\documentclass{article}

\usepackage[letterpaper, textwidth=5.5in, textheight=9in, centering]{geometry}
\usepackage{parskip}

\usepackage{microtype}
\usepackage{graphicx}
\usepackage{booktabs}
\usepackage{arydshln}
\usepackage{multirow}
\DeclareUnicodeCharacter{2212}{\textminus}
\DeclareUnicodeCharacter{2007}{\hphantom{0}}
\usepackage{capt-of}
\usepackage[section]{placeins}
\usepackage[font=small]{caption}

\usepackage{natbib}

\usepackage{amsmath}
\usepackage{amssymb}
\usepackage{mathtools}
\mathtoolsset{showonlyrefs}
\usepackage{amsthm}

\usepackage{physics}

\usepackage{enumitem}

\usepackage{algorithm}
\usepackage{algpseudocode}

\usepackage{import}

\usepackage{tikz}
\usetikzlibrary{positioning, arrows.meta, calc, fit, backgrounds}

\definecolor{linkblue}{rgb}{0,0.08,0.45}
\usepackage{hyperref}
\hypersetup{colorlinks, allcolors=linkblue}
\usepackage{zref-clever}
\zcsetup{cap, noabbrev}
\zcLanguageSetup{english}{
  type = assumption,
    Name-sg = Assumption,
    name-sg = assumption,
    Name-pl = Assumptions,
    name-pl = assumptions,
}

\theoremstyle{plain}
\newtheorem{theorem}{Theorem}[section]
\newtheorem{proposition}[theorem]{Proposition}

\theoremstyle{definition}

\theoremstyle{remark}
\newtheorem{remark}[theorem]{Remark}
\AddToHook{env/proposition/begin}{\zcsetup{countertype={theorem=proposition}}}
\AddToHook{env/lemma/begin}{\zcsetup{countertype={theorem=lemma}}}
\AddToHook{env/corollary/begin}{\zcsetup{countertype={theorem=corollary}}}
\AddToHook{env/definition/begin}{\zcsetup{countertype={theorem=definition}}}
\AddToHook{env/assumption/begin}{\zcsetup{countertype={theorem=assumption}}}
\AddToHook{env/remark/begin}{\zcsetup{countertype={theorem=remark}}}

\newcommand{\regime}[1]{{\small\texttt{#1}}}

\title{Neural De-Americanisation for Implied Volatility}

\author{%
  Ruben Wiedemann\thanks{Imperial College London, UK.}
  \and
  Antoine Jacquier\footnotemark[1]
  \and
  Lukas Gonon\thanks{University of St.\ Gallen, Switzerland.}
}
\date{December 2026}

\begin{document}

\maketitle

\begin{abstract}

De-Americanisation estimates the early-exercise premium in American option quotes to obtain pseudo-European prices for implied volatility surface construction.
The classical procedure fits a separate constant volatility to each contract and requires repeated numerical American pricing within a carry estimation loop.
In theory, a shared local volatility function accounts for the smile and term structure when valuing early exercise, but its calibration entails a coupled, computationally demanding, and ill-conditioned inverse problem.
We propose a neural approach that directly learns the map from an American option chain to pseudo-European implied volatilities and residual carry under this local volatility assumption.
We formulate a prior for American option chains by combining a generative volatility surface model learned from historical market data with samplers for interest rate and carry curves, discrete dividends, and bid--ask quotes.
A transformer trained on this prior approximates marginal posterior quantiles of implied volatility and carry.
After training, the transformer de-Americanises a real option chain in a single forward pass.
On out-of-sample 2025 chains across nineteen US equities, over 99\% of contracts reprice inside the quoted spread.
On near-the-money Puts beyond three months, where assuming constant volatility introduces the largest bias, this share is 98\%, compared with 88\% under the classical procedure.
At the same time, inference on CPU is more than an order of magnitude faster, by moving numerical American pricing to offline training data generation.

\end{abstract}

\section{Introduction}
\label{sec:introduction}

\paragraph{Options Markets and Volatility Surfaces}

US listed option volume reached a record 15.2 billion contracts in 2025.
Annual volumes in individual equity, ETF, and index options increased by 26.8\%, 21.9\%, and 20.3\%, respectively \citep{optionsclearingcorporationOCCAnnual20252026}.
As these markets continue to scale, the reliable construction of \emph{implied volatility surfaces} is a crucial and increasingly demanding operational problem.

Option prices are represented through Black--Scholes implied volatilities.
As a common industrial practice, a parametric curve, or \emph{volatility slice}, gives a finite-dimensional representation of the observed strike cross-section at each quoted expiry.
The slices, together with prescribed interpolation and extrapolation rules across expiries, define the implied volatility surface, which supports quotation, risk reporting, and downstream pricing.
Trading desks use established or proprietary slice models, whose parameters, regularity, and wing conventions reflect modelling choices refined for their markets.

\paragraph{American Options and De-Americanisation}

Options on major equity indices typically have European-style exercise, while options on individual stocks and ETFs have American-style exercise.
For a European option, implied volatility is obtained by matching the closed-form Black--Scholes price to the observed option price.
The inversion is a scalar root problem for which specialised numerical routines achieve machine precision at low computational cost \citep{jackelLetsBeRational2015}.
The same convention is extended to American options by fitting the volatility of the Black--Scholes model through its American pricing functional.
Repricing the option under European exercise removes the early-exercise premium estimated under this constant volatility, giving a \emph{pseudo-European} price.
Estimating a pseudo-European price for use in downstream data pipelines, such as volatility surface construction, is known as \emph{de-Americanisation}, and using American implied volatilities directly as European ones is the classical approach.

The classical approach has two pain points.
First, the American price is the value of an optimal stopping problem whose numerical evaluation by tree or PDE methods is computationally expensive.
Research effort has focused on alleviating this bottleneck by solving integral equations for the early-exercise boundary efficiently, but fast methods are established only for a constant interest rate and a continuous dividend yield \citep{andersenHighperformanceAmericanOption2016,andersenFastAmericanOption2021}.
Since the early-exercise premium depends on residual carry that must itself be inferred from American quotes, de-Americanisation requires an iterative procedure combining numerical American pricing, cash-dividend treatment, and carry estimation.
Second, using the American implied volatility as a European one splits the observed American price into an unobserved pseudo-European price and an early-exercise premium.
This decomposition rests on a separate constant-volatility assumption over the life of each contract, without accounting for how the smile and term structure affect early exercise.
This introduces a bias that becomes material at higher interest rates and also affects forward estimates derived from Put--Call parity.
\citet{burkovskaCalibrationAmericanOptions2018} quantify this model risk for American Put prices generated under CEV, Heston, and Merton models.

\paragraph{De-Americanisation Using Local Volatility}

The \emph{local volatility} model generalises the Black--Scholes model by making the instantaneous volatility of the underlying a deterministic function of time and current price.
This extension affords exact calibration to any arbitrage-free set of European option prices \citep{dupirePricingSmile1994}.
For de-Americanisation, local volatility therefore replaces the independent scalar volatility inversions of the classical approach with a single model of the underlying that parametrises the full space of arbitrage-free European surfaces.
However, inferring the local volatility function and residual carry jointly from American Calls and Puts is a coupled, high-dimensional inverse problem.
Solving it by iterative optimisation requires local volatility pricing across the option chain at each objective evaluation.
Moreover, a finite set of quotes observed to bid--ask precision does not uniquely identify a local volatility surface, so the result depends on consequential choices of surface parametrisation and regularisation.
Several works address the numerics of calibrating local volatility directly to American prices \citep{huangMathematicalProgrammingEquilibrium2000,crepeyCalibrationLocalVolatility2003a,achdouVolatilityCalibrationAmerican2004,demarcoLocalVolatilityAmerican2017,gongReconstructionLocalVolatility2023}, but the combination of repeated American pricing, high-dimensional optimisation, and dependence on regularisation choices limits adoption in practice and makes the constant-volatility shortcut the industry default.

More recently, \citet{pommergardlindNNDeAmericanizationEfficient2025} use a neural network to accelerate de-Americanisation within the local volatility class induced by a power-law SSVI family.
They learn a surrogate for the Put early-exercise premium to use in iterative surface calibration.
The approach is demonstrated at a single expiry under a constant interest rate, for an underlying without dividends.
In this special case, American Calls are European and Put--Call parity yields the European Put prices, which \citet{yaoJointArbitragefreeSmoothing2027} leverage to calibrate with European pricers only.

\paragraph{The Bayesian View}

Calibrating local volatility from a finite option chain is an underdetermined inverse problem for both European and American options.
One can regularise this inverse problem by favouring surfaces close to a reference model, penalising roughness, or restricting calibration to a finite-dimensional family.
In a Bayesian formulation, the prior over surfaces encodes the regularisation assumptions, and the observation model relates each surface to the quoted prices.
In the European setting, \citet{gupta2014robust} apply this formulation to a discretised local volatility model, while \citet{tegnerProbabilisticApproachNonparametric2019,yinBayesianUncertaintyQuantification2023} place a Gaussian process prior over a transformed local volatility function.
These works approximate a posterior distribution over surfaces by Markov chain Monte Carlo (MCMC), with posterior computation repeated for each observed European surface.

\paragraph{Neural De-Americanisation}

We propose to amortise the complete de-Americanisation map from an observed American option chain to its contractwise European implied volatilities and residual carry curve (whereas expiry forwards in liquid European markets follow directly from Put--Call parity, American early-exercise premia couple the forward and the volatility surface, so both must be inferred jointly).
To learn this map, we condition on the supplied interest rates and dividend forecasts and combine a joint prior over local volatility surfaces and residual carry curves with an observation model for American quotes.
This defines the joint distribution of an observed chain $\mathcal{O}^{\text{Am}}$ and the prediction target $Y$, either the European implied volatility of a given contract or the residual carry yield at a given expiry.
A conditional distribution model trained on repeated draws of $(Y,\mathcal{O}^{\text{Am}})$ under a proper distributional loss approximates $\mathbb{P}(Y\in\cdot\mid\mathcal{O}^{\text{Am}})$ throughout the prior-predictive distribution.
This is the principle of amortised simulation-based inference: the conditional distribution is learned from joint simulations rather than computed separately for each observed chain \citep{cranmerFrontierSimulationbasedInference2020,paigeInferenceNetworksSequential2016}.

\paragraph{Amortised Inference in Quantitative Finance}

In quantitative finance, amortised inference has precedents in two related settings. Firstly, for parametric models, \citet{hernandezModelCalibrationNeural2016} trains a neural network to map a fixed grid of swaption volatilities and a yield curve to point estimates of Hull--White parameters, using simulated training data from a distribution fitted to historical calibrations. \citet{brigoUncertaintyExplainabilityDeep2026} use neural ratio estimation to infer the posterior distribution of rough Heston parameters from a European implied volatility surface, under a uniform prior on a bounded parameter domain.
In both works, the observations lie on a fixed instrument grid and the unknown is a finite-dimensional parameter vector.
By contrast, neural surrogates for the pricing map of parametric stochastic and rough volatility models, learned pointwise in strike and expiry \citep{liuNeuralNetworkbasedFramework2019} or on a fixed expiry--strike grid \citep{horvathDeepLearningVolatility2021}, are also trained offline but accelerate online calibration rather than replace it.

Secondly, for European options, operator deep smoothing \citep{wiedemannOperatorDeepSmoothing2025} amortises surface construction from entire option snapshots, training directly on historical quotes.
Several works have since followed in this direction.
HyperIV \citep{yangHyperIVRealtimeImplied2025} and AddMart \citep{luoArbitrageFreeImpliedVolatility2026} likewise map quote sets directly to a surface, focusing on reconstruction from a small reference set of quotes and benchmarking against operator deep smoothing.
\citet{bucheggerArbitrageawareMultistepForecasting2026} use the trained operator deep smoothing model to preprocess SPX quotes into regular implied volatility grids for latent diffusion forecasting, where earlier generative surface models used linear interpolation or kernel smoothing \citep{contSimulationArbitrageFreeImplied2023,vuleticVolGANGenerativeModel2024}.
Relatedly, \citet{kratsiosAFNOUniversalCertifiablyArbitrageFree2026} construct a certifiably arbitrage-free operator learning framework for European Call price surfaces, demonstrated on parametric pricing maps.
The setting, however, remains European throughout, where forwards and implied volatilities follow directly from the quotes.
For American options, both depend on the early-exercise premium, which must be estimated jointly with them.

\paragraph{Contributions}

Our approach extends operator deep smoothing to American options, where the pseudo-European implied volatilities and forwards are unobserved and inference must therefore be learned from simulations.
Compared with amortised calibration of parametric models, this presents two principal challenges.
First, the unknown is function-valued, so the prior must range over implied volatility surfaces as varied as those observed in markets, each inducing a Dupire local volatility under which American options are priced.
For each surface, it must then generate a complete American option snapshot, from contract listings, spot, interest rate and carry curves, and dividend schedules through to realistic bid and ask quotes.
Second, the inference architecture must process variable-size American option snapshots comprising quotes, spot, interest rates, and dividends (with varying numbers of contracts, expiries, and dividend events), respect their set structure, and return conditional distributions for a variable collection of implied volatility and carry queries.
Transformers provide a natural architecture \citep{vaswaniAttentionAllYou2017}, while the prior-data fitted network principle supplies the corresponding recipe of training on simulated data and applying the network directly to market data \citep{mullerTransformersCanBayesian2022,hollmann2025accurate,quTabICLv2BetterFaster2026}.

In summary, this paper makes the following contributions:
\begin{itemize}

    \item We formulate local volatility de-Americanisation as Bayesian inference over the pseudo-European implied volatility surface and residual carry curve. We specify the joint distribution through a generative prior over complete American option snapshots, combining a learned implied volatility surface model with samplers for contract listings, interest rates, residual carry, discrete dividends, and bid--ask quotes.

    \item We amortise this inference with a transformer tailored to option chains, the \emph{Volformer}, trained on draws from this prior. In a single forward pass, it returns posterior quantiles of pseudo-European implied volatilities and residual carry yields, moving the expensive American pricing calculations offline into data generation and reducing inference time by more than an order of magnitude relative to the classical approach with a finite-difference pricer. The Volformer also inherits the inductive bias of the surface prior: the predicted implied volatilities are smoothed across the option chain and can be queried beyond the observed contracts, lifting the representation away from the irregular and noisy quote set obtained under the classical approach.

    \item We show that the Volformer transfers to out-of-sample market snapshots from 2025 across nineteen US equities, including stressed volatility regimes and four underlyings excluded from the surface prior. Under local volatility, it reprices more than 99\% of contracts inside the observed bid--ask spread, against 98\% for classical de-Americanisation, with the largest advantage on near-the-money Puts beyond three months (98\% against 88\%).

    \item We analyse how the volatility smile and term structure bias classical de-Americanisation and the resulting carry estimates. In controlled experiments on prior samples and SSVI surfaces, the Volformer corrects these distortions and provides calibrated posterior uncertainty on the prior. On market data, we find the same bias in inferred forwards, long-dated Puts, and short-dated expiries around earnings, and show that the Volformer avoids it.
\end{itemize}

\paragraph{Outline}

\zcref{sec:background} reviews equity modelling and option pricing under local volatility, implied volatility smoothing, and classical de-Americanisation.
\zcref{sec:method} formulates de-Americanisation as posterior inference, specifies the prior over American snapshots, and describes the inference network and the subsequent European surface and carry fit.
\zcref{sec:results} evaluates the method on samples from the prior and on market data and analyses its computational cost.
The appendices detail static arbitrage conditions (\zcref{sec:static-arbitrage}), numerical pricing of American options (\zcref{sec:american-option-pricing}), market data processing (\zcref{sec:market-snapshot-preparation}), the complete prior (\zcref{sec:prior}), the inference network and its training (\zcref{sec:inference-network}), and repricing results by ticker and across three market periods (\zcref{sec:market-results-by-name,sec:market-periods}).
\section{Background}
\label{sec:background}

We review the fundamental concepts of option pricing and de-Americanisation, focusing on equity underlyings: individual shares (like AAPL), equity ETF shares (like SPY or QQQ), and price return equity indices (like SPX or NDX).

\subsection{Option Pricing}
\label{sec:option-pricing}

\subsubsection{Equity Modelling}
\label{sec:equity-modelling}

We consider a single equity underlying and fix a valuation date $T_0$ and time horizon $\overline{T}$.
We model its price over $[T_0, \overline{T}]$ by a process $(S_T)_{T \in [T_0, \overline{T}]}$ on a filtered probability space $(\Omega, \mathcal{F}, (\mathcal{F}_T)_{T \in [T_0, \overline{T}]}, \mathbb{Q})$ satisfying the usual conditions, with~$\mathbb{Q}$ a risk-neutral measure under which~$\mathbb{E}$ denotes expectation.
We follow the equity model of \citet{buehlerVolatilityDividendsVolatility2010}, specialised to the case without default risk.

\paragraph{Forward: Interest, Carry, Dividends}

We assume that the instantaneous risk-free interest rate $r = (r_T)_{T \in [T_0, \overline{T}]}$ and carry rate $q = (q_T)_{T \in [T_0, \overline{T}]}$ are deterministic.
The interest rate $r$ determines the accrual of the money-market account
\begin{equation}\label{eq:money-market-account}
    B_T
    =
    \exp\!\left(\int_{T_0}^T r_{T'}\,\mathrm{d}T'\right),
\end{equation}
which is the numeraire associated with $\mathbb{Q}$.
The carry rate $q$ measures the continuously accrued proportional income associated with holding and lending the underlying.
In addition, the underlying may pay dividends with deterministic ex-dividend dates $T_0 < T^\text{div}_1 < \cdots < T^\text{div}_{I^\text{div}}$.
Dividend $i$ has deterministic coefficients $\alpha_i \geq 0$ and $\beta_i \in [0,1)$, specifying its cash component and its proportional component (\emph{cash dividend} and  \emph{proportional dividend}).
The total payment is $\alpha_i+\beta_i S_{T^\text{div}_i-}$, so the ex-dividend price satisfies $S_{T^\text{div}_i}=(1-\beta_i)S_{T^\text{div}_i-}-\alpha_i$.
Under this structure, cash-and-carry replication gives the delivery-$T$ forward price \citep[Appendix~A.1]{buehlerVolatilityDividendsVolatility2010}
\begin{equation}\label{eq:forward}
    F_T = R_T\, S_{T_0} - \sum_{T^\text{div}_i \leq T} \frac{R_T}{R_{T^\text{div}_i}}\, \alpha_i,
\end{equation}
where
\begin{equation}\label{eq:growth-factor}
    R_T := \exp\!\left(\int_{T_0}^T (r_{T'} - q_{T'})\,\mathrm{d}T'\right)
    \prod_{T^\text{div}_i \leq T} (1-\beta_i).
\end{equation}
The cash components of the dividends still to be paid after $T$ determine the \emph{dividend floor}
\begin{equation}\label{eq:dividend-floor}
    D_T = R_T \sum_{T^\text{div}_i > T} \frac{\alpha_i}{R_{T^\text{div}_i}}.
\end{equation}
We assume $S_{T_0}>D_{T_0}$, so that $F_T-D_T=R_T(S_{T_0}-D_{T_0})>0$ for all $T$.

Near-term dividends are modelled as cash and transition to proportional dividends at longer horizons, becoming fully proportional from a fixed date $T^\text{blend}$ onwards.
Thus $\alpha_i=0$ whenever $T_i^\text{div}\geq T^\text{blend}$.
For an option expiring at $T$, dividends beyond $\max(T,T^\text{blend})$ affect neither the forward nor the dividend floor at any exercise time and therefore do not need to be projected.

\paragraph{Stock Price Normalisation and Modelling}

We measure time from the valuation date $T_0$ and write $t=T-T_0\in[0,\bar{t}]$, where $\bar{t}:=\overline{T}-T_0$.
We define the \emph{normalised stock price} by
\begin{equation}\label{eq:pure-stock}
    M_t := \frac{S_{T_0+t} - D_{T_0+t}}{F_{T_0+t} - D_{T_0+t}}.
\end{equation}
Under the risk-neutral measure $\mathbb{Q}$, $M$ is a non-negative local martingale with $M_0=1$, termed the ``pure stock price'' in \cite{buehlerVolatilityDividendsVolatility2010}.
The stock price therefore admits the decomposition
\begin{equation}\label{eq:pure-stock-decomposition}
    S_{T_0+t} = (F_{T_0+t} - D_{T_0+t})\, M_t + D_{T_0+t},
\end{equation}
where the forward $F_{T_0+t}$ and dividend floor $D_{T_0+t}$ are deterministic and account for the dividend jumps of $S$, while $M$ is continuous across ex-dividend dates.
This makes $M$ the natural target for modelling and simulation.
We focus on diffusive models
\begin{equation}\label{eq:pure-stock-diffusion}
    \mathrm{d}M_t = M_t \, \nu_t\, \mathrm{d}W_t, \qquad M_0 = 1,
\end{equation}
with $W$ a $\mathbb{Q}$-Brownian motion and $\nu$ a non-negative instantaneous volatility process.
The process $\nu$ may depend on the underlying price and additional stochastic factors, encompassing local, stochastic, and local-stochastic volatility models \citep{gatheralVolatilitySurfacePractitioners2006}.
We require $M$ to be a strictly positive true martingale.\footnote{A sufficient condition is Novikov's condition, $\mathbb{E}\left[\exp\left(\frac{1}{2}\int_0^{\bar{t}}\nu_t^2\,\mathrm{d}t\right)\right]<\infty$.}
It is then convenient to use log-coordinates $X_t = \log M_t$, so that
\begin{equation}\label{eq:log-pure-stock-diffusion}
    \mathrm{d}X_t = \nu_t\, \mathrm{d}W_t - \frac{1}{2} \nu_t^2\, \mathrm{d}t, \qquad X_0 = 0.
\end{equation}

\subsubsection{European and American Options}
\label{sec:european-american-options}

\paragraph{Options}

A \emph{Call} option grants its holder the right to buy the underlying security at a fixed \emph{strike} $K \in (0,\infty)$, while a \emph{Put} option grants the corresponding right to sell.
At stock price $s$, the \emph{intrinsic value} is the payoff from exercise, $I_+(s;K):=(s-K)^+$ for a Call and $I_-(s;K):=(K-s)^+$ for a Put.
The \emph{exercise style} specifies the admissible exercise times relative to the option's \emph{expiry} $T^\text{exp} \in (T_0,\overline{T}]$: a \emph{European} option may be exercised only at $T=T^\text{exp}$, whereas the exercise time of an \emph{American} option may be any $(\mathcal{F}_T)$-stopping time valued in $[T_0, T^\text{exp}]$.
We write $t = T^\text{exp} - T_0$ for the option's time to expiry.

Options are listed at fixed expiries $T_1<\cdots<T_I$ (on daily, weekly, monthly, and quarterly schedules, depending on the underlying), with a dense range of strikes $K_{i,1}<\cdots<K_{i,J_i}$ at each expiry.
We enumerate the listed contracts by $m=1,\ldots,M$, with expiry and strike indices $i(m)$ and $j(m)$, so that $K_m=K_{i(m),j(m)}$.
\emph{Out-of-the-money} (OTM) options (Puts with $K<F_T$ and Calls with $K>F_T$) tend to be more liquid, so quotes at low strikes may be available only for Puts and at high strikes only for Calls.
Puts with $K>F_T$ and Calls with $K<F_T$ are \emph{in the money} (ITM), and options with $K=F_T$ are \emph{at the money} (ATM).

\paragraph{Payoff Functions}

We define discounted payoff functions in the log-coordinates of \eqref{eq:log-pure-stock-diffusion},
\begin{equation}\label{eq:payoff-function}
    g \colon [0, \bar{t}]\times\mathbb{R}\to\mathbb{R}.
\end{equation}
For a Call or Put of strike $K$, $g_\pm(t,x;K)$ gives the intrinsic value at exercise time $T_0+t$ and log-price $X_t=x$, discounted to $T_0$:
\begin{equation}\label{eq:pure-stock-payoff}
    g_\pm(t,x;K)
    =
    B^{-1}_{T_0+t}\,
    I_\pm\!\left((F_{T_0+t}-D_{T_0+t})e^x+D_{T_0+t};K\right).
\end{equation}
European and American options of any expiry can be priced using $g_+$ and $g_-$; expiry and exercise style enter through the admissible exercise times in the pricing functionals defined below.

\paragraph{European Pricing}

Consider a European option with payoff function $g$ and expiry $T$ (and time to expiry $t = T - T_0$).
Its risk-neutral price is
\begin{equation}\label{eq:european-pricing-functional}
    \pi_\nu^{\text{Eu}}(t;g)
    :=
    \mathbb{E}\!\left[g(t,X_{t})\right],
\end{equation}
where we make the dependence on the volatility process $\nu$ explicit.
The European Call and Put prices are
\begin{equation}\label{eq:european-call-recovery}
c(T, K)
:=
\pi_\nu^{\text{Eu}}(t;g_+(\cdot,\cdot;K))
\qquad\text{and}\qquad
p(T, K)
:=
\pi_\nu^{\text{Eu}}(t;g_-(\cdot,\cdot;K)).
\end{equation}

European Call and Put pricing reduces to Call pricing on the normalised stock $M = \exp(X)$ in a market with zero interest and carry rates, and no dividends, at the \emph{normalised strike}
\begin{equation}\label{eq:pure-moneyness}
    \kappa := \frac{K - D_{T}}{F_{T} - D_{T}}.
\end{equation}
Since $M$ has unit forward, we also call $\kappa$ the \emph{moneyness} of an option on $S$ with expiry $T$ and strike $K$.
The Call price in this normalised market is
\begin{equation}\label{eq:undiscounted-call}
    u(t, \kappa) := \mathbb{E}\!\left[\left(M_t - \kappa\right)^+\right].
\end{equation}
From \eqref{eq:pure-stock-payoff}, we recover the nominal Call price by
\begin{equation}\label{eq:pricing-coordinates}
    c(T, K)
    =
    B^{-1}_{T}\, (F_{T} - D_{T}) \, u(t, \kappa).
\end{equation}
By Put--Call parity, the European Put price is
\begin{equation}\label{eq:put-pricing-coordinates}
    p(T, K)
    =
    B^{-1}_{T}\, (F_{T} - D_{T}) \, \bigl(u(t, \kappa) + \kappa - 1\bigr).
\end{equation}

A nominal strike $K\leq D_T$ corresponds to a normalised strike $\kappa\leq0$.
Since $M_t\geq0$ and $\mathbb{E}[M_t]=1$, the payoff expectation gives $u(t,\kappa)=1-\kappa$ for these strikes.
Thus $c(T,K)=B_T^{-1}(F_T-K)$ and $p(T,K)=0$.

\begin{remark}[Index Moneyness]
For broad price return indices such as SPX, whose dividends are spread over many constituents and ex-dividend dates, a common market convention is to account for them through the carry rate $q$, rather than through index-level cash dividends $\alpha_i$.
Setting $\alpha_i=0$ in \eqref{eq:forward} and \eqref{eq:dividend-floor} gives $D_T=0$.
The moneyness in \eqref{eq:pure-moneyness} then reduces to $\kappa=K/F_{T}$.
Indices whose constituents pay dividends on a few common dates, such as the KOSPI 200 and the Nikkei 225, are better represented by index-level cash dividends.
\end{remark}

\paragraph{American Pricing}

Consider an American option with payoff function $g$ and time to expiry $t$.
Let~$\mathcal{T}_{[0,t]}$ denote the set of admissible stopping times taking values in $[0,t]$.
The risk-neutral price of the option is
\begin{equation}\label{eq:american-pricing-functional}
    \pi_\nu^{\text{Am}}(t;g)
    :=
    \sup_{\tau\in\mathcal{T}_{[0,t]}}
    \mathbb{E}\!\left[g(\tau,X_\tau)\right].
\end{equation}
\citet{longstaffValuingAmericanOptions2001} approximate the solution of this optimal stopping problem by least-squares Monte Carlo.
The American Call and Put prices receive the shorthand notation
\begin{equation}\label{eq:american-risk-neutral-price}
C(T, K) :=\pi_\nu^{\text{Am}}(t;g_+(\cdot,\cdot;K))
\qquad\text{and}\qquad
P(T, K) :=
\pi_\nu^{\text{Am}}(t;g_-(\cdot,\cdot;K)).
\end{equation}

\paragraph{Early-Exercise Premium}

The difference between the American and European price is the \emph{early-exercise premium} (EEP),
\begin{equation}\label{eq:early-exercise-premium}
    \varepsilon_\nu(t;g)
    :=
    \pi_\nu^{\text{Am}}(t;g) - \pi_\nu^{\text{Eu}}(t;g) \geq 0.
\end{equation}
For a model $\nu$ fitted to the observed prices $\pi_m$ of a collection of American options with payoff functions~$g_m$ and times to expiry~$t_{i(m)}$, that is, $\pi_\nu^{\text{Am}}(t_{i(m)};g_m)\approx\pi_m$, we call $\pi_\nu^{\text{Eu}}(t_{i(m)};g_m)$ their \emph{pseudo-European} prices under $\nu$.
They remove the early-exercise premium implied by $\nu$.

\subsubsection{Implied Volatility}
\label{sec:implied-volatility}

\paragraph{Black--Scholes}

For the \emph{Black--Scholes model} \citep{blackPricingOptionsCorporate1973}, the constant-volatility case $\nu \equiv \sigma$ of \eqref{eq:pure-stock-diffusion} (so $X^\sigma_t$ is Gaussian), the normalised Call price \eqref{eq:undiscounted-call} has the closed form
\begin{equation}\label{eq:black-scholes-formula}
    u(t, \kappa)
    = \text{BS}^{\text{Eu}}_+(t, k, \sigma)
    := \Phi\!\left(d_1(t, k, \sigma)\right) - e^k\, \Phi\!\left(d_2(t, k, \sigma)\right),
\end{equation}
the \emph{Black--Scholes formula} in the \emph{log-moneyness} $k = \log \kappa$; here
\begin{equation}\label{eq:normalizing-transforms}
    d_1(t, k, \sigma)
    =
    \frac{-k}{\sigma \sqrt{t}} + \frac{1}{2} \sigma \sqrt{t},
    \qquad
    d_2(t, k, \sigma)
    =
    \frac{-k}{\sigma \sqrt{t}} - \frac{1}{2} \sigma \sqrt{t},
\end{equation}
and $\Phi$ denotes the cumulative distribution function of the standard Normal distribution.

\paragraph{Implied Volatility}

Although volatility is not constant, the Black--Scholes model remains an important reference point, defining \emph{implied volatility}: the volatility parameter $\hat\sigma$ that, when inserted into the Black--Scholes formula, reproduces a given European Call option price $\pi$:
\begin{equation}\label{eq:european-implied-volatility}
    \pi_{\hat{\sigma}}^{\text{Eu}}\!\left(t;g_+(\cdot,\cdot;K)\right) =\pi.
\end{equation}
Indeed,
\begin{equation*}
    (0, \infty) \to ((1 - \kappa)^+, 1), \quad \sigma \mapsto  \text{BS}^{\text{Eu}}_+(t,k,\sigma)
\end{equation*}
is smooth, strictly increasing, and onto, so the implied volatility exists and is unique, as long as $\pi$ lies in the interior of the no-arbitrage price bounds \eqref{eq:european-price-bounds}.
Implied volatility is defined analogously for Puts; by Put--Call parity, European Call and Put prices define the same implied volatility.
Considering options across different strikes and expiries gives an \emph{implied volatility surface}, which we denote by $v(t,k)$, with total implied variance $w(t,k) = t\,v(t,k)^2$.

Standard root-finding methods such as bisection, Newton's method, and Halley's method apply to \eqref{eq:european-implied-volatility}.
The \emph{Let's Be Rational} algorithm uses a fixed number of iterations to recover implied volatility to the accuracy attainable in double precision~\citep{jackelLetsBeRational2015}.

\paragraph{American Implied Volatility}

The concept of implied volatility can be applied to American options by replacing the European Black--Scholes pricing functional in \eqref{eq:european-implied-volatility} with the American pricing functional.
Given American Call and Put prices $\pi_\pm$, an \emph{American implied volatility} $\hat{\sigma}_\pm>0$ is a solution of
\begin{equation}\label{eq:american-flat-vol-inversion}
    \pi_{\hat{\sigma}_\pm}^{\text{Am}}
    \!\left(t;g_\pm(\cdot,\cdot;K)\right)
    =
    \pi_\pm.
\end{equation}
The European uniqueness argument does not carry over, as the American pricing map
\begin{equation}\label{eq:flat-vol-american-pricer}
    \sigma
    \longmapsto
    \pi_\sigma^{\text{Am}}
    \!\left(t;g_\pm(\cdot,\cdot;K)\right)
\end{equation}
is non-decreasing, but not necessarily strictly increasing (when the American option is already in the immediate exercise region).
Thus, \eqref{eq:american-flat-vol-inversion} may have several solutions.
Even when the Call and Put of the same strike each define a unique implied volatility, the two can differ.

Implied volatility \eqref{eq:american-flat-vol-inversion} is commonly computed by bisection applied to \eqref{eq:flat-vol-american-pricer}.
A classical implementation of~\eqref{eq:flat-vol-american-pricer} relies on recombining binomial trees.
Alternatively, the early-exercise premium admits an integral representation in terms of the boundary of the exercise region (\zcref{thm:early-exercise-premium}).
Under a constant interest rate and continuous dividends, modern fast Black--Scholes American pricers compute this boundary by fixed-point or Jacobi--Newton iterations and evaluate the resulting integral by high-order quadrature \citep{andersenHighperformanceAmericanOption2016,andreasenAmericanOptionPricing2021}.
\citet{liuNeuralNetworkExtract2021} approximate the inverse of \eqref{eq:flat-vol-american-pricer} by a neural network under the same assumptions.

\subsection{Local Volatility}
\label{sec:local-volatility}

\subsubsection{The Local Volatility Model}
\label{sec:lv-model}

\paragraph{Local Volatility Dynamics}

The local volatility model assumes that the instantaneous volatility is a deterministic function of time and current price:
\begin{equation}\label{eq:local-volatility-model}
    \mathrm{d}X_t = a(t, X_t)\, \mathrm{d}W_t - \frac{1}{2} a^2(t, X_t)\, \mathrm{d}t, \qquad X_0 = 0,
\end{equation}
with $W$ a $\mathbb{Q}$-Brownian motion.
The function $a \colon [0, \bar{t}] \times \mathbb{R} \to (0, \infty)$ is the \emph{local volatility function} (and $a^2$ the \emph{local variance}), which enters \eqref{eq:log-pure-stock-diffusion} as $\nu_t = a(t, X_t)$.
We assume $a$ is sufficiently regular so that \eqref{eq:local-volatility-model} admits a unique strong solution for which $M = e^X$ is a true martingale.\footnote{A sufficient condition is that $a$ is Borel measurable and locally Lipschitz continuous in $x$, with $a^2$ of at most linear growth in $x$, uniformly in $t \in [0, \bar{t}]$.}

\paragraph{Dupire's Equation}

If the local volatility function $a$ is sufficiently regular, then the normalised Call price surface \eqref{eq:undiscounted-call} satisfies \emph{Dupire's forward PDE} \citep{dupirePricingSmile1994},
\begin{equation}\label{eq:dupire-forward}
    \partial_t u(t,\kappa)
    =
    \frac{1}{2}
    a^2(t,\log\kappa)\,
    \kappa^2\partial_\kappa^2u(t,\kappa),
    \qquad t\in(0,\bar{t}),\quad \kappa>0.
\end{equation}
Wherever $\partial_\kappa^2u(t,\kappa)>0$, rearranging gives \emph{Dupire's equation}
\begin{equation}\label{eq:dupire-price}
    a^2(t,x)
    =
    \left.
    \frac{\partial_tu(t,\kappa)}
         {\frac{1}{2}\kappa^2\partial_\kappa^2u(t,\kappa)}
    \right|_{\kappa=e^x}.
\end{equation}

Now, let $v$ denote the implied volatility surface obtained from $u$.
Inserting $u(t, \kappa) = \text{BS}^{\text{Eu}}_+(t, k, v(t, k))$ into Dupire's equation~\eqref{eq:dupire-price} gives the implied volatility form \citep{gatheralVolatilitySurfacePractitioners2006}
\begin{equation}\label{eq:dupire}
    a^2(t, x)
    =
    \left.
    \frac{\mathcal{C}_\text{cal}[t v^2](t,k)}
         {\mathcal{C}_\text{str}[t v^2](t,k)}
    \right|_{k=x}
\end{equation}
where
\begin{align}
    \mathcal{C}_\text{cal}[w]
    &:=
    \partial_t w,
    \label{eq:calendar-arb}
    \\
    \mathcal{C}_\text{str}[w]
    &:=
    \left(1-\frac{k\,\partial_k w}{2w}\right)^2
    -
    \frac{(\partial_k w)^2}{4}
    \left(\frac{1}{w}+\frac{1}{4}\right)
    +
    \frac{\partial_k^2 w}{2}.
    \label{eq:butterfly-tv}
\end{align}
Non-negativity of both operators, together with a growth bound on total variance as $k \to \infty$, ensures that the implied volatility surface is free of static arbitrage \citep{gatheralArbitragefreeSVIVolatility2014,roperArbitrageFreeImplied2010}; see \zcref{sec:european-option-properties} for details.

\paragraph{Local Stochastic Volatility}

A \emph{local stochastic volatility model} takes $\nu_t=L(t,X_t)\sqrt{V_t}$ in~\eqref{eq:log-pure-stock-diffusion}, where $L$ is a deterministic \emph{leverage function} and $V$ is a non-negative variance factor, for example a Heston variance process \citep{hestonClosedformSolutionOptions1993}.
To reproduce a European surface with Dupire local volatility $a$, the leverage function must satisfy \citep[Chapter~12]{bergomiStochasticVolatilityModeling2015}
\begin{equation}\label{eq:lsv-leverage}
    L^2(t,x)\,\mathbb{E}\!\left[V_t \mid X_t=x\right] = a^2(t,x).
\end{equation}
Under this condition the two models have the same marginal law of $X_t$ at each expiry and hence the same European prices \citep{gyongyMimickingOnedimensionalMarginal1986}.
\citet{cuchieroGenerativeAdversarialNetwork2020} parametrise the leverage function by neural networks and calibrate it directly to European option prices.

\subsubsection{Local Volatility Calibration}
\label{sec:lv-calibration}

Local volatility calibration is a classical inverse problem.
A collection of calibration instruments $\mathcal{I}$ defines a pricing operator $\Pi(\cdot;\mathcal{I})$ that maps a local volatility surface $a$ to the corresponding model prices for their respective payoff functions.
Given observed prices $\pi$ for these instruments, calibration seeks a surface for which $\Pi(a;\mathcal{I})$ reproduces $\pi$.

In the idealised problem, Call prices are specified continuously at every strike and expiry, and Dupire's equation recovers the local variance exactly.
\citet[Theorem~5.4]{crepeyCalibrationLocalVolatility2003} shows that convergence of prices and their derivatives appearing in Dupire's equation does not guarantee convergence of the first (log-strike) derivatives of the local variances.
In practice, the observations are given by a finite number of quoted contracts and only to bid--ask precision.
This restriction of $\Pi$ additionally leaves infinitely many degrees of freedom in the local volatility surface undetermined.
\citet{crepeyCalibrationLocalVolatility2003} stabilises the inverse through Tikhonov regularisation, a special case of
\begin{equation}\label{eq:regularised-calibration}
    \widehat{a}
    \in
    \operatorname*{arg\,min}_{a}
    \;
    d\bigl(\Pi(a;\mathcal{I}),\pi\bigr)^2
    +
    \lambda_{\mathcal{R}}\,\mathcal{R}(a).
\end{equation}
Here $d$ measures the pricing discrepancy and $\mathcal{R}$ is a penalty term.
A finite-dimensional parametrisation provides regularisation by limiting the surface's degrees of freedom in the minimisation \eqref{eq:regularised-calibration}.

\paragraph{Calibration from European Options}

The ill-conditioning of Dupire's equation \eqref{eq:dupire} means that estimating its derivative terms by finite differences directly from market data produces unstable local variance surfaces and may make the inferred variance negative or undefined.
Practitioners stabilise \eqref{eq:dupire} by fitting a smooth surface parametrisation to the observed prices.
In implied volatility coordinates, this procedure is known as \emph{implied volatility smoothing}.
The fitted parametrisation provides stable derivatives for Dupire's equation and is of independent use as a finite-dimensional representation of the European option market for quotation, interpolation, and risk reporting.
For a sufficiently differentiable candidate implied volatility surface $v$, we denote by $a_\text{dup}[v]$ the local volatility inferred through Dupire's equation \eqref{eq:dupire}, wherever the numerator and denominator are positive:
\begin{equation}\label{eq:dupire-map}
    a_\text{dup}[v](t,x)
    :=
    \left.
    \sqrt{
        \frac{\mathcal{C}_\text{cal}[t v^2](t,k)}
             {\mathcal{C}_\text{str}[t v^2](t,k)}
    }
    \right|_{k=x}.
\end{equation}

Calibrating a local volatility parametrisation directly through~\eqref{eq:regularised-calibration} requires evaluating $\Pi(a;\mathcal{I})$ by numerical pricing, typically via PDE methods, at every optimisation step.
Implied volatility smoothing instead parametrises the implied volatility surface $v$, so model prices at the quoted contracts reduce to pointwise evaluation of the Black--Scholes formula~\eqref{eq:black-scholes-formula}, and Dupire's equation~\eqref{eq:dupire-map} yields the local volatility surface analytically once $v$ is fitted.
In exchange, ensuring that $a_\text{dup}[v]$ is well defined and positive imposes the nonlinear differential constraints $\mathcal{C}_\text{cal}[t v^2] > 0$ and $\mathcal{C}_\text{str}[t v^2] > 0$ on the parametrisation of $v$.
We explore the resulting engineering challenge of implied volatility smoothing in \zcref{sec:iv-smoothing}.

\paragraph{Calibration from American Options}

American option prices admit no analogue of Dupire's explicit inverse.
Evaluating model prices under a candidate local volatility surface therefore requires solving the optimal stopping problem~\eqref{eq:american-pricing-functional} for the quoted contracts at every step of the calibration.
Numerically, this entails backward induction on a tree or solving a free-boundary obstacle problem (see \zcref{sec:american-option-pricing}) repeatedly throughout the optimisation.
Evaluating the payoffs~\eqref{eq:pure-stock-payoff} also requires the forward~\eqref{eq:forward} and dividend floor~\eqref{eq:dividend-floor}, for which we take spot, interest rates, and dividend forecasts as given.
The residual carry curve $q$ primarily represents borrow, which is difficult to observe directly, but also absorbs misspecifications (spot synchronisation errors or incorrect dividend forecasts).\footnote{Implied dividend rates rely on the deliberate omission of discrete dividends, whose effect is instead represented through carry.}
Unlike in the European case, where Put--Call parity pins down the forwards independently of the volatility surface, we therefore infer $q$ jointly with the surface from the option quotes through the calibration objective
\begin{equation}\label{eq:american-calibration-objective}
    \mathcal{J}^\text{Am}(a,q)
    :=
    d\bigl(\Pi^\text{Am}(a;\mathcal{I}_q),\pi\bigr)^2
    +
    \lambda_{\mathcal{R}}\,\mathcal{R}(a,q),
\end{equation}
where the notation $\mathcal{I}_q$ indicates that the payoff functions depend on $q$.
The fitted surface and carry satisfy
\begin{equation}\label{eq:american-calibration}
    (\widehat{a},\widehat{q})
    \in
    \operatorname*{arg\,min}_{a,\,q}
    \mathcal{J}^\text{Am}(a,q).
\end{equation}

Rather than parametrise local volatility directly in~\eqref{eq:american-calibration}, one may reuse an implied volatility parametrisation $v$ from European markets via $a = a_\text{dup}[v]$.
This preserves existing surface infrastructure and established modelling choices for smile shape, regularity, interpolation, and extrapolation.
However, evaluating $\Pi^\text{Am}(a_\text{dup}[v];\mathcal{I}_q)$ requires $\mathcal{C}_\text{cal}[t v^2] > 0$ and $\mathcal{C}_\text{str}[t v^2] > 0$ at every iterate; otherwise $a_\text{dup}[v]$ in~\eqref{eq:dupire-map} is undefined and the American options cannot be priced.
Fitting $v$ directly to American quotes therefore combines repeated numerical American pricing with strict differential constraints throughout the optimisation, making~\eqref{eq:american-calibration} hard to productionise.

\subsection{Implied Volatility Smoothing}
\label{sec:iv-smoothing}

\paragraph{European Market Snapshots}
\label{sec:european-snapshot}

In liquid European option markets, Put--Call parity pins down the expiry forwards and discount factors from nominal quotes independently of the volatility surface.
Given dividend forecasts as an additional input, nominal option prices can then be inverted to implied volatilities~\eqref{eq:european-implied-volatility} prior to surface fitting.
At a fixed valuation date $T_0$, a processed European option snapshot accordingly records each expiry's forward $F_i=F_{T_0+t_i}$, discount factor $B_i^{-1}=B_{T_0+t_i}^{-1}$, and dividend floor $D_i=D_{T_0+t_i}$, alongside the bid, mid, and ask implied volatilities of the out-of-the-money contract at each strike:
\begin{equation}\label{eq:european-snapshot}
    \mathcal{O}^{\text{Eu}}
    =
    \left\{
        \left(
            t_i,F_i,B_i^{-1},D_i,
            \left\{
                \left(k_{i,j},\sigma_{i,j}^{\text{bid}},\sigma_{i,j}^{\text{mid}},\sigma_{i,j}^{\text{ask}}\right)
            \right\}_{j=1}^{J_i}
        \right)
    \right\}_{i=1}^{I}.
\end{equation}
See \zcref{sec:option-data-processing} for details.

\paragraph{Volatility Slice Parametrisations}

Market data are naturally slicewise: for each quoted expiry there is a dense cross-section of strikes, while the expiry grid itself is sparse and irregular.
A common practice is to represent each quoted expiry $t_i$ by a parametric shape model $\varphi_\text{IV}$ with parameters $p_i\in\mathbb{R}^{c_p}$:
\begin{equation*}
    v_i(k)
    :=
    \varphi_\text{IV}(k/\sqrt{t_i};p_i),
    \qquad
    w_i(k)
    :=
    t_i v_i(k)^2.
\end{equation*}
The parameters at all expiries form the joint array
\begin{equation}
    \vb{p}
    =
    (p_1,\ldots,p_I)
    \in\mathbb{R}^{I\times c_p}.
\end{equation}

An influential early shape model is the stochastic volatility inspired (SVI) parametrisation~\citep{gatheralParsimoniousArbitragefreeImplied2004}, with parameters $p=(a,b,\rho,m,\xi)$ and
\begin{equation}
    \varphi_\text{SVI}(x;p)
    =
    \sqrt{
        a
        +
        b\left\{
            \rho(x-m)
            +
            \sqrt{(x-m)^2+\xi^2}
        \right\}
    },
\end{equation}
which requires $b\geq0$, $|\rho|<1$, $\xi>0$, and $a+b\xi\sqrt{1-\rho^2}\geq0$ for $\varphi_\text{SVI}$ to be well-defined.

The slices are commonly assembled into a surface by linear interpolation of total variance between adjacent expiries: for $i = 1, \dots, I$,
\begin{equation}\label{eq:total-var-interp}
    \begin{aligned}
        w(t,k;\vb{p})
        &:=(1-\lambda)w_{i-1}(k;p_{i-1})+\lambda w_i(k;p_i),
        \quad \lambda:=\frac{t-t_{i-1}}{t_i-t_{i-1}},
        \quad t\in[t_{i-1},t_i],\\
        v(t,k;\vb{p})
        &:=\sqrt{w(t,k;\vb{p})/t},
    \end{aligned}
\end{equation}
where $t_0 = 0$ and $w_0 \equiv 0$.

\paragraph{Surface Calibration}

Given a European option snapshot $\mathcal{O}^{\text{Eu}}$~\eqref{eq:european-snapshot}, we calibrate the parametric surface $v(\cdot;\vb{p})$ to implied volatility estimates $\widehat{\boldsymbol{\sigma}}=(\widehat{\sigma}_{i,j})$ derived from the quotes (typically $\widehat{\sigma}_{i,j}=\sigma_{i,j}^{\text{mid}}$).
This takes the form of minimising a weighted loss subject to the static arbitrage constraints $\mathcal{C}=(\mathcal{C}_{\text{cal}},\mathcal{C}_{\text{str}})$ and with a regularisation term $\mathcal{R}$:
\begin{equation}\label{eq:iv-surface-calibration-objective}
    \begin{aligned}
        \text{minimise}\quad
        &\mathcal{J}^{\text{IV}}(\vb{p};\vb{t},\vb{k},\widehat{\boldsymbol{\sigma}})
        :=
        \sum_{i=1}^{I}\sum_{j=1}^{J_i}\lambda_{i,j}
        \ell\!\left(v(t_i,k_{i,j};\vb{p}),\widehat{\sigma}_{i,j}\right)
        +\lambda_{\mathcal{R}}\,\mathcal{R}(\vb{p})\\
        \text{subject to}\quad
        &\mathcal{C}[w(\cdot; \vb{p})]>0.
    \end{aligned}
\end{equation}
We impose strict constraint satisfaction so that Dupire's formula yields a well-defined, positive local variance.
For example, $\ell$ can be squared error (or relative squared error) to $\sigma_{i,j}^{\text{mid}}$, optionally combined with a hinge penalty outside $[\sigma_{i,j}^{\text{bid}},\sigma_{i,j}^{\text{ask}}]$, while the weights $\lambda_{i,j}$ incorporate Black--Scholes Vega, bid--ask spreads, or another measure of liquidity, and $\mathcal{R}$ expresses bounds or regularity on the slice parameters.
Neural networks have also served as surface parametrisations for European implied and local volatility calibration, fitted separately to each snapshot with no-arbitrage penalties or shape constraints \citep{ackererDeepSmoothingImplied2020,chataignerDeepLocalVolatility2020,chataignerShortCommunicationSurrogate2021,hoshisashiWhackamoleLearningPhysics2024,wangDeepSelfconsistentLearning2025}.

\paragraph{Arbitrage Constraints}

Under linear total variance interpolation \eqref{eq:total-var-interp} and backward derivative convention, the calendar operator is
\begin{equation}
    \mathcal{C}_{\text{cal}}[w](t,k)
    =
    \frac{w_i(k)-w_{i-1}(k)}{t_i - t_{i-1}},
    \qquad t\in(t_{i-1},t_i].
\end{equation}
For each $k$, this is piecewise constant in $t$, so it suffices to check calendar positivity at the discretisation given by the expiry grid $\vb{t}$.
In practice, the butterfly constraint is often checked only on $\vb{t}$ as well.
However, positivity on two adjacent slices does not ensure positivity on the interpolated surface between them, since $\mathcal{C}_{\text{str}}$ is nonlinear in $w$.
To ensure repriceability of the surface under Dupire local volatility, the butterfly constraint should therefore be checked on a refinement of the expiry grid $\vb{t}$.
Hard constraints, soft penalties, and post-calibration repair are all used in practice.
The slices may be fitted jointly, or sequentially from shortest to longest expiry with the preceding accepted slice supplying the calendar constraint for the next slice.

Where both operators are positive, Dupire's equation \eqref{eq:dupire} gives the local variance of the interpolated surface:
\begin{equation}\label{eq:iv-smoothing-lv}
    a(t,k; \vb{p})^2
    =
    \frac{
        \mathcal{C}_\text{cal}[w(\cdot; \vb{p})](t, k)
    }{
        \mathcal{C}_\text{str}[w(\cdot; \vb{p})](t,k)
    },
    \qquad
    t\in(t_{i-1},t_i], \qquad i = 1, \dots, I.
\end{equation}
With the left derivative convention, the resulting local volatility is left-continuous in time.

\subsection{De-Americanisation}
\label{sec:deamericanization}

As introduced in \zcref{sec:introduction}, de-Americanisation yields pseudo-European prices, which depend on the volatility model $\nu$ fitted to the American quotes (\zcref{sec:european-american-options}).
In theory, local volatility (\zcref{sec:local-volatility}) provides a single model of the underlying that parametrises the full space of arbitrage-free European surfaces.
Given the difficulties of direct calibration~\eqref{eq:american-calibration} discussed in \zcref{sec:lv-calibration}, the classical approach instead reprices each quote separately without early exercise at its American implied volatility $\hat\sigma$~\eqref{eq:american-flat-vol-inversion}, giving the pseudo-European price
\begin{equation}\label{eq:american-flat-vol-european-repricing}
    \hat\pi^{\text{Eu}}
    =
    \pi^{\text{Eu}}_{\hat\sigma}(t;g).
\end{equation}
The residual carry, on which $\hat\sigma$ depends, is bootstrapped from the same quotes through Put--Call parity.
Since early exercise is valued at a constant volatility per contract, both the pseudo-European prices and the bootstrapped forwards are biased relative to a model $\nu$ that correctly incorporates the smile and term structure.

\paragraph{American Market Snapshots}
\label{sec:american-snapshot}

An American option snapshot records the valuation date $T_0$, the spot $s_0=S_{T_0}$, the interest rate data, the dividends $\mathcal{D}^{\text{div}}$, and nominal bid and ask prices for each listed Call ($\chi_m=+$) and Put ($\chi_m=-$):
\begin{equation}\label{eq:american-snapshot}
\mathcal{O}^{\text{Am}}
=\left(T_0,s_0,
\left((t_1^{\text{int}},r_1),\dots,
(t_{I^{\text{int}}}^{\text{int}},r_{I^{\text{int}}})\right),
\mathcal{D}^\text{div},
\left\{
\left(t_{i(m)},K_m,\chi_m,\pi_m^{\text{bid}},\pi_m^{\text{ask}}\right)
\right\}_{m=1}^{M}
\right).
\end{equation}
The annualised rates $r_i$ specify a piecewise constant interest rate curve $r$ on the pillar times $0=t_0^{\text{int}}<t_1^{\text{int}}<\cdots<t_{I^{\text{int}}}^{\text{int}}$, with $r_{T_0+t}=r_i$ on $(t_{i-1}^{\text{int}},t_i^{\text{int}}]$ and $r_{T_0+t}=r_{I^{\text{int}}}$ for $t>t_{I^{\text{int}}}^{\text{int}}$.
The dividend schedule $\mathcal{D}^\text{div}=\{(T_{i'}^\text{div},d_{i'},p_{i'}^\text{div})\}_{i'=1}^{I^\text{div}}$ records each ex-dividend date, forecast amount $d_{i'}$, and proportional fraction $p_{i'}^\text{div}\in[0,1]$.
Given a residual carry curve $q$, the cash and proportional coefficients of \zcref{sec:equity-modelling} follow recursively across ex-dividend dates as
\begin{equation}
    \alpha_{i'}=(1-p_{i'}^{\text{div}})d_{i'},
    \qquad
    \beta_{i'}=\frac{p_{i'}^{\text{div}}d_{i'}}{F_{T_{i'}^{\text{div}}-}}.
\end{equation}
Together with the residual carry curve $q$, the market inputs and contract terms specify the calibration instruments
\begin{equation}\label{eq:deam-conditioning-inputs}
    \mathcal{I}_q
    :=\left(s_0,r,q,\mathcal{D}^{\text{div}},
        \{(t_{i(m)},K_m,\chi_m)\}_{m=1}^M\right).
\end{equation}

\paragraph{Classical De-Americanisation with Carry Bootstrap}

In classical de-Americanisation, we bootstrap the residual carry curve using a Put--Call parity condition on the pseudo-European prices.
Let $T_i=T_0+t_i$ denote the listed expiries.
We represent the residual carry by rates $\hat{q}_i$, constant on $(T_{i-1},T_i]$.
The forward at $T_i$ depends on $\hat{q}_1,\ldots,\hat{q}_i$, so the rates are estimated sequentially from the shortest expiry, each with the earlier rates fixed.
Through the dividend floor, later carry estimates also affect earlier option prices, but we find this effect small in practice and do not revisit earlier bootstrap estimates.
For European Call and Put prices at a common strike, Put--Call parity prescribes
\begin{equation}\label{eq:deam-put-call-parity}
    c(T_i,K)-p(T_i,K)
    =
    B^{-1}_{T_i}\left(F_{T_i}-K\right).
\end{equation}
At expiry $T_i$, the estimation proceeds in three steps.
\begin{enumerate}
    \item \emph{Strike selection.} Select strikes $K$ near the forward where the Call and Put mid-prices $C$ and $P$ have positive \emph{time values} $C-I_+(s_0;K)$ and $P-I_-(s_0;K)$.
    \item \emph{Joint estimation of carry and volatility.} Solve jointly at each selected strike $K$ for a Black--Scholes volatility $\hat{\sigma}_i(K) > 0$ and a candidate carry rate $\hat{q}_i(K) \in \mathbb{R}$ that reproduce $C$ and $P$:
    \begin{equation}\label{eq:carry-pair-system}
        \begin{aligned}
            \pi^{\text{Am}}_{\hat{\sigma}_i(K)}
                \!\left(t_i;g_+(\cdot,\cdot;K,\hat{q}_i(K))\right) &= C,\\
            \pi^{\text{Am}}_{\hat{\sigma}_i(K)}
                \!\left(t_i;g_-(\cdot,\cdot;K,\hat{q}_i(K))\right) &= P.
        \end{aligned}
    \end{equation}
    Here $g_\pm(\cdot,\cdot;K,\hat{q}_i(K))$ denotes the payoff \eqref{eq:pure-stock-payoff} with the dependence on the trial carry curve for $\hat{q}_i(K)$ made explicit.
    Subtracting the early-exercise premia at the common volatility $\hat{\sigma}_i(K)$ from $C$ and $P$ yields pseudo-European prices that imply, by Put--Call parity \eqref{eq:deam-put-call-parity}, the same forward as the trial curve for $\hat{q}_i(K)$.
    \item \emph{Rate aggregation.} Combine the strikewise rates $\hat{q}_i(K)$ into an aggregate rate $\hat{q}_i$, for example by the median. Pooling rates across strikes reduces sensitivity to noise in individual quotes, though repricing under the final curve can then leave parity residuals at individual strikes.
\end{enumerate}

With the carry curve fixed, every quote with time value is inverted and repriced through \eqref{eq:american-flat-vol-european-repricing}, which yields the pseudo-European snapshot.
Implementations differ in the strike selection rule, the aggregation, the treatment of expiries whose candidate strike rates disagree, and the American pricer; \zcref{sec:deamericanization-implementation} documents our implementation in detail.

\paragraph{Constant-Volatility Bias}
\label{sec:flat-vol-bias}

Under a generating model $\nu$ and known carry, $\pi_{\hat{\sigma}}^{\text{Am}}(t;g)=\pi_\nu^{\text{Am}}(t;g)$, so by~\eqref{eq:early-exercise-premium} and~\eqref{eq:american-flat-vol-european-repricing} the pseudo-European price error is $\hat{\pi}^{\text{Eu}}-\pi_\nu^{\text{Eu}}(t;g) = \varepsilon_\nu(t;g)-\varepsilon_{\hat{\sigma}}(t;g)$.
Overvaluing the early-exercise premium therefore causes $\hat{\pi}^{\text{Eu}}$ and $\hat{\sigma}$ to underestimate the true European price and implied volatility.
For Puts without dividends, \citet{burkovskaCalibrationAmericanOptions2018} study this error under CEV, Heston, and Merton models, finding small errors at zero interest rates, a larger bias at higher rates, and an effect of time to expiry that varies across models and parameter settings.
\citet{pommergardlindNNDeAmericanizationEfficient2025} examine local volatility $\nu = a(\cdot, X)$ induced by power-law SSVI surfaces across interest rates, skews, and at-the-money term structures, likewise for Puts without dividends and known carry.\footnote{The reference out-of-the-money American Put prices in their Figure~8 lie on their European Put curve shifted by $rt = 0.1$ in log-moneyness, that is, at the upper bound~\eqref{eq:american-price-upper-bounds}.
Unlike their statement for an increasing at-the-money term structure, we find that classical de-Americanisation overvalues the Put early-exercise premium under local volatility (\zcref{sec:carry-bias}).}
In this local volatility setting, let $\sigma$ be the contract's European implied volatility~\eqref{eq:european-implied-volatility}, so that $\pi_\sigma^{\text{Eu}}(t;g) = \pi_a^{\text{Eu}}(t;g)$.
Heuristically, if $a$ exceeds $\sigma$ near the early-exercise boundary, constant volatility $\sigma$ understates the continuation value relative to $a$ and therefore overvalues the early-exercise premium ($\pi_\sigma^{\text{Am}}(t;g) > \pi_a^{\text{Am}}(t;g)$), giving $\hat{\sigma}<\sigma$ in~\eqref{eq:american-flat-vol-inversion}.
For a Put, the boundary lies below the strike and approaches it near expiry (for $q\leq r$), so $a$ exceeds $\sigma$ near the boundary under a negative skew or an increasing term structure (for a Call with an early-exercise premium, whose boundary lies above the strike, a positive skew has this effect).

When residual carry is instead bootstrapped from Put--Call parity, errors in the early-exercise premia also bias the inferred forward and, through it, the implied volatilities at that expiry.
At a strike $K$ selected in~\eqref{eq:carry-pair-system}, let $\varepsilon_\pm := \varepsilon_\nu(t_i;g_\pm(\cdot,\cdot;K))$ denote the Call and Put early-exercise premia~\eqref{eq:early-exercise-premium} under $\nu$, and $\hat{\varepsilon}_\pm := \varepsilon_{\hat{\sigma}_i(K)}(t_i;g_\pm(\cdot,\cdot;K,\hat{q}_i(K)))$ those at $(\hat{\sigma}_i(K),\hat{q}_i(K))$, with candidate forward $\widehat{F}_{T_i}(K)$.
By Put--Call parity~\eqref{eq:deam-put-call-parity}, $C-P = B_{T_i}^{-1}(F_{T_i}-K)+\varepsilon_+-\varepsilon_-$ and likewise for $(\widehat{F}_{T_i}(K),\hat{\varepsilon}_\pm)$, so equating the two gives
\begin{equation}\label{eq:carry-bias-forward}
    \widehat{F}_{T_i}(K)
    =
    F_{T_i}
    +
    B_{T_i}\bigl((\varepsilon_+-\hat{\varepsilon}_+) + (\hat{\varepsilon}_--\varepsilon_-)\bigr).
\end{equation}
Undervaluing the Call's early-exercise premium ($\hat{\varepsilon}_+<\varepsilon_+$) and overvaluing the Put's ($\hat{\varepsilon}_->\varepsilon_-$) both give a candidate forward $\widehat{F}_{T_i}(K)$ that is too high (cumulative residual carry to $T_i$ too low), and conversely.
We quantify the errors in the early-exercise premium and in the forward on power-law SSVI surfaces in \zcref{sec:carry-bias} and on market data in \zcref{sec:results-real}.

\section{Method}
\label{sec:method}

We formulate de-Americanisation as conditional posterior inference under a generative model for American option price snapshots based on local volatility (\zcref{sec:bayesian-formulation}).
The model combines priors for implied volatility surfaces and the remaining market quantities with an observation model for quotes (\zcref{sec:deam-prior}).
An inference network trained on samples from this model estimates marginal conditional quantiles of European implied volatilities and residual carry from the observed American snapshot (\zcref{sec:deam-network}).
After training, the network is reused on real snapshots, amortising the cost of inference.
The network's predictions can then be used in place of classical de-Americanisation estimates in a conventional European surface fit (\zcref{sec:marginal-fit}), yielding a smooth parametric implied volatility surface.

\subsection{Bayesian Formulation}
\label{sec:bayesian-formulation}

We assume that the observed American snapshot $\mathcal{O}^\text{Am}$ is generated under a common latent local volatility surface $a$ and residual carry curve $q$.
Rather than solving the American calibration problem~\eqref{eq:american-calibration} directly, we adopt a Bayesian formulation and specify a joint law
\begin{equation}
    (a,q,\mathcal{O}^\text{Am})\sim\mathbb{P}.
    \label{eq:deam-joint-law}
\end{equation}
Conditioning on the observed snapshot gives the posterior $\mathbb{P}(\mathrm{d}a,\mathrm{d}q\mid\mathcal{O}^\text{Am})$.

We construct the joint distribution $\mathbb{P}$ through a data-generating process.
The local volatility prior is specified through an implied volatility surface $v$, via Dupire's equation $a=a_\text{dup}[v]$.
The spot, interest rate curve, dividend schedule and contract listings are observed directly.
A parametric observation model, inspired by market making and liquidity taking and calibrated to market data, generates bid and ask quotes around the calculated American prices.\footnote{%
If quotes were generated symmetrically around the American price, each quoted midpoint would recover the theoretical American price without noise.
Bids are floored at zero, which places the price of cheap options closer to the bid than to the ask.
The quotes must therefore be modelled explicitly, and we include a few additional properties of market quotes, such as tick rounding and separate noise for bid and ask.}
\zcref{sec:deam-prior} gives an overview and \zcref{sec:prior} the details.
Statistical expectations below are taken under this joint law $\mathbb{P}$ or its conditional distributions, while pricing expectations are under the risk-neutral measure $\mathbb{Q}$.

\paragraph{Amortised Inference}

Amortised Bayesian inference shares training cost across inference problems by learning a reusable map from observations to posterior quantities \citep{paigeInferenceNetworksSequential2016}.
In de-Americanisation under \eqref{eq:deam-joint-law}, we observe the snapshot $\mathcal{O}^\text{Am}$ and infer the pseudo-European implied volatilities of the observed contracts and the residual carry yields to the expiries:
\begin{equation}
    \sigma_m:=v(t_{i(m)},k_m(q)),
    \qquad
    \overline{q}_i:=\frac{1}{t_i}
        \int_0^{t_i}q_{T_0+t}\,\mathrm{d}t,
    \label{eq:deam-target-vectors}
\end{equation}
where we make the dependence of log-moneyness on $q$ through both forward and dividend floor explicit:
\begin{equation}
    k_m(q):=\log\frac{K_m-D_{T_0+t_{i(m)}}(q)}{F_{T_0+t_{i(m)}}(q)-D_{T_0+t_{i(m)}}(q)}.
\end{equation}

To learn the inference map, we train an inference network on American snapshots sampled from \eqref{eq:deam-joint-law}.
For each snapshot, we retain the pseudo-European implied volatilities $\sigma_m$ and carry yields $\overline{q}_i$ from the sampled implied volatility surface and carry curve as training labels.
As in the prior-data fitted network approach \citep{mullerTransformersCanBayesian2022}, we use a transformer \citep{vaswaniAttentionAllYou2017} to approximate the marginal conditional distributions of $\sigma_m$ and $\overline{q}_i$ given the observed snapshot.
Once trained, it replaces the repeated American pricing of classical de-Americanisation with a single forward pass, at the cost of generating a large number of training examples offline.

\subsection{The Prior}
\label{sec:deam-prior}

\paragraph{Market Data}
\label{sec:market-data}

Several components of the prior are learned or calibrated from historical market data, including the generative implied volatility surface model (\zcref{sec:prior-surface}) and the quote model (\zcref{sec:prior-quotes}).
We use three sources:
\begin{itemize}
    \item \textbf{Single-name equities:} daily American option snapshots from OptionMetrics (IvyDB US) for AAPL, MSFT, NVDA, AMZN, GOOGL, META, TSLA, JPM, XOM, JNJ, WMT, UNH, HD, PG and KO, from January 2016 to August 2025. The market evaluation in \zcref{sec:results-real} additionally includes AMD, NFLX, BAC, and VZ from January to August 2025 to test generalisation.
    \item \textbf{SPX:} European S\&P~500 index option snapshots from CBOE DataShop, from January 2012 to January 2022, at 20-minute intraday intervals with additional closing snapshots.
    \item \textbf{NDX:} European Nasdaq-100 index option snapshots from Nasdaq, from January 2022 to April 2025, at hourly intraday intervals.
\end{itemize}
The single-name equity snapshots form $\mathcal{D}_{\text{mkt}}^{\text{Am}}$.
We process them using the classical de-Americanisation procedure of \zcref{sec:deamericanization}.
The resulting pseudo-European snapshots, together with the natively European SPX and NDX snapshots, form $\mathcal{D}_{\text{mkt}}^{\text{Eu}}$.
We split each dataset by observation date: observations before 1 January 2025 form the training set, and those in 2025 form the test set, indicated by subscripts $\text{train}$ and $\text{test}$.
Four further underlyings (AMD, NFLX, BAC and VZ) enter only the test set.
Throughout, we restrict the data to contracts with time to expiry $t\in[t_{\min},t_{\max}]$, with $t_{\min}=0.001$ and $t_{\max}=2.5$ years.
This domain applies to the training of the volatility surface prior, to the historical snapshots that seed the synthetic snapshots, and to the market evaluation.

\paragraph{Synthetic Snapshots}

\begin{figure}[!htbp]
    \centering
    \resizebox{\textwidth}{!}{%
    \begin{tikzpicture}[
        font=\small,
        every node/.style={align=center},
        sampler/.style={draw, thick, fill=blue!5,
            rounded corners=3pt, minimum width=3.8cm, inner sep=0pt},
        termgroup/.style={draw=gray!60, semithick, fill=gray!3,
            rounded corners=5pt, minimum width=4.35cm,
            minimum height=13.09cm, inner sep=0pt},
        heading/.style={inner sep=0pt},
        regimebox/.style={draw=gray!55, fill=white,
            rounded corners=2pt, text width=3.25cm,
            minimum height=0.43cm, inner sep=3pt, font=\footnotesize},
        quantity/.style={draw, fill=white, rounded corners=2pt,
            minimum height=0.4cm, inner xsep=4pt, inner ysep=2pt},
        artifact/.style={draw, fill=green!7,
            double, double distance=1pt, text width=2.1cm,
            minimum height=0.8cm, inner sep=5pt},
        arrow/.style={-{Latex[length=2mm]}, semithick,
            rounded corners=3pt},
        crossing/.style={preaction={draw=white, -, line width=3pt}},
        assembly/.style={arrow, green!50!black, densely dashed},
        assemblyline/.style={-, green!50!black, semithick, densely dashed,
            rounded corners=3pt},
        historicalinput/.style={arrow, violet!70!black, densely dotted},
    ]
        \newcommand{\samplerheader}[2]{#1\hspace{0.12cm}%
            \tikz[baseline=(badge.base)]\node[quantity] (badge) {$#2$};}

        \node[draw=violet!70!black, thick, fill=violet!5,
            rounded corners=3pt, inner sep=6pt] (historical) at (0,5.8)
            {Historical snapshot};

        \node[heading] (spot-title) at (-4.8,4.79) {\samplerheader{Spot}{s_0}};
        \node[regimebox] (spot-regime-1) at (-4.8,4.18) {\regime{historical-noised}};
        \node[regimebox] (spot-regime-2) at (-4.8,3.62) {\regime{independent}};

        \node[heading] (interest-title) at (-4.8,2.39) {\samplerheader{Interest rates}{r}};
        \node[regimebox] (interest-regime-1) at (-4.8,1.78) {\regime{aggregate-posterior}};
        \node[regimebox] (interest-regime-2) at (-4.8,1.22) {\regime{constant}};

        \node[heading] (dividends-title) at (-4.8,-0.02) {\samplerheader{Dividends}{\mathcal{D}^{\text{div}}}};
        \node[regimebox] (dividends-regime-1) at (-4.8,-0.63) {\regime{non-payer}};
        \node[regimebox] (dividends-regime-2) at (-4.8,-1.19) {\regime{quarterly}};
        \node[regimebox] (dividends-regime-3) at (-4.8,-1.75) {\regime{semi-annual}};
        \node[regimebox] (dividends-regime-4) at (-4.8,-2.31) {\regime{annual}};

        \node[heading] (carry-title) at (-4.8,-3.57) {\samplerheader{Residual carry}{q}};
        \node[regimebox] (carry-regime-1) at (-4.8,-4.18) {\regime{regular}};
        \node[regimebox] (carry-regime-2) at (-4.8,-4.74) {\regime{financing}};
        \node[regimebox] (carry-regime-3) at (-4.8,-5.30) {\regime{special}};
        \node[regimebox] (carry-regime-4) at (-4.8,-5.86) {\regime{front}};
        \node[regimebox] (carry-regime-5) at (-4.8,-6.42) {\regime{dividend-yield}};
        \node[regimebox] (carry-regime-6) at (-4.8,-6.98) {\regime{constant}};

        \node[heading] (surface-title) at (0,0.99) {\samplerheader{Volatility surface}{v}};
        \node[regimebox] (surface-regime-1) at (0,0.38) {\regime{gp-prior}};
        \node[regimebox] (surface-regime-2) at (0,-0.18) {\regime{aggregate-posterior}};

        \node[heading] (grid-title) at (4.8,3.99) {\samplerheader{Listings}{\{t_{i(m)},K_m,\chi_m\}}};
        \node[regimebox, text width=3.95cm] (grid-regime-1) at (4.8,3.38) {\regime{historical}};

        \node[heading] (pricing-title) at (4.8,1.4) {\samplerheader{Pricing}{\boldsymbol{\pi}^{\text{theo}}}};
        \node[heading] (quotes-title) at (4.8,-0.41) {\samplerheader{Quotes}{\boldsymbol{\pi}^{\text{bid}},\ \boldsymbol{\pi}^{\text{ask}}}};
        \node[regimebox, text width=3.95cm] (quotes-regime-1) at (4.8,-1.02) {\regime{independent}};
        \node[regimebox, text width=3.95cm] (quotes-regime-2) at (4.8,-1.58) {\regime{trend}};

        \begin{scope}[on background layer]
            \node[termgroup] (term) at (-4.8,-1.245) {};
            \node[sampler, minimum height=1.9cm] (spot) at (-4.8,4.2) {};
            \node[sampler, minimum height=1.9cm] (interest) at (-4.8,1.795) {};
            \node[sampler, minimum height=3.05cm] (dividends) at (-4.8,-1.185) {};
            \node[sampler, minimum height=4.17cm] (carry) at (-4.8,-5.30) {};
            \node[sampler, minimum height=1.9cm] (surface) at (0,0.4) {};
            \node[sampler, minimum width=4.5cm, minimum height=1.34cm] (grid) at (4.8,3.68) {};
            \node[sampler, minimum width=4.5cm, minimum height=1.9cm] (quotes) at (4.8,-1.0) {};
            \node[draw, thick, fill=yellow!20, rounded corners=3pt,
                minimum width=2.8cm, minimum height=0.9cm,
                inner sep=0pt] (pricing) at (4.8,1.4) {};
        \end{scope}

        \node[artifact] (european) at (0,3.4) {$\mathcal{O}^{\text{Eu}}$};
        \node[artifact] (american) at (4.8,-4.7) {$\mathcal{O}^{\text{Am}}$};

        \draw[historicalinput, crossing] (historical.west) -- (-7.65,5.8)
            |- (spot-regime-1.west);
        \draw[historicalinput, crossing] (historical.east) -- (7.65,5.8)
            |- (grid-regime-1.east);

        \draw[arrow] ([yshift=12.7mm]term.east) -- (-2.45,0.025)
            -- (-2.45,4.8) -- (4.8,4.8) -- (grid.north);
        \draw[arrow] ([yshift=1.7mm]term.east) -- (-2.0,-1.075)
            -- (-2.0,2.05) -- (3.1,2.05)
            |- ([yshift=2.5mm]pricing.west);

        \draw[arrow] (grid.south) -- (pricing.north);
        \draw[arrow] (pricing.south) -- (quotes.north);
        \draw[arrow] ([yshift=2.5mm]surface.east) -- (2.4,0.65)
            |- ([yshift=-2.5mm]pricing.west);
        \draw[arrow] ([yshift=-2.5mm]surface.east) -- (2.15,0.15)
            |- (quotes.west);

        \draw[assembly, crossing] (surface.north) -- (european.south);
        \draw[assembly] ([yshift=7.2mm]term.east) -- (-2.225,-0.525)
            |- (european.west);

        \coordinate (spot-output) at ([yshift=-1mm]spot-regime-1.west);
        \draw[assemblyline] (spot.west |- spot-output) -- (-7.3,0 |- spot-output);
        \draw[assemblyline] (interest.west) -- (-7.3,1.795);
        \draw[assemblyline] (dividends.west) -- (-7.3,-1.185);
        \draw[assemblyline] (-7.3,0 |- spot-output) -- (-7.3,-8.14) -- (4.8,-8.14);
        \draw[assembly] (4.8,-8.14) -- (american.south);
        \node[font=\footnotesize, text=green!50!black, fill=white, inner sep=2pt]
            at (2.4,-8.14) {$s_0,r,\mathcal{D}^{\text{div}}$};

        \draw[assembly] (grid.west |- european.east) -- (european.east);
        \draw[assembly, crossing] (quotes.south) -- (american.north);
    \end{tikzpicture}%
    }
    \caption{Sampling graph of the joint law $\mathbb{P}$ of \protect\eqref{eq:deam-joint-law}.
    Blue boxes are samplers, with their mixture components inside.
    Solid arrows show sampling and pricing dependencies, dotted arrows the components that use the historical snapshot, and dashed arrows snapshot assembly.
    We sample from this graph to produce a training dataset of inputs $\mathcal{O}^{\text{Am}}$~\protect\eqref{eq:american-snapshot} and noise-free labels $\mathcal{O}^{\text{Eu}}$~\protect\eqref{eq:european-snapshot}.
    The residual carry $q$ affects the American prices but is not recorded in $\mathcal{O}^{\text{Am}}$.}
    \label{fig:snapshot-generation}
\end{figure}
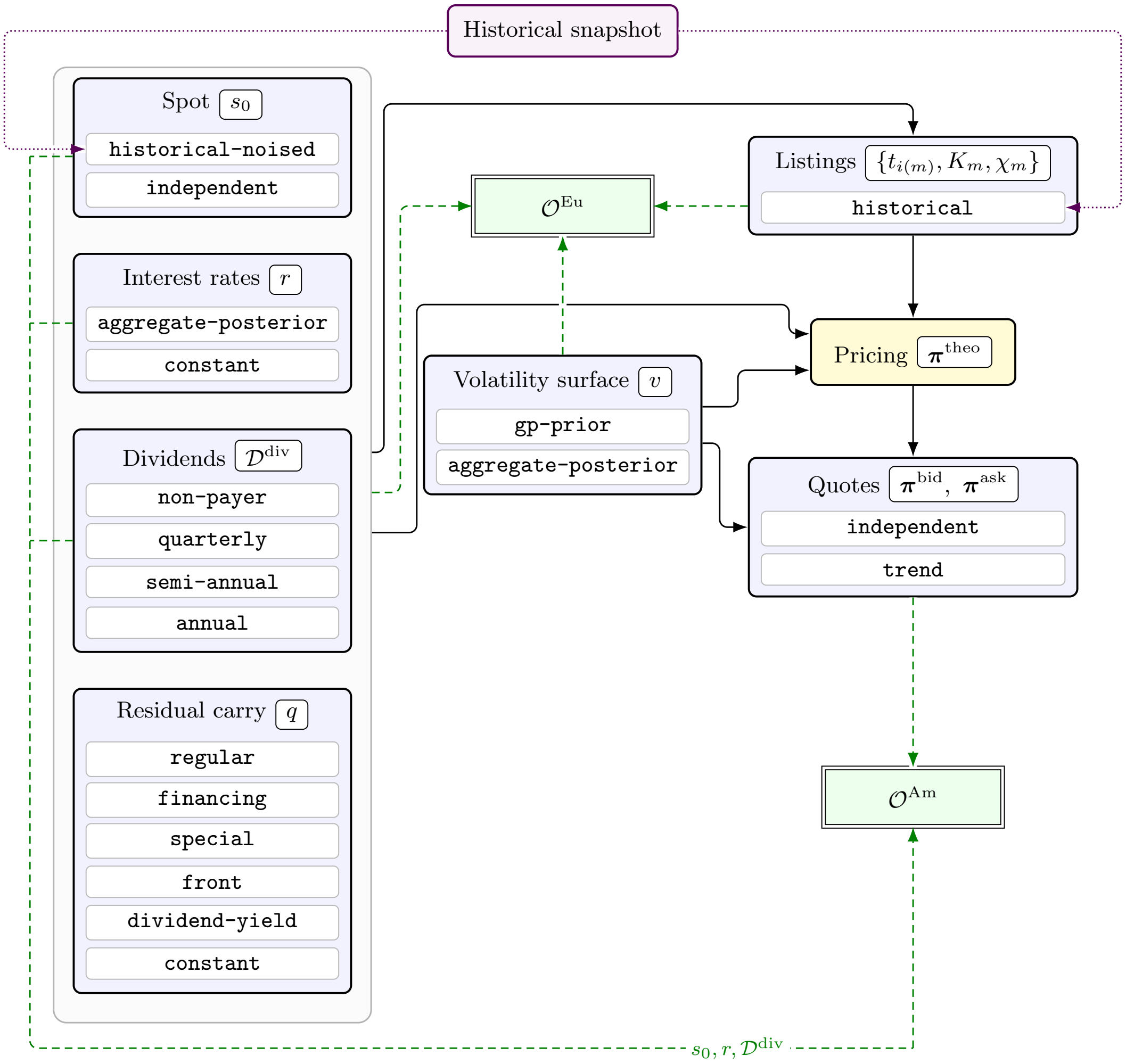

We implement the joint law $\mathbb{P}$ of \eqref{eq:deam-joint-law} as a sequential sampler, outlined in \zcref{fig:snapshot-generation}.
A draw starts from a randomly sampled historical snapshot, samples an implied volatility surface, a spot and a term structure, lists contracts, prices them under the local volatility $a = a_\text{dup}[v]$ and generates bid and ask quotes around these prices.
More precisely, the boxes in \zcref{fig:snapshot-generation} detail the sampling process through the conditional laws
\begin{align}
    \mathcal{O}^{\text{Am}}_{\text{hist}}
    &\sim\operatorname{Unif}(\mathcal{D}_{\text{mkt,train}}^{\text{Am}}),\\
    s_0
    &\sim\mathbb{P}_{s}(\,\cdot\mid\mathcal{O}^{\text{Am}}_{\text{hist}}),\\
    (\vb{t},\vb{K},\boldsymbol{\chi})
    &\sim\mathbb{P}_{\text{list}}(\,\cdot\mid\mathcal{O}^{\text{Am}}_{\text{hist}},s_0),\\
    r
    &\sim\mathbb{P}_{r},\\
    \mathcal{D}^{\text{div}}
    &\sim\mathbb{P}_{\text{div}}(\,\cdot\mid s_0,\vb{t}),\\
    q
    &\sim\mathbb{P}_{q}(\,\cdot\mid\vb{t}),\\
    v
    &\sim\mathbb{P}_{v}(\,\cdot\mid\vb{t}).
    \label{eq:prior-factorisation}
\end{align}
The inner boxes in \zcref{fig:snapshot-generation} are the mixture components of these laws, summarised in \zcref{tab:prior-regime-overview} along with their sampling weights.
If the sampled surface exhibits static arbitrage, we discard the draw and resample the snapshot (\zcref{sec:prior-surface}).
The sampled components form the instruments $\mathcal{I}_q$ of \eqref{eq:deam-conditioning-inputs}, which we price under the Dupire local volatility of $v$ before generating quotes:
\begin{align}
    \boldsymbol{\pi}^{\text{theo}}
    &=\widehat{\Pi}_{\text{PDE}}\bigl(a_{\text{dup}}[v];\mathcal{I}_q\bigr),
    \label{eq:theo}\\
    (\boldsymbol{\pi}^{\text{bid}},\boldsymbol{\pi}^{\text{ask}})
    &\sim\mathbb{P}_{\text{quote}}\bigl(\,\cdot\mid\boldsymbol{\pi}^{\text{theo}},v,\mathcal{I}_q\bigr).
    \label{eq:quotes-sampler}
\end{align}
The quotes and listings, together with spot, interest rates and dividends, form $\mathcal{O}^{\text{Am}}$ of \eqref{eq:american-snapshot}, while $v$ and $q$ give the exact training labels $\sigma_m$ and $\overline{q}_i$ \eqref{eq:deam-target-vectors} of the corresponding European snapshot $\mathcal{O}^{\text{Eu}}$.
Together, these steps define the joint law $\mathbb{P}$ of \eqref{eq:deam-joint-law}, with $a=a_{\text{dup}}[v]$.
Independent draws form the generated dataset $\mathcal{D}_{\text{gen}}=\{(\mathcal{O}_n^{\text{Am}},\mathcal{O}_n^{\text{Eu}})\}_{n=1}^{N_{\text{gen}}}$.

\begin{table}[!h]
    \centering
    \small
    \setlength{\tabcolsep}{5pt}
    \begin{tabular*}{\linewidth}{@{}p{0.19\linewidth}@{\extracolsep{\fill}}p{0.227\linewidth}p{0.07\linewidth}p{0.46\linewidth}@{}}
        \toprule
        Component & Regime & Weight & Description \\
        \midrule
        Listings & \regime{historical} & 1.0 & Expiries, strikes and option types from the historical snapshot, with strikes rescaled to the sampled spot. \\
        \cmidrule{1-4}
        Spot & \regime{historical-noised} & 0.8 & Historical spot with a small random percentage change. \\
         & \regime{independent} & 0.2 & Spot drawn independently over a broad range. \\
        \cmidrule{1-4}
        Interest rates & \regime{aggregate-posterior} & 0.95 & Random variations of Nelson--Siegel--Svensson fits to historical rates. \\
         & \regime{constant} & 0.05 & A randomly drawn constant curve. \\
        \cmidrule{1-4}
        Dividends & \regime{non-payer} & 0.300 & No payments. \\
         & \regime{quarterly} & 0.539 & Quarterly payments. \\
         & \regime{semi-annual} & 0.070 & Semi-annual payments. \\
         & \regime{annual} & 0.091 & Annual payments. \\
        \cmidrule{1-4}
        Residual carry & \regime{regular} & 0.1485 & Low and positive, with small fluctuations. \\
         & \regime{financing} & 0.1485 & Approaching a negative level at longer expiries. \\
         & \regime{special} & 0.1485 & High at short expiries, reverting towards a positive level. \\
         & \regime{front} & 0.396 & Negative at short expiries, reverting over months towards a low positive level. \\
         & \regime{dividend-yield} & 0.1485 & Either sign, covering differences between expected and supplied dividends. \\
         & \regime{constant} & 0.01 & A randomly drawn constant curve. \\
        \cmidrule{1-4}
        Volatility surface & \regime{gp-prior} & 0.25 & Latent paths from a Gaussian process prior, decoded to implied volatility surfaces. The prior and decoder are learned from market data. \\
         & \regime{aggregate-posterior} & 0.75 & Latent paths learned for market snapshots, perturbed, resampled onto the expiry grid and decoded. \\
        \cmidrule{1-4}
        Quotes & \regime{independent} & 0.5 & Spread levels and quote variability drawn independently from market-estimated distributions. \\
         & \regime{trend} & 0.5 & Spread levels and quote variability drawn jointly from historical observations, shifted by a random multiple of their change between periods. \\
        \bottomrule
    \end{tabular*}
    \caption{Overview of the sampling mixture components and their unconditional sampling weights.
    \zcref{sec:prior} gives full details.}
    \label{tab:prior-regime-overview}
\end{table}

\subsection{The Inference Network}
\label{sec:deam-network}

We represent the marginal conditional distributions of $Y = \sigma_m$ and $Y = \overline{q}_i$ through their quantile functions,
\begin{equation}
    Q^Y(\beta\mid\mathcal{O}^{\text{Am}})
    :=\inf\{y:\mathbb{P}(Y\leq y\mid\mathcal{O}^{\text{Am}})\geq\beta\},
    \qquad \beta \in (0, 1).
    \label{eq:deam-conditional-quantile}
\end{equation}
The inference network $\widehat{Q}_\psi$, with trainable parameters $\psi$, takes an American snapshot $\mathcal{O}^{\text{Am}}$~\eqref{eq:american-snapshot} as input and approximates these quantile functions:
\begin{equation}
    \widehat{Q}_\psi\colon\;
    \mathcal{O}^{\text{Am}}
    \;\longmapsto\;
    \left(
        \bigl(\widehat{Q}_\psi^{\sigma_m}(\,\cdot\mid\mathcal{O}^{\text{Am}})\bigr)_{m=1}^{M},\;
        \bigl(\widehat{Q}_\psi^{\overline{q}_i}(\,\cdot\mid\mathcal{O}^{\text{Am}})\bigr)_{i=1}^{I}
    \right).
    \label{eq:deam-network-map}
\end{equation}

\paragraph{Learning Conditional Quantiles}

We parametrise each learned quantile function by its values at a finite set of probabilities $\mathcal{B}\subset(0,1)$, which the network predicts.
We interpolate between these levels and extrapolate flat in the tails, as specified at the end of \zcref{sec:architecture}.
Conditional quantiles can be learned by minimising the expected \emph{pinball loss}
\begin{equation}
    \rho_\beta(u):=u\left(\beta-\mathbf{1}_{\{u<0\}}\right).
    \label{eq:deam-pinball-loss}
\end{equation}
For integrable $Y$, the conditional expected loss $\mathbb{E}[\rho_\beta(Y-c)\mid\mathcal{O}^{\text{Am}}]$ is minimised at $c=Q^Y(\beta\mid\mathcal{O}^{\text{Am}})$.

\paragraph{Architecture}

We implement the inference network for our prior as a transformer tailored to option chains, which we call \emph{Volformer} (\zcref{sec:inference-network}).
Its tokeniser converts the American snapshot into the rows of the network input matrices:
\begin{equation}
    \operatorname{Tok}\colon\;
    \mathcal{O}^{\text{Am}}
    \;\longmapsto\;
    \bigl(\{\vb{x}_i^{\text{strike}}\}_{i=1}^{I},\,\vb{x}^{\text{term}}\bigr).
    \label{eq:deam-tokeniser}
\end{equation}
The strike tokens $\vb{x}_i^{\text{strike}}$ combine the available Call and Put quotes at each strike of expiry $t_i$, and the term-structure tokens $\vb{x}^{\text{term}}$ encode interest rates and dividends jointly (\zcref{sec:tokenization}).
A shared transformer-based encoder processes these tokens, with separate transformer-based decoders for volatility and carry:
\begin{equation}
    \begin{aligned}
        \vb{h}
        &=\operatorname{Enc}_\psi\bigl(\{\vb{x}_i^{\text{strike}}\}_{i=1}^{I},\,\vb{x}^{\text{term}}\bigr),\\
        \bigl(\widehat{Q}_\psi^\sigma(\beta;t_i,K\mid\mathcal{O}^{\text{Am}})\bigr)_{\beta\in\mathcal{B}}
        &=\operatorname{Dec}^{\sigma}_\psi(t_i,K;\vb{h}),\\
        \bigl(\widehat{Q}_\psi^{\overline{q}}(\beta;t_i\mid\mathcal{O}^{\text{Am}})\bigr)_{\beta\in\mathcal{B}}
        &=\operatorname{Dec}^{q}_\psi(t_i;\vb{h}).
    \end{aligned}
    \label{eq:deam-encoder-decoder}
\end{equation}
The volatility decoder accepts a query $(t_i,K)$, with an arbitrary strike $K$ at each listed expiry $t_i$; the carry decoder accepts an expiry $t_i$.
Evaluating the decoders at the observed contract coordinates gives the predictions in \eqref{eq:deam-network-map}:
\begin{equation}
    \begin{aligned}
        \widehat{Q}_\psi^{\sigma_m}
            (\beta\mid\mathcal{O}^{\text{Am}})
        &=\widehat{Q}_\psi^\sigma
            (\beta;t_{i(m)},K_m\mid\mathcal{O}^{\text{Am}}),\\
        \widehat{Q}_\psi^{\overline{q}_i}
            (\beta\mid\mathcal{O}^{\text{Am}})
        &=\widehat{Q}_\psi^{\overline{q}}
            (\beta;t_i\mid\mathcal{O}^{\text{Am}}).
    \end{aligned}
\end{equation}

\paragraph{Training}

\begin{figure}[t]
    \centering
    \includegraphics[width=\textwidth]{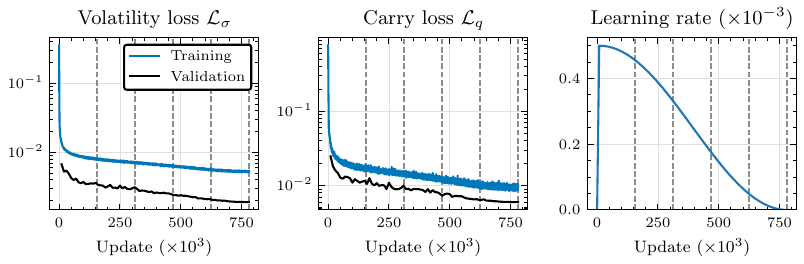}
    \caption{Training and validation losses in \protect\eqref{eq:deam-quantile-objective} and the learning rate over five epochs (780,470 updates).
    Training losses are averaged over 100 updates with quote holdout; validation losses are evaluated on complete snapshots from $\mathcal{D}_{\text{gen,val}}$ every 10,000 updates.
    Dashed grey lines mark the epoch ends.}
    \label{fig:training-curves}
\end{figure}

We generate $N_{\text{gen}}=10^7$ snapshot pairs $(\mathcal{O}_n^{\text{Am}},\mathcal{O}_n^{\text{Eu}})$.
We reserve a random 0.1\% of $\mathcal{D}_{\text{gen}}$ as $\mathcal{D}_{\text{gen,val}}$ for validation and development, and train the network on the remaining set $\mathcal{D}_{\text{gen,train}}$ by minimising the sum of volatility and carry pinball losses,
\begin{equation}
    \mathcal{L}_{\text{train}}(\psi)
    =\mathcal{L}_\sigma(\psi)+\mathcal{L}_q(\psi).
    \label{eq:deam-quantile-objective}
\end{equation}
Writing $\sigma_{i,j}$ for the European implied volatility target at strike $K_{i,j}$, so that $\sigma_m=\sigma_{i(m),j(m)}$, the two terms are
\begin{align}
    \mathcal{L}_\sigma(\psi)
    &:=\mathbb{E}\!\left[
        \frac{1}{I}\sum_{i=1}^{I}
        \frac{1}{J_i}\sum_{j=1}^{J_i}
        \frac{1}{|\mathcal{B}|}\sum_{\beta\in\mathcal{B}}
        \rho_\beta\!\left(
            \gamma_\sigma(\sigma_{i,j})
            -\widehat{Q}_\psi^{\gamma_\sigma(\sigma)}
                (\beta;t_i,K_{i,j}\mid\mathcal{O}^{\text{Am}})
        \right)
    \right],\\
    \mathcal{L}_q(\psi)
    &:=\mathbb{E}\!\left[
        \frac{1}{I}\sum_{i=1}^{I}
        \frac{1}{|\mathcal{B}|}\sum_{\beta\in\mathcal{B}}
        \rho_\beta\!\left(
            \gamma_q(\overline{q}_i;t_i)
            -\widehat{Q}_\psi^{\gamma_q(\overline{q})}
                (\beta;t_i\mid\mathcal{O}^{\text{Am}})
        \right)
    \right],
\end{align}
where $\gamma_\sigma(\sigma)=\log\sigma$ and $\gamma_q(\overline{q};t)=\sqrt{t}\,\overline{q}/0.01$ are the target transformations of the quantile heads (\zcref{sec:quantile-head}).
We train by optimising empirical estimates of \eqref{eq:deam-quantile-objective} using mini-batches of 64 snapshots from $\mathcal{D}_{\text{gen,train}}$ with the Muon optimiser, for five epochs (780,470 updates in total).
The learning rate follows a linear warmup to $5\times10^{-4}$ over the first 1\% of updates and a cosine decay to zero over the remainder.
During training, we apply a random quote holdout, drawn independently for each input snapshot, that drops quotes while keeping every original strike as a supervised query, so that the network also learns to predict at strikes without quotes.
\zcref{sec:training} gives the remaining holdout and optimisation details, and \zcref{fig:training-curves} shows the losses and learning rate during training.

\subsection{Surface and Carry Fitting}
\label{sec:marginal-fit}

The network replaces the classical de-Americanisation step, supplying pseudo-European implied volatility and residual carry estimates for fitting a slicewise parametric surface $v(t,k;\vb{p})$, as described in \zcref{sec:iv-smoothing}.
Residual carry is represented by a piecewise constant curve on the expiry intervals.
In our approach, we fix the carry curve~$\widehat{q}$ at its predicted conditional mean: $\widehat{q}$ is the curve with yields
\begin{equation}
    \widehat{\overline{q}}_i
    :=\int_0^1
        \widehat{Q}_\psi^{\overline{q}_i}(\beta\mid\mathcal{O}^{\text{Am}})
        \,\mathrm{d}\beta,
    \qquad i=1,\dots,I,
    \label{eq:deam-predicted-carry-means}
\end{equation}
evaluated by quadrature as specified at the end of \zcref{sec:architecture}.
Other statistics, such as the posterior median, or additional smoothing of the estimate can be applied at this stage.

The selected carry $\widehat{q}$ determines the forwards $\widehat{F}_i$, dividend floors $\widehat{D}_i$, and log-moneynesses $\widehat{k}_{i,j}$.
With $\widehat{\vb{k}}$ and the weights $\lambda_{i,j}$ fixed, we minimise the posterior expectation of the European calibration loss~\eqref{eq:iv-surface-calibration-objective}.
This expectation depends only on the marginal conditional distribution of each $\sigma_{i,j}$:
\begin{equation}
    \mathbb{E}\!\left[
        \mathcal{J}^{\text{IV}}(\vb{p};\vb{t},\widehat{\vb{k}},\boldsymbol{\sigma})
        \,\middle|\,\mathcal{O}^{\text{Am}}
    \right]
    =
    \sum_{i=1}^{I}\sum_{j=1}^{J_i}\lambda_{i,j}
    \int_0^1
        \ell\!\left(
            v(t_i,\widehat{k}_{i,j};\vb{p}),
            Q^{\sigma_{i,j}}(\beta\mid\mathcal{O}^{\text{Am}})
        \right)\,\mathrm{d}\beta
    +\lambda_{\mathcal{R}}\,\mathcal{R}(\vb{p}),
    \label{eq:deam-marginal-calibration-objective}
\end{equation}
which we approximate by replacing $Q^{\sigma_{i,j}}$ with $\widehat{Q}_\psi^{\sigma_{i,j}}$.
For squared loss $\ell(v,\sigma)=(v-\sigma)^2$ and finite second moments, each contract's conditional variance is additive in~\eqref{eq:deam-marginal-calibration-objective} and independent of $\vb{p}$, reducing the fit to~\eqref{eq:iv-surface-calibration-objective} with the predicted conditional means $\widehat{\sigma}_{i,j}:=\int_0^1\widehat{Q}_\psi^{\sigma_{i,j}}(\beta\mid\mathcal{O}^{\text{Am}})\,\mathrm{d}\beta$ in place of midpoint quotes.
Under other losses, one can either evaluate~\eqref{eq:deam-marginal-calibration-objective} by quadrature or substitute another point estimate, such as the predicted median $\widehat{Q}_\psi^{\sigma_{i,j}}(\tfrac{1}{2}\mid\mathcal{O}^{\text{Am}})$.

Whereas classical de-Americanisation inverts each quote in isolation, yielding noisy mid implied volatilities on the irregular set of listed strikes, the Volformer conditions on the full option chain under our surface prior.
Its estimates are therefore already smoothed across strikes and expiries, and the volatility decoder~\eqref{eq:deam-encoder-decoder} can also supply them on uniform strike grids, in the extrapolated wings, or at sparsely quoted expiries.
The calibration~\eqref{eq:iv-surface-calibration-objective} then serves to project these estimates onto the chosen slice family under strict arbitrage constraints.
More broadly, downstream data pipelines can be tailored directly to the Volformer's distributional outputs, for example by deriving calibration weights or band penalties from the predicted quantiles, or by using the predicted means and variances in the measurement updates of Kalman filters across snapshots.
After fitting the surface, Dupire's formula~\eqref{eq:dupire-map} yields the associated local volatility function.
In \zcref{sec:results-real}, we assess agreement with the observed American bid--ask quotes by repricing the contracts under the resulting local volatility function and selected carry curve.
\section{Results}
\label{sec:results}

We compare our neural de-Americanisation method with classical de-Americanisation on samples from the prior and on market data.
On held-out prior samples, we measure prediction errors and assess the calibration of the predicted quantiles.
These tests assess how well the network has learned inference under the training prior (\zcref{sec:results-flat-vol}).
We also use synthetic examples to examine the bias introduced by classical de-Americanisation relative to local volatility, and its effect on the inferred forward (\zcref{sec:carry-bias}).

Performance on the prior does not establish how well inference transfers to market data.
For market snapshots, the corresponding European prices and residual carry are unobserved, so we assess accuracy by repricing the American quotes under the fitted local volatility surface and inferred carry (\zcref{sec:results-real}).
Repricing under local stochastic volatility then tests whether spot--variance correlation accounts for residual repricing errors and how de-Americanisation affects downstream correlation estimates (\zcref{sec:results-lsv}).
We conclude by comparing computational cost (\zcref{sec:results-cost}).

\subsection{Validation on the Prior}
\label{sec:results-flat-vol}

We first validate the Volformer on held-out snapshots from the prior it was trained on.
The European implied volatilities and carry are known exactly, so we can measure the errors of its point estimates and the coverage of its predicted quantiles.

\paragraph{Held-Out Evaluation}

We evaluate on a dataset $\mathcal{D}_{\text{gen,test}}$ of $N_{\text{test}} = 4\times10^4$ snapshots drawn from the joint law~\eqref{eq:deam-joint-law} independently of $\mathcal{D}_{\text{gen}}$.
We evaluate two input modes: simulated bid--ask quotes \eqref{eq:quotes-sampler} and a control with bid--ask quotes collapsed to the theoretical American prices  \eqref{eq:theo}.

For classical de-Americanisation, we report results with bootstrapped carry (``bootstrap'') and with the true carry supplied (``oracle'').
We measure implied volatility and relative forward errors in basis points:
\begin{equation}
    \delta_{\sigma,m}
    :=10^4(\widehat{\sigma}_m-\sigma_m),
    \qquad
    \delta_{F,i}
    :=10^4\left(\frac{\widehat{F}_i}{F_i}-1\right),
    \label{eq:synthetic-errors}
\end{equation}
where $\widehat{\sigma}_m$ is the method's implied volatility estimate and $\widehat{F}_i$ is the forward implied by its carry estimate.
\zcref{tab:synthetic-accuracy} reports the mean and standard deviation of the signed errors and the 50th, 90th and 99th percentiles of their absolute values.

\zcref{tab:synthetic-accuracy} shows that the point estimates of the trained transformer are accurate on the prior's quotes.
Its implied volatility errors have a mean of $-0.2$ basis points and a median absolute value of 2.1 basis points.
The median absolute relative forward error is 0.3 basis points.
Here, classical de-Americanisation with bootstrapped carry has a median absolute implied volatility error of 7.2 basis points, more than three times that of the transformer.
The control with theoretical American prices measures accuracy without simulated quote noise.
Under this control, the 99th percentile of the absolute implied volatility error decreases from 36.6 to 15.3 basis points, and that of the absolute relative forward error from 7.3 to 2.4 basis points.

\begin{table}[!ht]
    \caption{%
        Implied volatility error $\delta_\sigma$ and relative forward error $\delta_F$~\eqref{eq:synthetic-errors} in basis points on the $4\times10^4$ held-out snapshots from the training prior, for the Volformer and for classical de-Americanisation with bootstrapped and true (oracle) carry.
        Inputs are the simulated bid--ask quotes and, as a control, the theoretical American prices (theo).
        For each error, we report the mean and standard deviation of the signed error and the 50th, 90th and 99th percentiles of its absolute value.
        The statistics for $\delta_\sigma$ are computed over all out-of-the-money quotes whose strikes lie within two at-the-money standard deviations of the forward at their respective expiries.
        The statistics for $\delta_F$ are computed over all expiries.
        Classical de-Americanisation under the true carry has no forward error.
    }
    \label{tab:synthetic-accuracy}
    \centering
    \small
    \resizebox{\textwidth}{!}{\begin{tabular}{@{}llrrrr@{}}
\toprule
 &  & \multicolumn{2}{c}{$\delta_\sigma$} & \multicolumn{2}{c}{$\delta_F$} \\
\cmidrule(lr){3-4}\cmidrule(lr){5-6}
Input & Method & mean ± std & $q_{50}/q_{90}/q_{99}$ & mean ± std & $q_{50}/q_{90}/q_{99}$ \\
\midrule
\multirow[t]{3}{*}{bid--ask} & Volformer & −0.2 ±  10.3 & 2.1/ 9.4/ 36.6 &  0.0 ±  2.1 & 0.3/ 1.8/ 7.3 \\
 & Classical (bootstrap carry) & 11.9 ± 179.3 & 7.2/60.7/511.8 & −0.2 ± 23.7 & 1.5/16.1/84.7 \\
 & Classical (oracle carry) & 12.0 ± 179.4 & 5.9/58.3/515.7 & \multicolumn{2}{c}{---} \\
\addlinespace
\multirow[t]{3}{*}{theo} & Volformer &  0.1 ±   4.3 & 1.4/ 5.0/ 15.3 &  0.0 ±  0.9 & 0.0/ 0.4/ 2.4 \\
 & Classical (bootstrap carry) & −0.1 ±  43.7 & 1.3/15.6/ 97.8 &  0.3 ± 49.2 & 0.6/13.9/93.9 \\
 & Classical (oracle carry) &  0.0 ±  42.1 & 0.6/ 8.3/ 85.3 & \multicolumn{2}{c}{---} \\
\bottomrule
\end{tabular}
}
\end{table}

\paragraph{Classical De-Americanisation Errors}

On theoretical American prices generated under the prior's local volatility models, supplying the true carry removes quote noise and carry estimation error.
The remaining errors therefore measure the constant-volatility bias of classical de-Americanisation in this local volatility setting, up to numerical pricing and inversion error.
The median absolute implied volatility error is 0.6 basis points, but the 99th percentile reaches 85.3 basis points.
When classical de-Americanisation instead bootstraps the carry, Put--Call parity additionally translates errors in the early-exercise premia into errors in the inferred forward, as in \eqref{eq:carry-bias-forward}.
On the same theoretical prices, the 99th percentile of the absolute relative forward error is 93.9 basis points, compared with 2.4 for the trained transformer.
Estimating the carry also roughly doubles the median and 90th percentile of the absolute implied volatility error, from 0.6 and 8.3 to 1.3 and 15.6 basis points.
With simulated bid--ask quotes, the 99th percentile of the absolute relative forward error remains comparable at 84.7 basis points, indicating that quote noise is not its main source.\footnote{%
    The standard deviation is larger on theoretical prices because Calls with bids just above the immediate exercise value enter the carry estimation and destabilise it in 0.5\% of the snapshots.
    With quote noise, most of these bids fall below the exercise value and are excluded.%
}
The 99th percentile of the absolute implied volatility error, however, rises above 500 basis points under both bootstrapped and true carry, as inverting each mid quote in isolation propagates quote noise directly into the estimates.

\paragraph{Coverage of Predicted Quantiles}

\begin{figure}[t]
    \centering
    \includegraphics[width=0.8\textwidth]{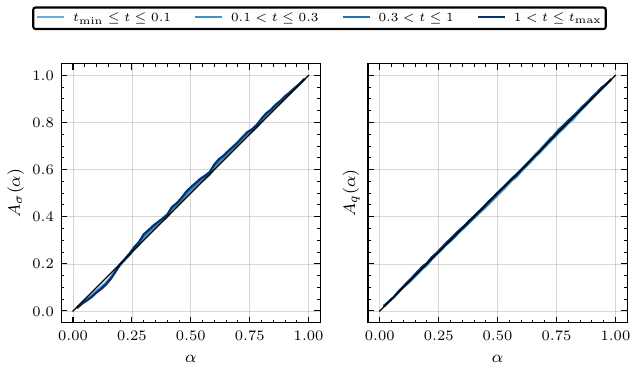}
    \caption{%
        Empirical against nominal coverage~\protect\eqref{eq:results-coverage} of the Volformer's central intervals on the held-out snapshots, for the implied volatilities $\sigma_{i,j}^{(n)}$ at the listed strikes (left) and the carry yields $\overline{q}_i^{(n)}$ (right), by expiry bucket. The Volformer is well calibrated on the prior.
    }
    \label{fig:synthetic-coverage}
\end{figure}

We assess whether the network recovers the true conditional distributions by computing the empirical coverages of its central prediction intervals.
The predicted cumulative distribution functions (CDFs) are
\begin{equation}
    \begin{aligned}
        \widehat{F}_\psi^\sigma(y;t_i,K\mid\mathcal{O}^{\text{Am}})
        &:=\sup\bigl\{\beta\in(0,1):\widehat{Q}_\psi^\sigma(\beta;t_i,K\mid\mathcal{O}^{\text{Am}})\leq y\bigr\},\\
        \widehat{F}_\psi^{\overline{q}}(y;t_i\mid\mathcal{O}^{\text{Am}})
        &:=\sup\bigl\{\beta\in(0,1):\widehat{Q}_\psi^{\overline{q}}(\beta;t_i\mid\mathcal{O}^{\text{Am}})\leq y\bigr\},
    \end{aligned}
    \label{eq:results-pit}
\end{equation}
with $\sup\emptyset:=0$.
We compute the probability integral transforms (PITs) by evaluating the predicted CDFs at the sampled implied volatilities and carry yields.
If the network recovers the true conditional distributions (and these are continuous), the PIT is uniformly distributed on $(0,1)$ under the prior.
Consequently, for each $\alpha\in(0,1)$, a central prediction interval with nominal coverage $\alpha$ contains the sampled implied volatility or carry yield with probability $\alpha$.

The corresponding empirical coverages are
\begin{align}
    A_\sigma(\alpha)
    &=\frac{1}{N_{\text{test}}}\sum_{n=1}^{N_{\text{test}}}
    \frac{1}{I^{(n)}}\sum_{i=1}^{I^{(n)}}\frac{1}{J_i^{(n)}}\sum_{j=1}^{J_i^{(n)}}
    \mathbf{1}\bigl\{\tfrac{1-\alpha}{2}<\widehat{F}_\psi^\sigma(\sigma_{i,j}^{(n)};t_i^{(n)},K_{i,j}^{(n)}\mid\mathcal{O}_n^{\text{Am}})<\tfrac{1+\alpha}{2}\bigr\},\\
    A_q(\alpha)
    &=\frac{1}{N_{\text{test}}}\sum_{n=1}^{N_{\text{test}}}
    \frac{1}{I^{(n)}}\sum_{i=1}^{I^{(n)}}
    \mathbf{1}\bigl\{\tfrac{1-\alpha}{2}<\widehat{F}_\psi^{\overline{q}}(\overline{q}_i^{(n)};t_i^{(n)}\mid\mathcal{O}_n^{\text{Am}})<\tfrac{1+\alpha}{2}\bigr\}.
    \label{eq:results-coverage}
\end{align}
For volatility, we average the coverage indicators equally over strikes within each expiry, then over expiries within each snapshot, and finally over snapshots.
For carry, we average equally over expiries within each snapshot and then over snapshots.
For each expiry bucket, we restrict the inner sums and counts to that bucket and average over snapshots with at least one included label.
\zcref{fig:synthetic-coverage} plots $A_\sigma(\alpha)$ (left) and $A_q(\alpha)$ (right) against $\alpha$.
For a standard uniform PIT, expected coverage equals the nominal level $\alpha$, giving the diagonal benchmark.
Curves below this benchmark indicate undercoverage (intervals too narrow), while curves above it indicate overcoverage (intervals too wide).
The empirical coverages are close to their nominal levels across expiry buckets, indicating that the central prediction intervals are well calibrated under the prior.

\subsection{Power-Law SSVI Surfaces}
\label{sec:carry-bias}

\begin{figure}[t]
    \centering
    \includegraphics{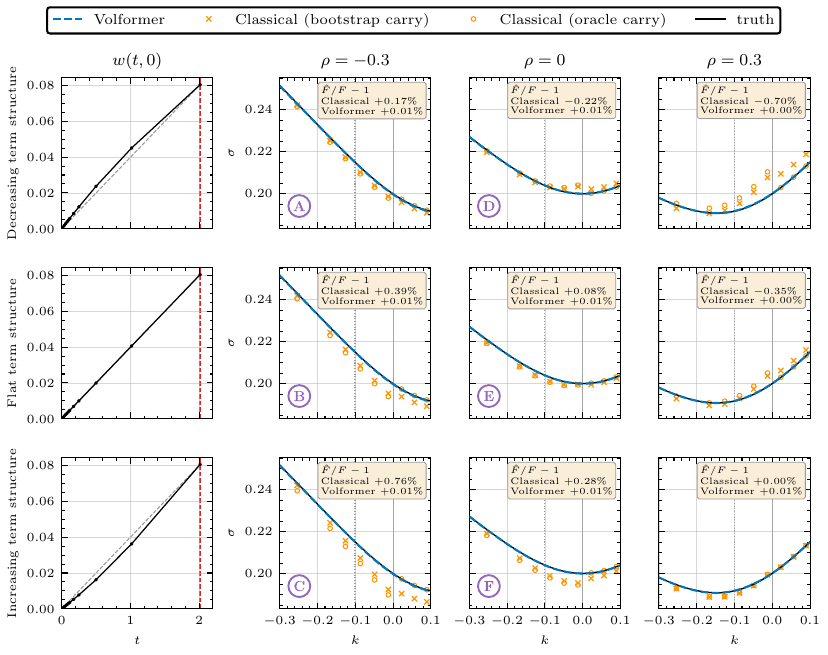}
    \caption{%
        De-Americanisation of $3\times3$ power-law SSVI regimes using theoretical American prices as inputs, at a 5\% interest rate and zero residual carry.
        Rows index the at-the-money term structure: decreasing, flat, and increasing from top to bottom.
        The left panels show the piecewise linear at-the-money total variance $w(t,0)$ across the listed expiries (dots), accumulating the same amount by the two-year expiry (corresponding to 20\% at-the-money implied volatility).
        The vertical red dashed line marks this expiry.
        The three remaining panels in each row compare the recovered and true two-year implied volatility smiles for $\rho\in\{-0.3,0,0.3\}$ from left to right.
        The black curve shows the ground truth, and the blue dashed curve and band show the Volformer estimate and its 98\% interval.
        Crosses and circles show the estimates from classical de-Americanisation for the listed out-of-the-money options under bootstrapped and true carry, respectively.
        The boxes report the relative forward errors $\widehat{F}/F-1$ under the bootstrapped and Volformer carry estimates.
        The lettered badges are reused in \zcref{fig:market-put-regimes} to locate each SSVI surface in the market-data heatmap by its at-the-money term structure and two-year skew.
    }
    \label{fig:ssvi-cross}
\end{figure}

We de-Americanise snapshots generated from power-law SSVI surfaces, the setting of \citet{pommergardlindNNDeAmericanizationEfficient2025}.
Power-law SSVI \citep{gatheralArbitragefreeSVIVolatility2014} parametrises total implied variance through the at-the-money total variance $\theta_t := w(t,0)$:
\begin{equation}\label{eq:ssvi}
    w_{\text{SSVI}}(t,k)
    =
    \frac{\theta_t}{2}
    \Bigl\{
        1 + \rho\varphi(\theta_t)k + \sqrt{\bigl(\varphi(\theta_t)k+\rho\bigr)^2 + 1-\rho^2}
    \Bigr\},
    \qquad
    \varphi(\theta) = \eta\,\theta^{-\gamma}.
\end{equation}
The correlation $\rho$ sets the skew and $\theta_t$ the term structure.
We take $\eta$ and $\gamma$ from \citet{pommergardlindNNDeAmericanizationEfficient2025} and vary $\rho$ and the parametric term structure $\theta_t$\footnote{%
    $\theta_t=\bar\theta t+(V-\bar\theta)\tfrac{1-e^{-\kappa_1 t}}{\kappa_1}+(V'-\bar\theta)\tfrac{\kappa_1}{\kappa_1-\kappa_2}\bigl(\tfrac{1-e^{-\kappa_2 t}}{\kappa_2}-\tfrac{1-e^{-\kappa_1 t}}{\kappa_1}\bigr)$, the double mean-reverting form of \citet{pommergardlindNNDeAmericanizationEfficient2025}.
    We keep $\kappa_1=5.5$ and set $\kappa_2=0.979$, so that the at-the-money volatility at two years is 20\%.%
} as in \zcref{fig:ssvi-cross}.
We evaluate \eqref{eq:ssvi} at the eleven listed expiries (one week to two years) of a historical option chain layout and interpolate total variance linearly between them~\eqref{eq:total-var-interp}.
Each snapshot quotes the theoretical American prices~\eqref{eq:theo} on this chain at a 5\% interest rate $r \equiv 0.05$, with zero residual carry $q = 0$, and no dividends.

\paragraph{Skew and Term Structure in the Early-Exercise Premium}

\zcref{fig:ssvi-cross} compares the true and recovered implied volatilities across log-moneyness at the two-year expiry.
Given the true residual carry $q = 0$, Calls have no early-exercise premium and classical de-Americanisation recovers them to within 0.4 basis points, while Put errors exhibit the bias in the early-exercise premium discussed in \zcref{sec:flat-vol-bias}.
Its sign follows the term structure and the skew as expected: an increasing term structure and a negative $\rho$ each cause classical de-Americanisation to overvalue the early-exercise premium and underestimate the Put implied volatilities, and a decreasing term structure and a positive $\rho$ have the reverse effect.
The two effects layer.
Where both effects point in the same direction, the Put error, averaged over the expiry, ranges from 28 basis points ($\rho=0.3$, decreasing) to $-46$ basis points ($\rho=-0.3$, increasing).
Where they point in opposite directions, the larger one determines the sign: the error is $-16$ basis points for $\rho=-0.3$ under the decreasing term structure, and $-10$ basis points for $\rho=0.3$ under the increasing one.
The curvature of the smile adds a small overvaluation ($-13$ basis points at $\rho=0$ under the flat term structure).

In contrast, the Volformer is trained to invert the local volatility pricing map used to generate the American prices from these SSVI surfaces.
It therefore accounts for the dependence of the early-exercise premium on skew and term structure and recovers the implied volatilities shown in \zcref{fig:ssvi-cross} to within 3 basis points in all nine settings.

\paragraph{Bias in the Inferred Forward}

Under the bootstrapped carry, the forward at the two-year expiry deviates from the true forward by between $-0.70\%$ and 0.76\%, with the sign predicted by \eqref{eq:carry-bias-forward}, opposite to that of the Put error.
For $\rho=-0.3$ under the flat term structure, the bootstrapped forward is 0.39\% too high.
Inverting under this higher forward reduces the Put error in magnitude from $-32$ to $-18$ basis points and introduces a Call error of $-24$ basis points.
Under the true carry, classical de-Americanisation thus violates Put--Call parity, so that the Put and the Call at a common strike have different implied volatilities (the gap at $k=0$); under the bootstrapped carry, it satisfies parity at the selected strikes, and the error appears in both the Puts and the Calls.

The Volformer avoids this source of bias by inferring residual carry from the full option chain under the local volatility model used to generate the American SSVI prices.
It recovers the two-year forward to within 0.01\% in all nine settings.

\subsection{Market Evaluation under Local Volatility}
\label{sec:results-real}

We evaluate on $\mathcal{D}_{\text{mkt,test}}^{\text{Am}}$ for the fifteen single-name equities used to construct the prior (prior underlyings) and four additional equities (non-prior underlyings): AMD, NFLX, BAC and VZ.
The evaluation period runs from 1 January to 29 August 2025 and contains 165 snapshots for each equity (164 for MSFT, NVDA, META and NFLX, see \zcref{sec:deamericanization-implementation}).
This provides a temporal out-of-sample evaluation for all nineteen equities and a cross-sectional generalisation test for the four additional equities.

On each snapshot, we use both classical de-Americanisation with bootstrapped carry and the Volformer to de-Americanise the option chain.
For each method, we then fit a Convex Volatility Interpolation (CVI) surface \citep{deschatresConvexVolatilityInterpolation2026} to its out-of-the-money European implied volatility estimates, as described in \zcref{sec:surface-calibration-details}.
For the Volformer fit, the predicted 25\% and 75\% quantiles replace the bid and ask implied volatilities supplied to the CVI fitter.
We then reprice the American Calls and Puts under the Dupire local volatility of the fitted CVI surface and the inferred carry.
\zcref{tab:market-inside} reports the share of repriced contracts inside the quoted bid--ask spread, and \zcref{tab:market-inside-otm,tab:market-inside-itm} break it down by ticker.

\begin{table}[t]
    \caption{%
        Inside share: the share (\%) of American Calls and Puts priced inside the quoted bid--ask spread under the Dupire local volatility of the surface obtained using classical de-Americanisation/the Volformer, averaged over the 2025 evaluation snapshots of the fifteen underlyings used to construct the prior (``Prior'') and of the four additional evaluation-only underlyings (``Non-prior''), by side (OTM and ITM), expiry, and absolute log-moneyness $|k|/\sqrt{t}$.
        Contracts with a zero bid are left out.
        Bold marks the better method where the shares differ by at least one percentage point and the 95\% confidence interval of their mean per-snapshot difference (1.96 standard errors) excludes zero.
        Thus, if neither method is marked bold, the difference is not statistically significant or is below one percentage point.
    }
    \label{tab:market-inside}
    \centering
    \small
    \begin{tabular}{@{}llllrrrr@{}}
\toprule
 &  &  &  & \multicolumn{4}{c}{Inside share (\%) by $|k|/\sqrt{t}$ (Classical / Volformer)} \\
\cmidrule(lr){5-8}
Side & Tickers & Type & Expiry & $[0,0.1)$ & $[0.1,0.25)$ & $[0.25,0.75)$ & $[0.75,\infty)$ \\
\midrule
\multirow[t]{16}{*}{OTM} & \multirow[t]{8}{*}{Prior} & \multirow[t]{4}{*}{Call} & $<$1m &  98.3/ 98.6 &  99.1/ 98.8 &  97.6/ 97.4 &  \textbf{90.3}/ 87.0 \\
 &  &  & 1--3m &  99.0/ 99.0 &  99.6/ 99.5 &  98.7/ 98.4 &  \textbf{97.7}/ 93.4 \\
 &  &  & 3m--1y &  99.6/ 99.6 &  99.9/ 99.8 &  99.7/ 98.9 &  \textbf{99.1}/ 96.6 \\
 &  &  & $>$1y &  99.8/ 99.8 &  99.9/ 99.8 &  \textbf{99.9}/ 98.7 &  \textbf{99.8}/ 92.1 \\
 &  & \multirow[t]{4}{*}{Put} & $<$1m &  99.4/ 99.6 &  99.8/ 99.6 &  99.2/ 99.1 &  \textbf{94.7}/ 93.5 \\
 &  &  & 1--3m &  96.7/ \textbf{99.8} &  99.4/ 99.8 &  99.5/ 99.6 &  98.3/ 97.5 \\
 &  &  & 3m--1y &  88.9/ \textbf{99.7} &  97.6/ \textbf{99.8} &  99.8/ 99.8 &  99.2/ 98.3 \\
 &  &  & $>$1y &  87.1/ \textbf{99.6} &  97.6/ \textbf{99.8} &  99.8/ 99.8 &  99.5/ 98.8 \\
\addlinespace[\aboverulesep]\cdashline{2-8}[0.4pt/1.2pt]\addlinespace[\belowrulesep]
 & \multirow[t]{8}{*}{Non-prior} & \multirow[t]{4}{*}{Call} & $<$1m &  96.9/ 97.5 &  98.1/ 98.0 &  98.1/ 97.4 &  \textbf{92.9}/ 87.2 \\
 &  &  & 1--3m &  95.3/ \textbf{98.4} &  97.8/ \textbf{99.3} &  99.2/ 99.1 &  \textbf{98.2}/ 96.8 \\
 &  &  & 3m--1y &  94.4/ \textbf{99.2} &  99.0/ 99.6 &  99.8/ 99.7 &  \textbf{99.8}/ 98.5 \\
 &  &  & $>$1y &  97.4/ \textbf{99.6} & 100.0/ 99.8 &  99.9/ 99.8 & \textbf{100.0}/ 97.3 \\
 &  & \multirow[t]{4}{*}{Put} & $<$1m &  99.6/ 99.3 &  99.7/ 99.3 &  98.7/ 98.7 &  93.6/ 93.4 \\
 &  &  & 1--3m &  96.0/ \textbf{99.9} &  98.9/ 99.8 &  99.5/ 99.3 &  98.7/ 97.9 \\
 &  &  & 3m--1y &  94.1/ \textbf{99.8} &  96.9/ \textbf{99.8} &  99.6/ 99.8 &  99.4/ 98.7 \\
 &  &  & $>$1y &  97.2/ \textbf{99.8} &  99.4/ 99.7 &  99.8/ 99.7 &  99.5/ 98.9 \\
\midrule
\multirow[t]{16}{*}{ITM} & \multirow[t]{8}{*}{Prior} & \multirow[t]{4}{*}{Call} & $<$1m &  96.5/ \textbf{98.8} &  97.8/ \textbf{99.4} &  99.5/ 99.9 & 100.0/100.0 \\
 &  &  & 1--3m &  97.1/ \textbf{99.4} &  97.9/ \textbf{99.6} &  99.2/ 99.9 &  99.9/100.0 \\
 &  &  & 3m--1y &  97.9/ \textbf{99.8} &  98.2/ \textbf{99.8} &  99.1/100.0 &  99.9/100.0 \\
 &  &  & $>$1y &  98.3/ \textbf{99.7} &  97.3/ \textbf{99.9} &  98.9/ \textbf{99.9} &  99.0/ 99.4 \\
 &  & \multirow[t]{4}{*}{Put} & $<$1m &  98.3/ \textbf{99.8} &  99.3/ 99.8 &  99.8/100.0 &  99.9/100.0 \\
 &  &  & 1--3m &  95.6/ \textbf{99.7} &  99.0/ 99.7 &  99.8/ 99.9 &  99.9/100.0 \\
 &  &  & 3m--1y &  85.3/ \textbf{97.8} &  96.0/ \textbf{98.8} &  99.5/ 99.8 &  99.8/ 99.9 \\
 &  &  & $>$1y &  81.7/ \textbf{95.1} &  93.6/ \textbf{97.2} &  99.2/ 99.4 &  98.7/ 98.8 \\
\addlinespace[\aboverulesep]\cdashline{2-8}[0.4pt/1.2pt]\addlinespace[\belowrulesep]
 & \multirow[t]{8}{*}{Non-prior} & \multirow[t]{4}{*}{Call} & $<$1m &  95.9/ \textbf{98.2} &  98.0/ \textbf{99.0} &  99.5/ 99.9 & 100.0/100.0 \\
 &  &  & 1--3m &  94.7/ \textbf{98.4} &  97.4/ \textbf{99.5} &  99.2/ 99.9 &  99.8/100.0 \\
 &  &  & 3m--1y &  95.0/ \textbf{99.2} &  95.9/ \textbf{98.8} &  98.7/ \textbf{99.8} &  99.8/100.0 \\
 &  &  & $>$1y &  91.6/ \textbf{98.6} &  93.3/ \textbf{97.8} &  98.8/ \textbf{99.8} &  99.5/ 99.7 \\
 &  & \multirow[t]{4}{*}{Put} & $<$1m &  98.1/ \textbf{99.7} &  99.0/ 99.7 &  99.7/ 99.9 &  99.9/100.0 \\
 &  &  & 1--3m &  95.7/ \textbf{99.9} &  99.3/ 99.8 &  99.7/ 99.9 &  99.7/ 99.9 \\
 &  &  & 3m--1y &  96.5/ \textbf{99.9} &  99.3/ 99.9 &  99.2/ 99.7 & 100.0/100.0 \\
 &  &  & $>$1y &  92.7/ \textbf{99.9} &  96.7/ \textbf{99.5} &  98.9/ 99.4 & 100.0/100.0 \\
\bottomrule
\end{tabular}

\end{table}

\begin{table}[t]
    \caption{%
        Forward comparison and in-the-money Call ($-0.75\sqrt{t}<k<0$) repricing over the 2025 snapshots, split by one-year dividend yield $q_{\text{div}}$.
        Reported are the per-snapshot median relative forward difference $\Delta_F = \widehat{F}^{\text{Volformer}}/\widehat{F}^{\text{Classical}}-1$ in basis points, the per-snapshot median near-the-money ($|k|/\sqrt{t}<0.15$) premium bias terms $\delta_\varepsilon^+$ and $\delta_\varepsilon^-$ of~\eqref{eq:eep-forward-bias-terms}, and the shares of in-the-money Calls inside the spread and above the ask, each averaged over snapshots.
        Bold marks the better inside share as in \zcref{tab:market-inside}.
    }
    \label{tab:market-forwards}
    \centering
    \small
    \begin{tabular}{@{}llrrrrr@{}}
\toprule
 &  & \multicolumn{1}{c}{Forward} & \multicolumn{2}{c}{EEP bias (bp)} & \multicolumn{2}{c}{ITM Call (Classical/Volformer)} \\
\cmidrule(lr){3-3}\cmidrule(lr){4-5}\cmidrule(lr){6-7}
$q_{\text{div}}$ & Expiry & $\Delta_F$ (bp) & $\delta_\varepsilon^+$ & $\delta_\varepsilon^-$ & Inside (\%) & Above ask (\%) \\
\midrule
\multirow[t]{2}{*}{$< 1.25\%$} & 3m--1y &  −1.0 & 0.2 & 1.5 &  99.3/100.0 &   0.4/  0.0 \\
 & $>$1y &  −5.0 & 0.3 & 5.9 &  98.8/ \textbf{99.9} &   0.9/  0.0 \\
\addlinespace
\multirow[t]{2}{*}{$1.25\text{--}5\%$} & 3m--1y &  −3.7 & 0.7 & 2.2 &  98.3/ \textbf{99.9} &   1.5/  0.1 \\
 & $>$1y &  −9.4 & 1.8 & 4.0 &  97.9/ \textbf{99.9} &   1.8/  0.1 \\
\addlinespace
\multirow[t]{2}{*}{$\geq 5\%$} & 3m--1y &  −5.3 & 5.5 & 0.6 &  90.4/ \textbf{97.7} &   9.4/  2.3 \\
 & $>$1y & −31.3 & 7.7 & 2.2 &  86.8/ \textbf{96.4} &  12.9/  3.6 \\
\bottomrule
\end{tabular}

\end{table}

\paragraph{Overall Accuracy}

On average over the snapshots, the Volformer prices 99.1\% of the contracts on the prior underlyings inside the quoted spread, against 98.3\% for classical de-Americanisation.
On the non-prior underlyings, the shares are 99.3\% versus 98.4\%.
The Volformer's advantage is largest for near-the-money Puts beyond three months ($|k|/\sqrt{t}<0.1$: 98.0\% versus 85.8\% on the prior underlyings, 99.8\% versus 95.1\% on the non-prior ones).
There, early-exercise premia are substantial and depend on the skew and term structure, so classical de-Americanisation is biased relative to local volatility repricing (\zcref{sec:flat-vol-bias,sec:carry-bias}).
On the prior underlyings, the Volformer's largest shortfall is for far out-of-the-money Calls beyond one year ($|k|/\sqrt{t}\geq 0.75$: 92.1\% versus 99.8\%, and 97.3\% versus 100.0\% on the non-prior ones).
Only five prior underlyings have positive-bid quotes in this bin: NVDA (85.0\%) and TSLA (89.4\%) account for most of the shortfall, whereas UNH, GOOGL and META range from 94.8\% to 99.9\% (\zcref{tab:market-inside-otm}).
On NVDA and TSLA, the Volformer's fitted surfaces have median implied volatility errors of 6--7 basis points on these Calls, against narrow median half-spreads of 15--19 basis points (compared with wider spreads on the other three underlyings).
Moreover, these contracts have implied volatilities of 50--65\%, which lie in the thin upper tail of the surface prior beyond one year (\zcref{fig:prior-surface-diversity}).
At the same time, NVDA and TSLA pay negligible or no dividends, so their Calls have negligible early-exercise premia and classical de-Americanisation is essentially exact.

\paragraph{Near-the-Money Puts}

Near the money ($|k|/\sqrt{t}<0.1$), under the negative skew typical of equity smiles, classical de-Americanisation overvalues the Put's early-exercise premium relative to the Dupire local volatility of the fitted surface (\zcref{sec:flat-vol-bias}), lowering the out-of-the-money Put implied volatilities directly and, through the upward forward bias~\eqref{eq:carry-bias-forward}, the out-of-the-money Call implied volatilities as well.
Repricing under local volatility restores a smaller premium than was removed from the out-of-the-money Put mid quotes, and Put--Call parity under the higher forward carries this shortfall to in-the-money Puts, so repriced Puts lie below the mid.
Beyond three months and for the prior underlyings, 87.1--88.9\% of out-of-the-money and 81.7--85.3\% of in-the-money Puts reprice inside the spread under classical de-Americanisation, compared with 99.6--99.7\% and 95.1--97.8\% under the Volformer.
\zcref{tab:market-inside-otm,tab:market-inside-itm} show that the misses under classical de-Americanisation concentrate in MSFT, AAPL, AMZN and META.
These underlyings combine a low dividend yield (so Put early-exercise premia are large), a negative skew, and narrow bid--ask spreads near the money of about 0.3--0.4 volatility points.
Where dividends reduce the Put premium or spreads are wider (including the non-prior NFLX, BAC and VZ), the inside share remains above 81\%; NVDA, TSLA and AMD have narrow spreads and negligible dividends, but flatter skews.
For META beyond one year, 75.7\% of the out-of-the-money Puts and 58.3\% of the in-the-money Puts reprice inside the spread under classical de-Americanisation, compared with 100.0\% and 99.6\% under the Volformer.
\zcref{fig:market-first-last} shows three expiries of the META snapshot of 28 July 2025.
At its last expiry ($t = 2.39$, right), the implied volatilities from classical de-Americanisation lie below the Volformer's, and the repriced Puts fall below the mid out of the money and below the bid near and in the money, while all of the Volformer's repriced Puts lie inside the spread.

\paragraph{Forward and In-the-Money Calls}

Repricing metrics of out-of-the-money Calls are insensitive to a forward error when dividends are small: early-exercise premia~\eqref{eq:early-exercise-premium} vanish, so inverting under a biased forward $\widehat{F}_{T_i}$ shifts the implied volatilities without changing the pseudo-European Call prices, and repricing under $\widehat{F}_{T_i}$ cancels the shift.
In the money ($k<0$), the fitted surface is instead determined by the out-of-the-money Put.
Near the money ($|k|/\sqrt{t}<0.1$), where~\eqref{eq:carry-pair-system} fits carry and volatility jointly to Put--Call pairs, the negative error in the pseudo-European Put price $\hat{p}$ and the positive forward bias~\eqref{eq:carry-bias-forward} largely offset each other in $\hat{p} + B_{T_i}^{-1}(\widehat{F}_{T_i}-K)$.
Further in the money ($|k|/\sqrt{t}\geq 0.1$), the Put's early-exercise premium is small, so the forward error enters the repriced Call almost in full; in \zcref{fig:market-first-last} (right), the repriced Calls under classical de-Americanisation accordingly sit close to the mid when out of or near the money, and rise above the mid further in the money.

To estimate the Call and Put premium biases in~\eqref{eq:carry-bias-forward} on market data, at a strike with American implied volatilities $\hat{\sigma}_\pm$ under the bootstrapped carry (forward $\widehat{F}_{T_i}$) we compare the constant-volatility premia against those under the Dupire local volatility $\hat{a}$ of the CVI surface obtained using classical de-Americanisation, in basis points:
\begin{equation}\label{eq:eep-forward-bias-terms}
    \delta_\varepsilon^+ := 10^4\,\frac{\varepsilon_{\hat{a}}(t_i;g_+) - \varepsilon_{\hat{\sigma}_+}(t_i;g_+)}{B_{T_i}^{-1}\widehat{F}_{T_i}},
    \qquad
    \delta_\varepsilon^- := 10^4\,\frac{\varepsilon_{\hat{\sigma}_-}(t_i;g_-) - \varepsilon_{\hat{a}}(t_i;g_-)}{B_{T_i}^{-1}\widehat{F}_{T_i}}.
\end{equation}
\zcref{tab:market-forwards} summarises the resulting forward differences, premium biases, and Call repricing by dividend yield (broken down by ticker in \zcref{tab:market-forwards-by-ticker}).
Unlike the single-strike identity~\eqref{eq:carry-bias-forward}, $\Delta_F$ also reflects the median over strikewise rates and skipped expiries in \zcref{alg:deamericanization}, as well as the Volformer's smooth surface, which does not reprice each Call--Put pair exactly at its mids.
For low-dividend underlyings ($q_{\text{div}}<1.25\%$), $\delta_\varepsilon^-$ averages 5.9 basis points beyond one year while $\delta_\varepsilon^+$ is 0.3, and the bootstrapped forward exceeds the Volformer's by 5.0 basis points on average (5.0 to 12.2 basis points on AAPL, AMZN, GOOGL, META and MSFT).
Because high-Delta Calls have wider dollar spreads than out-of-the-money Puts (about 10--45 basis points of spot on AAPL and MSFT), 98.8\% of in-the-money Calls beyond one year still reprice inside the spread under classical de-Americanisation, against 99.9\% under the Volformer.
For moderate dividend payers ($1.25\%\leq q_{\text{div}}<5\%$, eight underlyings), Calls have early-exercise premia before ex-dividend dates that classical de-Americanisation undervalues ($\delta_\varepsilon^+ = 1.8$ basis points beyond one year, adding to $\delta_\varepsilon^- = 4.0$).
Beyond one year, the Volformer's forward is 9.4 basis points lower on average, and its in-the-money Call inside share reaches 99.9\% against 97.9\% for classical de-Americanisation (99.9\% against 98.3\% at 3m--1y).
On VZ ($q_{\text{div}} = 6.4\%$, the only underlying with $q_{\text{div}}\geq 5\%$), $\delta_\varepsilon^+$ reaches 5.5 and 7.7 basis points and the bootstrapped forward exceeds the Volformer's by 31.3 basis points beyond one year.
The Volformer reduces the above-ask share from 9.4\% to 2.3\% at 3m--1y and from 12.9\% to 3.6\% beyond one year.

\paragraph{Term Structure and Skew}

\begin{figure}[t]
    \centering
    \includegraphics{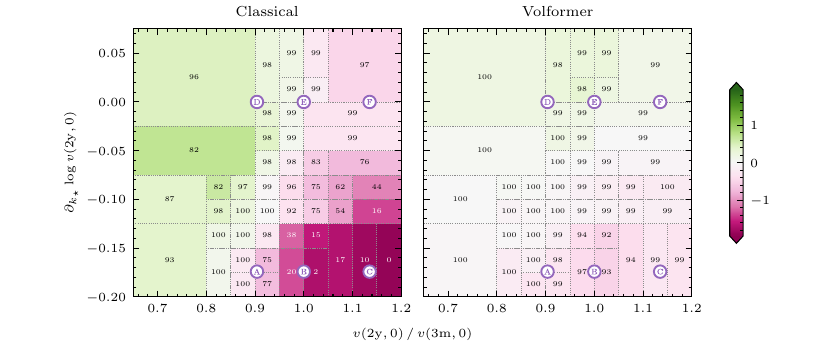}
    \caption{%
        Puts beyond one year with $-0.25 < k_\star < 0$, $k_\star := k/(v(t,0)\sqrt{t})$, repriced as in \zcref{tab:market-inside}, by the at-the-money term structure $v(2\mathrm{y},0)/v(3\mathrm{m},0)$ and skew $\partial_{k_\star}\log v(2\mathrm{y},0)$ of the Volformer's surface, on the snapshots of \zcref{tab:market-inside} with a dividend yield below 1.25\% to one year (ten underlyings, 1{,}638 snapshots).
        Colour: distance of the repriced Put from the mid in half-spreads, so that $\pm 1$ marks the bid and the ask, averaged over each snapshot's Puts and over the snapshots of a tile.
        Numbers: mean share (\%) of these Puts inside the spread, rounded down.
        Each tile contains at least five snapshots.
        Letters position the SSVI surfaces of \zcref{fig:ssvi-cross}.
    }
    \label{fig:market-put-regimes}
\end{figure}

\begin{figure}[t]
    \centering
    \includegraphics[width=\textwidth]{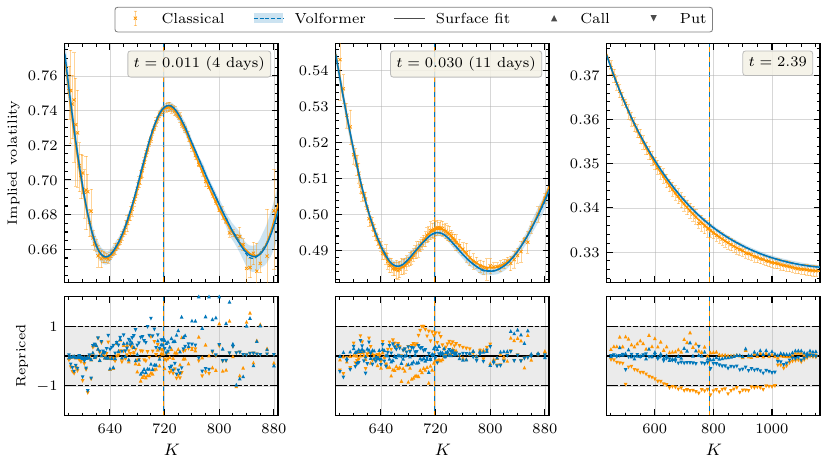}
    \caption{%
        META snapshot of 28 July 2025, ahead of the earnings release after the close on 30 July: first expiry ($t = 0.011$, 4 days; left), second expiry ($t = 0.030$, 11 days; centre), and last expiry ($t = 2.39$; right).
        Top: out-of-the-money implied volatilities from classical de-Americanisation (mid with its bid and ask inversions) and from the Volformer (mean with 1\% and 99\% quantile band), with the CVI surface obtained using each method; the dashed lines mark each method's forward.
        Bottom: the American Calls and Puts repriced under the Dupire local volatility of each fitted surface, as their distance from the mid in half-spreads, so that the quoted bid--ask spread is the band $[-1, 1]$.
        Contracts with a zero bid are left out.
    }
    \label{fig:market-first-last}
\end{figure}

Restricting to the low-dividend snapshots ($q_{\text{div}} < 1.25\%$, ten underlyings, 1{,}638 snapshots), where dividends do not suppress Put early-exercise premia, \zcref{fig:market-put-regimes} groups the near-the-money Puts beyond one year by the at-the-money term structure and skew of the Volformer's fitted surface.
As in the SSVI experiment of \zcref{fig:ssvi-cross}, the direction of the error under classical de-Americanisation varies with the term structure.
Where two-year volatility is less than 85\% of three-month volatility, the Puts repriced using classical de-Americanisation lie above the mid on average in every tile.
The largest shortfall occurs where two-year volatility exceeds three-month volatility by 10--20\% and the two-year skew lies between $-0.20$ and $-0.125$.
There, the Puts repriced using classical de-Americanisation lie an average of 1.83 half-spreads below the mid, compared with 0.28 for the Volformer.

\paragraph{Events}

The first two expiries of \zcref{fig:market-first-last} (left and centre, spanning the 30 July earnings release and with no ex-dividend date for 56 days) show that the steeply decreasing term structure around a scheduled event causes classical de-Americanisation to undervalue the Put early-exercise premium even at short calendar times to expiry.
At-the-money implied volatility decreases from $74.1\%$ at $t_1 = 0.011$ (4 days) to $49.5\%$ at $t_2 = 0.030$ (11 days), so $82\%$ of the 11-day total variance accrues by $t_1$ and the forward volatility on $(t_1, t_2]$ is $26.6\%$.
Classical de-Americanisation values early exercise at $t_2$ using each contract's 11-day implied volatility throughout $(0, t_2]$, overstating continuation value on $(t_1, t_2]$ relative to the local volatility~\eqref{eq:iv-smoothing-lv} of the fitted surface.
Near the forward ($|k|/\sqrt{t} < 0.25$), the Put early-exercise premium at $t_2$ averages \$0.05 under constant volatility against \$0.21 under local volatility.
Since Calls have zero early-exercise premium before the first dividend, this undervaluation lowers the bootstrapped forward~\eqref{eq:carry-bias-forward} by \$0.18 (2.4 basis points) relative to the Volformer's.
Inverting the Calls under this lower forward raises their implied volatilities, and Put--Call parity near the forward raises the Put implied volatilities alongside them, by 12--21 basis points across the peak of the W-shaped smile.
Measured at the post-release volatility of $26.6\%$, the excess variance before $t_1$ equals 27 days of variance accrual, whereas interest accrues over only four calendar days.
Constant-volatility pricers capture this mismatch between variance accrual and interest accrual only when paired with an event-calibrated volatility clock alongside calendar-time discounting.
Across listed expiries, local volatility on calendar time instead infers the change in variance rate directly from the option chain.
Before the first expiry, linear total variance interpolation~\eqref{eq:total-var-interp} distributes the release variance uniformly over the four days, leaving only a negligible smile effect over that horizon, so the two methods agree near the forward at $t_1$.

\subsection{Market Evaluation under Local Stochastic Volatility}
\label{sec:results-lsv}

The Volformer still exhibits a faint bias in \zcref{fig:market-put-regimes}.
Unlike the bias under classical de-Americanisation, it has no systematic dependence on the term structure, but varies with the skew: repriced Puts fall below the mid at negative skews and lie above it at positive skews (observed for TSLA, AMD and NVDA).
The Volformer's lowest inside share is on AAPL: near the money, it reprices 86.0\% of in-the-money Puts inside the spread at 3m--1y and 53.8\% beyond one year (54.7\% and 30.9\% under classical de-Americanisation), with every miss below the bid.
Under local volatility, the fitted skew arises entirely from the spot dependence of $a(t,x)$.
Repricing under local stochastic volatility ($\nu_t=L(t,X_t)\sqrt{V_t}$ in~\eqref{eq:log-pure-stock-diffusion}) tests whether spot--variance correlation accounts for the Volformer's remaining bias and shows how the constant-volatility bias of classical de-Americanisation propagates into a downstream calibration.

\paragraph{Heston Factor and Correlation Filter}

For the low-dividend snapshots of \zcref{fig:market-put-regimes} ($q_{\text{div}} < 1.25\%$), we reprice the Calls and Puts beyond one year with $|k_\star| < 0.5$ under local stochastic volatility, with the variance factor $V$ following a unit-mean Heston process \citep{hestonClosedformSolutionOptions1993},
\begin{equation}\label{eq:heston-factor}
    \mathrm{d}V_t = \kappa(1 - V_t)\,\mathrm{d}t + \xi\sqrt{V_t}\,\mathrm{d}Z_t,
    \qquad V_0 = 1,
    \qquad \mathrm{d}\langle W, Z\rangle_t = \rho\,\mathrm{d}t.
\end{equation}
We set the mean reversion $\kappa=1.2$ and the volatility of variance $\xi=0.9$ from the dynamics of at-the-money implied variance across the fifteen prior underlyings over 2016--2024.
For each spot--variance correlation $\rho \in \{-1,-0.75,\ldots, 0.75, 1\}$, we calibrate $L$ in~\eqref{eq:lsv-leverage} separately to each method's fitted European surface using the particle method \citep{guyonBeingParticularCalibration2012}, and interpolate the repriced values linearly between these correlations.
We say that a repriced option matches its quote if it lies within the bid--ask spread up to a small numerical tolerance (a tenth of a tick on each side).
Higher-dividend snapshots are excluded because dividends suppress Put early-exercise premia, while pre-dividend Call exercise concentrates at the final ex-dividend date shortly before expiry, where matching the European marginals via~\eqref{eq:lsv-leverage} leaves little sensitivity to $\rho$.

We filter $\rho$ across consecutive snapshots $n$ on a fine grid in $[-1, 1]$, modelling its evolution as a Gaussian random walk over business days.
On snapshot $n$, the update uses the likelihood $(1-p_{\text{out}})^{M_n^{\text{in}}(\rho)}\,p_{\text{out}}^{M_n^{\text{out}}(\rho)}$, where $M_n^{\text{in}}(\rho)$ and $M_n^{\text{out}}(\rho)$ count the options that do and do not match their quote, and a fixed $p_{\text{out}} = 0.005$ allows for isolated outlying quotes.\footnote{%
    Starting from a uniform prior on a grid of step 0.005, each snapshot applies a Gaussian transition (truncated to $[-1, 1]$) with variance proportional to elapsed business days, then updates by Bayes' rule.
    The daily standard deviation maximises the marginal likelihood per underlying and fitted surface.}
The estimate is the posterior mean given the snapshots up to $n$, with its 5\% and 95\% quantiles as the interval.

\begin{figure}[t]
    \centering
    \includegraphics{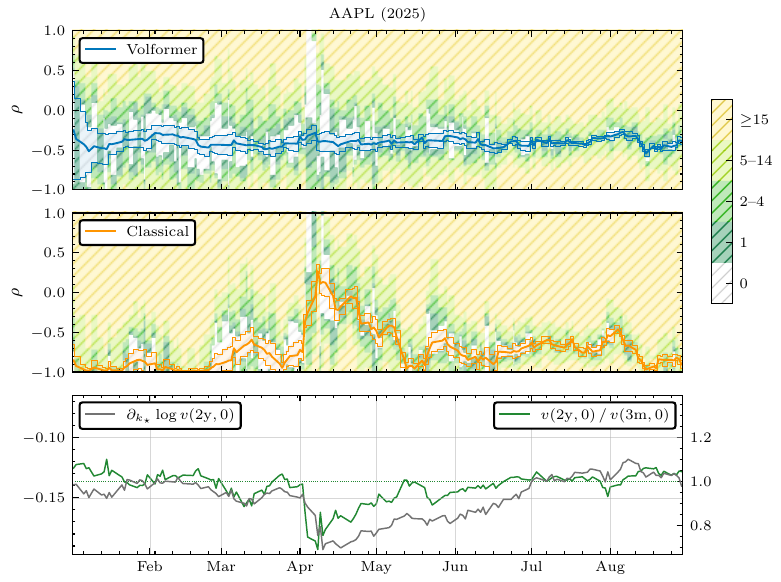}
    \caption{%
        AAPL, January--August 2025.
        The top two panels show, for the surfaces obtained using the Volformer and classical de-Americanisation, the number $M_n^{\text{out}}(\rho)$ of options that do not match their quote at each correlation $\rho$ (colour), and the estimate of $\rho$ with its interval (line and band).
        The bottom panel shows the two-year at-the-money skew (left axis) and the ratio of two-year to three-month at-the-money volatility (right axis) of the Volformer's surface.
    }
    \label{fig:market-lsv-rho}
\end{figure}

\paragraph{Filtered Spot--Variance Correlation}

\zcref{fig:market-lsv-rho} shows the resulting filter on AAPL, where the Volformer's inside share is lowest.
For the surface obtained using the Volformer, the estimated correlation stays near $-0.40$ across the eight months, including during the April tariff shock when $v(2\mathrm{y},0)/v(3\mathrm{m},0)$ drops to 0.69.
For that obtained using classical de-Americanisation, the estimate instead varies with the term structure (squared correlation $R^2 = 0.73$ with $v(2\mathrm{y},0)/v(3\mathrm{m},0)$, versus 0.02 for the Volformer), lying close to $-1$ in January--February, rising to $+0.27$ during the April tariff shock, and returning to $-0.73$ in May--August as $\rho$ compensates for the constant-volatility bias.

\paragraph{Repricing across Term Structure and Skew}

\begin{figure}[t]
    \centering
    \includegraphics{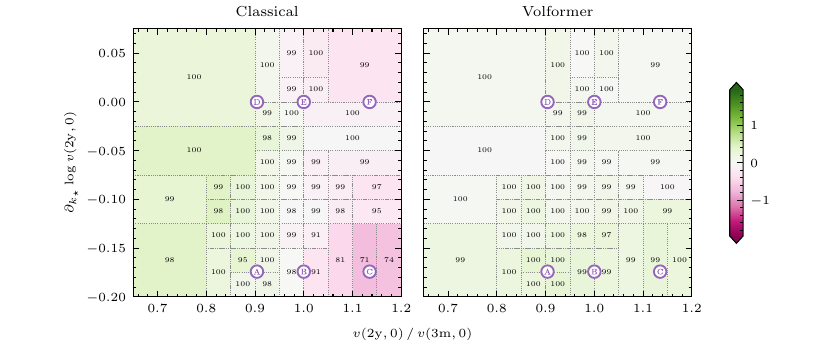}
    \caption{%
        The Puts of \zcref{fig:market-put-regimes} repriced under local stochastic volatility~\eqref{eq:heston-factor}, at each snapshot's estimate of $\rho$ for the respective surface.
        Tiles, colour scale and numbers as in \zcref{fig:market-put-regimes}.
    }
    \label{fig:market-put-regimes-lsv}
\end{figure}

Repricing the Puts of \zcref{fig:market-put-regimes} at each snapshot's filtered correlation largely removes the skew dependence of the Volformer's residuals (\zcref{fig:market-put-regimes-lsv}): the overall inside share rises from 99.3\% to 99.8\% (at least 97.7\% in every tile), and tile mean positions narrow from $[-0.52, +0.36]$ to $[-0.03, +0.35]$ half-spreads.
Under classical de-Americanisation, repricing at its filtered correlation still leaves tiles down to 71.7\% inside ($-0.71$ half-spreads in that tile).
These results are conditional on the fixed variance parameters $(\kappa, \xi)$ and the local volatility hypothesis classes combining our CVI slice fit and linear total variance interpolation~\eqref{eq:total-var-interp} with the Volformer's explicit prior and the contractwise constant-volatility inversions of classical de-Americanisation (biased under local volatility repricing).
An unconstrained calibration of local volatility and residual carry to a finite option chain quoted to bid--ask precision retains degrees of freedom between listed expiries and in the carry that could absorb the remaining Put residuals without stochastic volatility.
Under the slicewise representation with linear total variance interpolation, however, local volatility between expiries is determined by the fitted slices, so removing the Volformer's skew residual within local volatility would require slices or a forward that differ from its de-Americanised estimates (whereas local stochastic volatility preserves them via~\eqref{eq:lsv-leverage}).

\subsection{Computational Cost}
\label{sec:results-cost}

\paragraph{Baseline: Classical De-Americanisation}

Under the term structure of \zcref{sec:equity-modelling}, classical de-Americanisation (\zcref{sec:deamericanization,sec:deamericanization-implementation}) proceeds in two phases: carry inference from Put--Call parity and quote-by-quote inversion \eqref{eq:american-flat-vol-inversion}.
Carry inference scales linearly in the number of expiries, while quote inversion scales linearly in the number of options and dominates the runtime.
Each inversion evaluates the American pricing map \eqref{eq:flat-vol-american-pricer} several times, and one evaluation by our finite-difference pricer takes about 0.33\,ms (Apple M3 Pro CPU).
A bisection on the American price to a tolerance of $10^{-4}$ in volatility requires about 16 evaluations, which extrapolates linearly to about 5\,ms per option.
In our implementation, warm starts, secant iterations and batched execution reduce this to around 2\,ms per option on the held-out snapshots.
This is consistent with the literature: \citet{andreasenAmericanOptionPricing2021} places finite-difference pricing on the order of 1\,ms per price and a calibration to 100 American options on the order of 1\,s, and \citet{andersenHighperformanceAmericanOption2016} report about 3\,ms for a Crank--Nicolson grid of comparable size ($100 \times 100$).
Integral-equation methods based on the early-exercise boundary reach about 10\,\textmu{}s per price under a constant interest rate and a constant continuous dividend yield per option \citep{andersenHighperformanceAmericanOption2016,andreasenAmericanOptionPricing2021}.
\citet{andersenHighperformanceAmericanOption2016} defer discrete dividends to future work, which \citet{andersenRealTimeAmerican2015} takes up for proportional dividends on Puts (Calls left to classical methods) and \citet{itkinSemiAnalyticalPricingAmerican2026} has recently targeted for cash dividends together with time-dependent coefficients.
Integral-equation methods may thus reduce the cost per price by more than an order of magnitude relative to finite-difference pricing, but do not yet replace finite-difference pricing across complete option chains.

\paragraph{Volformer}

\begin{figure}[t]
    \centering
    \includegraphics[width=0.8\textwidth]{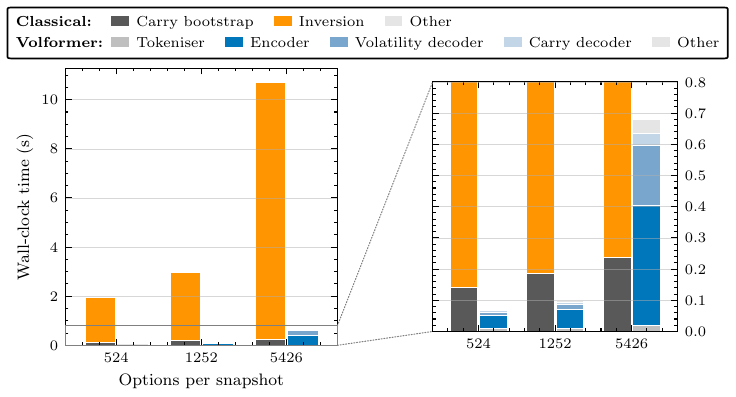}
    \caption{%
        Wall-clock time of classical de-Americanisation and of the Volformer on three held-out snapshots of increasing size, split into their phases.
        Each bar is the median of three calls after one warm-up call, on one CPU (Apple M3 Pro).
        Classical de-Americanisation bootstraps the carry from Put--Call pairs and then inverts the mid, bid, and ask of every quote with an American PDE pricer (128 nodes, 66 steps) in batches of 1,024 quotes.
        The Volformer reads the chain in a single forward pass.
        The right panel enlarges the short times.
    }
    \label{fig:cost-phases}
\end{figure}

The Volformer de-Americanises a chain in a single forward pass, without evaluating an American pricer.
On held-out snapshots of 524, 1,252 and 5,426 options in \zcref{fig:cost-phases}, it takes 0.07, 0.10 and 0.68\,s, against 2.0, 3.0 and 10.7\,s for classical de-Americanisation on the same CPU.
Almost all of the runtime of classical de-Americanisation is spent on inversion, while the encoder and volatility decoder account for most of the Volformer runtime.
This excludes the one-off cost of training: the Volformer is trained for 780,470 updates with batches of 64 snapshots (five epochs over $\mathcal{D}_\text{gen,train}$) at about 0.73\,s per update on one NVIDIA L40S GPU, about 158\,h in total.
Generating the $10^7$ synthetic snapshots adds over 20,000 CPU hours, parallelised across a computing cluster.

Attention over a sequence of $n$ tokens costs $O(n^2)$, so a transformer reading all options of a chain as one sequence would scale quadratically in the number of options.
In our architecture (detailed in \zcref{sec:inference-network}), attention to strike tokens is restricted to a single expiry, so its cost is quadratic in the number of strikes per expiry instead.
Interaction between expiries occurs only through a fixed number of learned inducing points per expiry.
The cost of joint self-attention over these points is quadratic in the number of expiries.
For the chain sizes considered here, the runtime grows at most linearly in the number of expiries times strikes at the widest expiry (due to padding).

\section{Conclusion}
\label{sec:conclusion}

\paragraph{Amortised Local Volatility De-Americanisation}

We show that de-Americanisation under Dupire local volatility can be amortised offline on synthetic data and transfers to real equity option chains.
The Volformer performs conditional posterior inference on early-exercise premia and residual carry, predicting marginal posterior quantiles of pseudo-European implied volatilities and carry yields in a single forward pass.
Its estimates replace classical de-Americanisation outputs directly in conventional slicewise European surface calibration and reduce CPU runtime on complete chains by more than an order of magnitude relative to constant-volatility inversion with finite-difference pricing.
Our prior proves broad enough for a single network to de-Americanise out-of-sample market snapshots from 2025 to bid--ask precision, including in stressed volatility regimes and on underlyings not used to construct it.
Accuracy nevertheless degrades on contracts in thin prior tails (such as long-dated far out-of-the-money TSLA and NVDA Calls in \zcref{sec:results-real})\footnote{With little or no dividends, these Calls have negligible early-exercise premia, so European inversion at the inferred forward could replace the Volformer's predictions there.} and is not guaranteed if future market regimes leave the training distribution.
Because the transformer scales to large simulated datasets and market errors concentrate where prior density is low, prior engineering is the primary next step, starting with broader tail coverage across the surface, dividend and carry priors.

\paragraph{Constant-Volatility Bias and Market Repricing}

Classical de-Americanisation ignores the effects of volatility smile and term structure on the early-exercise premium, and Put--Call parity propagates this bias into the bootstrapped forward and across the chain.
In a control on theoretical prices from held-out prior snapshots and power-law SSVI surfaces, the Volformer reduces the tail of the relative forward error by more than an order of magnitude.
On the market snapshots of nineteen single-name equities, it reprices over 99\% of contracts inside the quoted spread under local volatility, against 98\% for classical de-Americanisation.
The advantage is largest on near-the-money Puts beyond three months (98\% against 88\%) and extends to short-dated Puts ahead of an earnings release (\zcref{fig:market-first-last}).
Beyond local volatility, filtering spot--variance correlation under local stochastic volatility largely removes the remaining skew dependence of the Volformer's Put residuals (\zcref{fig:market-put-regimes-lsv}).
On AAPL, where Puts remain undervalued even under our local volatility prior, the filtered correlation is stable, whereas that from classical de-Americanisation is confounded by the term structure (\zcref{fig:market-lsv-rho}).

\paragraph{Volatility Smoothing from a Prior}

Classical de-Americanisation inverts each quote in isolation, so quote noise passes directly into its estimates, with smoothing controlled by the subsequent CVI fit.
The Volformer is used in the same role, but conditions on the full option chain and returns estimates that are already smoothed under the prior.
This reduces the surface fit from a calibration to noisy quotes to a projection onto a chosen slice family.
The smoothing is learned in value only: training is pointwise and leaves strike derivatives unregularised, so the surface fit still enforces the absence of arbitrage.
The predicted quantiles, which here only set the weights of the surface fit, could further quantify the uncertainty on sparsely quoted expiries.

\paragraph{Market Data and Volatility Time}

At inside-spread shares above 99\%, the evaluation becomes sensitive to choices in market data processing (\zcref{sec:deamericanization-implementation}), for which our implementation remains prototypical.
Undeclared dividends are extrapolated from historical payments, and the spot is synchronised to the snapshot times from a separate data provider.
More importantly, we omit settlement offsets and measure variance accrual in calendar time rather than on a separate volatility clock accounting for market hours, overnights, weekends, and scheduled announcements within an expiry interval (such as the release before the first listed expiry in \zcref{fig:market-first-last}).

\paragraph{Offline Training and Modelling Conventions}

Finally, our neural de-Americanisation approach concentrates computation in a substantial one-off cost, pricing $10^7$ synthetic American chains in over 20,000 CPU hours and training the network for about 158 GPU hours (\zcref{sec:results-cost}), and commits the trained network to the modelling conventions of the prior.
American early-exercise premia depend on local volatility between expiries, which our prior defines through linear total variance interpolation~\eqref{eq:total-var-interp}.
Adopting a different inter-expiry interpolation rule for repricing, or a different dividend specification than \zcref{sec:equity-modelling}, therefore requires regenerating the training data and retraining the network.
In return, the prior can be made broader than market history, which may make the network more robust to future regimes without historical precedent.

\section*{Acknowledgements}

Access to the SPX data was made possible through the Clearify Project funding by an Imperial College SME engagement grant jointly with Zeliade Systems, as well as the MSc in Mathematics and Finance, Imperial College London.
We thank Nasdaq for providing the NDX option data.
AJ gratefully acknowledges financial support from the EPSRC grants EP/W032643/1 and EP/T032146/1.
RW was supported by the Department of Mathematics, Imperial College, through the Roth scholarship scheme.
Computational resources and support were provided by the Imperial College Research Computing Service \citep{harveyImperialCollegeResearch2017}.
For the purpose of open access, the authors have applied a Creative Commons Attribution (CC BY) licence to any Author Accepted Manuscript version arising from this work.
The authors declare no competing interests.

\bibliography{lib}
\bibliographystyle{plainnat-concise}

\newpage
\appendix

\section{Static Arbitrage}
\label{sec:static-arbitrage}

\subsection{European Options}
\label{sec:european-option-properties}

European pricing reduces to the undiscounted Call price on the normalised stock price $M$ \eqref{eq:pure-stock}, so the object of modelling for European options is a function $u\colon[0,\bar{t}]\times[0,\infty)\to\mathbb{R}$ of the form \eqref{eq:undiscounted-call} for some non-negative martingale $M$ with $M_0=1$, in which case we also say that $u$ is \emph{free of static arbitrage}.
Indeed, no costless portfolio of fixed option positions and finitely many rebalancing trades in the underlying then has an almost surely non-negative payoff that is positive with positive probability (a static arbitrage).

\begin{theorem}[European Option Prices]\label{thm:european-options}
    \begin{enumerate}[label=\alph*), left=1em, ref=(\alph*), wide]
        \item\label{thm:european-basic-properties} Let $u\colon[0,\bar{t}]\times[0,\infty)\to\mathbb{R}$ be free of static arbitrage, with representing martingale $M$.
        Then the following hold.
        \begin{enumerate}[label=(\roman*)]
            \item Expiry monotonicity: $u(\cdot,\kappa)$ is non-decreasing at fixed moneyness $\kappa$, with $u(0,\kappa)=(1-\kappa)^+$.
            \item Strike monotonicity and convexity: $u(t,\cdot)$ is non-increasing and convex, with $u(t,\kappa)\to0$ as $\kappa\to\infty$.
            It is 1-Lipschitz in strike.
            \item Price bounds:
            \begin{equation}\label{eq:european-price-bounds}
                (1-\kappa)^+\leq u(t,\kappa)\leq1.
            \end{equation}
        \end{enumerate}
        \item\label{thm:static-arbitrage} Static arbitrage conditions: a function $u\colon[0,\bar{t}]\times[0,\infty)\to\mathbb{R}$ is free of static arbitrage if and only if it satisfies the properties of \ref{thm:european-basic-properties} \citep[Theorem~2.1]{roperArbitrageFreeImplied2010}.
        \item Put--Call parity:
        \begin{equation*}
            u(t,\kappa)-\mathbb{E}[(\kappa-M_t)^+]=1-\kappa.
        \end{equation*}
        \item Breeden--Litzenberger: the right strike derivative of $u$ gives the cumulative distribution function of $M_t$ through
        \begin{equation*}
            \mathbb{Q}(M_t\leq\kappa)=1+\partial_\kappa^+u(t,\kappa),\qquad \kappa\geq0.
        \end{equation*}
        If $M$ is strictly positive, then $\partial_\kappa^+u(t,0)=-1$.
        If $M_t$ has a continuous density $p_{M_t}$, then $p_{M_t}(\kappa)=\partial_\kappa^2u(t,\kappa)$ for $\kappa>0$.
    \end{enumerate}
\end{theorem}

The static arbitrage conditions of \zcref{thm:european-options}\ref{thm:european-basic-properties} translate into shape constraints on the implied volatility surface (up to the large-strike condition of \zcref{rem:large-strike}) \citep{gatheralArbitragefreeSVIVolatility2014, lucicNormalizingVolatilityTransforms2021, roperArbitrageFreeImplied2010}.

\begin{theorem}[Volatility Validation]\label{thm:model-validation}
    Let $v \colon (0, \bar{t}] \times \mathbb{R} \to (0, \infty)$ be continuous.
    Suppose that for $w(t, k) = t\,v(t, k)^2$ the following hold:
    \begin{enumerate}[label=\roman*), left=0.5ex, ref=(\roman*)]
        \item\label{thm:calendar} Calendar: for each $k$, the map $t \mapsto w(t, k)$ is non-decreasing and vanishes as $t \downarrow 0$;
        \item\label{thm:butterfly} Butterfly: for each $t$, the slice $v(t, \cdot)$ is of class $C^2$ with $\mathcal{C}_{\text{str}}[w](t,k) \geq 0$ for the operator \eqref{eq:butterfly-tv}, and $\limsup_{k \to \infty} w(t, k) / k < 2$.
    \end{enumerate}
    Then $u(t, \kappa) = \text{BS}^{\text{Eu}}_+(t, k, v(t, k))$ with $k = \log \kappa$, the pointwise Black--Scholes pricing \eqref{eq:black-scholes-formula} of $v$, extended continuously to $t=0$ and $\kappa=0$, is free of static arbitrage.
\end{theorem}

In \zcref{thm:model-validation}, when $v$ is differentiable in time, the monotonicity condition in \ref{thm:calendar} is equivalent to $\mathcal{C}_{\text{cal}}[w]=\partial_t w\geq0$.
The butterfly condition $\mathcal{C}_{\text{str}}[w]\geq0$ in \ref{thm:butterfly} is equivalent to convexity of the Call price in strike.
When $M_t$ is strictly positive, the Breeden--Litzenberger identity gives the density of $X_t=\log M_t$ as
\begin{equation*}
    p_{X_t}(k)
    = \frac{\phi\!\left(d_2(t,k,v(t,k))\right)}{v(t,k)\sqrt{t}}
      \,\mathcal{C}_{\text{str}}[w](t,k),
\end{equation*}
where $\phi=\Phi'$ is the standard normal density.

\begin{remark}[Large-Strike Condition]
\label{rem:large-strike}
For fixed $t>0$, write $d_+(k)=d_1(t,k,v(t,k))$.
Absence of static arbitrage also requires Call prices to vanish as the strike tends to infinity, which the condition $d_+(k)\to-\infty$ as $k\to\infty$ ensures \citep[Theorem~2.9]{roperArbitrageFreeImplied2010}.
The strict bound $\limsup_{k\to\infty} w(t,k)/k<2$ in \zcref{thm:model-validation} implies this condition.
Under the non-strict bound $\limsup_{k\to\infty} w(t,k)/k\leq 2$, which is Lee's moment bound, it may fail \citep[Proposition~2.11]{roperArbitrageFreeImplied2010}: $w(t,k)=2k+2$ for sufficiently large $k$ satisfies the butterfly condition, but $d_+(k)=1/\sqrt{2k+2}\to0$ and the normalised Call price tends to $1/2$.
\end{remark}

\subsection{American Options}
\label{sec:american-options}

For the American Call and Put prices $C(T,K)$ and $P(T,K)$ in~\eqref{eq:american-risk-neutral-price}, we collect necessary conditions across strikes and expiries, together with bounds in terms of European prices.
Here expiry monotonicity holds at fixed nominal strike $K$, while the European condition on $u(t,\kappa)$ holds at fixed moneyness $\kappa$.

\begin{proposition}[American Option Prices]\label{thm:american-options}
    \begin{enumerate}[label=(\roman*)]
        \item Expiry monotonicity: at fixed strike $K$, $C(\cdot,K)$ and $P(\cdot,K)$ are non-decreasing.
        \item Strike monotonicity and convexity: $C(T,\cdot)$ is non-increasing and $P(T,\cdot)$ is non-decreasing.
        Both are convex.
        \item Price bounds:
        \begin{equation}\label{eq:american-price-lower-bounds}
            C(T,K) \geq \max\!\left\{(s_0-K)^+,\, c(T,K)\right\},
            \qquad
            P(T,K) \geq \max\!\left\{(K-s_0)^+,\, p(T,K)\right\}.
        \end{equation}
        Without discrete dividends and with $r,q\geq0$, also
        \begin{equation}\label{eq:american-price-upper-bounds}
            C(T,K)\leq \frac{B_T}{R_T}\,c\!\left(T,K\frac{R_T}{B_T}\right),
            \qquad
            P(T,K)\leq p(T,KB_T).
        \end{equation}
        In particular, American and European Calls coincide when $q=0$, and American and European Puts when $r=0$.
    \end{enumerate}
\end{proposition}

The lower bounds and strike properties follow from payoff ordering, convexity and the supremum over stopping times.
The upper bounds follow by dominance: by the European lower bound and $r,q\geq0$, the European Put with strike $KB_T$ is worth at least $K-S_{T'}$, and $B_T/R_T$ European Calls with strike $KR_T/B_T$ are worth at least $S_{T'}-K$, at every $T'\in[T_0,T]$.
Expiry monotonicity follows from inclusion of the admissible exercise sets.

\section{Local Volatility Pricing}
\label{sec:american-option-pricing}

\subsection{Backward Pricing}

Fix an expiry $T=T_0+t$ and strike $K>0$.
For the local volatility model, define the conditional American value in $T_0$ units by
\begin{equation}\label{eq:american-conditional-value}
    U_\pm^{\text{Am}}(s,x;t,K)
    :=
    \sup_{\tau\in\mathcal{T}_{[s,t]}}
    \mathbb{E}\!\left[g_\pm(\tau,X_\tau;K)\mid X_s=x\right], \quad s \in [0, t], \quad x\in \mathbb{R}.
\end{equation}
The exercise and continuation regions are
\begin{equation}\label{eq:american-exercise-regions}
    \begin{aligned}
        \mathcal{E}_\pm&:=\{(s,x):U_\pm^{\text{Am}}(s,x;t,K)=g_\pm(s,x;K)\},\\
        \mathcal{C}_\pm&:=\{(s,x):U_\pm^{\text{Am}}(s,x;t,K)>g_\pm(s,x;K)\}.
    \end{aligned}
\end{equation}
Their interface is the early-exercise boundary.

Let $U^{\text{Eu}}_\pm(s,x;t,K)$ denote the conditional European value corresponding to the American value \eqref{eq:american-conditional-value}, both discounted to $T_0$.
The generator of \eqref{eq:local-volatility-model} is
\begin{equation}
    \mathcal{L}_s
    = \frac{1}{2}a^2(s,x)\left(\partial_x^2-\partial_x\right).
    \label{eq:pricing-generator}
\end{equation}
Between ex-dividend dates, under sufficient regularity, their backward pricing equations are
\begin{align}
    (\partial_s+\mathcal{L}_s)U^{\text{Eu}}_\pm &= 0,
    \label{eq:european-backward-pricing}
    \\
    \max\!\left\{(\partial_s+\mathcal{L}_s)U^{\text{Am}}_\pm,
        g_\pm-U^{\text{Am}}_\pm\right\} &= 0,
    \label{eq:american-obstacle-pricing}
\end{align}
with terminal values $U^{\text{Eu}}_\pm(t,x;t,K)=U^{\text{Am}}_\pm(t,x;t,K)=g_\pm(t,x;K)$.
At an ex-dividend time $t^{\text{div}}\leq t$, $X$ is continuous and the matching conditions use the same spatial coordinate:
\begin{align}
    U^{\text{Eu}}_\pm(t^{\text{div}}-,x;t,K)
    &=U^{\text{Eu}}_\pm(t^{\text{div}},x;t,K),
    \label{eq:european-dividend-matching}
    \\
    U^{\text{Am}}_\pm(t^{\text{div}}-,x;t,K)
    &=\max\!\left\{g_\pm(t^{\text{div}}-,x;K),U^{\text{Am}}_\pm(t^{\text{div}},x;t,K)\right\}.
    \label{eq:american-dividend-matching}
\end{align}

A finite-difference discretisation of $\mathcal{L}_s$ gives a numerical scheme for both backward pricing equations \citep[Section~12.3]{pascucciPDEMartingaleMethods2011}.
For European options, \eqref{eq:european-dividend-matching} is trivial: rollback continues through dividend dates at fixed $x$.
For American options, our PDE pricer \eqref{eq:theo} rolls back in blocks between ex-dividend dates, applying \eqref{eq:american-dividend-matching} at each date.
We use SDIRK2 time stepping \citep{alexanderDiagonallyImplicitRunge1977} and Brennan--Schwartz treatment of the early-exercise constraint \citep{brennanValuationAmericanPut1977,ikonenPricingAmericanOptions2007}.

\subsection{Early-Exercise Premium}

Fast American pricers in the Black--Scholes model rest on an integral representation of the early-exercise premium over the exercise boundary.
For $T_0\leq T\leq T'$, denote the interest accrual factor and growth factor over $(T,T']$ by
\begin{equation}\label{eq:inference-interval-factors}
    B(T,T') := \frac{B_{T'}}{B_T},
    \qquad
    R(T,T') := \frac{R_{T'}}{R_T}.
\end{equation}

\begin{proposition}[Early-Exercise Premium without Discrete Dividends]\label{thm:early-exercise-premium}
    Assume there are no discrete dividends, fix an expiry $T=T_0+t$ and strike $K>0$, and set $N_T=B_T^{-1}F_T$ and $\kappa=K/F_T$.
    Let $X$ follow the local volatility model \eqref{eq:local-volatility-model}, and suppose $r$ and $q$ are bounded.
    Under sufficient smoothness of $U^{\text{Am}}_\pm$, the Put and Call premia satisfy \citep{andersenHighperformanceAmericanOption2016}
    \begin{equation}\label{eq:early-exercise-premium-representation}
        \begin{aligned}
            \frac{P(T,K)-p(T,K)}{N_T}
            &=\mathbb{E}\!\left[
                \int_0^t B(T_0+s,T)
                \left(
                    r_{T_0+s}\kappa
                    -q_{T_0+s}\frac{M_s}{R(T_0+s,T)}
                \right)
                \mathbf{1}_{\mathcal{E}_-}(s,X_s)\,\mathrm{d}s
            \right],
            \\[1ex]
            \frac{C(T,K)-c(T,K)}{N_T}
            &=\mathbb{E}\!\left[
                \int_0^t B(T_0+s,T)
                \left(
                    q_{T_0+s}\frac{M_s}{R(T_0+s,T)}
                    -r_{T_0+s}\kappa
                \right)
                \mathbf{1}_{\mathcal{E}_+}(s,X_s)\,\mathrm{d}s
            \right].
        \end{aligned}
    \end{equation}
\end{proposition}

The premium representations follow by applying It\^o's formula to $U_\pm^{\text{Am}}(s,X_s;t,K)$ and taking expectations.
The drift vanishes in the continuation region and is obtained from $g_\pm$ in the exercise region.

The Black--Scholes model is the special case $a \equiv \sigma$.
With constant $r$ and $q$, no discrete dividends, and a single exercise boundary, the premium representation \eqref{eq:early-exercise-premium-representation} gives an integral equation for the exercise boundary.
Fast American pricers solve this equation iteratively before evaluating the premium by quadrature \citep{andersenHighperformanceAmericanOption2016,andreasenAmericanOptionPricing2021}.
\citet{andersenFastAmericanOption2021} extend this approach to the case of two exercise boundaries.
For Puts with discrete proportional dividends, \citet{andersenRealTimeAmerican2015} applies the method by solving backwards over the intervals between dividend dates.
Exercise immediately before a dividend is suboptimal for a Put, so its value is continuous along the stock-price jump.
For Calls with discrete dividends, the author falls back on classical backward methods.
\citet{itkinSemiAnalyticalPricingAmerican2026} extends the integral-equation approach to Puts with time-dependent coefficients and cash dividends (under a different cash-dividend model than in \zcref{sec:equity-modelling}).

\subsection{European Forward Pricing}

For a given local volatility surface $a$, the normalised Call price surface $u$ can be computed from Dupire's forward PDE~\eqref{eq:dupire-forward} with the initial condition
\begin{equation}
    u(0,\kappa)=(1-\kappa)^+.
\end{equation}
The spatial variable is the moneyness $\kappa$, so a single solve gives Call prices across strikes and expiries.
Nominal Call and Put prices are recovered through \eqref{eq:pricing-coordinates} and \eqref{eq:put-pricing-coordinates}.
This avoids separate backward solves for individual contracts, making forward pricing efficient for direct local volatility calibration to a European snapshot.

\section{Market Data Processing}
\label{sec:market-snapshot-preparation}

\subsection{European Snapshots}
\label{sec:option-data-processing}

For our raw SPX and NDX data, we construct the processed snapshots $\mathcal{O}^{\text{Eu}}$ of \eqref{eq:european-snapshot} as follows.

\paragraph{Quote Selection}
We process each valuation date and expiry separately.
We discard records with missing contract fields or prices, non-positive time to expiry, negative bids, or bids greater than or equal to asks.
Time to expiry is measured in years on an ACT/365 basis.
The mid price is the arithmetic mean of the bid and ask.
We require at least eight strikes with both a Call and a Put mid price at each retained expiry.

\paragraph{Discount Factors and Forwards}
Fix an expiry $T=T_0+t$ and let $K_1<\cdots<K_J$ be the strikes for which both Call and Put mid prices are available.
At strike $K_j$, denote these prices by $c_j$ and $p_j$, respectively.
We estimate the discount factor from box spreads:
\begin{equation}
    B_T^{-1}
    =
    \operatorname{median}_{1\leq j<j'\leq J}
    \frac{(c_j-c_{j'})+(p_{j'}-p_j)}{K_{j'}-K_j}.
    \label{eq:index-box-discount}
\end{equation}
We estimate the forward from the strike with the smallest absolute Call--Put mid-price difference:
\begin{equation}
    j^\ast=\operatorname*{arg\,min}_{1\leq j\leq J}|c_j-p_j|,
    \qquad
    F_T=K_{j^\ast}+\frac{c_{j^\ast}-p_{j^\ast}}{B_T^{-1}}.
    \label{eq:index-parity-forward}
\end{equation}

\paragraph{Implied Volatilities}
Index dividends are represented through carry, so $D_T=0$ and $k=\log(K/F_T)$.
We invert each nominal bid, mid, and ask price through \eqref{eq:european-implied-volatility} using J\"ackel's specialised routine \citep{jackelLetsBeRational2015}, relying on the implementation in {\small\texttt{fast-vollib}} \citep{saqurFastvollibFastImplied2026}.\footnote{{\small\url{https://github.com/raeidsaqur/fast-vollib}}}
Bids at or below the discounted forward intrinsic value $B_T^{-1}I_\pm(F_T;K)$ are assigned zero implied volatility.
Other prices outside the inversion bounds have no assigned implied volatility.
We retain the out-of-the-money quote at each strike (Puts for $K<F_T$ and Calls for $K>F_T$).

\subsection{American Snapshots}
\label{sec:deamericanization-implementation}

\paragraph{OptionMetrics}

OptionMetrics combines option quotes recorded one minute before the close (typically at 15:59 New York time) with the daily zero-rate curve, declared dividends and their payment-frequency codes, and the underlying's closing price.
The stock price can change substantially between the option valuation time and the close.
To pair the quotes with a synchronised spot, we use the stock bid--ask midpoint at the option capture time from an alternative source of intraday stock quotes.\footnote{We use historical stock quotes from Alpaca Markets ({\small\url{https://alpaca.markets/}}).}
As for the European snapshots, we discard records with missing contract fields or prices, non-positive time to expiry, negative bids, or bids greater than or equal to asks.
We leave out the snapshots of MSFT, NVDA, META and NFLX of 4 April 2025, on which the OptionMetrics best bid exceeds the best offer for most contracts near the money.

\paragraph{Dividend Blend}

We reconstruct dividend schedules from declared payments and their frequency codes.
We use cash dividends up to one year and blend linearly to fully proportional dividends at two years, so $T^{\text{blend}}=T_0+2$.

\paragraph{De-Americanisation Implementation}

\zcref{alg:deamericanization} specifies the implementation of classical de-Americanisation used throughout this paper.
We use it to compute the benchmark results in \zcref{sec:results} and to generate the historical pseudo-European snapshots used to learn the volatility surface prior in \zcref{sec:prior-surface}.

\begin{algorithm}[t]
\caption{Classical de-Americanisation.}
\label{alg:deamericanization}
\begin{algorithmic}[1]
\Require American snapshot $\mathcal{O}^{\text{Am}}$; maximum strikes $N$, minimum converged solves $N_{\min}$, rate tolerance $\varepsilon$, fallback carry rate $q_0$
\State Discard missing and crossed quotes, and quotes whose mid is at or below the immediate exercise value
\State $i^\ast \gets 0$ \Comment{last identified expiry}
\For{$i=1,\ldots,I$}
    \State Select up to $N$ strikes with Call and Put bids above the immediate exercise value, ranked by increasing $|C-P|$ for mid prices $C$ and $P$
    \For{each selected strike $K$}
        \State Solve \eqref{eq:carry-pair-system} for $(\hat{\sigma}_i(K),\hat{q}_i(K))$, with carry rate $\hat{q}_i(K)$ on $(T_{i^\ast},\overline{T}]$
    \EndFor
    \State $n \gets$ number of converged solves
    \If{$n\geq N_{\min}$}
        \State $s_i \gets 1.4826\,\mathrm{MAD}/\sqrt{n}$ for the rates from converged solves
        \If{$s_i\leq\varepsilon$}
            \State $\hat{q}_i \gets$ median of the rates from converged solves
            \State Set $\hat{q}_T=\hat{q}_i$ for $T\in(T_{i^\ast},T_i]$, and $i^\ast\gets i$
        \EndIf
    \EndIf
\EndFor
\State Continue the curve after $T_{i^\ast}$ at its last rate, or at $q_0$ if no expiry is identified
\State Invert the bid, mid, and ask of every remaining quote under the final curve through \eqref{eq:american-flat-vol-inversion} and reprice through \eqref{eq:american-flat-vol-european-repricing}
\State \Return carry curve, pseudo-European implied volatilities and prices
\end{algorithmic}
\end{algorithm}

In \zcref{alg:deamericanization}, we set $N=8$, $N_{\min}=2$, $\varepsilon=0.01$, and $q_0=0$.
In the dispersion check $s_i=1.4826\,\mathrm{MAD}/\sqrt{n}$, $\mathrm{MAD}$ denotes the median absolute deviation of the fitted carry rates about their median, scaled by $1/\Phi^{-1}(0.75)\approx 1.4826$ so that the population value equals the standard deviation for a normal distribution.
We solve \eqref{eq:carry-pair-system} using Broyden's method, initialised with the rate implied by European Put--Call parity and the European implied volatility of the out-of-the-money quote.

We use the finite-difference scheme of \zcref{sec:american-option-pricing} at constant volatility, with 128 spatial nodes and 66 SDIRK2 time steps.
Quote inversions use the secant method.

\section{The Prior}
\label{sec:prior}

We detail the prior used to generate paired American and European snapshots for training the inference network for de-Americanisation.

\subsection{Volatility Surface}
\label{sec:prior-surface}

The prior requires a distribution over the space of local volatility surfaces $a\in\mathcal{A}$.
We assume that market surfaces are drawn from such a distribution $\mathbb{P}_a$ on $\mathcal{A}$.
Our goal is to learn a latent representation $z\in\mathcal{Z}$ that allows us to model $\mathbb{P}_a$ by sampling from a simple distribution $\mathbb{P}_z$ on $\mathcal{Z}$.

Learning this representation from market quotes inherits the underdetermination and ill-conditioning of local volatility calibration.
As argued in \zcref{sec:lv-calibration}, an established implied volatility surface parametrisation provides a hypothesis class for local volatility through its Dupire image $a_\text{dup}[v]$.
Such a parametrisation combines parametric slices at the quoted expiries with an interpolation rule between expiries.
The sequence of slice parameters, however, is an inconvenient sampling coordinate: even when each slice is free of strike arbitrage, independently sampled slices may cross in total variance and produce calendar arbitrage.
A distribution on their joint parameter space $\mathcal{P}$ must therefore respect nonlinear constraints both within and across slices, making it unsuitable as a choice for $\mathcal{Z}$.

We propose to derive the latent space $\mathcal{Z}$ from the induced local volatility.
We learn two decoders, $\operatorname{Dec}^\theta_\text{IV}\colon\mathcal{Z}\to\mathcal{V}$ and $\operatorname{Dec}^\theta_\text{LV}\colon\mathcal{Z}\to\mathcal{A}$, jointly with their shared latent representation.
The implied volatility decoder is fitted to market quotes, while reconstruction of its Dupire image through the local volatility decoder gives the representation its local volatility structure.
Positivity of $\operatorname{Dec}^\theta_\text{LV}$ is enforced through the activation function, so every latent code specifies a local volatility surface, allowing us to model $\mathbb{P}_a$ through a simple distribution on $\mathcal{Z}$.

\subsubsection{Learning from Market Snapshots}
\label{sec:surface-learning}

We learn the volatility surface model from $\mathcal{D}_{\text{mkt,train}}^{\text{Eu}}$ introduced in \zcref{sec:market-data}, of which we retain out-of-the-money options with positive bids.
We select 100 snapshots per ticker to reduce temporal redundancy.
The snapshots provide sparse observations of implied volatility, while local volatility remains unobserved.

\paragraph{Latent Embeddings}

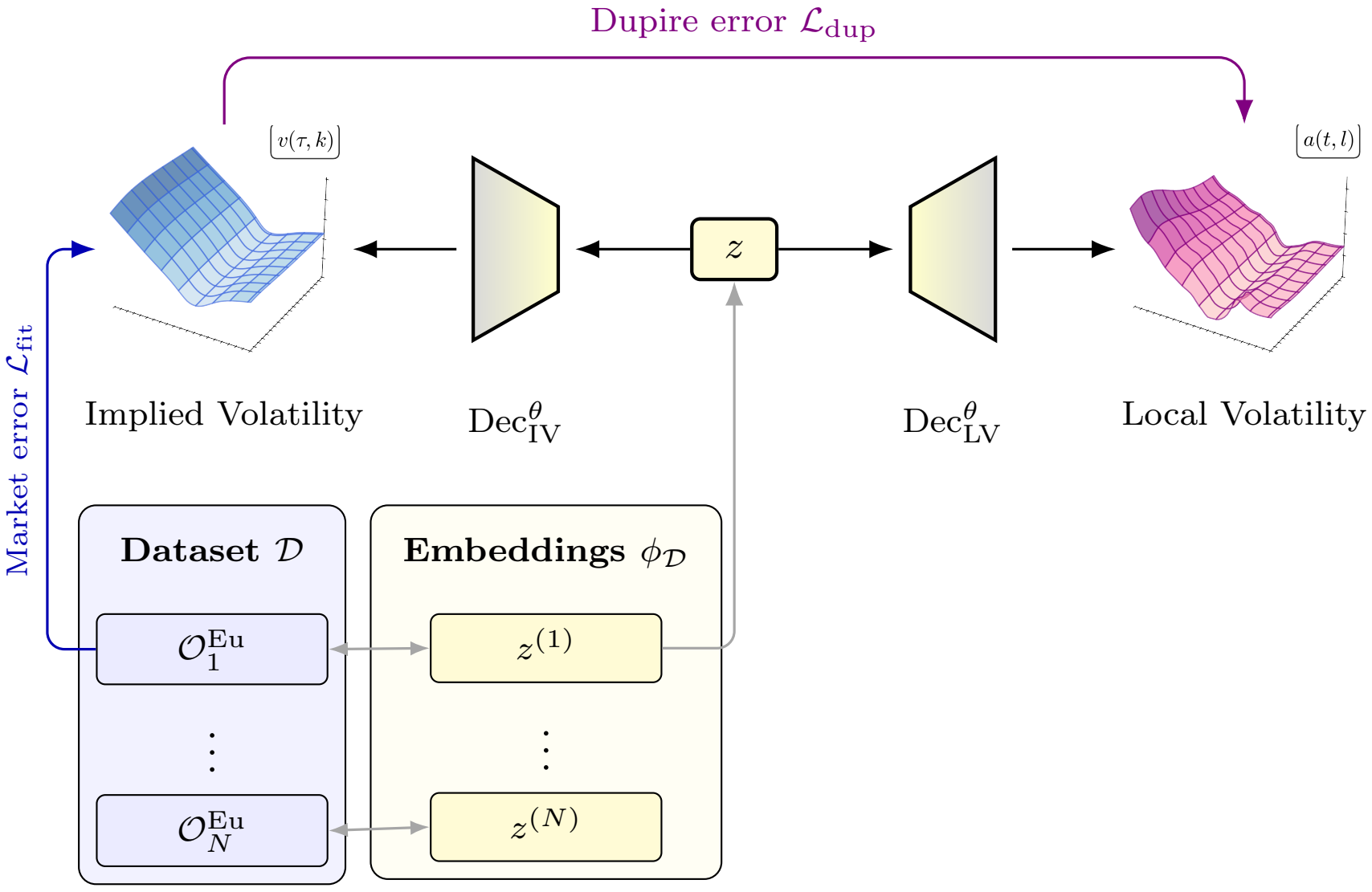
\begin{figure}[t]
    \centering
    \begin{tikzpicture}[
        font=\small,
        every node/.style={align=center},
        arrow/.style={-{Latex[length=2mm]}, semithick},
        cbentry/.style={draw, rounded corners=2pt, minimum width=1.9cm,
                        minimum height=0.4cm, font=\footnotesize},
    ]
    \node[draw, thick, fill=yellow!20, rounded corners=2pt,
          minimum width=0.7cm, minimum height=0.5cm, inner sep=2pt] (latent) at (0, 0.8) {$z$};
    \node (ivdec) at (-1.8, 0.8) {%
        \begin{tikzpicture}
            \shade[left color=black!15, right color=yellow!20]
                (0,0.75) -- (0.7,0.35) -- (0.7,-0.35) -- (0,-0.75) -- cycle;
            \draw[thick] (0,0.75) -- (0.7,0.35) -- (0.7,-0.35) -- (0,-0.75) -- cycle;
        \end{tikzpicture}};
    \node (lvdec) at (1.8, 0.8) {%
        \begin{tikzpicture}
            \shade[left color=yellow!20, right color=black!15]
                (0,0.35) -- (0.7,0.75) -- (0.7,-0.75) -- (0,-0.35) -- cycle;
            \draw[thick] (0,0.35) -- (0.7,0.75) -- (0.7,-0.75) -- (0,-0.35) -- cycle;
        \end{tikzpicture}};
    \node[inner sep=0pt] (iv) at (-4.2, 0.8) {\includegraphics[width=2.1cm]{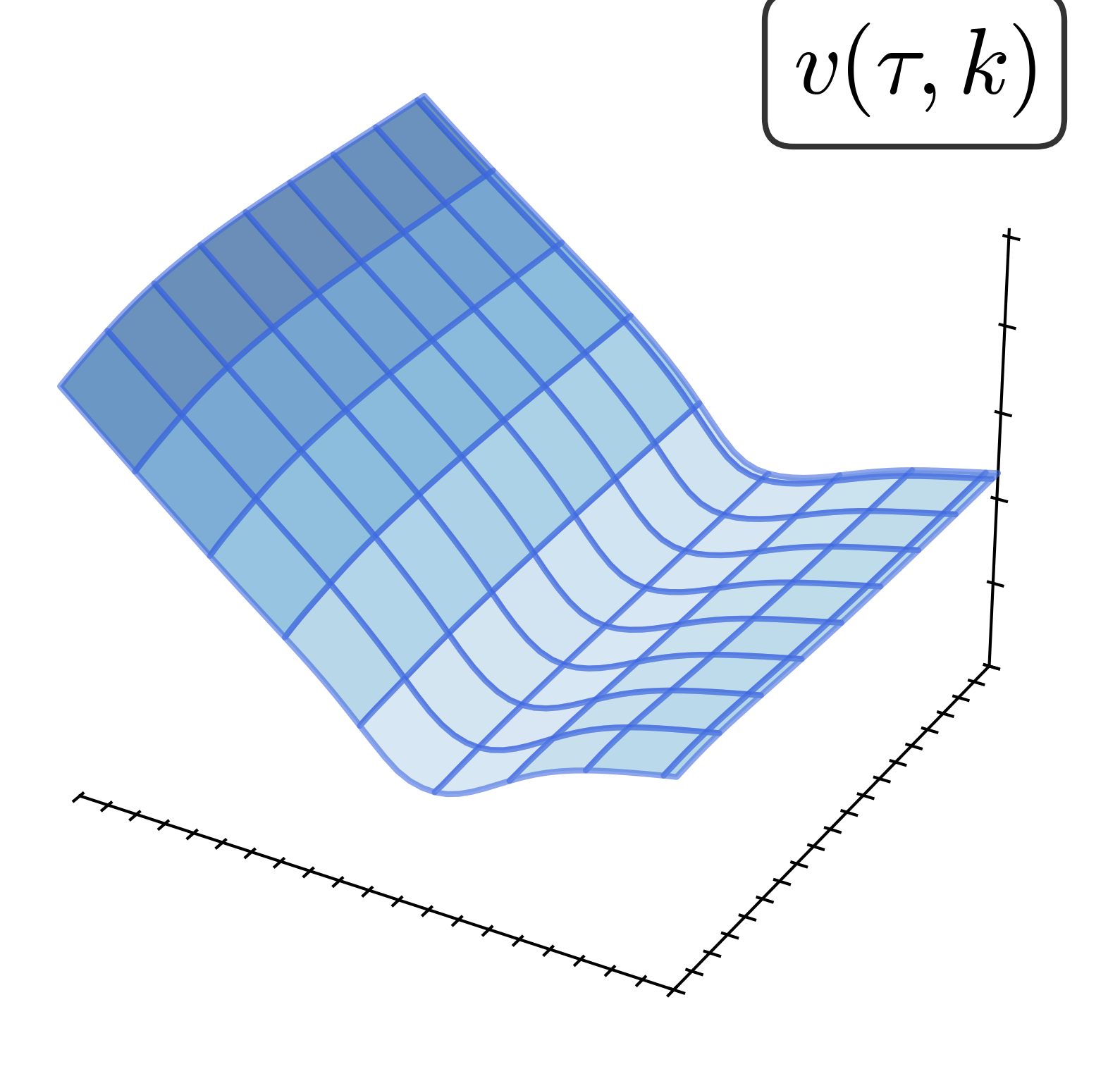}};
    \node[inner sep=0pt] (lv) at ( 4.2, 0.8) {\includegraphics[width=2.1cm]{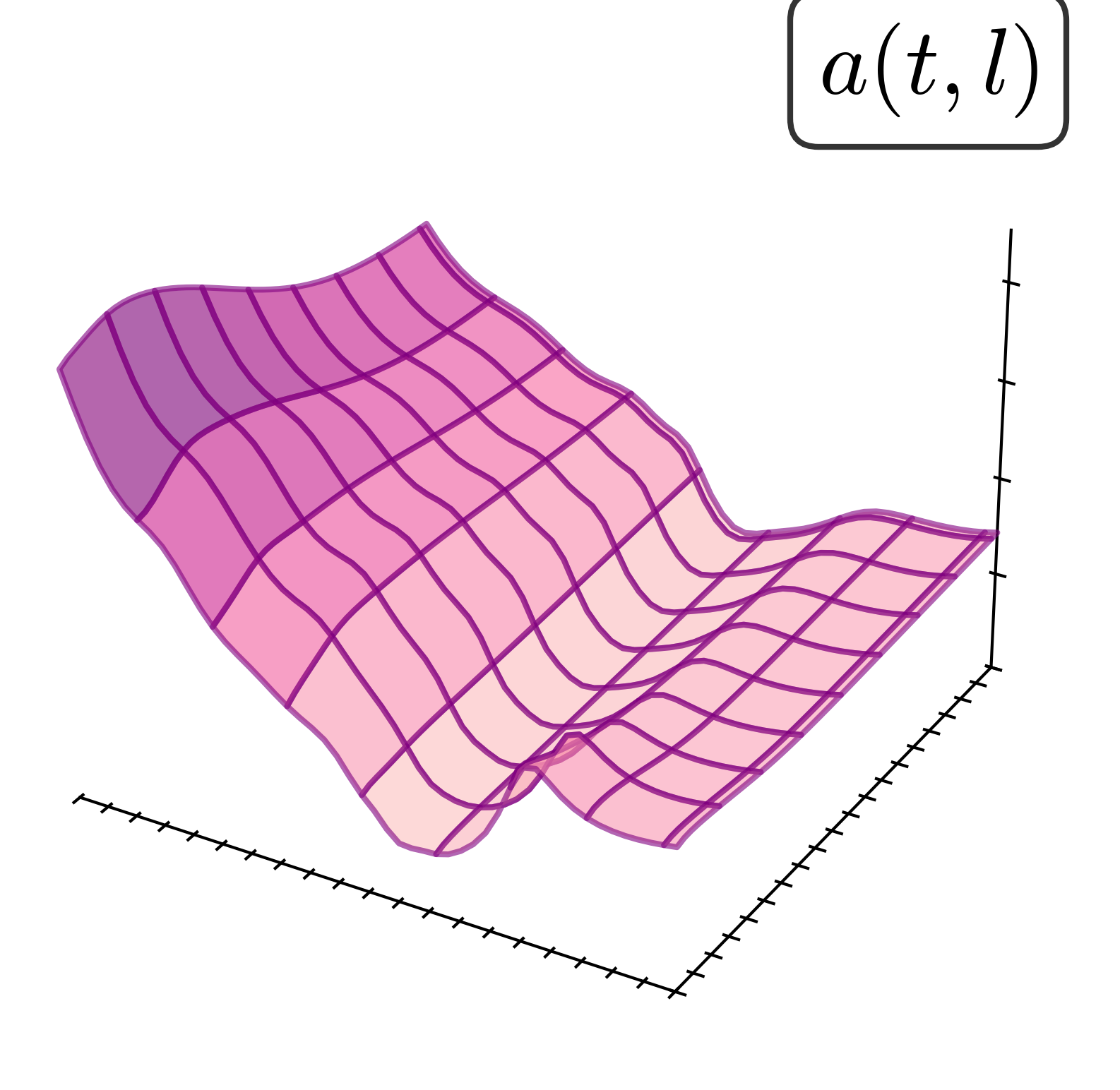}};
    \coordinate (label-y) at ([yshift=-0.1cm]iv.south);
    \node[anchor=north, font=\footnotesize] at (iv.south   |- label-y) {Implied Volatility};
    \node[anchor=north, font=\footnotesize] at (ivdec.south |- label-y) {$\operatorname{Dec}^{\theta}_{\text{IV}}$};
    \node[anchor=north, font=\footnotesize] at (lvdec.south |- label-y) {$\operatorname{Dec}^{\theta}_{\text{LV}}$};
    \node[anchor=north, font=\footnotesize] at (lv.south   |- label-y) {Local Volatility};
    \draw[arrow] (latent.west) -- (ivdec.east);
    \draw[arrow] (ivdec.west) -- (iv.east);
    \draw[arrow] (latent.east) -- (lvdec.west);
    \draw[arrow] (lvdec.east) -- (lv.west);
    \draw[arrow, violet, rounded corners=6pt]
        (iv.north) -- ([yshift=0.55cm]iv.north)
        -- node[above, font=\footnotesize, text=violet] {Dupire error $\mathcal{L}_\text{dup}$}
        ([yshift=0.55cm]lv.north) -- (lv.north);
    \node[font=\footnotesize\bfseries] (ds_hdr) at (-4.3, -1.7) {Dataset $\vphantom{\phi_\mathcal{D}}\mathcal{D}$};
    \node[font=\footnotesize\bfseries] (cb_hdr) at (-1.55, -1.7) {Embeddings $\vphantom{\mathcal{D}}\phi_\mathcal{D}$};
    \node[cbentry, fill=blue!8, below=0.25cm of ds_hdr] (d1) {$\vphantom{k^{(N)}}\mathcal{O}_1^\text{Eu}$};
    \node[below=0.06cm of d1, font=\normalsize] (ddots) {$\vdots$};
    \node[cbentry, fill=blue!8, below=0.06cm of ddots] (dN) {$\vphantom{k^{(N)}}\mathcal{O}_N^\text{Eu}$};
    \node[cbentry, fill=yellow!20, below=0.25cm of cb_hdr] (z1) {$\vphantom{(k^{(N)})}z^{(1)}$};
    \node[below=0.06cm of z1, font=\normalsize] (zdots) {$\vdots$};
    \node[cbentry, fill=yellow!20, below=0.06cm of zdots] (zN) {$\vphantom{(k^{(N)})}z^{(N)}$};
    \draw[{Latex[length=1.6mm]}-{Latex[length=1.6mm]}, semithick, gray!70] (d1.east) -- (z1.west);
    \draw[{Latex[length=1.6mm]}-{Latex[length=1.6mm]}, semithick, gray!70] (dN.east) -- (zN.west);
    \begin{scope}[on background layer]
        \node[draw, rounded corners=4pt, fill=blue!5,   inner sep=4pt, fit=(ds_hdr)(d1)(dN)] (ds_frame) {};
        \node[draw, rounded corners=4pt, fill=yellow!5, inner sep=4pt, fit=(cb_hdr)(z1)(zN)] (cb_frame) {};
    \end{scope}
    \draw[arrow, gray!70, rounded corners=4pt] (z1.east) -| (latent.south);
    \draw[arrow, blue!70!black, rounded corners=4pt]
        (d1.west) -- ++(-0.4, 0)
        |- node[left, font=\scriptsize, text=blue!70!black, pos=0.25, rotate=90, anchor=south] {Market error $\mathcal{L}_\text{fit}$}
        (iv.west);
    \end{tikzpicture}
    \caption{
        Learning the shared latent representation from market snapshots.
        The embedding table supplies a learned mean code $z^{(n)}=\bar z_n^\phi$ for each snapshot in the dataset $\mathcal{D}=\mathcal{D}_{\text{mkt,train}}^{\text{Eu}}$.
        The learned codes and their perturbations are decoded into implied and local volatility surfaces.
        Market quotes supervise the implied volatility decoder; Dupire reconstruction through the positive local volatility decoder regularises the shared representation.
        The embedding table and decoders are learned jointly.
    }
    \label{fig:surface-codebook}
\end{figure}

We learn a separate latent code $\bar z_n^\phi$ for each snapshot $n$.
The codes are optimised jointly with the decoders, without an encoder.
Both decoders read the same latent code.
For $z\in\mathcal{Z}$, write
\begin{equation*}
    v^\theta(z):=\operatorname{Dec}^\theta_\text{IV}(z),
    \qquad
    w^\theta(z)(t,k):=t\,v^\theta(z)(t,k)^2,
    \qquad
    a^\theta(z):=\operatorname{Dec}^\theta_\text{LV}(z).
\end{equation*}
\zcref{fig:surface-codebook} illustrates this construction.

\paragraph{Market Fitting and Dupire Supervision}

Let $\mathcal{L}_\text{fit}(\theta;z,\mathcal{O}_n^\text{Eu})$ denote the fitting loss comparing $v^\theta(z)$ with the observed quotes of snapshot $n$.
We regularise the shared representation through reconstruction of the Dupire image:
\begin{equation}
    \mathcal{L}_\text{dup}(\theta;z)
    :=
    \left\|
        a^\theta(z)
        -
        \operatorname{stopgrad}\!\left(
            a_\text{dup}[v^\theta(z)]
        \right)
    \right\|_{L^2(A^\theta(z))}^2,
    \label{eq:surface-dupire-supervision}
\end{equation}
where
\begin{equation*}
    A^\theta(z)
    :=
    \left\{
        \mathcal{C}_\text{cal}[w^\theta(z)]>0,\;
        \mathcal{C}_\text{str}[w^\theta(z)]>0
    \right\}.
\end{equation*}
The loss domain $A^\theta(z)$ is recomputed at each evaluation and contributes no gradient in a masking-based implementation.
The operator $\operatorname{stopgrad}$ holds $a_\text{dup}[v^\theta(z)]$ fixed when differentiating the loss.
Gradients flow only through $a^\theta(z)$, training the local volatility decoder and regularising the shared latent codes.

\paragraph{Deterministic Reconstruction and Regularisation}

We separate market reconstruction from regularisation of the decoder's variation around each learned code, following \citet{ghoshVariationalDeterministicAutoencoders2020}.
The fitting loss is evaluated at $\bar z_n^\phi$.
For regularisation and Dupire supervision, we draw perturbed codes from a distribution $q^\phi_{z\mid n}$ centred at $\bar z_n^\phi$.
Its covariance specifies the perturbation neighbourhood, rather than calibrated posterior uncertainty.
A consistency penalty $\mathcal{L}_\text{cons}(\theta,\phi;z,n)$ measures decoded variation between the learned code and its perturbations.
Its weight controls this variation independently of the fitting loss.

The reconstruction and consistency objective is
\begin{align}
    \mathcal{L}_\text{rec}(\theta,\phi;n)
    ={}&
    \lambda_\text{fit}\,
    \mathcal{L}_\text{fit}(\theta;\bar z_n^\phi,\mathcal{O}_n^\text{Eu})
    +
    \lambda_\text{dup}\,
    \mathcal{L}_\text{dup}(\theta;\bar z_n^\phi)
    \notag\\
    &+
    \mathbb{E}_{z\sim q^\phi_{z\mid n}}
    \left[
        \lambda_\text{dup}\,
        \mathcal{L}_\text{dup}(\theta;z)
        +
        \lambda_\text{cons}\,
        \mathcal{L}_\text{cons}(\theta,\phi;z,n)
    \right].
    \label{eq:surface-reconstruction}
\end{align}
Dupire supervision is therefore imposed both at the learned code and throughout its perturbation neighbourhood.
Since market reconstruction is evaluated at the mean code rather than averaged over the code distribution, this construction does not give an evidence lower bound (ELBO).

\paragraph{Neural Slack Variables for No-Arbitrage}

Following \citet{wiedemannNeuralSlackVariables2026}, we encourage positivity of the calendar and strike indicators by matching them to neural slack variables.
These are supplied by a two-channel coordinate network $s^\theta(z)=(s^\theta_\text{cal}(z),s^\theta_\text{str}(z))$ with exponential output activations, with loss
\begin{equation}
    \mathcal{L}_\text{slack}(\theta;z)
    :=
    \left\|
        \gamma\!\left(s^\theta_\text{cal}(z)\right)
        -
        \gamma\!\left(\mathcal{C}_\text{cal}[w^\theta(z)]\right)
    \right\|^2
    +
    \left\|
        \gamma\!\left(s^\theta_\text{str}(z)\right)
        -
        \gamma\!\left(\mathcal{C}_\text{str}[w^\theta(z)]\right)
    \right\|^2.
    \label{eq:surface-arbitrage-supervision}
\end{equation}
The fixed transformation $\gamma(y)=\varepsilon\operatorname{asinh}(y/\varepsilon)$ with scale $\varepsilon>0$ attenuates differences between large values, similar to a symmetric relative error.
We evaluate this penalty at the mean code and throughout its perturbation neighbourhood:
\begin{equation}
    \mathcal{L}_\text{arb}(\theta,\phi;n)
    =
    \mathcal{L}_\text{slack}(\theta;\bar z_n^\phi)
    +
    \mathbb{E}_{z\sim q^\phi_{z\mid n}}
    \left[\mathcal{L}_\text{slack}(\theta;z)\right].
    \label{eq:surface-aggregate-arbitrage-loss}
\end{equation}
The arbitrage loss is evaluated throughout the collocation domain, including outside $A^\theta(z)$, encouraging positivity of both indicators and hence extending the region on which local volatility is supervised.

\paragraph{Full Training Objective}

The full training objective combines reconstruction, prior regularisation, and static arbitrage supervision:
\begin{equation}
    \mathcal{L}(\theta,\phi;n)
    =
    \mathcal{L}_\text{rec}(\theta,\phi;n)
    +
    \lambda_\text{prior}\,\mathcal{L}_\text{prior}(\phi;n)
    +
    \lambda_\text{arb}\,\mathcal{L}_\text{arb}(\theta,\phi;n),
    \label{eq:surface-codebook-objective}
\end{equation}
where $\mathcal{L}_\text{prior}$ is the KL penalty towards $\mathbb{P}_z$, used as a regulariser.
We minimise the empirical average of $\mathcal{L}(\theta,\phi;n)$ over the training snapshots, jointly in the embedding table and network parameters.
Within each snapshot's objective, expectations under $q^\phi_{z\mid n}$ are estimated using one reparametrised draw per optimisation step.
The same draw is shared across all sampled loss terms.

\subsubsection{Slicewise Architecture}
\label{sec:surface-architecture}

\paragraph{Latent Path}

We model the local volatility surface slicewise.
The local volatility decoder is a per-slice coordinate map
\begin{equation}\label{eq:lv-decoder}
    \operatorname{Dec}^\theta_\text{LV}(t, x; z) \;=\; \varphi^\theta_\text{LV}\bigl(x / \sqrt{t}; z_t\bigr),
\end{equation}
where the latent code is a path
\begin{equation*}
    z \colon [0, \bar{t}] \to \mathbb{R}^{c_z},
\end{equation*}
and $\varphi^\theta_\text{LV}$ is a neural network that reads the path values $z_t$.
In practice, we represent the latent path by its values at a discretisation $\vb{t} = (t_1, \dots, t_I)$ of $[0, \bar{t}]$:
\begin{equation}\label{eq:slice-discretisation}
    \vb{z} = (z_1, \dots, z_I) = (z_{t_1}, \dots, z_{t_I}) \in \mathbb{R}^{I \times c_z}.
\end{equation}
Each $z_i \in \mathbb{R}^{c_z}$ encodes the $i$-th local volatility slice.

\paragraph{Neural Parametric Slice Models}

Learning the slice family $\varphi^\theta_\text{LV}(\cdot;z_t)$ requires a conditioning strategy.
\emph{Concatenation} passes the spatial coordinate and latent code jointly through a network; a \emph{hypernetwork}~\citep{haHyperNetworks2017} maps the latent code to the coordinate network's parameters.
We use \emph{feature-wise linear modulation} (FiLM)~\citep{perezFiLMVisualReasoning2018}, a restricted hypernetwork that predicts per-layer affine modulators for the coordinate network's intermediate features.
The coordinate network has two hidden layers.

One shape model is shared across all slices and surfaces, allowing sparse per-expiry observations to inform a common family.
The normalised input $x/\sqrt{t}$ gives slices comparable spatial scales; the latent codes describe the remaining shape variation.

\paragraph{Latent Pricer}

The implied volatility slice at time to expiry $t$ is determined by the distribution of $M_t$.
This marginal is obtained by evolving the local volatility SDE, equivalently the Dupire forward equation, over $[0,t]$.
Since the latent path $z$ represents local volatility, the implied volatility decoder must therefore realise this pricing operation internally, instead of reading the positions of $z$ directly.
This distinction motivates an explicit architectural bias: we retain slicewise decoding on the implied volatility side by factoring the pricing operation into a separate, learned non-anticipative path-to-path operator $F^\theta$.
Thus, the implied volatility slice at $t$ can depend on the latent history up to $t$, rather than only on $z_t$.
Given a latent local volatility path $z$, this operator produces a path of slice parameters
\begin{equation*}
    p=F^\theta(z) \colon (0, \bar{t}] \to \mathbb{R}^{c_p}.
\end{equation*}
The implied volatility decoder reads $p_t$ through the chosen slice shape model $\varphi^\theta_\text{IV}$:
\begin{equation}\label{eq:iv-decoder}
    \operatorname{Dec}^\theta_\text{IV}(t,k;z)
    =
    \varphi^\theta_\text{IV}(k/\sqrt{t};p_t).
\end{equation}
We choose to learn the implied volatility shape model $\varphi^\theta_\text{IV}$ as well, jointly with the latent representation and the pricer.
It uses the same coordinate network construction as the local volatility slice model, with two hidden layers and FiLM conditioning on $p_t$.

\begin{figure}[t]
  \centering
  \includegraphics[width=0.8\textwidth]{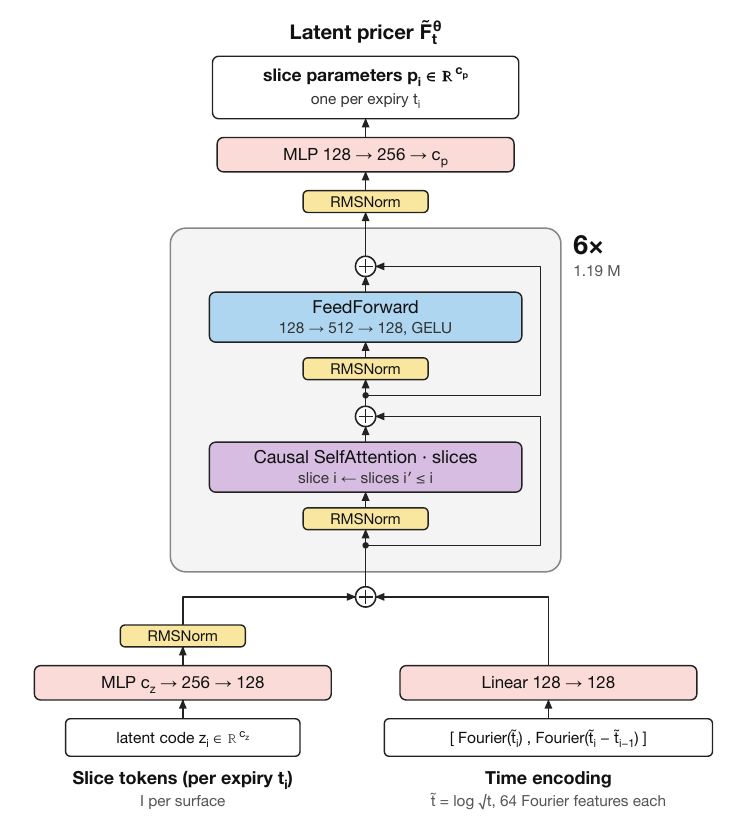}
  \caption{%
    Architecture of the latent pricer $\tilde F^\theta_{\vb t}$.
    Every attention layer has 4 heads at model width $c = 128$.
    The latent codes have $c_z = 16$ channels, and $c_p$ is set by the slice shape model.
    The model has 1.28\,M parameters, plus $257\,c_p$ in the output layer of the projection.
  }
  \label{fig:latent-pricer}
\end{figure}

We realise this construction on the listed expiry grid $\vb{t}$.
A small causal transformer $\tilde{F}^\theta$ maps the sampled latent path to slice parameters:
\begin{equation}\label{eq:surface-discrete-pricer}
    \tilde{F}^\theta_{\vb{t}} \colon \mathbb{R}^{I \times c_z} \longrightarrow \mathbb{R}^{I \times c_p}, \quad \vb{z} = (z_1, \dots, z_I) \longmapsto \vb{p} = (p_1, \dots, p_I)
\end{equation}
Each latent state $z_i$ is a token, with a Fourier-feature positional encoding of the transformed time to expiry $\tilde{t}_i=\log\sqrt{t_i}$.
Causal attention enforces the non-anticipativity of $F^\theta$ on the expiry grid: $p_i$ can depend on $(z_1,\ldots,z_i)$, but not on later path values.
\zcref{fig:latent-pricer} shows the transformer architecture.

Between decoded expiries, we interpolate linearly in total variance, forcing through Dupire's equation a potentially inconsistent interpolation rule for the latent path, as local volatility may be ill-defined.
Nonetheless, we retain this market convention and simply tie the temporal resolution of the Dupire supervision to the listed expiries, accepting the resulting discretisation bias in the learned local volatility slices.

\paragraph{Latent Prior and Code Distributions}

We model the $c_z$ components of the latent path independently under $\mathbb{P}_z$.
Each is a centred Mat\'ern-$1/2$ Gaussian process in the transformed time-to-expiry coordinate $\tilde{t}=\log\sqrt{t}$, with a learned variance $\sigma_j^2$ and lengthscale $\rho_j$.
On the grid $\vb{t}$, the prior is
\begin{equation}
    \mathbb{P}_{\vb{z}\mid\vb{t}}
    =
    \bigotimes_{j=1}^{c_z}\mathcal{N}(0,\vb{K}_j),
    \qquad
    \vb{K}_j[i,i']
    =
    \sigma_j^2
    \exp\!\left(-\frac{|\tilde{t}_i-\tilde{t}_{i'}|}{\rho_j}\right).
    \label{eq:surface-gp-prior}
\end{equation}
The Mat\'ern-$1/2$ prior has a Markov structure with a bidiagonal precision factor, which we use for sampling and KL evaluation.
This choice imposes little temporal smoothness on the latent paths, whose effect on prices is integrated over time.
We nevertheless observe increasing lengthscales during training, indicating that stronger temporal correlation is learned, and accept the remaining roughness under resampling as additional prior variation.

For snapshot $n$, let $I^{(n)}$ denote its number of listed expiries and $\vb{K}_{n,j}$ the covariance on its expiry grid.
We prescribe a Gaussian code distribution centred at the learned code, with covariance the prior covariance reduced by a fixed factor:
\begin{equation}
    q^\phi_{\vb{z}\mid n}
    =
    \bigotimes_{j=1}^{c_z}
    \mathcal{N}(\bar{\vb{z}}_{n,j}^\phi,\alpha^2\vb{K}_{n,j}),
    \qquad
    \alpha=\tfrac{1}{2}.
    \label{eq:surface-grid-code-distribution}
\end{equation}
The prior penalty in \eqref{eq:surface-codebook-objective} is the KL divergence
\begin{equation}
    \mathcal{L}_\text{prior}(\phi;n)
    =
    \frac{1}{I^{(n)}}
    \operatorname{KL}\!\left[
        q^\phi_{\vb{z}\mid n}
        \,\Vert\,
        \mathbb{P}_{\vb{z}\mid\vb{t}_n}
    \right].
    \label{eq:surface-grid-prior-penalty}
\end{equation}
Writing $\vb{S}_{n,j}=\alpha^2\vb{K}_{n,j}$ for the perturbation covariance, the penalty has the explicit form
\begin{equation}
    \mathcal{L}_\text{prior}(\phi;n)
    =\frac{1}{2I^{(n)}}\sum_{j=1}^{c_z}\left[
        \operatorname{tr}(\vb{K}_{n,j}^{-1}\vb{S}_{n,j})
        +(\bar{\vb{z}}_{n,j}^\phi)^\top
            \vb{K}_{n,j}^{-1}\bar{\vb{z}}_{n,j}^\phi
        -I^{(n)}+\log|\vb{K}_{n,j}|-\log|\vb{S}_{n,j}|
    \right].
    \label{eq:surface-explicit-kl}
\end{equation}
Substituting $\vb{S}_{n,j}=\alpha^2\vb{K}_{n,j}$ gives
\begin{equation}
    \mathcal{L}_\text{prior}(\phi;n)
    =\frac{1}{2I^{(n)}}\sum_{j=1}^{c_z}
        (\bar{\vb{z}}_{n,j}^\phi)^\top
            \vb{K}_{n,j}^{-1}\bar{\vb{z}}_{n,j}^\phi
        +\frac{c_z}{2}\left(\alpha^2-1-\log\alpha^2\right).
    \label{eq:surface-kl-value}
\end{equation}
The penalty is thus a quadratic form in the mean codes plus a constant.
For differentiation, we use \eqref{eq:surface-explicit-kl}, holding $\vb{S}_{n,j}$ fixed while retaining gradients through $\vb{K}_{n,j}$ and the mean codes.
We recompute the perturbation covariance from the current prior at each optimisation step.

\begin{figure}[t]
  \centering
  \includegraphics[width=0.7\textwidth]{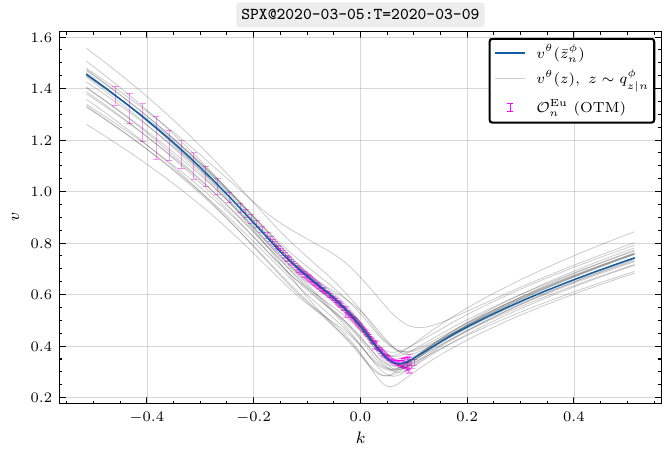}
  \caption{%
    Implied volatility for SPX on 2020-03-05, expiring 2020-03-09.
    The blue curve is $v^\theta(\bar{z}_n^\phi)$, the decoded mean code of snapshot $n$.
    The grey curves show 20 decoded draws $v^\theta(z)$ with $z\sim q^\phi_{z\mid n}$.
    Magenta bars show market bid--ask implied volatilities for out-of-the-money options.
  }
  \label{fig:vol-surface-prior}
\end{figure}

\zcref{fig:vol-surface-prior} compares the implied volatility smiles decoded from the mean code and its sampled perturbations with market quotes at one expiry.

\paragraph{Sampling}
\label{sec:surface-sampling}

On a requested expiry grid $\vb{t}$, we sample latent codes using the regimes in \zcref{tab:prior-surface-regimes}.
\begin{center}
    \begin{minipage}{\linewidth}
    \centering
    \small
    \begin{tabular*}{\linewidth}{@{}l@{\extracolsep{\fill}}lp{0.53\linewidth}@{}}
        \toprule
        Regime & Weight & Details \\
        \midrule
        \addlinespace
        \regime{gp-prior} & 0.25 & Draw latent codes from the learned GP prior on $\vb{t}$. \\
        \addlinespace
        \regime{aggregate-posterior} & 0.75 & Draw perturbed codes from a uniformly selected embedding table entry and conditionally sample codes on $\vb{t}$. \\
        \bottomrule
    \end{tabular*}
    \normalsize
    \captionof{table}{Volatility surface sampling regimes on the requested expiry grid $\vb{t}$.}
    \label{tab:prior-surface-regimes}
    \end{minipage}
\end{center}
Let $N_\text{cb}$ be the number of embedding table entries.
The two sampling laws are
\begin{equation}
    \mathbb{P}^{\text{GP}}_{\vb{z}\mid\vb{t}}
    =\mathbb{P}_{\vb{z}\mid\vb{t}},
    \qquad
    \mathbb{P}^{\text{agg}}_{\vb{z}\mid\vb{t}}
    =\frac{1}{N_\text{cb}}\sum_{n=1}^{N_\text{cb}}
        q^\phi_{\vb{z}\mid n,\vb{t}}.
    \label{eq:surface-sampling-laws}
\end{equation}
For \regime{gp-prior}, we take the requested expiry grid $\vb{t}$ from the historical snapshot and draw $\vb{z}\sim\mathbb{P}_{\vb{z}\mid\vb{t}}$ using the learned lengthscales and variances.
For \regime{aggregate-posterior}, we select an embedding table entry $n$ uniformly, including the reflected snapshots described in \zcref{sec:surface-training-specification}, and draw source codes $\tilde{\vb{z}}_n^\phi\sim q^\phi_{\vb{z}\mid n}$ on its stored expiry grid $\vb{t}_n$.
The GP defines a joint law on the source and target expiry grids, from which we sample $\vb{z}$ on $\vb{t}$ conditional on $\tilde{\vb{z}}_n^\phi$.
The resulting marginal law of $\vb{z}$ is $q^\phi_{\vb{z}\mid n,\vb{t}}$ in \eqref{eq:surface-sampling-laws}.
The decoded implied volatility surface still depends on the chosen expiry grid through the transformer and total variance interpolation.
Since we price with $a_\text{dup}[v^\theta(z)]$, we redraw the whole snapshot when the calendar or strike indicator of the decoded surface is not positive everywhere on the PDE pricing grid.
This redraw occurs for $0.009\%$ of sampled surfaces.

\begin{figure}[p]
  \centering
  \includegraphics[width=\textwidth]{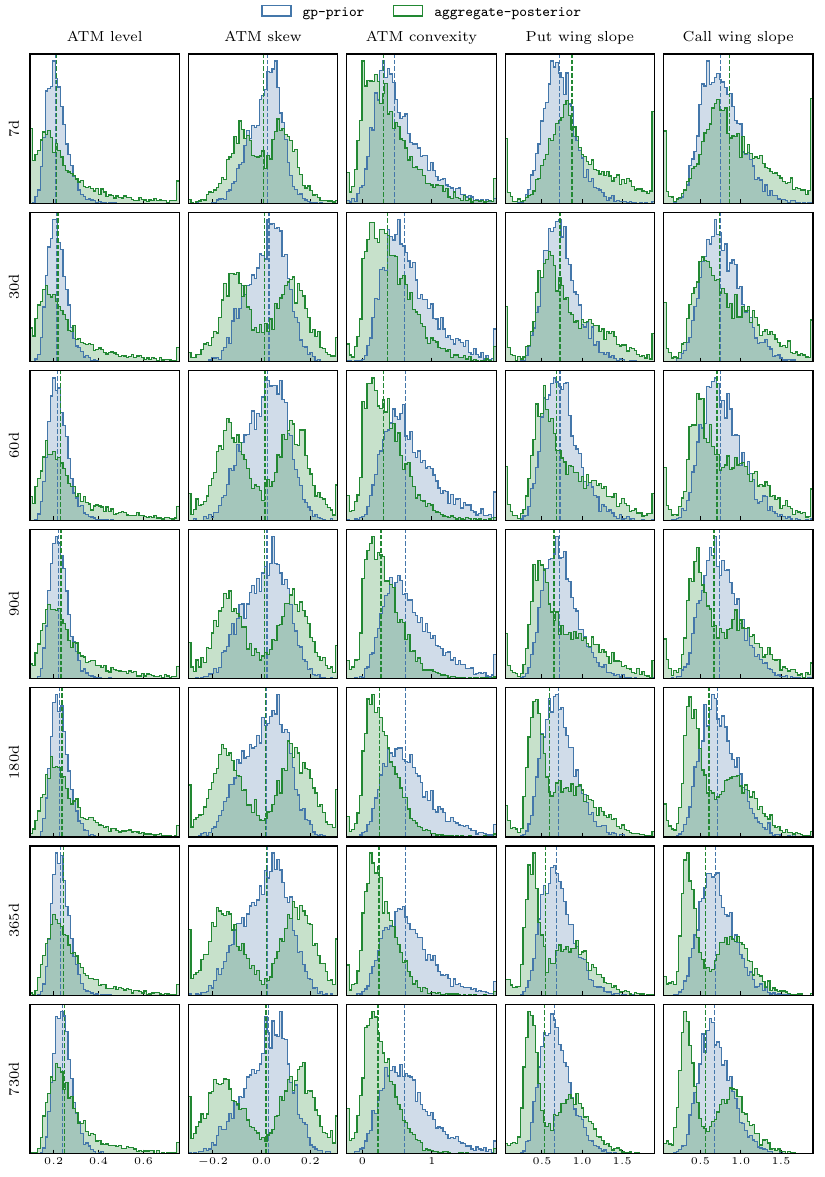}
  \caption{%
    Smile statistics of decoded surfaces under the \regime{gp-prior} and \regime{aggregate-posterior} regimes, from 4,000 draws each on the expiries of 7, 30, 60, 90, 180, 365 and 730 days.
    Rows are expiries.
    Columns show the ATM level $v(t,0)$, ATM skew $\sqrt{t}\,\partial_k v(t,0)$, ATM convexity $t\,\partial_k^2 v(t,0)$, and the Put and Call wing slopes.
    Wing slopes are the absolute asymptotic slopes of total variance $w$ in $k$, divided by $\sqrt{w(t,0)}$.
    Dashed lines mark the medians.
    Each column shares one range and binning, clipped to the 0.5\% to 99.5\% quantiles pooled over both regimes and all expiries.
    All draws of both regimes are free of calendar and butterfly arbitrage at the collocation points of $\mathcal{L}_\text{arb}$.
  }
  \label{fig:prior-surface-diversity}
\end{figure}

\zcref{fig:prior-surface-diversity} compares smile statistics of surfaces drawn under the two regimes.

\subsubsection{Training}
\label{sec:surface-training-specification}

\paragraph{Data Augmentation}

Equity option data are asymmetric.
Demand and liquidity concentrate on downside protection, so quoted surfaces usually extend farther and more densely into negative log-moneyness, and equity smiles typically have negative skew.
To balance this asymmetry in the training distribution and improve generative diversity, we include each snapshot reflected in log-moneyness.
The reflection replaces $k_m$ by $-k_m$ while retaining the expiry-level inputs and bid, mid and ask implied volatility values.
The reflected snapshot is a separate embedding table entry.

\paragraph{Loss Evaluation}

Market reconstruction is evaluated at the mean code using relative mid implied volatility error and a penalty for predictions outside the bid--ask band.
The mid penalty is quadratic and the band-violation penalty is linear in the relative error.
The band term is integrated over log-moneyness by the trapezoidal rule and normalised by the quoted strike range.
The mid term averages squared relative errors over the observed quotes.
We average the per-expiry losses within each snapshot.

For the sampled terms in \eqref{eq:surface-reconstruction} and \eqref{eq:surface-aggregate-arbitrage-loss}, we draw the perturbed code under $q^\phi_{\vb{z}\mid n,\vb{t}}$ on another snapshot's expiry grid $\vb{t}$ from the current batch, reusing observed layouts to train the latent pricer across expiry grids.
The Dupire, consistency and slack losses are evaluated on a collocation grid of 128 equally spaced points in the normalised coordinate $k/\sqrt{t}$ on $[-5,5]$ at each expiry of the corresponding grid.
The time derivative of total variance uses the preceding expiry interval, as in \eqref{eq:iv-smoothing-lv}.
In practice, the Dupire and consistency losses use the relative residuals
\begin{align*}
    r_\text{dup}
    &=\frac{
        a^\theta(z)
        -\operatorname{stopgrad}\!\left(a_\text{dup}[v^\theta(z)]\right)
    }{
        \max\!\left\{\operatorname{stopgrad}\!\left(a_\text{dup}[v^\theta(z)]\right),10^{-2}\right\}
    },\\
    r_\text{cons}
    &=\frac{
        v^\theta(z)
        -\operatorname{stopgrad}\!\left(v^\theta(\bar z_n^\phi)\right)
    }{
        \max\!\left\{\operatorname{stopgrad}\!\left(v^\theta(\bar z_n^\phi)\right),10^{-2}\right\}
    },
\end{align*}
evaluated pointwise on the collocation grid.
The Dupire loss averages $r_\text{dup}^2\,\mathbf{1}_{A^\theta(z)}$ and the consistency loss averages $r_\text{cons}^2$ over the grid.
For the slack loss, we use the scale $\varepsilon=10^{-2}$.

The loss weights in \eqref{eq:surface-reconstruction} and \eqref{eq:surface-codebook-objective} are:
\begin{center}
    \begin{tabular}{ccccc}
        \toprule
        $\lambda_\text{fit}$ & $\lambda_\text{dup}$ & $\lambda_\text{cons}$ & $\lambda_\text{prior}$ & $\lambda_\text{arb}$ \\
        \midrule
        $1$ & $1$ & $10^{-2}$ & $10^{-3}$ & $10^{3}$ \\
        \bottomrule
    \end{tabular}
\end{center}

\paragraph{Optimisation}

We train for 500 epochs in batches of 16 snapshots, with gradient norms clipped at 20.
Both GP hyperparameters are learned separately for each channel, with GP variances initialised at $10^{-4}$ and lengthscales at 1, where lengthscales are constrained to $[0.1,10]$ throughout training.
For the decoders, we use Schedule-Free optimisation~\citep{defazioRoadLessScheduled2024}, with Muon for the hidden layers' weight matrices and AdamW for remaining parameters, at learning rate $10^{-3}$, a warmup of 1,000 updates and zero weight decay.
The embedding tables use a ``sparse'' Adam variant with Schedule-Free averaging at learning rate $10^{-2}$ and a warmup of two epochs.
Adam's running estimates of squared gradients and the Schedule-Free parameter averages are updated only for entries sampled in the current batch.

\subsection{Spot and Term Structure}
\label{sec:prior-term-structure}

We sample a spot $s_0$, an interest rate curve $r$, a dividend schedule $\mathcal{D}^\text{div}$, and a residual carry curve $q$.
These quantities determine the forward and dividend floor of \eqref{eq:forward} and \eqref{eq:dividend-floor}.

\subsubsection{Spot}
\label{sec:prior-spot}

Let $s_0^{\text{obs}}$ denote the spot of the sampled historical snapshot.
We sample the spot $s_0$ using the regimes in \zcref{tab:prior-spot-regimes}.
\begin{center}
    \begin{minipage}{\linewidth}
    \centering
    \small
    \begin{tabular*}{\linewidth}{@{}l@{\extracolsep{\fill}}lp{0.60\linewidth}@{}}
        \toprule
        Regime & Weight & Details \\
        \midrule
        \addlinespace
        \regime{historical-noised} & 0.8 & $s_0=s_0^{\text{obs}}e^{0.05Z}$, with $Z\sim\mathcal{N}(0,1)$. \\
        \addlinespace
        \regime{independent} & 0.2 & $s_0$ log-uniform on $[5,2000]$, independently of the historical snapshot. \\
        \bottomrule
    \end{tabular*}
    \normalsize
    \captionof{table}{Spot sampling regimes.}
    \label{tab:prior-spot-regimes}
    \end{minipage}
\end{center}
The price level enters the dividend amounts and the rounding of quotes to the dollar tick grid.

\subsubsection{Interest Rates}
\label{sec:prior-interest}

Our historical rate observations are zero-rate curves recorded at their own pillar grids:
\begin{equation*}
    \mathcal{D}_r
    =\{(\vb{t}^{\text{int}}_n,\vb{y}^{\text{obs}}_n)\}_{n=1}^{N_r}.
\end{equation*}
The index $n$ orders the observations by date.
We fit a Nelson--Siegel--Svensson (NSS) state model to this sequence using an iterated extended Kalman filter.
The state $\vartheta=(\beta_0,\beta_1,\beta_2,\beta_3,\eta_1,\eta_2)$ contains four yield coefficients and two transformed decay scales.
The decay scales are $\lambda_1=\lambda_{\min}+e^{\eta_1}$ and $\lambda_2=\lambda_{\min}+e^{\eta_2}$, with $\lambda_{\min}=0.01$ years.
Writing $f(x)=(1-e^{-x})/x$, the NSS zero-rate curve is
\begin{align}
    y_{\text{NSS}}(t;\vartheta)
    ={}&\beta_0+\beta_1 f(t/\lambda_1)
    \notag\\
    &+\beta_2\bigl(f(t/\lambda_1)-e^{-t/\lambda_1}\bigr)
      +\beta_3\bigl(f(t/\lambda_2)-e^{-t/\lambda_2}\bigr).
    \label{eq:prior-rate-nss}
\end{align}

At each observation $n$, the filter supplies an approximate Gaussian posterior for the state conditional on the rate observations up to that date:
\begin{equation}
    q^r_{\vartheta\mid n}
    =\mathcal{N}(\mu^r_n,\Sigma^r_n).
    \label{eq:prior-rate-state}
\end{equation}
We use the sampling regimes in \zcref{tab:prior-rate-regimes}, with aggregate posterior
\begin{equation}
    \mathbb{P}^{\text{agg}}_{\vartheta}
    =\frac{1}{N_r}\sum_{n=1}^{N_r}q^r_{\vartheta\mid n}.
    \label{eq:prior-rate-aggregate}
\end{equation}
\begin{center}
    \begin{minipage}{\linewidth}
    \centering
    \small
    \begin{tabular*}{\linewidth}{@{}l@{\extracolsep{\fill}}lp{0.60\linewidth}@{}}
        \toprule
        Regime & Weight & Details \\
        \midrule
        \addlinespace
        \regime{aggregate-posterior} & 0.95 & Select an observation $n$ uniformly and draw $\vartheta\sim q^r_{\vartheta\mid n}$. \\
        \addlinespace
        \regime{constant} & 0.05 & Draw $r_0\sim\operatorname{Unif}[-1\%,10\%]$ and set $r \equiv r_0$. \\
        \addlinespace
        \bottomrule
    \end{tabular*}
    \normalsize
    \captionof{table}{Interest rate sampling regimes and their sampling weights.}
    \label{tab:prior-rate-regimes}
    \end{minipage}
\end{center}

In the aggregate-posterior regime, the selected observation also supplies its pillar grid $\vb{t}^{\text{int}}_n$ and residual vector
\begin{equation*}
    \varepsilon_{n,j}
    =y^{\text{obs}}_{n,j}
      -y_{\text{NSS}}(t^{\text{int}}_{n,j};\mu^r_n).
\end{equation*}
At these pillars, we set
\begin{equation}
    y_j
    =y_{\text{NSS}}(t^{\text{int}}_{n,j};\vartheta)+\varepsilon_{n,j}.
    \label{eq:prior-rate-pillars}
\end{equation}
We interpolate log discount factors linearly between the pillars, starting from $B_{T_0}^{-1}=1$.
We continue the final interval rate beyond the last pillar.
Writing $T^{\text{int}}_{n,j}=T_0+t^{\text{int}}_{n,j}$, the pillar discount factors and resulting piecewise constant instantaneous interest rate are
\begin{equation}
    B_{T^{\text{int}}_{n,j}}^{-1}=e^{-t^{\text{int}}_{n,j}y_j},
    \qquad
    r_{T_0+t}=-\frac{\mathrm{d}}{\mathrm{d}t}\log B_{T_0+t}^{-1}.
    \label{eq:prior-rate-curve}
\end{equation}

\subsubsection{Dividends}
\label{sec:prior-dividends}

We select a dividend component with the weights in \zcref{tab:prior-dividend-mixture}.
The non-payer component gives an empty schedule.
Each payer component specifies a payment period $\Delta$ in years.
We draw the first payment time $U\sim\operatorname{Unif}(0,\Delta)$ and an annual dividend yield $Y$ log-uniform on $[0.01\%,12\%]$, independently.
Payment dates are $T_{i'}^\text{div}=T_0+U+(i'-1)\Delta$, retained up to $\max(T_I,T^\text{blend})$.
Each payment is cancelled ($d_{i'}=0$) independently with probability $p_{\text{cancel}}=0.10$; otherwise,
\begin{equation}
    d_{i'}
    =s_0 Y\Delta
      \exp\!\left(\omega Z_{i'}-\tfrac12\omega^2\right),
    \qquad
    Z_{i'}\overset{\text{iid}}{\sim}\mathcal{N}(0,1),
    \label{eq:prior-dividend-amounts}
\end{equation}
with $\omega=0.25$ and $Z_{i'}$ independent of $U$, $Y$ and the cancellation indicators.
We apply the same cash/proportional blend as for the historical snapshots (\zcref{sec:deamericanization-implementation}) to determine $p_{i'}^\text{div}$.

\begin{center}
    \begin{minipage}{\linewidth}
    \centering
    \small
    \begin{tabular*}{\linewidth}{@{}l@{\extracolsep{\fill}}lp{0.64\linewidth}@{}}
        \toprule
        Component & Weight & Details \\
        \midrule
        \addlinespace
        \regime{non-payer} & 0.300 & Empty dividend schedule. \\
        \addlinespace
        \regime{quarterly} & 0.539 & Payment period $\Delta=0.25$ years. \\
        \addlinespace
        \regime{semi-annual} & 0.070 & Payment period $\Delta=0.5$ years. \\
        \addlinespace
        \regime{annual} & 0.091 & Payment period $\Delta=1$ year. \\
        \addlinespace
        \bottomrule
    \end{tabular*}
    \normalsize
    \captionof{table}{Dividend components and their unconditional sampling weights.
    The payer probability is $p_{\text{pay}}=0.70$.
    Conditional on payment, the quarterly, semi-annual and annual weights are 0.77, 0.10 and 0.13, respectively.}
    \label{tab:prior-dividend-mixture}
    \end{minipage}
\end{center}

\subsubsection{Residual Carry}
\label{sec:prior-carry}

For the nonconstant residual carry components, we first specify a base process along time to expiry:
\begin{equation}
    \mathrm{d}q^{\text{base}}_{T_0+t}
    =-\kappa\bigl(q^{\text{base}}_{T_0+t}-L\bigr)\,\mathrm{d}t
       +\nu\,\mathrm{d}W_t,
    \qquad
    q^{\text{base}}_{T_0}=L+A.
    \label{eq:prior-carry-ou}
\end{equation}
Here $L$ is the reversion level, $A$ the initial displacement, $\kappa$ the reversion rate, and $\nu$ the diffusion scale.
The process $W$ is a standard Brownian motion independent of these parameters.
The conditional mean is $L+A e^{-\kappa t}$.

The interval carry rates are
\begin{equation}
    q_i
    =\frac{1}{T_i-T_{i-1}}
      \int_{T_{i-1}}^{T_i}q^{\text{base}}_T\,\mathrm{d}T
      +\xi_i.
    \label{eq:prior-carry-perturbation}
\end{equation}
We use $q_i$ as the constant carry rate on $(T_{i-1},T_i]$ for pricing; the inference target is the yield $\overline{q}_i$ of~\eqref{eq:deam-target-vectors}.

For each curve, we select a component with the weights in \zcref{tab:prior-carry-mixture}.
For the nonconstant components, we draw $L$, $A$ and $\kappa$ as in the table and $\nu\sim\operatorname{Unif}[0,1\%]$, independently and once per curve.
We then sample the base interval averages jointly from their exact Ornstein--Uhlenbeck law.
The perturbations are $\xi_i=\pm10^{-4}e^{Z_i}/(T_i-T_{i-1})$, with independent random signs and $Z_i\sim\mathcal{N}(0,1)$.
They add roughness between expiries.

\begin{center}
    \begin{minipage}{\linewidth}
    \centering
    \small
    \begin{tabular*}{\linewidth}{@{}l@{\extracolsep{\fill}}lp{0.64\linewidth}@{}}
        \toprule
        Component & Weight & Details \\
        \midrule
        \addlinespace
        \regime{regular} & 0.1485 &
        Low positive levels with small fluctuations.
        \begin{itemize}[leftmargin=*, itemsep=1pt, topsep=3pt, parsep=0pt, partopsep=0pt]
            \item $L\sim\operatorname{Unif}[0,0.6\%]$.
            \item $A\sim\operatorname{Unif}[-0.2\%,0.4\%]$.
            \item $\kappa\sim\operatorname{Unif}[1,4]$.
        \end{itemize} \\
        \addlinespace
        \regime{financing} & 0.1485 &
        Negative levels at long expiries with a signed initial displacement.
        Negative residual carry corresponds to growth above the supplied benchmark rate.
        \begin{itemize}[leftmargin=*, itemsep=1pt, topsep=3pt, parsep=0pt, partopsep=0pt]
            \item $L\sim\operatorname{Unif}[-2\%,0]$.
            \item $A\sim\operatorname{Unif}[-0.5\%,2\%]$.
            \item $\kappa\sim\operatorname{Unif}[0.3,3]$.
        \end{itemize} \\
        \addlinespace
        \regime{special} & 0.1485 &
        Elevated initial carry reverting towards a positive level.
        \begin{itemize}[leftmargin=*, itemsep=1pt, topsep=3pt, parsep=0pt, partopsep=0pt]
            \item $L\sim\operatorname{Unif}[0.1\%,6\%]$.
            \item $A$ log-uniform on $[1\%,40\%]$.
            \item $\kappa\sim\operatorname{Unif}[0.25,3]$.
        \end{itemize} \\
        \addlinespace
        \regime{front} & 0.396 &
        Negative carry at short expiries that reverts over months to a low positive level.
        \begin{itemize}[leftmargin=*, itemsep=1pt, topsep=3pt, parsep=0pt, partopsep=0pt]
            \item $L\sim\operatorname{Unif}[0,0.6\%]$.
            \item $A\sim\operatorname{Unif}[-2\%,0]$.
            \item $\kappa\sim\operatorname{Unif}[2,10]$.
        \end{itemize} \\
        \addlinespace
        \regime{dividend-yield} & 0.1485 &
        Carry of either sign covering discrepancies between market dividend expectations and the supplied dividends.
        \begin{itemize}[leftmargin=*, itemsep=1pt, topsep=3pt, parsep=0pt, partopsep=0pt]
            \item $L\sim\operatorname{Unif}[-10\%,10\%]$.
            \item $A\sim\operatorname{Unif}[-10\%,10\%]$.
            \item $\kappa$ log-uniform on $[1,10]$.
        \end{itemize} \\
        \addlinespace
        \regime{constant} & 0.01 & Draw $Q\sim\operatorname{Unif}[-2\%,6\%]$ and set $q_i=Q$ for every expiry interval. \\
        \addlinespace
        \bottomrule
    \end{tabular*}
    \normalsize
    \captionof{table}{Residual carry components and their unconditional sampling weights.
    Time is measured in years, with $L$ and $A$ in annual rate units, and $\kappa$ in inverse years.}
    \label{tab:prior-carry-mixture}
    \end{minipage}
\end{center}

\subsection{Option Listings}
\label{sec:prior-layout}

We sample times to expiry $t_i$, strikes $K^{\text{obs}}_{i,j}$, and the option types $\chi_m\in\{+,-\}$ listed at each strike from historical contract layouts.
The numbers of expiries, strikes and contracts vary across snapshots.
The sampled spot rescales these strikes:
\begin{equation}
    K_{i,j}=\frac{s_0}{s_0^{\text{obs}}}K^{\text{obs}}_{i,j}.
    \label{eq:prior-listed-strikes}
\end{equation}

\subsection{Pricing}
\label{sec:prior-pricing}

The sampled implied volatility surface $v$ determines the local volatility $a_\text{dup}[v]$ through Dupire's map.
We compute the American model prices of the instruments $\mathcal{I}_q$ of \eqref{eq:deam-conditioning-inputs} with a PDE-based pricer $\widehat{\Pi}_\text{PDE} \approx\Pi^{\text{Am}}$:
\begin{equation}
    \boldsymbol{\pi}^{\text{theo}}
    =\widehat{\Pi}_\text{PDE}\bigl(a_\text{dup}[v];\mathcal{I}_q\bigr).
    \label{eq:prior-pricing-map}
\end{equation}
We use a finite-difference PDE pricer in log coordinates (\zcref{sec:american-option-pricing}), combining SDIRK2 time stepping \citep{alexanderDiagonallyImplicitRunge1977} with Brennan--Schwartz treatment of the early-exercise constraint \citep{brennanValuationAmericanPut1977,ikonenPricingAmericanOptions2007}.
The deterministic term structure enters through the exercise payoff, including its changes at ex-dividend dates.
The European implied volatility targets follow directly from $v$ and $q$ through \eqref{eq:deam-target-vectors}.

\subsection{Quotes}
\label{sec:prior-quotes}

We simulate bid and ask quotes around the American price $\pi_m^{\text{theo}}$ of each listed contract $m$.
We use a parametric quote model inspired by market making and liquidity taking, with a maker phase followed by a taker phase, and final tick rounding.
The maker phase sets a half spread around the price, with random variation across expiries and strikes.
The taker phase randomly moves the bid and ask quotes inward or outward.
Finally, we round the resulting prices to the option's tick grid.
Compositionally:
\begin{equation}
    (\boldsymbol{\pi}^{\text{bid}},\boldsymbol{\pi}^{\text{ask}})
    =\bigl(\$\circ\mathcal{T}_{\omega_{\text{side}},p_J}
              \circ\mathcal{M}_{W_0,g,p,c_\Delta,g_\Delta}\bigr)
      (\boldsymbol{\pi}^{\text{theo}};\mathcal{I}_q,v).
    \label{eq:quote-composition}
\end{equation}
The maker conditions control the at-the-money width $W_0$, its variation across expiries $(g)$ and strikes $(p)$, and the level and expiry dependence of the hedging cost $(c_\Delta,g_\Delta)$.
The taker conditions control the noise of the separate bid and ask half spreads $(\omega_{\text{side}})$ and occasional quote movements $(p_J)$.
We draw the conditions once per snapshot from distributions calibrated to market observations.

\begin{figure}[t]
  \centering
  \includegraphics[width=0.8\textwidth]{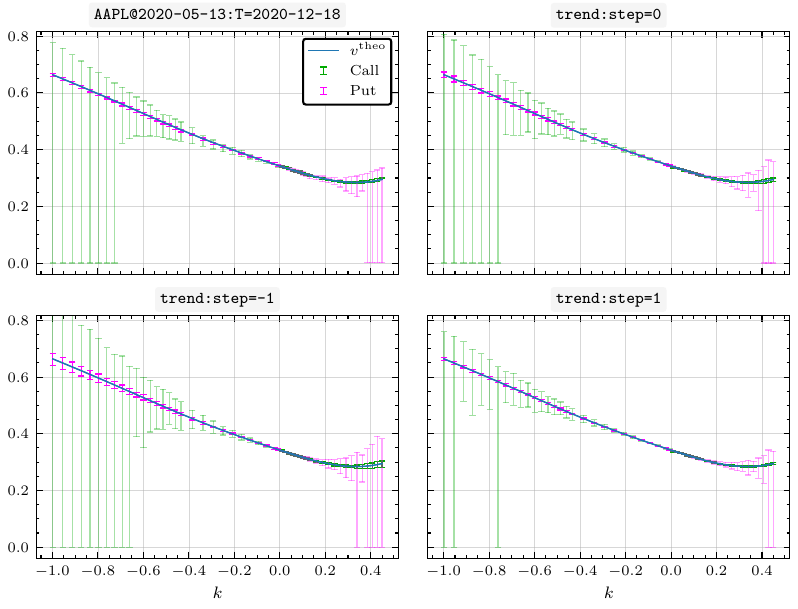}
  \caption{%
    Observed and generated quotes in European implied volatility for AAPL on 2020-05-13, expiring 2020-12-18.
    The top-left panel shows observed quotes after de-Americanisation.
    For this illustration, generated quotes are sampled in European price space.
    Expiry levels are those fitted to the snapshot; side noise and quote movements remain random.
    The three \texttt{trend} panels start from quoting conditions calibrated to the snapshot.
    At \texttt{step=0}, we generate a new set of quotes under these fitted conditions.
    The bottom panels move the conditions in opposite directions along the historical trend by \texttt{step} amount, keeping the theoretical curve and random seed fixed.
  }
  \label{fig:prior-quotes}
\end{figure}

\paragraph{Maker Half Spread}

The maker component returns the prices together with their random half spreads:
\begin{equation}
    \mathcal{M}_{W_0,g,p,c_\Delta,g_\Delta}
    (\boldsymbol{\pi}^{\text{theo}};\mathcal{I}_q,v)
    =(\boldsymbol{\pi}^{\text{theo}},\vb{h}).
    \label{eq:quote-maker-map}
\end{equation}
For contract $m$ at expiry $i=i(m)$, let $v_m = v(t_i, k_m)$ and $k_{\star,m}=k_m/(v_m\sqrt{t_i})$.
The half spread $h_m$ is defined relative to the nominal price scale $N_i=B_i^{-1}(F_i-D_i)$ (see \eqref{eq:pricing-coordinates}) of its expiry:
\begin{equation}
    h_m / N_i = \tfrac{1}{2}\,W_i\,\operatorname{vega}_i^{1-p_i}\,\operatorname{vega}_m^{p_i}
        +c_{\Delta,i}\,(1+|k_{\star,m}|)\,|\delta_m|^4.
    \label{eq:quote-maker-half-spread}
\end{equation}

The first term quotes a width in implied volatility.
Its at-the-money width is $W_i=W_0(t_i/t_{\text{ref}})^g e^{\varepsilon_i}$, with $t_{\text{ref}}=0.25$ years and a random expiry deviation $\varepsilon_i$.
The Vega factor converts this width to price units.
Here $\operatorname{vega}_m=\partial_\sigma\text{BS}^{\text{Eu}}_+(t_i,k_m,v_m)$ is the contract's European Vega, and $\operatorname{vega}_i = \partial_\sigma\text{BS}^{\text{Eu}}_+(t_i, 0,v(t_i, 0))$ is the ATM European Vega.
For $p_i=0$, the first term is constant in price across strikes, and for $p_i=1$ constant in implied volatility to first order.
At each expiry, $p_i$ varies randomly around $p$.
In the far wings, we cap $|k_{\star,m}|$ and floor the ratio $\operatorname{vega}_m/\operatorname{vega}_i$.

The second term is motivated by hedge risk.
Its coefficient $c_{\Delta,i}=c_\Delta(t_i/t_{\text{ref}})^{g_\Delta}e^{\eta_i}$ has the same form as $W_i$, with a random expiry deviation $\eta_i$.
Here $|\delta_m|=\Phi\bigl(\chi_m d_1(t_i,k_m,v_m)\bigr)$ is the absolute value of the European Delta, with $d_1$ from \eqref{eq:normalizing-transforms}.
The factor $|\delta_m|^4$ is small unless $|\delta_m|$ is close to one, and $1+|k_{\star,m}|$ increases the term further into the money.

\paragraph{Taker Component}

The taker component produces unrounded bid and ask prices:
\begin{equation}
    \mathcal{T}_{\omega_{\text{side}},p_J}
    (\boldsymbol{\pi}^{\text{theo}},\vb{h};\mathcal{I}_q,v)
    =(\boldsymbol{\pi}^{\text{theo}}-\vb{d}^{\text{bid}},
      \boldsymbol{\pi}^{\text{theo}}+\vb{d}^{\text{ask}}).
    \label{eq:quote-taker-map}
\end{equation}
The distances combine noised half spreads with additive jumps:
\begin{equation}
    d_m^{\text{bid}} = \tilde{h}_m^{\text{bid}}+J_m^{\text{bid}}, \qquad d_m^{\text{ask}} = \tilde{h}_m^{\text{ask}}+J_m^{\text{ask}}.
    \label{eq:quote-taker-composition}
\end{equation}
We obtain the noised half spreads $\tilde{h}_m^{\text{bid}}$ and $\tilde{h}_m^{\text{ask}}$ in two steps. 
First, we randomly select contracts and randomly shrink $h_m$, representing liquidity concentrated at individual strikes.
Then, for every contract, we use independent multiplicative lognormal noise to generate bid and ask half spreads from the resulting $h_m$, with log-scale $\omega_{\text{side}}$ and clipped at two standard deviations in log space.

The additive jumps are generated from a simple model of buy and sell orders handled by the market maker.
For each contract, the two orders arrive independently, each with probability
\begin{equation}
    p_m^{\text{jump}}
    =\begin{cases}
        \min\{\tfrac{1}{2},p_J\exp(|k_{\star,m}|/2)\},
            & \text{out of the money},\\
        p_J, & \text{in the money}.
    \end{cases}
    \label{eq:quote-jump-probability}
\end{equation}
If an order reaches the opposite side, we assume it consumes all quotes up to its price and set the new quote there.
Otherwise, the order improves its own side unless it crosses $\pi_m^{\text{theo}}$ by more than $0.05h_m$, in which case we discard it.
These rules preserve the ordering of bid and ask, but allow $\pi_m^{\text{theo}}$ to lie outside the spread.

\paragraph{Tick Grid}

Let $\$_{\downarrow}$ and $\$_{\uparrow}$ round a price down and up to the selected tick grid, and let $\$_{\min}$ be its smallest tick.
The tick map converts an unrounded bid--ask pair $(b,a)$ into recorded quotes:
\begin{equation}
    \$(b,a)
    =\left(\max\{0,\$_{\downarrow}(b)\},\max\{\$_{\min},\$_{\uparrow}(a)\}\right).
    \label{eq:quote-rounded-prices}
\end{equation}
The penny schedule uses ticks of \$0.01 below \$3 and \$0.05 at or above it; the non-penny schedule uses \$0.05 and \$0.10.
The all-penny schedule uses \$0.01 throughout.
The tick size is determined by the resulting rounded price.

\paragraph{Quoting Conditions}

We calibrate the quote model on the single-name snapshots from $\mathcal{D}_{\text{mkt,train}}^{\text{Am}}$ selected in \zcref{sec:surface-learning}.
Together with the decoder~\eqref{eq:iv-decoder}, the learned embedding table (\zcref{fig:surface-codebook}) provides a calibrated implied volatility surface $v^\theta(\bar{z}_n^\phi)$ for each of these snapshots.
Taking $v = v^\theta(\bar{z}_n^\phi)$ in \eqref{eq:quote-composition}, we reprice each snapshot's contracts as American options (under the bootstrapped carry) to obtain $\boldsymbol{\pi}^{\text{theo}}$.
We then fit $W_i$, $p$, $c_\Delta$ and $g_\Delta$ in \eqref{eq:quote-maker-half-spread} by robust least squares on log spreads, allowing for tick rounding.
Out-of-the-money zero bids give lower bounds on the half spread.
Regressing $\log W_i$ on $\log(t_i/t_{\text{ref}})$ gives $\log W_0$ and $g$.
With the maker parameters fixed, we choose $\omega_{\text{side}}$ and $p_J$ by grid search so that simulated quotes match the market's variation across strikes.
We measure this variation by fourth-order finite differences of quoted implied volatilities across strikes, scaled by the half spread.
Averaging over draws, we match the median absolute value for $\omega_{\text{side}}$ and the frequency of large outward values for $p_J$.
We fit the sampling regimes in \zcref{tab:prior-quote-regimes} to the snapshot estimates of the transformed condition vector
\begin{equation*}
    \zeta
    =\left(
        \log W_0,g,p,\log c_\Delta,g_\Delta,
        \log\omega_{\text{side}},
        \log\frac{p_J}{1-p_J}
    \right).
\end{equation*}
\begin{center}
    \begin{minipage}{\linewidth}
    \centering
    \small
    \begin{tabular*}{\linewidth}{@{}l@{\extracolsep{\fill}}lp{0.64\linewidth}@{}}
        \toprule
        Regime & Weight & Details \\
        \midrule
        \regime{independent} & 0.5 & Draw the components of $\zeta$ independently, $\log W_0$ and $p$ normally and the others uniformly:
        \begin{itemize}[leftmargin=*, itemsep=1pt, topsep=3pt, parsep=0pt, partopsep=0pt]
            \item $\log W_0\sim\mathcal{N}(\log 0.00484,\,0.864^2)$.
            \item $p\sim\mathcal{N}(0.151,\,0.277^2)$.
            \item $g$ uniform on $[-0.492,1.05]$.
            \item $c_\Delta$ log-uniform between the 1\% and 99\% quantiles of its estimates.
            \item $g_\Delta$ uniform on $[-0.103,0.789]$.
            \item $\omega_{\text{side}}$ log-uniform on $[0.0316,0.622]$.
            \item $p_J$ logit-uniform on $[5.00\cdot10^{-5},0.500]$.
        \end{itemize} \\
        \addlinespace
        \regime{trend} & 0.5 & Select one fitted condition vector uniformly from the calibration snapshots and set $\zeta'=\zeta+Zd$, with $Z\sim\mathcal{N}(0,1)$ and
        $d=(-0.412,0.248,0.240,-0.389,0.135,0.0784,0.580)$.
        Each component of $d$ is the median of the corresponding component of $\zeta$ in 2023--2024 minus its median in 2016--2017. \\
        \bottomrule
    \end{tabular*}
    \normalsize
    \captionof{table}{Quote-condition sampling regimes.
    The distributions and the trend are computed from the conditions fitted to the calibration snapshots.
    The normal distributions use the median and standard deviation of the estimates, and the uniform ranges their 1\% and 99\% quantiles.}
    \label{tab:prior-quote-regimes}
    \end{minipage}
\end{center}

\zcref{fig:prior-quotes} compares observed quotes with draws from the trend regime at three fixed steps.

\section{Inference Network, Training and Evaluation}
\label{sec:inference-network}

\begin{figure}[p]
  \centering
  \includegraphics[width=\textwidth]{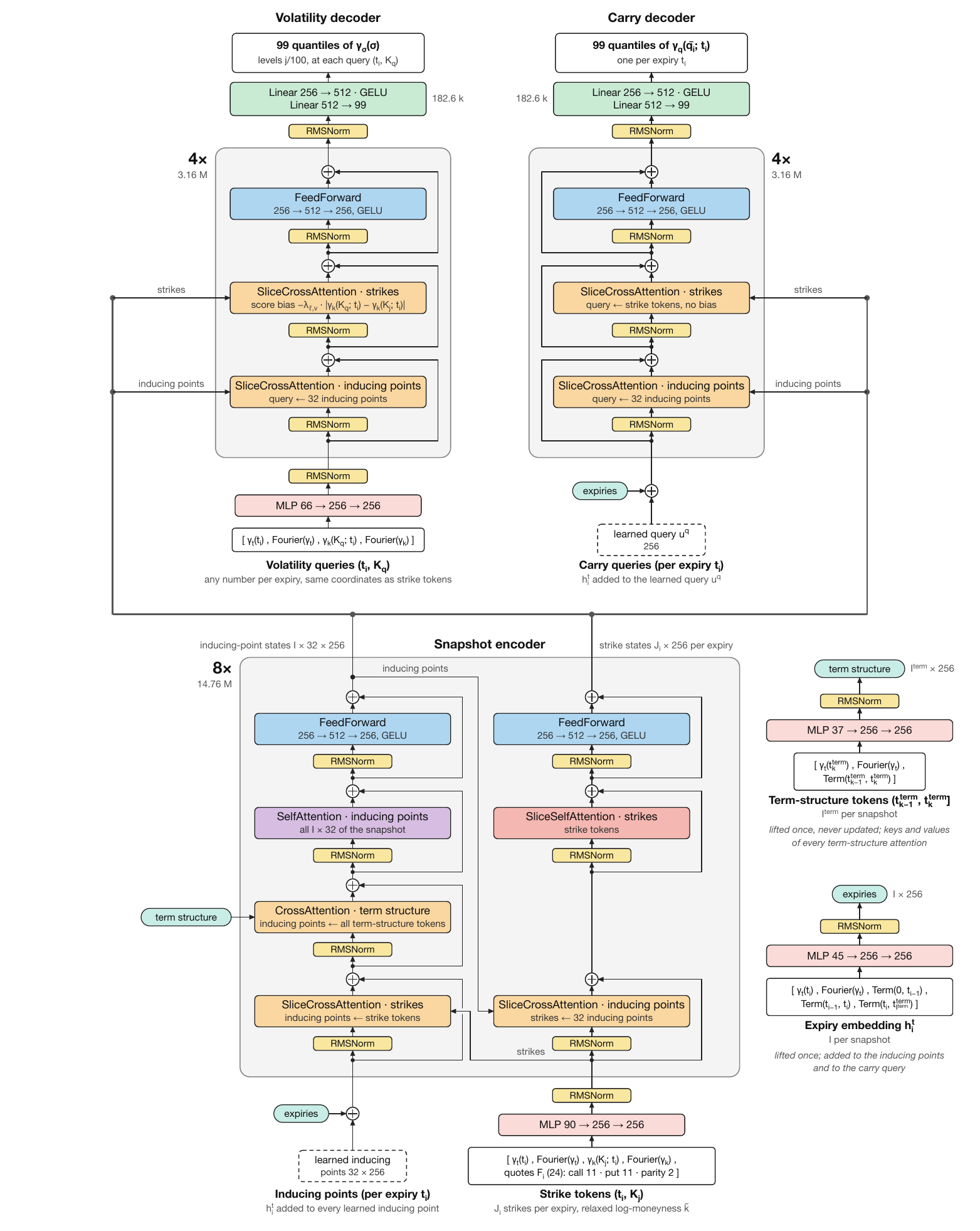}
  \caption{%
    Architecture of the Volformer.
    Every attention layer has 8 heads at model width $c = 256$ and normalises each head's queries and keys by RMSNorm.
    Slice attention layers attend within each expiry.
    The model has 21.78\,M parameters in total.
  }
  \label{fig:volformer-architecture}
\end{figure}

\zcref{fig:volformer-architecture} shows the architecture of the tokeniser, encoder and decoders in \eqref{eq:deam-tokeniser} and \eqref{eq:deam-encoder-decoder}.

\subsection{Input Encoding and Tokenisation}
\label{sec:tokenization}

The tokeniser \eqref{eq:deam-tokeniser} converts the snapshot $\mathcal{O}^{\text{Am}}$ \eqref{eq:american-snapshot} into feature vectors that form the rows of the network input matrices.
Strike tokens encode the quotes at each observed expiry and strike under a reference term structure determined by the spot, interest rate curve and dividend schedule.
Term-structure tokens provide the reference term structure directly as a network input, encoded over consecutive time intervals.

At expiry $t_i$, let $\vb{K}_i=(K_{i,1},\dots,K_{i,J_i})$ collect the distinct strikes.
For Calls ($\chi=+$) and Puts ($\chi=-$), the nominal bid and ask price vectors are aligned to $\vb{K}_i$:
\begin{equation}
    \begin{aligned}
        \boldsymbol{\pi}_{i,\chi}^{\text{bid}}
        &:=(\pi_{i,1,\chi}^{\text{bid}},\dots,
            \pi_{i,J_i,\chi}^{\text{bid}}),\\
        \boldsymbol{\pi}_{i,\chi}^{\text{ask}}
        &:=(\pi_{i,1,\chi}^{\text{ask}},\dots,
            \pi_{i,J_i,\chi}^{\text{ask}}).
    \end{aligned}
\end{equation}
We set both prices to zero when the corresponding side is unquoted.

The term-structure grid $\vb{t}^{\text{term}}=(t_1^{\text{term}},\dots,t_{I^{\text{term}}}^{\text{term}})$ is the ordered union of the expiry times $\vb{t}^{\text{exp}}$, the interest rate pillar times $\vb{t}^{\text{int}}$, and the ex-dividend times $\vb{t}^\text{div}$.
We associate $t_0^{\text{term}}=0$.

We apply encoding maps rowwise to vector arguments.

\paragraph{Reference Normalisation}

We compute the input features under a reference term structure.
We retain the supplied spot $s_0$, reconstructed interest rate curve $r$ and dividend schedule $\mathcal{D}^{\text{div}}$, but set the unknown residual carry curve $q$ to zero.
A superscript $(0)$ denotes quantities computed under this reference term structure.
For $T=T_0+t$, the reference moneyness and option price scale are
\begin{equation}
    \kappa^{(0)}(K;t)
    :=\frac{K-D_T^{(0)}}{F_T^{(0)}-D_T^{(0)}},
    \qquad
    N_T^{(0)}
    :=B_T^{-1}\bigl(F_T^{(0)}-D_T^{(0)}\bigr).
    \label{eq:inference-input-normalisation}
\end{equation}

\paragraph{Coordinate Encoding}

Internally, we convert strikes to a relaxed log-moneyness coordinate:
\begin{equation}
    \widetilde{k}(K;t_i)
    :=\operatorname{asinh}\!\left(
        \frac{\kappa^{(0)}(K;t_i)}{\varepsilon}
    \right)
    -\operatorname{asinh}\!\left(\frac{1}{\varepsilon}\right),
    \qquad \varepsilon=10^{-3}.
    \label{eq:inference-moneyness-encoding}
\end{equation}
This coordinate vanishes at the reference forward and is defined even when the reference moneyness is non-positive.
For positive moneyness well above $\varepsilon$, it approximates conventional log-moneyness $\log\kappa^{(0)}$.
We define the time and moneyness transformations
\begin{equation}
    \gamma_t(t):=\log\sqrt{t},
    \qquad
    \gamma_k(K;t):=\operatorname{asinh}\!\left(\frac{\widetilde{k}(K;t)}{\sqrt{t}}\right),
    \label{eq:inference-coordinate-transforms}
\end{equation}
whose Fourier features we denote by $\operatorname{Fourier}(\gamma_t(t))$ and $\operatorname{Fourier}(\gamma_k(K;t))$, respectively.
Each Fourier feature vector has dimension $c_{\text{Four}}$.
We define the positional encodings
\begin{equation}
    \begin{aligned}
        \operatorname{Pos}(t)
        &:=\left[
            \gamma_t(t),\;
            \operatorname{Fourier}\!\left(\gamma_t(t)\right)
        \right]
        \in\mathbb{R}^{1+c_{\text{Four}}},\\
        \operatorname{Pos}(t,K)
        &:=\left[
            \operatorname{Pos}(t),\;
            \gamma_k(K;t),\;
            \operatorname{Fourier}\!\left(\gamma_k(K;t)\right)
        \right]
        \in\mathbb{R}^{2+2c_{\text{Four}}}.
    \end{aligned}
    \label{eq:inference-positional-encodings}
\end{equation}

\paragraph{Quote Encoding and Strike Tokens}

\begin{figure}[t]
    \centering
    \includegraphics{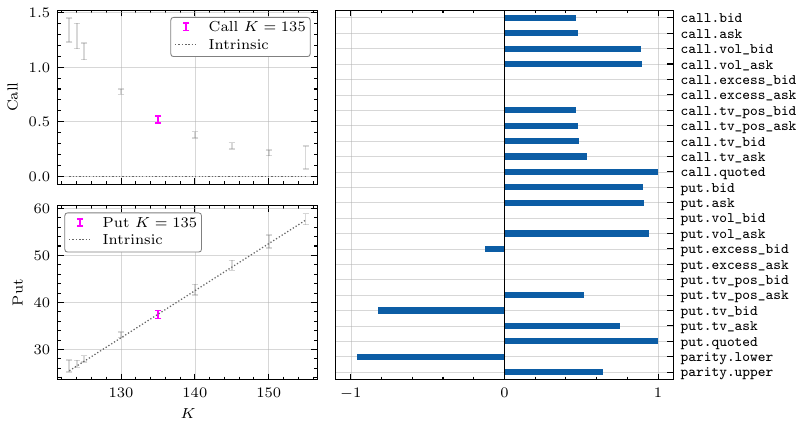}
    \caption{Strike-token quote features.}
    \label{fig:strike-token}
\end{figure}

At each expiry, we form the strike token matrix
\begin{equation}
    \vb{x}_i^{\text{strike}}
    :=\operatorname{Strike}(t_i,\vb{K}_i).
    \label{eq:inference-strike-tokens}
\end{equation}
Each token is defined as
\begin{equation}
    \operatorname{Strike}(t_i,K)
    :=\left[
        \operatorname{Pos}(t_i,K),\;
        \operatorname{Call}(t_i,K),\;
        \operatorname{Put}(t_i,K),\;
        \operatorname{Par}(t_i,K)
    \right].
    \label{eq:inference-strike-encoding}
\end{equation}
The Call and Put encodings are
\begin{equation}
    \begin{aligned}
        \operatorname{Call}(t_i,K)
        &:=\mathbf{1}_{\{\pi_+^{\text{ask}} > 0\}}
        \begin{aligned}[t]
            \bigl[\operatorname{asinh}_{\mathrm{bp}}(p_+),\;
            \operatorname{asinh}_{\%}(\sigma_+),\;
            \operatorname{asinh}(e_+/0.01),&\\
            \operatorname{asinh}_{\mathrm{bp}}((v_+)^+),\;
            \operatorname{asinh}(v_+/0.01),\;
            1\bigr]&,
        \end{aligned}\\[1.2ex]
        \operatorname{Put}(t_i,K)
        &:=\mathbf{1}_{\{\pi_-^{\text{ask}} > 0\}}
        \begin{aligned}[t]
            \bigl[\operatorname{asinh}_{\mathrm{bp}}(p_-),\;
            \operatorname{asinh}_{\%}(\sigma_-),\;
            \operatorname{asinh}(e_-/0.01),&\\
            \operatorname{asinh}_{\mathrm{bp}}((v_-)^+),\;
            \operatorname{asinh}(v_-/0.01),\;
            1\bigr]&,
        \end{aligned}
    \end{aligned}
    \label{eq:inference-side-features}
\end{equation}
where 
\begin{equation}
    \operatorname{asinh}_\varepsilon(x)
    :=\frac{\operatorname{asinh}(x/\varepsilon)}
            {\operatorname{asinh}(1/\varepsilon)},
    \label{eq:inference-feature-transforms}
\end{equation}
$\mathrm{bp} = 10^{-4}$ and $\% = 10^{-2}$, and for either side $\chi\in\{+,-\}$:
\begin{itemize}[leftmargin=2em]
    \item The normalised prices are
    \begin{equation}
        p_\chi=(b_\chi,a_\chi)
        :=\frac{1}{N_{T_i}^{(0)}}
          \left(\pi_\chi^{\text{bid}},\pi_\chi^{\text{ask}}\right).
    \end{equation}

    \item $\sigma_\chi$ contains the European Black--Scholes volatilities obtained from misinterpreting $p_\chi$ as a European price under the reference term structure, clipped to $[0,\sigma_{\max}]$ with $\sigma_{\max}=10$.
    We assign zero at or below the European lower bound and $\sigma_{\max}$ at or above the upper bound.

    \item The signed European excess is
    \begin{equation}
        e_\chi
        :=p_\chi-\operatorname{clip}(p_\chi,L_\chi,U_\chi),
        \label{eq:inference-european-excess}
    \end{equation}
    with normalised price bounds
    \begin{equation}
        \begin{aligned}
            L_+&=(1-\kappa^{(0)})^+,
            &U_+&=\max(1,1-\kappa^{(0)}),\\
            L_-&=(\kappa^{(0)}-1)^+,
            &U_-&=(\kappa^{(0)})^+.
        \end{aligned}
        \label{eq:inference-european-bands}
    \end{equation}

    \item The American time values are
    \begin{equation}
        v_\chi:=p_\chi-i_\chi,
    \end{equation}
    with normalised spot intrinsic values
    \begin{equation}
        i_+:=\frac{(s_0-K)^+}{N_{T_i}^{(0)}},
        \qquad
        i_-:=\frac{(K-s_0)^+}{N_{T_i}^{(0)}}.
        \label{eq:inference-spot-intrinsic}
    \end{equation}

\end{itemize}
The parity feature is defined as
\begin{equation}
    \operatorname{Par}(t_i,K)
    :=\mathbf{1}_{\{\pi_+^{\text{ask}}, \pi_-^{\text{ask}} > 0\}}\operatorname{asinh}\!\left(
        \frac{1}{0.01}
        \left(
            b_+-a_--(1-\kappa^{(0)}),\;
            a_+-b_--(1-\kappa^{(0)})
        \right)
    \right).
    \label{eq:inference-parity-features}
\end{equation}
\zcref{fig:strike-token} shows these features for one strike.

\begin{remark}
We deliberately misinterpret the observed American prices as European prices under the reference term structure when computing $\sigma_\pm$.
The excess and parity features likewise compare the observed prices with European price bounds and Put--Call parity under this reference.
We motivate this choice by the base case of zero interest rates, no dividends and zero residual carry.
In this case, American and European option prices coincide, and the reference term structure is exact.
Thus $\sigma_\pm$ provide direct estimates of the target implied volatilities, subject to quote noise.
European snapshots admit this representation after normalisation by \eqref{eq:pricing-coordinates}.
We expect the network to smooth the implied volatility estimates in this base case.
In the general case, it must also account for early exercise and unknown residual carry.
\end{remark}

\paragraph{Term-Structure Tokens}

Early exercise depends on interest and dividends between the exercise date and expiry.
For $T=T_0+t$ and $T'=T_0+t'$, we use the interval accrual and growth factors \eqref{eq:inference-interval-factors}, together with the cash dividend term
\begin{equation*}
    D(T,T') := \sum_{T<T_{i'}^{\text{div}}\leq T'} \frac{\alpha_{i'}}{R(T,T_{i'}^{\text{div}})},
\end{equation*}
to encode the reference term structure as
\begin{equation}
    \operatorname{Term}(t,t')
    :=\left(
        \sqrt{t'} - \sqrt{t},
        \log B(T,T'),\;
        \log R^{(0)}(T,T'),\;
        \frac{D^{(0)}(T,T')}{F_T^{(0)} - D_T^{(0)}}
    \right).
    \label{eq:inference-term-structure-shifts}
\end{equation}
The four components are the time interval, log interest accrual factor, log growth factor, and cash dividends over the period.
The encoding is additive over adjacent intervals:
$\operatorname{Term}(t,t'')=\operatorname{Term}(t,t')+\operatorname{Term}(t',t'')$.

The term-structure tokens correspond to the consecutive intervals $(t_{i-1}^{\text{term}},t_i^{\text{term}}]$.
We concatenate the positional encoding of each right endpoint with the interval encoding:
\begin{equation}
    \vb{x}^{\text{term}}
    :=\begin{bmatrix}
        \operatorname{Pos}(t_1^{\text{term}})
        & \operatorname{Term}(t_0^{\text{term}},t_1^{\text{term}})\\
        \vdots & \vdots\\
        \operatorname{Pos}(t_{I^{\text{term}}}^{\text{term}})
        & \operatorname{Term}(t_{I^{\text{term}}-1}^{\text{term}},t_{I^{\text{term}}}^{\text{term}})
    \end{bmatrix}
    \in\mathbb{R}^{I^{\text{term}}\times(5+c_{\text{Four}})}.
\end{equation}

\subsection{Architecture}
\label{sec:architecture}

We represent the observed snapshot using a set of learned inducing points $\vb{s}_i$ \citep{leeSetTransformerFramework2019} at each listed expiry $t_i$.
The encoder of \eqref{eq:deam-encoder-decoder} updates these inducing points from the input tokens, as shown in \zcref{fig:volformer-architecture}, and returns
\begin{equation}
    \vb{h}
    =\bigl(\{\vb{s}_i\}_{i=1}^{I},\,\{\vb{h}^{\text{strike}}_i\}_{i=1}^{I}\bigr).
    \label{eq:inference-encoder-output}
\end{equation}
At expiry $t_i$, the decoders attend to the inducing points $\vb{s}_i$ and directly to the strike embeddings $\vb{h}^{\text{strike}}_i$.
The strike embeddings are updated alongside the inducing points, while the term-structure embeddings remain fixed after lifting.
The strike tokens provide a ``workspace'' in which the network can interpret each noisy bid--ask spread in the context of other quotes at the same expiry and the information aggregated in the inducing points.
Direct attention of the volatility decoder to the refined strike tokens allows us to express a locality bias, motivated by the contractwise inversion of classical de-Americanisation.
To limit the computational cost, we restrict attention to strike tokens (including strike self-attention) to within each expiry.
Information between expiries is exchanged through the inducing points.

\paragraph{Snapshot Encoder}

The encoder first lifts all inputs to the model width $c$.
Each lift is a separately parametrised MLP followed by RMSNorm.

The lifted strike and term-structure embeddings are
\begin{equation}
    \vb{h}_i^{\text{strike},(0)}
    :=\operatorname{Lift}^{\text{strike}}_\psi(\vb{x}_i^{\text{strike}})
    \in\mathbb{R}^{J_i\times c},
    \qquad
    \vb{h}^{\text{term}}
    :=\operatorname{Lift}^{\text{term}}_\psi(\vb{x}^{\text{term}}).
\end{equation}

At each expiry $t_i$, we form a shared expiry embedding from the time coordinate and term-structure increments:
\begin{equation}
    \begin{aligned}
        f_i^{t}
        &:=\left[
            \operatorname{Pos}(t_i),\;
            \operatorname{Term}(0,t_{i-1}),\;
            \operatorname{Term}(t_{i-1},t_i),\;
            \operatorname{Term}(t_i,t_{I^{\text{term}}}^{\text{term}})
        \right]
        \in\mathbb{R}^{13+c_{\text{Four}}},\\
        h_i^{t}
        &:=\operatorname{Lift}^{t}_\psi(f_i^{t})
        \in\mathbb{R}^{c}.
    \end{aligned}
    \label{eq:inference-expiry-embedding}
\end{equation}
The inducing points are initialised by adding this embedding to $J^{\text{ind}}$ learned vectors:
\begin{equation}
    s_{i,j}^{(0)}:=u_j+h_i^{t},
    \qquad j=1,\ldots,J^{\text{ind}}.
\end{equation}
The vectors $u_j\in\mathbb{R}^{c}$ are shared across expiries and snapshots.
Stacking the inducing-point states gives $\vb{s}_i^{(0)}\in\mathbb{R}^{J^{\text{ind}}\times c}$.

Each encoder layer updates the inducing points jointly and then the strike tokens at each expiry:
\begin{equation}
    \begin{aligned}
        \left(\vb{s}_i^{(l+1)}\right)_{i=1}^{I}
        &=\operatorname{InducingBlock}_{l}\!\left(
            \{\vb{s}_i^{(l)}\}_{i=1}^{I};
            \{\vb{h}_i^{\text{strike},(l)}\}_{i=1}^{I},
            \vb{h}^{\text{term}}
        \right),\\
        \left(\vb{h}_i^{\text{strike},(l+1)}\right)_{i=1}^I
        &=\left(\operatorname{StrikeBlock}_{l}\!\left(
            \vb{h}_i^{\text{strike},(l)};
            \vb{s}_i^{(l+1)}
        \right)\right)_{i=1}^I
    \end{aligned}
\end{equation}
with the details made clear in \zcref{fig:volformer-architecture}.
The encoder returns the final inducing-point and strike states as $\vb{s}_i$ and $\vb{h}_i^{\text{strike}}$.

\paragraph{Volatility and Carry Decoders}

The volatility decoder lifts the query $(t_i,K)$ using the same coordinate encoding as the strike tokens, while the carry decoder combines the expiry embedding $h_i^{t}$ from \eqref{eq:inference-expiry-embedding} with a learned query-type encoding $u^{q}$:
\begin{equation}
    \begin{aligned}
        x_i^{\sigma,(0)}(K)
        &:=\operatorname{Lift}^{\sigma}_\psi\!\left(\operatorname{Pos}(t_i,K)\right),\\
        x_i^{q,(0)}
        &:=u^{q}+h_i^{t}.
    \end{aligned}
\end{equation}

Each decoder layer attends to $\vb{s}_i$ and then to $\vb{h}^{\text{strike}}_i$.
Queries do not attend to each other, so each prediction is unchanged by the other queries evaluated alongside it.
The volatility decoder favours nearby observed strikes through a bias in its strike-attention scores:
\begin{equation}
    -\lambda
    \left|\gamma_k(K;t_i)-\gamma_k(K';t_i)\right|,
    \qquad \lambda>0,
    \label{eq:inference-strike-distance-bias}
\end{equation}
where $K'$ is a context strike and $\lambda$ is learned separately for each layer and head.
The lengthscales $1/\lambda$ are initialised geometrically across heads.

\paragraph{Quantile Heads}
\label{sec:quantile-head}

Each decoder's quantile head maps its final query state to predictions at probabilities
\begin{equation}
    \mathcal{B}=\{0.01,0.02,\ldots,0.99\}.
    \label{eq:inference-quantile-levels}
\end{equation}
For each target $Y$, the head predicts quantiles of $\gamma(Y)$ using the transformations
\begin{equation}
    \gamma_\sigma(\sigma)=\log\sigma,
    \qquad
    \gamma_q(\overline{q};t_i)=\sqrt{t_i}\,\overline{q}/0.01.
    \label{eq:inference-target-transforms}
\end{equation}
Both transformations are continuous and strictly increasing in the target.
The transformed volatility and carry predictions are, respectively,
\begin{equation}
    \widehat{Q}_\psi^{\gamma_\sigma(\sigma)}(\beta;t_i,K\mid\mathcal{O}^{\text{Am}}),
    \qquad
    \widehat{Q}_\psi^{\gamma_q(\overline{q})}(\beta;t_i\mid\mathcal{O}^{\text{Am}}),
    \qquad \beta\in\mathcal{B}.
    \label{eq:inference-quantile-outputs}
\end{equation}
The heads do not impose monotonicity during training.
Following TabICLv2 \citep{quTabICLv2BetterFaster2026}, at inference we sort each query's predicted values and assign them to the ordered probabilities, giving the finite-grid form of monotone rearrangement \citep{chernozhukovQuantileProbabilityCurves2010}.
For probabilities between grid points, we interpolate linearly between the sorted predictions in transformed coordinates.
We use flat extrapolation outside the quantile range $[0.01,0.99]$.
Applying the inverse target transformation gives the decoded quantile function $\widehat{Q}_\psi^{Y}=\gamma^{-1}\circ\widehat{Q}_\psi^{\gamma(Y)}$ in the original units.
We estimate conditional means by trapezoidal quadrature of the decoded quantile grid, including the extrapolated values at probabilities 0 and 1.

\subsection{Training}
\label{sec:training}

\paragraph{Quote Holdout and Supervision}

During training, we mix complete snapshots with snapshots from which quotes have been randomly dropped.
The filters include scattered strikes, contiguous gaps, wings, entire expiry slices, and in-the-money quotes, with some cuts applied across expiries.
All original strikes remain supervised queries, including those removed from the input.
We also supervise implied volatility predictions at additional points on the generating surface's grid.
Validation uses complete snapshots.

\paragraph{Optimisation}

We train for five epochs (780,470 updates) with an effective batch size of 64 snapshots.
We use Muon and AdamW with a base learning rate of $5\times10^{-4}$ and weight decay 0.01.
The gradient norm is clipped at 10.
The learning rate increases linearly over the first 1\% of updates (warmup), then follows a cosine decay to zero.

\subsection{Surface Calibration}
\label{sec:surface-calibration-details}

For the market experiments, we use Convex Volatility Interpolation (CVI) \citep{deschatresConvexVolatilityInterpolation2026} for the parametric slices of \zcref{sec:iv-smoothing}.
The same calibration procedure is applied to the pseudo-European estimates from classical de-Americanisation and the Volformer.

\paragraph{Slice Parametrisation}

At expiry $t_i$, CVI represents implied variance by a cubic spline in log-moneyness normalised by an at-the-money volatility $\sigma_{\star,i}$ estimated before calibration:
\begin{equation}
    v_i(k)^2
    =\sum_{j'}p_{i,j'}B_{i,j'}\!\left(
        \frac{k}{\sigma_{\star,i}\sqrt{t_i}}
    \right).
    \label{eq:cvi-slice}
\end{equation}
Here $B_{i,j'}$ are the B-spline basis functions and $p_i$ contains their fitted coefficients.
Beyond the outermost knots, implied variance is extrapolated linearly.
Zero second derivatives at the outermost knots make this continuation twice continuously differentiable.
We place knots more densely near the money and adapt their range to the quoted strikes at each expiry.
The slices are combined by the total variance interpolation of \eqref{eq:total-var-interp}.

\paragraph{Calibration}

CVI fits all expiries jointly by weighted least squares in implied variance, with weights inversely proportional to the squared bid--ask variance spreads.
The regularisation term is the total variation of normalised variance curvature at the knots.
In our fits, the targets are the squared implied volatilities obtained from the mid prices under classical de-Americanisation or the squared predicted mean implied volatilities from the Volformer.
For the Volformer, the predicted 25\% and 75\% quantiles replace the bid and ask volatilities.

Variance positivity, calendar monotonicity and wing slope restrictions give linear constraints on the spline coefficients.
The nonlinear butterfly constraints are linearised around the current fit, giving a sequence of quadratic programmes.

We additionally impose butterfly constraints on intermediate slices of the interpolated surface~\eqref{eq:total-var-interp}, as discussed in \zcref{sec:iv-smoothing}.
These constraints are linearised together with those at the listed expiries.
We include positive numerical margins in the calendar and butterfly constraints.

\section{Repricing Results by Ticker}
\label{sec:market-results-by-name}

\zcref{tab:market-inside-otm,tab:market-inside-itm} break down \zcref{tab:market-inside} by ticker, and \zcref{tab:market-forwards-by-ticker} breaks down \zcref{tab:market-forwards}.

\begin{table}[p]
    \caption{%
        Breakdown of \zcref{tab:market-inside} by ticker: out-of-the-money Calls and Puts.
    }
    \label{tab:market-inside-otm}
    \centering
    \footnotesize
    \setlength{\tabcolsep}{5pt}
    \resizebox*{!}{0.9\textheight}{\begin{tabular}{@{}llrrrrrrrr@{}}
\toprule
 &  & \multicolumn{8}{c}{Inside share (\%) by $|k|/\sqrt{t}$ (Classical / Volformer)} \\
\cmidrule(lr){3-10}
 &  & \multicolumn{2}{c}{\makebox[0pt]{$[0,0.1)$}} & \multicolumn{2}{c}{\makebox[0pt]{$[0.1,0.25)$}} & \multicolumn{2}{c}{\makebox[0pt]{$[0.25,0.75)$}} & \multicolumn{2}{c}{\makebox[0pt]{$[0.75,\infty)$}} \\
\cmidrule(lr){3-4}\cmidrule(lr){5-6}\cmidrule(lr){7-8}\cmidrule(lr){9-10}
Expiry & Ticker & Call & Put & Call & Put & Call & Put & Call & Put \\
\midrule
\multirow[t]{19}{*}{$<$1m} & AAPL &  99.8/ 99.3 &  99.7/ 99.4 &  99.6/ 99.1 &  99.8/ 99.5 &  \textbf{98.9}/ 96.7 &  \textbf{99.8}/ 98.6 &  \textbf{96.2}/ 93.9 &  \textbf{97.8}/ 96.5 \\
 & AMZN & 100.0/ 99.3 &  99.4/ 99.5 & 100.0/ 99.1 &  99.7/ 99.9 &  \textbf{99.2}/ 97.5 &  99.6/ 99.0 &  \textbf{96.1}/ 94.2 &  \textbf{97.1}/ 95.7 \\
 & GOOGL &  99.9/ 99.7 &  99.6/100.0 & 100.0/ 99.1 &  99.8/ 99.8 &  \textbf{99.6}/ 98.5 &  99.9/ 99.6 &  \textbf{97.2}/ 95.4 &  97.3/ 96.7 \\
 & HD &  98.7/ 99.0 &  99.8/ 99.9 &  99.0/ 99.4 & 100.0/100.0 &  94.9/ \textbf{97.4} &  98.4/ \textbf{99.4} &  82.8/ 82.5 &  93.4/ \textbf{95.8} \\
 & JNJ &  93.7/ \textbf{95.7} &  99.2/ 99.7 &  97.8/ 98.6 &  99.8/ 99.4 &  94.7/ \textbf{96.8} &  98.2/ 98.7 &  77.5/ 76.0 &  90.1/ 90.2 \\
 & JPM &  97.5/ 97.4 &  99.7/ 99.4 &  98.1/ 97.9 &  99.8/ 99.8 &  98.3/ 97.9 &  99.9/ 99.2 &  91.9/ 87.1 &  95.0/ 95.6 \\
 & KO &  96.9/ 96.0 &  99.9/ 99.8 &  99.1/ 98.4 & 100.0/ 99.8 &  96.9/ 97.1 &  99.1/ 99.3 &  \textbf{72.1}/ 57.0 &  93.1/ 94.0 \\
 & META & 100.0/ 99.9 &  98.4/ \textbf{99.8} & 100.0/ 99.7 &  99.5/ 99.9 &  99.7/ 98.9 &  99.8/ 99.6 &  \textbf{96.3}/ 94.7 &  95.8/ 96.0 \\
 & MSFT &  98.3/ \textbf{99.5} &  98.8/ \textbf{99.9} &  99.1/ 98.8 &  99.9/ 99.7 &  \textbf{97.8}/ 96.3 &  99.5/ 98.7 &  \textbf{93.7}/ 88.5 &  96.0/ 96.1 \\
 & NVDA &  99.6/ 99.3 &  \textbf{99.5}/ 98.5 &  \textbf{99.7}/ 97.9 &  \textbf{99.6}/ 97.7 &  \textbf{98.8}/ 97.0 &  \textbf{99.3}/ 97.9 &  \textbf{96.2}/ 94.0 &  \textbf{95.5}/ 93.7 \\
 & PG &  98.1/ \textbf{99.3} &  98.1/ \textbf{99.6} &  99.3/ 99.7 &  99.9/ 99.7 &  91.8/ \textbf{94.3} &  97.8/ \textbf{99.2} &  58.1/ 62.6 &  \textbf{92.8}/ 86.4 \\
 & TSLA &  \textbf{99.8}/ 98.8 &  99.7/ 99.0 & \textbf{100.0}/ 97.6 & \textbf{100.0}/ 98.9 &  \textbf{99.8}/ 97.1 &  \textbf{99.9}/ 98.2 &  \textbf{96.3}/ 88.7 &  \textbf{95.5}/ 85.4 \\
 & UNH &  99.3/ 99.5 &  99.9/ 99.9 &  99.4/ 99.2 &  99.8/100.0 &  99.3/ 99.1 &  99.8/ 99.8 &  94.6/ 94.1 &  95.2/ 94.8 \\
 & WMT &  99.7/ 99.3 &  99.5/ 99.8 &  99.8/ 99.5 & 100.0/ 99.8 &  98.2/ 97.9 &  99.1/ 99.5 &  \textbf{92.5}/ 85.6 &  93.7/ 93.1 \\
 & XOM &  93.5/ \textbf{97.0} &  99.6/ 99.7 &  96.2/ \textbf{97.8} & 100.0/ 99.9 &  96.6/ \textbf{97.9} &  98.6/ 99.0 &  \textbf{86.9}/ 80.9 &  91.9/ 92.9 \\
\addlinespace[\aboverulesep]\cdashline{2-10}[0.4pt/1.2pt]\addlinespace[\belowrulesep]
 & AMD &  99.9/ 99.7 &  99.7/ 99.4 &  99.8/ 99.5 &  99.9/ 99.7 &  \textbf{99.7}/ 98.6 &  99.8/ 99.3 &  \textbf{97.3}/ 95.7 &  97.7/ 96.8 \\
 & BAC &  95.4/ 96.2 &  \textbf{99.5}/ 98.5 &  \textbf{97.7}/ 96.3 &  \textbf{99.6}/ 98.4 &  97.8/ 97.5 &  98.6/ 98.0 &  \textbf{92.1}/ 81.4 &  95.7/ 95.7 \\
 & NFLX &  99.8/ 99.7 &  99.9/ 99.7 &  99.9/ 99.8 &  99.9/ 99.7 &  99.4/ 99.1 &  99.7/ 99.4 &  94.1/ 93.3 &  94.3/ \textbf{95.3} \\
 & VZ &  92.4/ \textbf{94.5} &  99.2/ 99.6 &  94.9/ \textbf{96.5} &  99.5/ 99.2 &  95.6/ 94.5 &  96.6/ \textbf{98.0} &  \textbf{82.6}/ 66.7 &  86.4/ 85.0 \\
\addlinespace
\multirow[t]{19}{*}{1--3m} & AAPL & 100.0/ 99.8 &  98.6/ \textbf{99.9} & 100.0/ 99.8 &  99.7/ 99.9 &  \textbf{99.3}/ 97.4 &  99.9/ 99.4 &  \textbf{97.4}/ 94.9 &  \textbf{99.3}/ 98.1 \\
 & AMZN & 100.0/ 99.9 &  92.2/\textbf{100.0} & 100.0/ 99.7 &  98.5/\textbf{100.0} &  \textbf{99.4}/ 98.4 &  99.9/ 99.8 &  \textbf{97.7}/ 95.6 &  \textbf{99.0}/ 97.5 \\
 & GOOGL & 100.0/100.0 &  96.3/ \textbf{99.8} &  99.9/ 99.6 &  99.7/ 99.9 &  99.7/ 99.0 &  99.9/ 99.6 &  \textbf{99.2}/ 97.6 &  99.5/ 98.9 \\
 & HD &  99.1/ 99.9 &  99.4/ 99.9 &  99.8/ 99.9 & 100.0/100.0 &  97.4/ \textbf{98.6} &  99.2/ 99.4 &  91.2/ 91.6 &  97.8/ 98.0 \\
 & JNJ &  98.3/ \textbf{99.4} &  97.0/\textbf{100.0} &  98.3/ \textbf{99.7} &  99.7/ 99.6 &  95.1/ 96.5 &  97.9/ \textbf{99.3} &  85.8/ 79.3 &  94.7/ 93.7 \\
 & JPM &  98.3/\textbf{100.0} &  98.2/ \textbf{99.9} &  99.0/ 99.9 &  99.6/ 99.8 &  99.9/ 99.7 &  99.9/ 99.6 &  \textbf{98.8}/ 93.6 &  99.3/ 98.7 \\
 & KO &  94.3/ 93.2 &  98.3/ \textbf{99.8} &  \textbf{99.1}/ 97.8 &  99.7/ 99.9 &  98.6/ 97.7 &  99.3/ 99.6 &  \textbf{96.2}/ 65.4 &  97.6/ 97.7 \\
 & META & 100.0/ 99.5 &  90.0/ \textbf{99.9} & 100.0/ 99.6 &  97.1/\textbf{100.0} & 100.0/ 99.8 &  99.9/ 99.9 &  99.0/ 98.3 &  99.0/ 98.5 \\
 & MSFT &  \textbf{99.6}/ 98.4 &  89.4/ \textbf{99.7} &  99.9/ 99.2 &  98.9/ \textbf{99.9} &  99.1/ 98.3 &  99.9/ 99.5 &  \textbf{98.9}/ 90.1 &  99.3/ 98.6 \\
 & NVDA & 100.0/ 99.8 &  97.2/ \textbf{99.7} & 100.0/ 99.8 &  98.8/ \textbf{99.8} &  \textbf{99.8}/ 98.5 &  99.8/ 99.3 &  \textbf{98.5}/ 96.0 &  \textbf{98.1}/ 96.1 \\
 & PG &  98.4/ 99.0 &  96.3/ \textbf{98.9} &  99.4/ 99.6 &  99.8/ 99.8 &  95.4/ \textbf{97.6} &  97.8/ \textbf{99.5} & 100.0/ 92.3 &  98.0/ 98.8 \\
 & TSLA &  99.9/ 99.8 &  99.1/ 99.7 & 100.0/ 99.9 &  99.8/ 99.6 & \textbf{100.0}/ 97.9 & 100.0/ 99.7 &  \textbf{99.1}/ 93.4 &  \textbf{98.7}/ 94.0 \\
 & UNH &  99.6/ 99.0 &  99.1/ 99.9 &  99.7/ 98.9 &  99.9/ 99.8 &  99.1/ 99.5 &  99.7/ 99.6 &  \textbf{96.5}/ 95.1 &  98.3/ 97.7 \\
 & WMT &  \textbf{99.6}/ 98.4 &  99.3/ 99.9 & 100.0/ 99.2 &  99.6/ 99.6 &  99.5/ 99.2 &  99.4/ 99.6 &  \textbf{98.7}/ 90.5 &  97.7/ 97.9 \\
 & XOM &  98.5/ \textbf{99.6} &  99.9/ 99.9 &  99.0/ 99.6 &  99.9/100.0 &  98.8/ 98.4 &  99.4/ 99.7 &  \textbf{98.5}/ 90.6 &  98.6/ 97.9 \\
\addlinespace[\aboverulesep]\cdashline{2-10}[0.4pt/1.2pt]\addlinespace[\belowrulesep]
 & AMD & 100.0/ 99.7 &  99.1/100.0 & 100.0/ 99.7 &  99.9/100.0 & 100.0/ 99.3 & 100.0/ 99.7 &  \textbf{98.9}/ 97.0 &  \textbf{99.5}/ 98.2 \\
 & BAC &  95.1/ \textbf{99.2} &  88.6/ \textbf{99.9} &  98.3/ \textbf{99.6} &  96.4/ \textbf{99.5} &  99.2/ 99.0 &  99.5/ 99.1 &  \textbf{99.1}/ 96.5 &  \textbf{98.8}/ 97.4 \\
 & NFLX &  99.9/ 99.9 &  97.0/ \textbf{99.9} & 100.0/ 99.9 &  99.5/100.0 &  99.7/ 99.7 &  99.9/ 99.9 &  96.7/ 96.6 &  97.8/ 97.9 \\
 & VZ &  86.2/ \textbf{94.7} &  99.2/ 99.7 &  93.0/ \textbf{98.1} &  99.9/ 99.7 &  97.8/ 98.3 &  98.6/ 98.6 &  98.5/ 97.0 &  98.8/ 98.3 \\
\addlinespace
\multirow[t]{19}{*}{3m--1y} & AAPL & 100.0/ 99.8 &  72.8/ \textbf{99.6} & 100.0/ 99.8 &  95.8/ \textbf{99.8} &  \textbf{99.6}/ 98.3 &  99.9/ 99.8 &  \textbf{98.2}/ 96.3 &  \textbf{99.3}/ 98.3 \\
 & AMZN & 100.0/ 99.9 &  78.2/ \textbf{99.9} & 100.0/100.0 &  94.4/\textbf{100.0} & 100.0/ 99.8 &  99.8/ 99.8 &  \textbf{99.2}/ 97.2 &  99.5/ 98.9 \\
 & GOOGL & 100.0/ 99.8 &  92.8/ \textbf{99.8} & 100.0/ 99.9 &  98.9/ \textbf{99.9} & 100.0/ 99.7 & 100.0/ 99.8 &  \textbf{99.8}/ 98.3 &  99.6/ 99.0 \\
 & HD &  99.9/ 99.9 &  99.0/ 99.9 & 100.0/ 99.8 &  99.6/ 99.9 &  \textbf{99.6}/ 98.6 &  99.9/ 99.9 &  97.2/ 93.7 &  99.3/ 99.0 \\
 & JNJ &  99.1/ 99.7 &  97.6/ \textbf{99.4} &  99.9/ 99.7 &  99.3/ 99.6 &  99.1/ 98.3 &  99.5/ 99.7 & 100.0/100.0 &  99.0/ 99.4 \\
 & JPM &  99.9/ 99.9 &  87.8/ \textbf{99.9} & 100.0/ 99.9 &  98.9/ \textbf{99.9} & 100.0/ 99.7 & 100.0/ 99.8 & 100.0/100.0 &  99.8/ 99.4 \\
 & KO &  \textbf{97.9}/ 96.7 &  94.0/ \textbf{99.8} &  \textbf{99.8}/ 98.7 &  99.2/100.0 &  \textbf{99.2}/ 98.1 &  99.6/ 99.8 & --- &  99.7/ 99.3 \\
 & META & 100.0/ 99.9 &  81.0/\textbf{100.0} & 100.0/100.0 &  90.9/ \textbf{99.9} & 100.0/ 99.9 &  99.6/100.0 &  99.7/ 99.2 &  99.3/ 98.9 \\
 & MSFT & 100.0/ 99.5 &  50.9/ \textbf{99.0} & 100.0/ 99.6 &  91.9/ \textbf{99.9} &  99.9/ 99.0 &  99.9/ 99.8 &  \textbf{97.1}/ 95.9 &  99.5/ 99.1 \\
 & NVDA & 100.0/ 99.9 &  92.1/ \textbf{99.7} & 100.0/ 99.8 &  96.8/ \textbf{99.7} &  \textbf{99.9}/ 98.9 &  99.7/ 99.6 &  \textbf{99.3}/ 94.9 &  \textbf{98.5}/ 96.7 \\
 & PG &  99.9/ 99.8 &  94.8/ \textbf{99.9} &  99.9/ 99.9 &  99.5/ 99.8 &  99.2/ 98.9 &  99.8/ 99.6 & 100.0/100.0 &  \textbf{98.3}/ 96.1 \\
 & TSLA &  99.9/ 99.8 &  96.6/ \textbf{99.1} & 100.0/ 99.9 &  98.9/ 99.4 & \textbf{100.0}/ 96.2 &  99.8/ 99.9 &  \textbf{99.9}/ 97.7 &  \textbf{99.0}/ 95.5 \\
 & UNH &  99.4/ 99.7 &  99.7/ 99.8 &  99.9/ 99.7 & 100.0/ 99.8 &  99.9/ 99.4 &  99.9/ 99.8 &  \textbf{98.5}/ 96.0 &  \textbf{99.5}/ 98.1 \\
 & WMT &  99.4/ 99.8 &  98.1/ \textbf{99.8} & 100.0/ 99.9 &  99.5/ 99.8 &  99.9/ 99.6 &  99.8/ 99.8 &  99.8/ 98.1 &  99.1/ 99.1 \\
 & XOM &  98.8/ 99.7 &  98.4/ \textbf{99.8} &  99.6/ 99.8 &  99.8/ 99.8 &  99.4/ 99.2 &  99.8/ 99.9 &  \textbf{98.7}/ 92.0 &  98.6/ 98.3 \\
\addlinespace[\aboverulesep]\cdashline{2-10}[0.4pt/1.2pt]\addlinespace[\belowrulesep]
 & AMD & 100.0/ 99.8 &  99.1/ 99.9 & 100.0/100.0 &  99.7/ 99.9 & 100.0/ 99.7 &  99.9/100.0 &  \textbf{99.8}/ 98.3 &  99.7/ 99.1 \\
 & BAC &  95.9/ \textbf{99.9} &  81.5/ \textbf{99.7} &  98.8/ 99.7 &  88.6/ \textbf{99.9} &  99.9/ 99.8 &  98.6/ \textbf{99.6} & 100.0/ 99.7 &  \textbf{99.3}/ 98.0 \\
 & NFLX & 100.0/100.0 &  99.0/ 99.9 & 100.0/100.0 &  99.9/ 99.9 & 100.0/ 99.8 & 100.0/ 99.9 &  99.6/ 98.8 &  98.9/ 98.3 \\
 & VZ &  81.7/ \textbf{97.2} &  96.7/ \textbf{99.8} &  97.3/ \textbf{98.7} &  99.5/ 99.7 &  99.3/ 99.4 &  99.8/ 99.8 & 100.0/ 95.7 &  99.6/ 99.5 \\
\addlinespace
\multirow[t]{19}{*}{$>$1y} & AAPL & 100.0/ 99.5 &  40.7/ \textbf{96.8} & 100.0/ 99.7 &  88.6/ \textbf{99.9} & 100.0/ 99.2 &  99.9/ 99.9 & --- &  \textbf{99.1}/ 97.7 \\
 & AMZN & 100.0/ 99.9 &  67.7/ \textbf{99.8} & 100.0/ 99.8 &  94.9/ \textbf{99.9} & 100.0/ 99.9 &  99.9/ 99.9 & --- & 100.0/ 99.6 \\
 & GOOGL & 100.0/ 99.8 &  94.6/ \textbf{99.9} & 100.0/ 99.8 &  98.9/ 99.7 & 100.0/ 99.5 &  99.9/ 99.7 & 100.0/ 98.7 &  99.6/ 99.2 \\
 & HD & 100.0/ 99.9 &  99.9/100.0 & 100.0/ 99.9 &  99.9/100.0 & 100.0/ 99.7 & 100.0/ 99.8 & --- &  99.6/ 99.8 \\
 & JNJ &  99.9/ 99.9 &  99.8/ 99.9 &  99.9/ 99.7 &  99.9/ 99.9 & \textbf{100.0}/ 98.5 &  99.7/ 99.3 & --- & 100.0/100.0 \\
 & JPM &  99.9/ 99.9 &  95.1/ \textbf{99.9} & 100.0/ 99.9 &  99.7/ 99.9 & 100.0/ 99.9 &  99.9/ 99.7 & --- & 100.0/ 99.8 \\
 & KO &  99.0/ 99.8 &  97.5/\textbf{100.0} &  99.8/ 99.8 & 100.0/ 99.9 &  99.8/ 99.7 &  99.8/ 99.8 & --- & 100.0/100.0 \\
 & META & 100.0/100.0 &  75.7/\textbf{100.0} & 100.0/100.0 &  94.8/ \textbf{99.8} & 100.0/ 99.9 & 100.0/ 99.8 & 100.0/ 99.9 &  \textbf{98.8}/ 97.7 \\
 & MSFT & 100.0/ 99.9 &  48.3/ \textbf{99.9} & 100.0/ 99.9 &  92.6/ \textbf{99.9} & 100.0/ 99.7 &  99.9/ 99.8 & --- &  99.9/ 99.4 \\
 & NVDA & 100.0/100.0 &  93.5/ \textbf{99.9} & 100.0/ 99.9 &  97.3/ \textbf{99.6} & 100.0/ 99.5 &  99.7/ 99.8 & \textbf{100.0}/ 85.0 &  \textbf{98.7}/ 97.6 \\
 & PG &  99.9/ 99.9 &  99.6/ 99.9 &  99.9/ 99.8 &  99.8/ 99.9 &  99.9/ 99.1 & 100.0/ 99.8 & --- & 100.0/100.0 \\
 & TSLA & 100.0/ 99.9 &  98.4/ 99.0 & 100.0/ 99.9 &  99.0/ 99.7 &  \textbf{99.9}/ 86.8 &  99.2/ 99.6 &  \textbf{99.9}/ 89.4 &  \textbf{98.8}/ 97.3 \\
 & UNH &  99.6/ 99.3 &  99.7/ 99.6 &  99.9/ 99.4 &  99.9/ 99.7 &  99.8/ 99.2 &  99.9/ 99.6 &  \textbf{99.4}/ 94.8 &  99.8/ 99.3 \\
 & WMT &  98.9/ \textbf{99.9} &  96.8/ \textbf{99.9} &  99.9/ 99.8 &  99.3/100.0 & 100.0/ 99.9 &  99.9/ 99.8 & --- & 100.0/100.0 \\
 & XOM &  99.8/ 99.4 &  99.0/ 99.8 & 100.0/ 99.6 &  99.9/ 99.5 &  99.9/ 99.6 & 100.0/ 99.9 & --- & 100.0/100.0 \\
\addlinespace[\aboverulesep]\cdashline{2-10}[0.4pt/1.2pt]\addlinespace[\belowrulesep]
 & AMD & 100.0/ 99.8 &  98.2/ \textbf{99.9} & 100.0/ 99.9 &  98.8/ 99.9 & 100.0/ 99.7 &  99.7/ 99.9 & \textbf{100.0}/ 97.3 & 100.0/ 99.8 \\
 & BAC &  99.0/ 99.7 &  96.9/ \textbf{99.8} & 100.0/ 99.9 &  99.5/ 99.8 & 100.0/ 99.9 &  99.9/ 99.4 & --- & 100.0/ 98.1 \\
 & NFLX & 100.0/ 99.7 &  99.2/ 99.8 & 100.0/ 99.9 &  99.8/ 99.9 & 100.0/ 99.9 &  99.9/ 99.7 & 100.0/100.0 &  98.6/ 98.1 \\
 & VZ &  90.4/ \textbf{99.2} &  94.5/ \textbf{99.7} &  99.9/ 99.7 &  99.6/ 99.1 &  99.7/ 99.8 &  99.9/ 99.8 & --- & 100.0/100.0 \\
\bottomrule
\end{tabular}
}
\end{table}

\begin{table}[p]
    \caption{%
        Breakdown of \zcref{tab:market-inside} by ticker: in-the-money Calls and Puts.
    }
    \label{tab:market-inside-itm}
    \centering
    \footnotesize
    \setlength{\tabcolsep}{5pt}
    \resizebox*{!}{0.9\textheight}{\begin{tabular}{@{}llrrrrrrrr@{}}
\toprule
 &  & \multicolumn{8}{c}{Inside share (\%) by $|k|/\sqrt{t}$ (Classical / Volformer)} \\
\cmidrule(lr){3-10}
 &  & \multicolumn{2}{c}{\makebox[0pt]{$[0,0.1)$}} & \multicolumn{2}{c}{\makebox[0pt]{$[0.1,0.25)$}} & \multicolumn{2}{c}{\makebox[0pt]{$[0.25,0.75)$}} & \multicolumn{2}{c}{\makebox[0pt]{$[0.75,\infty)$}} \\
\cmidrule(lr){3-4}\cmidrule(lr){5-6}\cmidrule(lr){7-8}\cmidrule(lr){9-10}
Expiry & Ticker & Call & Put & Call & Put & Call & Put & Call & Put \\
\midrule
\multirow[t]{19}{*}{$<$1m} & AAPL &  96.9/ \textbf{99.8} &  98.3/ \textbf{99.8} &  98.4/ \textbf{99.8} &  98.9/ \textbf{99.9} &  99.3/ 99.8 &  99.7/100.0 &  99.9/100.0 & 100.0/100.0 \\
 & AMZN &  98.5/\textbf{100.0} &  97.8/ \textbf{99.9} &  98.6/ \textbf{99.9} &  99.0/ 99.8 &  99.4/100.0 &  99.8/100.0 & 100.0/100.0 & 100.0/100.0 \\
 & GOOGL &  98.0/\textbf{100.0} &  98.2/\textbf{100.0} &  97.9/\textbf{100.0} &  98.9/\textbf{100.0} &  99.5/100.0 &  99.8/100.0 & 100.0/100.0 & 100.0/100.0 \\
 & HD &  97.7/ \textbf{99.3} &  99.2/ 99.9 &  99.0/ 99.8 &  99.5/100.0 &  99.8/100.0 &  99.9/100.0 & 100.0/100.0 & 100.0/100.0 \\
 & JNJ &  88.6/ \textbf{95.2} &  95.5/ \textbf{99.8} &  94.3/ \textbf{98.6} &  99.3/100.0 &  99.5/ 99.9 & 100.0/100.0 & 100.0/100.0 & 100.0/100.0 \\
 & JPM &  96.0/ \textbf{97.7} &  98.8/ \textbf{99.8} &  97.8/ 98.1 &  99.6/ 99.7 &  99.4/ 99.4 &  99.4/100.0 & 100.0/100.0 &  99.3/100.0 \\
 & KO &  94.0/ \textbf{96.9} &  98.4/ \textbf{99.9} &  97.6/ \textbf{98.6} &  99.3/100.0 &  99.6/ 99.9 &  99.6/ 99.9 &  99.9/100.0 &  99.9/100.0 \\
 & META & 100.0/ 99.9 &  99.1/ 99.8 &  99.7/ 99.9 &  99.9/100.0 &  99.7/ 99.9 & 100.0/100.0 & 100.0/100.0 & 100.0/100.0 \\
 & MSFT &  96.6/ \textbf{99.0} &  98.9/ 99.6 &  96.0/ \textbf{99.0} &  99.4/ 99.8 &  99.7/ 99.9 &  99.9/100.0 & 100.0/100.0 & 100.0/100.0 \\
 & NVDA &  98.0/ \textbf{99.7} &  99.3/ 99.9 &  97.9/ \textbf{99.9} &  99.2/ 99.7 &  99.4/100.0 &  99.5/ 99.9 &  99.9/100.0 &  99.9/100.0 \\
 & PG &  94.6/ \textbf{99.0} &  96.1/ \textbf{99.1} &  95.9/ \textbf{98.9} &  98.1/ 98.9 &  99.5/ 99.9 &  99.8/ 99.9 & 100.0/100.0 & 100.0/100.0 \\
 & TSLA &  99.7/ 99.4 &  99.5/ 99.6 &  99.8/ 99.8 &  99.8/100.0 &  99.8/100.0 &  99.8/100.0 & 100.0/100.0 & 100.0/100.0 \\
 & UNH &  98.1/ \textbf{99.1} &  98.8/ \textbf{99.8} &  98.5/ 99.0 &  99.4/100.0 &  99.1/ 99.5 &  99.9/100.0 & 100.0/100.0 & 100.0/100.0 \\
 & WMT &  97.6/ \textbf{99.2} &  98.6/ \textbf{99.7} &  99.1/ 99.7 &  99.7/100.0 &  99.8/ 99.9 &  99.8/100.0 & 100.0/100.0 & 100.0/100.0 \\
 & XOM &  93.9/ \textbf{97.4} &  98.2/ \textbf{99.8} &  96.7/ \textbf{99.4} &  99.1/ 99.9 &  99.6/100.0 &  99.9/100.0 & 100.0/100.0 & 100.0/100.0 \\
\addlinespace[\aboverulesep]\cdashline{2-10}[0.4pt/1.2pt]\addlinespace[\belowrulesep]
 & AMD &  99.4/100.0 &  99.5/ 99.9 &  99.1/100.0 &  99.5/ 99.9 &  99.6/100.0 &  99.8/100.0 & 100.0/100.0 & 100.0/100.0 \\
 & BAC &  91.8/ \textbf{95.3} &  97.4/ \textbf{99.3} &  95.6/ \textbf{97.2} &  97.9/ \textbf{99.3} &  99.2/ 99.6 &  99.3/ 99.7 & 100.0/100.0 &  99.5/ 99.9 \\
 & NFLX &  99.6/ 99.8 &  99.7/ 99.7 &  99.6/ 99.8 &  99.8/ 99.9 &  99.9/100.0 & 100.0/100.0 & 100.0/100.0 & 100.0/100.0 \\
 & VZ &  92.9/ \textbf{97.8} &  96.0/ \textbf{99.9} &  97.8/ \textbf{99.0} &  98.5/ \textbf{99.7} &  99.4/ 99.9 &  99.7/100.0 &  99.9/100.0 & 100.0/100.0 \\
\addlinespace
\multirow[t]{19}{*}{1--3m} & AAPL &  98.1/\textbf{100.0} &  97.3/ \textbf{99.9} &  97.0/\textbf{100.0} &  99.6/100.0 &  98.7/\textbf{100.0} &  99.9/100.0 & 100.0/100.0 & 100.0/100.0 \\
 & AMZN &  98.7/ \textbf{99.9} &  91.1/ \textbf{99.8} &  97.0/ \textbf{99.9} &  97.8/ \textbf{99.9} &  98.2/\textbf{100.0} &  99.9/100.0 & 100.0/100.0 & 100.0/100.0 \\
 & GOOGL &  98.5/\textbf{100.0} &  95.0/\textbf{100.0} &  98.9/\textbf{100.0} &  99.5/100.0 &  99.6/100.0 &  99.9/100.0 & 100.0/100.0 & 100.0/100.0 \\
 & HD &  98.2/ \textbf{99.9} &  98.3/\textbf{100.0} &  98.3/ \textbf{99.8} &  99.7/100.0 &  99.5/100.0 & 100.0/100.0 &  99.9/100.0 & 100.0/100.0 \\
 & JNJ &  93.7/\textbf{100.0} &  94.1/\textbf{100.0} &  94.1/ \textbf{99.2} &  98.8/\textbf{100.0} &  97.9/ \textbf{99.9} &  99.9/100.0 &  99.8/100.0 & 100.0/100.0 \\
 & JPM &  97.8/ \textbf{99.4} &  97.8/ \textbf{99.8} &  99.4/ 99.9 &  99.8/100.0 &  99.4/ 99.9 &  99.7/ 99.9 & 100.0/100.0 &  99.8/100.0 \\
 & KO &  92.2/ \textbf{95.4} &  96.3/\textbf{100.0} &  95.4/ \textbf{98.4} &  99.2/100.0 &  98.7/ \textbf{99.8} &  98.7/ \textbf{99.9} &  99.4/100.0 &  99.4/100.0 \\
 & META &  99.7/ 99.6 &  91.2/\textbf{100.0} &  99.3/ 99.7 &  98.1/ \textbf{99.9} &  99.3/ 99.7 & 100.0/100.0 & 100.0/ 99.7 & 100.0/100.0 \\
 & MSFT &  98.6/ 99.4 &  88.0/ \textbf{99.2} &  99.1/100.0 &  99.1/ 99.9 &  99.9/100.0 & 100.0/100.0 & 100.0/100.0 & 100.0/100.0 \\
 & NVDA &  99.4/ 99.8 &  95.7/ \textbf{99.8} &  98.7/ \textbf{99.9} &  97.6/\textbf{100.0} &  99.8/100.0 &  99.9/100.0 & 100.0/100.0 & 100.0/100.0 \\
 & PG &  89.8/ \textbf{99.8} &  93.4/ \textbf{97.0} &  95.3/ \textbf{98.4} &  97.7/ 96.0 &  99.4/ 99.7 &  99.8/ 99.4 & 100.0/100.0 & 100.0/100.0 \\
 & TSLA &  99.7/ 99.9 &  99.2/ 99.9 &  99.9/ 99.9 &  99.5/100.0 & 100.0/100.0 &  99.6/ 99.9 & 100.0/100.0 & 100.0/100.0 \\
 & UNH &  96.9/ \textbf{98.7} &  98.2/\textbf{100.0} &  98.2/ \textbf{99.3} &  98.9/\textbf{100.0} &  99.2/ 99.6 &  99.9/100.0 & 100.0/100.0 & 100.0/100.0 \\
 & WMT &  98.1/ \textbf{99.4} &  98.9/\textbf{100.0} &  99.0/ 99.6 &  99.8/100.0 &  99.4/ 99.9 &  99.8/100.0 &  99.9/100.0 & 100.0/100.0 \\
 & XOM &  96.9/\textbf{100.0} &  98.9/\textbf{100.0} &  98.6/ \textbf{99.9} &  99.2/100.0 &  99.7/100.0 &  99.8/ 99.9 & 100.0/100.0 & 100.0/100.0 \\
\addlinespace[\aboverulesep]\cdashline{2-10}[0.4pt/1.2pt]\addlinespace[\belowrulesep]
 & AMD &  99.4/ 99.9 &  98.6/\textbf{100.0} &  99.6/100.0 &  98.9/\textbf{100.0} &  99.7/100.0 &  99.7/ 99.9 & 100.0/100.0 & 100.0/100.0 \\
 & BAC &  93.1/ \textbf{99.2} &  89.6/ \textbf{99.5} &  97.5/ \textbf{99.7} &  99.3/ 99.8 &  99.1/ 99.9 &  99.7/ 99.8 &  99.8/100.0 &  99.1/100.0 \\
 & NFLX &  99.5/ 99.8 &  98.5/\textbf{100.0} &  99.1/100.0 &  99.9/100.0 &  99.3/100.0 & 100.0/100.0 &  99.7/100.0 & 100.0/100.0 \\
 & VZ &  86.9/ \textbf{94.5} &  96.2/ \textbf{99.9} &  93.4/ \textbf{98.2} &  99.2/ 99.6 &  98.6/ \textbf{99.8} &  99.5/ 99.8 &  99.9/100.0 &  99.8/ 99.8 \\
\addlinespace
\multirow[t]{19}{*}{3m--1y} & AAPL &  99.7/ 99.9 &  54.7/ \textbf{86.0} &  99.0/ 99.9 &  87.5/ \textbf{91.9} &  99.0/ 99.9 & 100.0/100.0 & 100.0/100.0 & 100.0/100.0 \\
 & AMZN &  99.6/100.0 &  63.8/ \textbf{97.1} &  97.9/ \textbf{99.9} &  87.3/ \textbf{96.5} &  98.4/\textbf{100.0} &  99.9/ 99.9 & 100.0/100.0 & 100.0/100.0 \\
 & GOOGL &  99.3/ 99.9 &  88.9/ \textbf{99.7} &  99.3/ 99.9 &  98.1/ \textbf{99.7} &  99.6/100.0 & 100.0/100.0 & 100.0/100.0 & 100.0/100.0 \\
 & HD &  98.7/\textbf{100.0} &  98.1/\textbf{100.0} &  97.6/ \textbf{99.9} &  99.0/\textbf{100.0} &  99.3/100.0 & 100.0/100.0 & 100.0/100.0 & 100.0/100.0 \\
 & JNJ &  93.3/ \textbf{99.7} &  95.6/\textbf{100.0} &  96.1/ \textbf{99.8} &  99.2/100.0 &  98.5/\textbf{100.0} & 100.0/100.0 &  99.5/100.0 & 100.0/100.0 \\
 & JPM &  99.0/ 99.9 &  85.3/ \textbf{99.9} &  98.5/ \textbf{99.9} &  99.7/100.0 &  99.5/100.0 &  99.9/100.0 & 100.0/100.0 &  97.7/100.0 \\
 & KO &  94.4/ \textbf{98.7} &  96.1/ \textbf{99.9} &  96.5/ \textbf{99.0} &  99.4/ 99.9 &  97.7/ \textbf{99.9} &  98.8/ 99.7 &  99.6/100.0 & 100.0/100.0 \\
 & META &  99.9/ 99.9 &  74.1/ \textbf{99.5} &  99.6/100.0 &  94.4/ \textbf{99.3} &  99.7/100.0 & 100.0/100.0 & 100.0/100.0 & 100.0/100.0 \\
 & MSFT &  99.3/ 99.8 &  47.7/ \textbf{85.7} &  98.7/ \textbf{99.8} &  89.7/ \textbf{96.3} &  99.7/ 99.9 & 100.0/100.0 & 100.0/100.0 & 100.0/100.0 \\
 & NVDA &  99.8/ 99.9 &  89.9/ \textbf{99.9} &  99.5/100.0 &  92.7/ \textbf{99.4} &  99.2/100.0 &  99.2/ 99.8 &  99.7/ 99.7 & 100.0/100.0 \\
 & PG &  97.1/\textbf{100.0} &  97.0/ \textbf{99.9} &  98.0/ \textbf{99.8} &  \textbf{99.8}/ 98.8 &  99.5/ 99.9 & 100.0/ 99.6 &  99.8/100.0 & 100.0/100.0 \\
 & TSLA & 100.0/ 99.9 &  96.1/ \textbf{99.8} &  99.9/100.0 &  95.3/ \textbf{99.7} &  99.9/100.0 &  95.2/ \textbf{98.3} &  99.8/ 99.8 &  98.8/ 99.0 \\
 & UNH &  98.1/ \textbf{99.8} &  99.1/ 99.9 &  98.1/ \textbf{99.9} &  99.3/ 99.9 &  99.4/100.0 &  99.9/100.0 & 100.0/100.0 & 100.0/100.0 \\
 & WMT &  96.7/ \textbf{99.9} &  96.8/ \textbf{99.9} &  97.3/ \textbf{99.9} &  99.2/ 99.8 &  98.5/\textbf{100.0} &  99.8/ 99.9 &  99.8/100.0 & 100.0/100.0 \\
 & XOM &  94.4/ \textbf{99.9} &  96.0/ \textbf{99.9} &  96.8/ \textbf{99.9} &  99.5/100.0 &  99.3/100.0 & 100.0/100.0 & 100.0/100.0 &  99.9/100.0 \\
\addlinespace[\aboverulesep]\cdashline{2-10}[0.4pt/1.2pt]\addlinespace[\belowrulesep]
 & AMD &  99.7/100.0 &  99.0/\textbf{100.0} &  99.9/100.0 &  99.4/100.0 &  99.8/100.0 &  98.2/ \textbf{99.2} & 100.0/100.0 & 100.0/100.0 \\
 & BAC &  98.4/\textbf{100.0} &  92.0/ \textbf{99.8} &  98.5/ \textbf{99.9} &  99.4/100.0 &  98.6/\textbf{100.0} &  99.5/ 99.7 &  99.5/100.0 & 100.0/100.0 \\
 & NFLX &  99.8/ 99.9 &  99.3/100.0 &  99.7/100.0 &  99.9/100.0 &  99.8/100.0 & 100.0/100.0 &  99.9/100.0 & 100.0/100.0 \\
 & VZ &  82.0/ \textbf{97.1} &  95.7/ \textbf{99.7} &  85.7/ \textbf{95.3} &  98.6/ \textbf{99.6} &  96.4/ \textbf{99.3} &  99.1/ 99.7 & 100.0/100.0 & 100.0/100.0 \\
\addlinespace
\multirow[t]{19}{*}{$>$1y} & AAPL &  99.7/ 99.7 &  30.9/ \textbf{53.8} &  99.1/ 99.8 &  80.3/ \textbf{83.3} &  99.3/ 99.9 & 100.0/100.0 & 100.0/100.0 & --- \\
 & AMZN &  99.7/100.0 &  53.0/ \textbf{89.1} &  99.6/ 99.9 &  76.2/ \textbf{86.8} &  98.9/ \textbf{99.9} &  99.9/100.0 &  97.6/\textbf{100.0} & --- \\
 & GOOGL &  99.3/ 99.3 &  87.1/ \textbf{99.8} &  98.9/ \textbf{99.9} &  94.5/ \textbf{99.4} &  99.6/ 99.9 & 100.0/100.0 & 100.0/100.0 & 100.0/100.0 \\
 & HD &  99.7/ 99.9 &  99.9/100.0 &  99.9/100.0 & 100.0/100.0 & 100.0/100.0 & 100.0/100.0 & 100.0/100.0 & --- \\
 & JNJ &  99.4/100.0 &  99.4/100.0 &  98.2/\textbf{100.0} &  99.9/100.0 &  99.5/100.0 & 100.0/100.0 & 100.0/100.0 & --- \\
 & JPM &  99.4/ 99.9 &  82.5/ \textbf{99.5} &  97.7/\textbf{100.0} &  98.9/ 99.5 &  99.3/100.0 & 100.0/100.0 & 100.0/100.0 & --- \\
 & KO &  92.2/ \textbf{99.9} &  95.9/\textbf{100.0} &  89.7/\textbf{100.0} &  99.5/100.0 &  97.5/\textbf{100.0} & 100.0/100.0 & 100.0/100.0 & --- \\
 & META &  99.7/ 99.9 &  58.3/ \textbf{99.6} &  99.7/ 99.9 &  80.1/ \textbf{97.6} &  99.9/100.0 &  99.8/100.0 & 100.0/100.0 & 100.0/100.0 \\
 & MSFT &  99.6/ 99.6 &  34.8/ \textbf{86.0} &  98.3/ \textbf{99.9} &  87.1/ \textbf{94.6} &  99.7/100.0 & 100.0/100.0 & 100.0/100.0 & --- \\
 & NVDA &  99.7/ 99.7 &  92.2/\textbf{100.0} &  98.9/ \textbf{99.9} &  92.4/ \textbf{99.2} &  98.8/\textbf{100.0} &  98.2/ \textbf{99.2} &  97.0/ 97.4 & 100.0/100.0 \\
 & PG &  99.8/100.0 &  99.1/100.0 &  99.3/100.0 &  99.8/100.0 &  99.9/100.0 & 100.0/100.0 & 100.0/100.0 & --- \\
 & TSLA &  99.9/ 99.8 &  98.2/ 98.5 &  99.7/100.0 &  97.0/ \textbf{98.5} &  99.4/100.0 &  89.8/ \textbf{92.2} &  96.9/ 96.9 &  97.0/ 97.1 \\
 & UNH &  97.9/ \textbf{99.0} &  99.9/ 99.7 &  98.6/ \textbf{99.8} &  99.8/ 99.8 &  99.6/ 99.9 &  99.9/ 99.9 &  99.7/ 99.7 & 100.0/100.0 \\
 & WMT &  91.0/ \textbf{99.4} &  96.5/ \textbf{99.9} &  88.1/ \textbf{99.8} &  99.3/ 99.9 &  95.2/ \textbf{99.9} & 100.0/100.0 &  97.9/ 99.6 & --- \\
 & XOM &  97.5/ \textbf{99.8} &  97.3/\textbf{100.0} &  93.4/ \textbf{99.7} &  99.1/ 99.8 &  97.4/ \textbf{99.6} & 100.0/100.0 & 100.0/100.0 & --- \\
\addlinespace[\aboverulesep]\cdashline{2-10}[0.4pt/1.2pt]\addlinespace[\belowrulesep]
 & AMD &  99.8/ 99.8 &  98.0/ \textbf{99.8} &  99.8/ 99.8 &  99.2/ 99.9 &  99.8/100.0 &  98.0/ 98.7 & 100.0/100.0 & 100.0/100.0 \\
 & BAC &  95.3/ \textbf{99.6} &  92.4/\textbf{100.0} &  95.6/ \textbf{99.9} &  98.7/ \textbf{99.8} &  97.3/ \textbf{99.7} & 100.0/100.0 &  97.6/ 98.8 & --- \\
 & NFLX &  99.9/ 99.9 &  99.3/ 99.9 & 100.0/100.0 &  99.7/ 99.9 & 100.0/100.0 & 100.0/100.0 & 100.0/100.0 & 100.0/100.0 \\
 & VZ &  71.4/ \textbf{95.2} &  81.2/ \textbf{99.9} &  77.8/ \textbf{91.3} &  89.1/ \textbf{98.5} &  98.2/ \textbf{99.4} &  97.4/ \textbf{98.8} & 100.0/100.0 & --- \\
\bottomrule
\end{tabular}
}
\end{table}

\begin{table}[p]
    \caption{%
        Breakdown of \zcref{tab:market-forwards} by ticker, ordered by descending mean one-year dividend yield $q_{\text{div}}$ (dotted rules at $5\%$ and $1.25\%$).
    }
    \label{tab:market-forwards-by-ticker}
    \centering
    \footnotesize
    \setlength{\tabcolsep}{5pt}
    \begin{tabular}{@{}lllrrrrr@{}}
\toprule
 &  &  & \multicolumn{1}{c}{Forward} & \multicolumn{2}{c}{EEP bias (bp)} & \multicolumn{2}{c}{ITM Call (Classical/Volformer)} \\
\cmidrule(lr){4-4}\cmidrule(lr){5-6}\cmidrule(lr){7-8}
Expiry & Ticker & $q_{\text{div}}$ (\%) & $\Delta_F$ (bp) & $\delta_\varepsilon^+$ & $\delta_\varepsilon^-$ & Inside (\%) & Above ask (\%) \\
\midrule
\multirow[t]{19}{*}{3m--1y} & \multirow[t]{1}{*}{VZ} & 6.4 &  −5.3 & 5.5 &  0.6 &  90.4/ \textbf{97.7} &   9.4/  2.3 \\
\addlinespace[\aboverulesep]\cdashline{2-8}[0.4pt/1.2pt]\addlinespace[\belowrulesep]
 & \multirow[t]{1}{*}{XOM} & 3.6 &  −2.9 & 1.5 &  1.2 &  97.9/\textbf{100.0} &   1.8/  0.0 \\
 & \multirow[t]{1}{*}{JNJ} & 3.2 &  −4.5 & 1.1 &  2.6 &  97.1/ \textbf{99.9} &   2.4/  0.1 \\
 & \multirow[t]{1}{*}{KO} & 3.0 &  −3.7 & 0.9 &  2.3 &  96.8/ \textbf{99.5} &   2.9/  0.5 \\
 & \multirow[t]{1}{*}{PG} & 2.5 &  −5.2 & 0.1 &  4.0 &  98.7/ \textbf{99.9} &   1.0/  0.0 \\
 & \multirow[t]{1}{*}{HD} & 2.4 &  −3.9 & 0.2 &  2.0 &  98.8/\textbf{100.0} &   0.7/  0.0 \\
 & \multirow[t]{1}{*}{BAC} & 2.4 &  −4.5 & 0.3 &  2.9 &  98.6/\textbf{100.0} &   1.4/  0.0 \\
 & \multirow[t]{1}{*}{UNH} & 2.3 &  −1.9 & 1.5 &  0.0 &  99.0/ 99.9 &   0.8/  0.0 \\
 & \multirow[t]{1}{*}{JPM} & 2.0 &  −3.0 & 0.2 &  2.6 &  99.2/100.0 &   0.7/  0.0 \\
\addlinespace[\aboverulesep]\cdashline{2-8}[0.4pt/1.2pt]\addlinespace[\belowrulesep]
 & \multirow[t]{1}{*}{WMT} & 0.9 &  −0.9 & 0.4 &  1.5 &  97.9/\textbf{100.0} &   1.1/  0.0 \\
 & \multirow[t]{1}{*}{MSFT} & 0.7 &  −3.2 & 0.1 &  4.2 &  99.4/ 99.9 &   0.5/  0.0 \\
 & \multirow[t]{1}{*}{AAPL} & 0.5 &  −1.4 & 0.1 &  2.9 &  99.1/ 99.9 &   0.1/  0.0 \\
 & \multirow[t]{1}{*}{GOOGL} & 0.5 &  −0.9 & 0.1 &  1.7 &  99.5/ 99.9 &   0.2/  0.0 \\
 & \multirow[t]{1}{*}{META} & 0.3 &  −0.9 & 0.2 &  1.5 &  99.7/100.0 &   0.2/  0.0 \\
 & \multirow[t]{1}{*}{NVDA} & 0.0 &  −0.5 & 0.2 &  0.5 &  99.4/100.0 &   0.6/  0.0 \\
 & \multirow[t]{1}{*}{NFLX} & 0.0 &  −1.6 & 0.2 &  1.7 &  99.8/100.0 &   0.1/  0.0 \\
 & \multirow[t]{1}{*}{TSLA} & 0.0 &   0.6 & 0.2 & −1.3 &  99.9/100.0 &   0.1/  0.0 \\
 & \multirow[t]{1}{*}{AMD} & 0.0 &   0.1 & 0.2 & −0.1 &  99.8/100.0 &   0.1/  0.0 \\
 & \multirow[t]{1}{*}{AMZN} & 0.0 &  −1.0 & 0.1 &  2.5 &  98.5/\textbf{100.0} &   0.5/  0.0 \\
\midrule
\multirow[t]{19}{*}{$>$1y} & \multirow[t]{1}{*}{VZ} & 6.4 & −31.3 & 7.7 &  2.2 &  86.8/ \textbf{96.4} &  12.9/  3.6 \\
\addlinespace[\aboverulesep]\cdashline{2-8}[0.4pt/1.2pt]\addlinespace[\belowrulesep]
 & \multirow[t]{1}{*}{XOM} & 3.6 &  −7.4 & 2.9 &  0.8 &  96.3/ \textbf{99.7} &   3.4/  0.3 \\
 & \multirow[t]{1}{*}{JNJ} & 3.2 & −10.4 & 2.5 &  3.5 &  99.1/100.0 &   0.7/  0.0 \\
 & \multirow[t]{1}{*}{KO} & 3.0 & −11.7 & 2.6 &  3.0 &  94.3/\textbf{100.0} &   5.0/  0.0 \\
 & \multirow[t]{1}{*}{PG} & 2.5 &  −9.2 & 0.2 &  6.7 &  99.7/100.0 &   0.3/  0.0 \\
 & \multirow[t]{1}{*}{HD} & 2.4 &  −9.8 & 2.4 &  4.7 &  99.9/100.0 &   0.1/  0.0 \\
 & \multirow[t]{1}{*}{BAC} & 2.4 &  −9.0 & 2.6 &  4.6 &  96.3/ \textbf{99.7} &   3.1/  0.2 \\
 & \multirow[t]{1}{*}{UNH} & 2.3 & −10.7 & 1.4 &  2.5 &  99.1/ 99.7 &   0.8/  0.1 \\
 & \multirow[t]{1}{*}{JPM} & 2.0 &  −7.4 & 0.2 &  6.3 &  99.0/\textbf{100.0} &   0.8/  0.0 \\
\addlinespace[\aboverulesep]\cdashline{2-8}[0.4pt/1.2pt]\addlinespace[\belowrulesep]
 & \multirow[t]{1}{*}{WMT} & 0.9 &  −5.7 & 0.8 &  2.1 &  92.1/ \textbf{99.7} &   4.9/  0.1 \\
 & \multirow[t]{1}{*}{MSFT} & 0.7 & −12.2 & 0.2 & 14.4 &  99.3/ 99.9 &   0.7/  0.0 \\
 & \multirow[t]{1}{*}{AAPL} & 0.5 &  −5.0 & 0.2 & 10.5 &  99.3/ 99.8 &   0.2/  0.0 \\
 & \multirow[t]{1}{*}{GOOGL} & 0.5 &  −6.1 & 0.2 &  6.7 &  99.4/ 99.8 &   0.4/  0.0 \\
 & \multirow[t]{1}{*}{META} & 0.3 &  −5.1 & 0.2 &  6.7 &  99.8/100.0 &   0.2/  0.0 \\
 & \multirow[t]{1}{*}{NVDA} & 0.0 &  −3.2 & 0.2 &  2.5 &  99.0/ 99.9 &   1.0/  0.0 \\
 & \multirow[t]{1}{*}{NFLX} & 0.0 &  −3.0 & 0.2 &  6.6 & 100.0/100.0 &   0.0/  0.0 \\
 & \multirow[t]{1}{*}{TSLA} & 0.0 &  −1.6 & 0.1 & −1.4 &  99.5/ 99.9 &   0.4/  0.0 \\
 & \multirow[t]{1}{*}{AMD} & 0.0 &  −1.6 & 0.2 &  0.7 &  99.8/ 99.9 &   0.2/  0.0 \\
 & \multirow[t]{1}{*}{AMZN} & 0.0 &  −6.4 & 0.2 &  9.8 &  99.2/ 99.9 &   0.7/  0.0 \\
\bottomrule
\end{tabular}

\end{table}

\section{Repricing in Three Market Periods}
\label{sec:market-periods}

We repeat the repricing of \zcref{sec:results-real} on three periods of the evaluation window, each one snapshot of every underlying: a market shock, an earnings season, and a calm day.
Each subsection lists the snapshots of its period, reports the share of contracts priced inside the quoted bid--ask spread as in \zcref{tab:market-inside}, and shows one page per underlying.

\subsection{Tariff Shock}
\label{sec:market-period-tariff}

The tariff shock period is the snapshot of 8 April 2025 of every underlying, the day in the evaluation window with the highest median 30-day at-the-money implied volatility across the fifteen prior underlyings, during the market turmoil that followed the announcement of US import tariffs on 2 April 2025.
\zcref{tab:period-tariff-inside} reports the repricing, and \zcref[range]{fig:period-tariff-aapl,fig:period-tariff-vz} show the snapshots.

\begin{table}[!ht]
    \caption{%
        Inside share as in \zcref{tab:market-inside}, over the snapshots of the tariff shock period of the prior and non-prior underlyings.
    }
    \label{tab:period-tariff-inside}
    \centering
    \small
    \begin{tabular}{@{}llllrrrr@{}}
\toprule
 &  &  &  & \multicolumn{4}{c}{Inside share (\%) by $|k|/\sqrt{t}$ (Classical / Volformer)} \\
\cmidrule(lr){5-8}
Side & Tickers & Type & Expiry & $[0,0.1)$ & $[0.1,0.25)$ & $[0.25,0.75)$ & $[0.75,\infty)$ \\
\midrule
\multirow[t]{16}{*}{OTM} & \multirow[t]{8}{*}{Prior} & \multirow[t]{4}{*}{Call} & $<$1m & 100.0/100.0 &  99.6/100.0 &  99.6/ 99.0 &  90.7/ 90.4 \\
 &  &  & 1--3m &  98.7/100.0 & 100.0/100.0 &  98.5/ 98.7 &  98.3/ 97.4 \\
 &  &  & 3m--1y & 100.0/100.0 &  99.9/ 99.8 &  99.4/ 99.0 &  99.9/ 97.9 \\
 &  &  & $>$1y & 100.0/100.0 & 100.0/100.0 & 100.0/ 99.2 & 100.0/ 99.8 \\
 &  & \multirow[t]{4}{*}{Put} & $<$1m & 100.0/ 98.7 & 100.0/100.0 & 100.0/ 99.1 &  99.6/ 96.5 \\
 &  &  & 1--3m & 100.0/100.0 & 100.0/100.0 & 100.0/100.0 &  99.8/ 99.0 \\
 &  &  & 3m--1y &  91.0/ 99.6 &  95.5/100.0 &  98.9/ 99.9 &  \textbf{99.5}/ 97.1 \\
 &  &  & $>$1y &  84.0/100.0 &  91.7/100.0 &  98.5/100.0 &  98.4/ 97.5 \\
\addlinespace[\aboverulesep]\cdashline{2-8}[0.4pt/1.2pt]\addlinespace[\belowrulesep]
 & \multirow[t]{8}{*}{Non-prior} & \multirow[t]{4}{*}{Call} & $<$1m & 100.0/100.0 & 100.0/100.0 &  99.0/ 97.9 &  98.3/ 95.4 \\
 &  &  & 1--3m &  93.8/100.0 &  99.4/ 99.4 & 100.0/100.0 &  99.3/ 98.4 \\
 &  &  & 3m--1y &  98.1/100.0 &  99.0/100.0 & 100.0/100.0 &  99.9/ 99.2 \\
 &  &  & $>$1y & 100.0/100.0 & 100.0/100.0 & 100.0/100.0 & 100.0/ 97.9 \\
 &  & \multirow[t]{4}{*}{Put} & $<$1m & 100.0/100.0 & 100.0/ 98.7 & 100.0/ 99.5 &  98.9/ 97.8 \\
 &  &  & 1--3m & 100.0/100.0 & 100.0/100.0 &  99.7/ 99.7 &  99.9/ 98.6 \\
 &  &  & 3m--1y &  92.3/100.0 &  94.2/100.0 &  98.6/100.0 &  99.9/ 99.9 \\
 &  &  & $>$1y &  75.0/100.0 &  75.0/100.0 &  97.1/100.0 & 100.0/ 99.0 \\
\midrule
\multirow[t]{16}{*}{ITM} & \multirow[t]{8}{*}{Prior} & \multirow[t]{4}{*}{Call} & $<$1m &  99.0/100.0 & 100.0/100.0 & 100.0/ 99.7 & 100.0/100.0 \\
 &  &  & 1--3m & 100.0/100.0 & 100.0/100.0 &  99.2/100.0 & 100.0/100.0 \\
 &  &  & 3m--1y &  98.0/100.0 &  97.9/100.0 &  97.0/100.0 & 100.0/100.0 \\
 &  &  & $>$1y &  96.4/100.0 &  97.3/100.0 &  97.3/ 99.6 &  99.4/ 99.3 \\
 &  & \multirow[t]{4}{*}{Put} & $<$1m &  97.8/100.0 & 100.0/ 98.7 & 100.0/100.0 & 100.0/100.0 \\
 &  &  & 1--3m & 100.0/100.0 & 100.0/100.0 & 100.0/100.0 & 100.0/100.0 \\
 &  &  & 3m--1y &  95.9/ 99.6 &  98.6/ 99.3 & 100.0/ 99.9 & 100.0/100.0 \\
 &  &  & $>$1y &  91.2/ 99.6 &  93.6/ 99.1 &  99.9/100.0 & 100.0/100.0 \\
\addlinespace[\aboverulesep]\cdashline{2-8}[0.4pt/1.2pt]\addlinespace[\belowrulesep]
 & \multirow[t]{8}{*}{Non-prior} & \multirow[t]{4}{*}{Call} & $<$1m &  95.0/100.0 & 100.0/100.0 &  96.1/ 98.7 & 100.0/100.0 \\
 &  &  & 1--3m & 100.0/100.0 & 100.0/100.0 &  96.8/100.0 & 100.0/100.0 \\
 &  &  & 3m--1y & 100.0/100.0 & 100.0/100.0 &  98.9/100.0 & 100.0/100.0 \\
 &  &  & $>$1y & 100.0/100.0 & 100.0/100.0 & 100.0/100.0 & 100.0/100.0 \\
 &  & \multirow[t]{4}{*}{Put} & $<$1m & 100.0/ 98.2 &  96.9/100.0 &  99.0/100.0 & 100.0/100.0 \\
 &  &  & 1--3m &  96.4/100.0 &  97.5/100.0 & 100.0/100.0 & 100.0/100.0 \\
 &  &  & 3m--1y &  97.7/100.0 & 100.0/100.0 &  99.7/100.0 & 100.0/100.0 \\
 &  &  & $>$1y &  75.0/100.0 &  95.5/100.0 &  99.5/ 99.7 & 100.0/100.0 \\
\bottomrule
\end{tabular}

\end{table}

\begin{figure}[p]
    \centering
    \includegraphics[height=0.93\textheight]{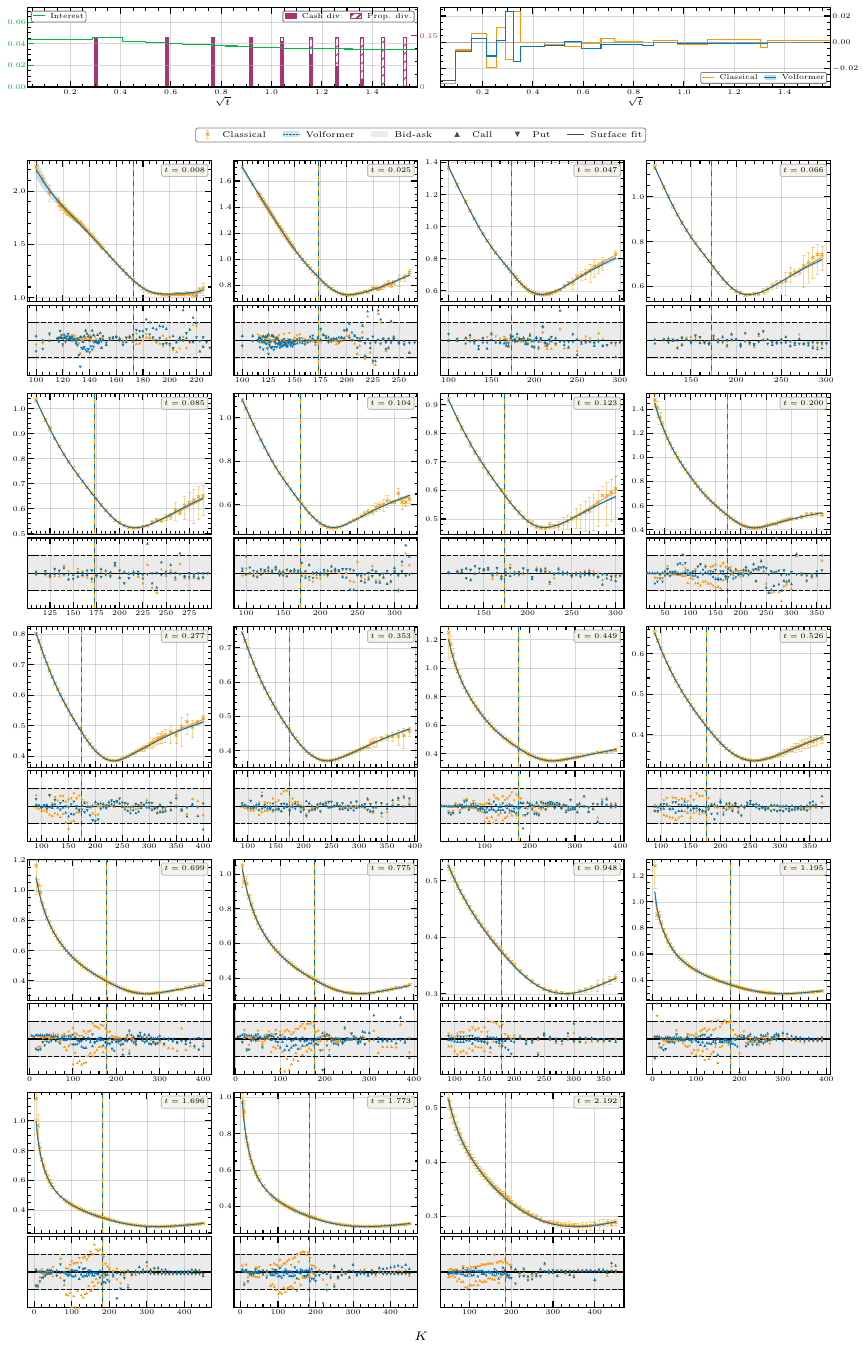}
    \caption{Tariff shock: AAPL snapshot of 8 April 2025.}
    \label{fig:period-tariff-aapl}
\end{figure}

\begin{figure}[p]
    \centering
    \includegraphics[height=0.93\textheight]{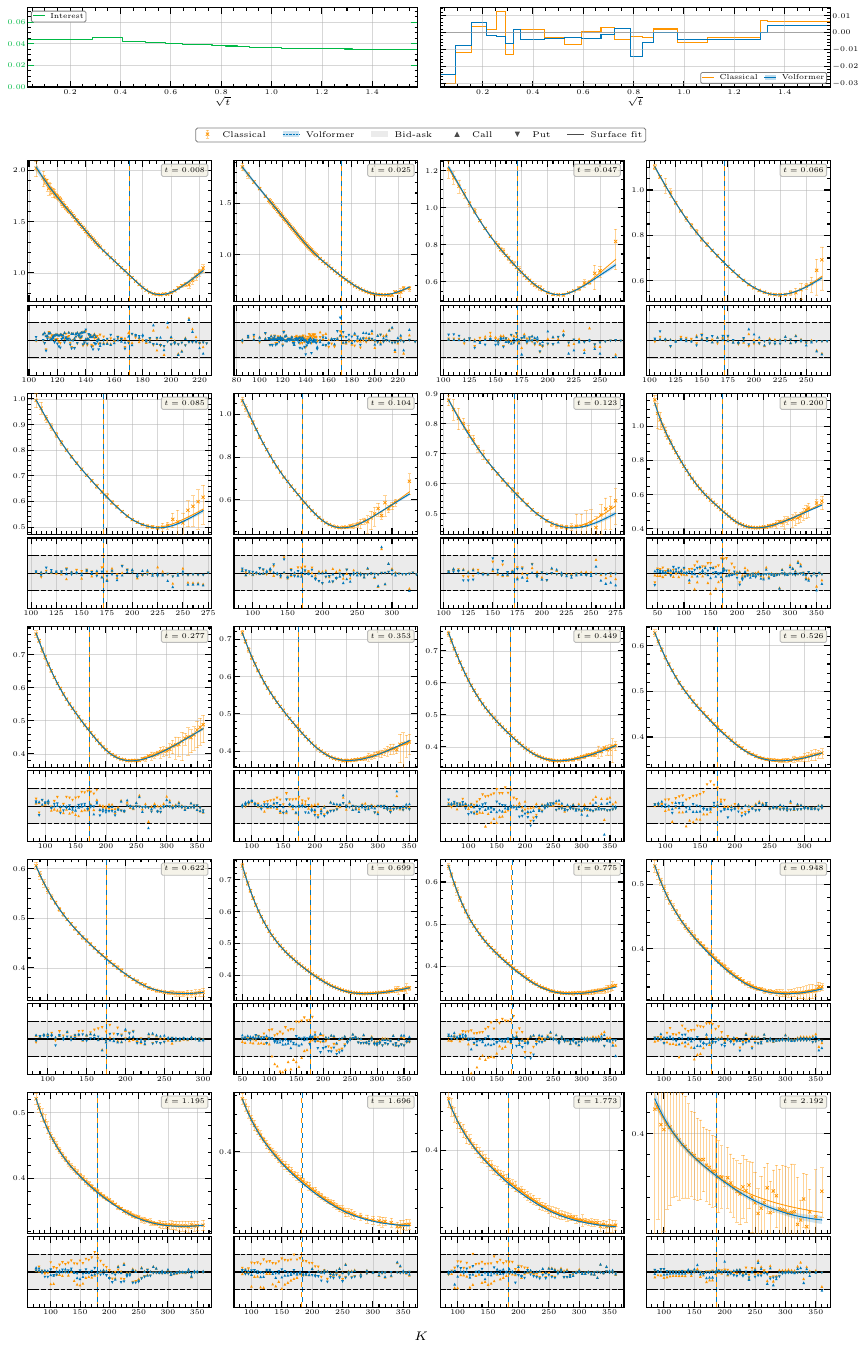}
    \caption{Tariff shock: AMZN snapshot of 8 April 2025.}
    \label{fig:period-tariff-amzn}
\end{figure}

\begin{figure}[p]
    \centering
    \includegraphics[height=0.93\textheight]{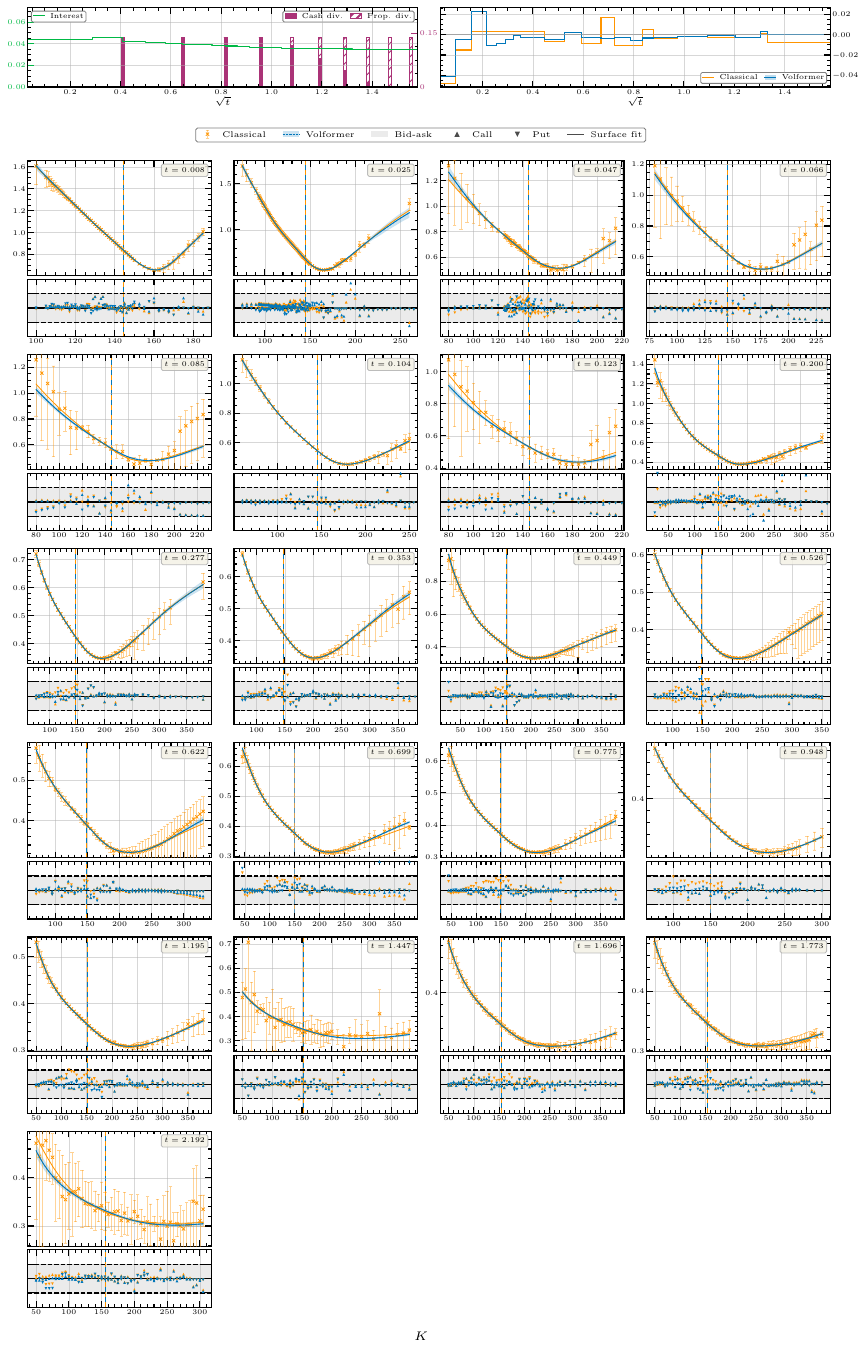}
    \caption{Tariff shock: GOOGL snapshot of 8 April 2025.}
    \label{fig:period-tariff-googl}
\end{figure}

\begin{figure}[p]
    \centering
    \includegraphics[height=0.93\textheight]{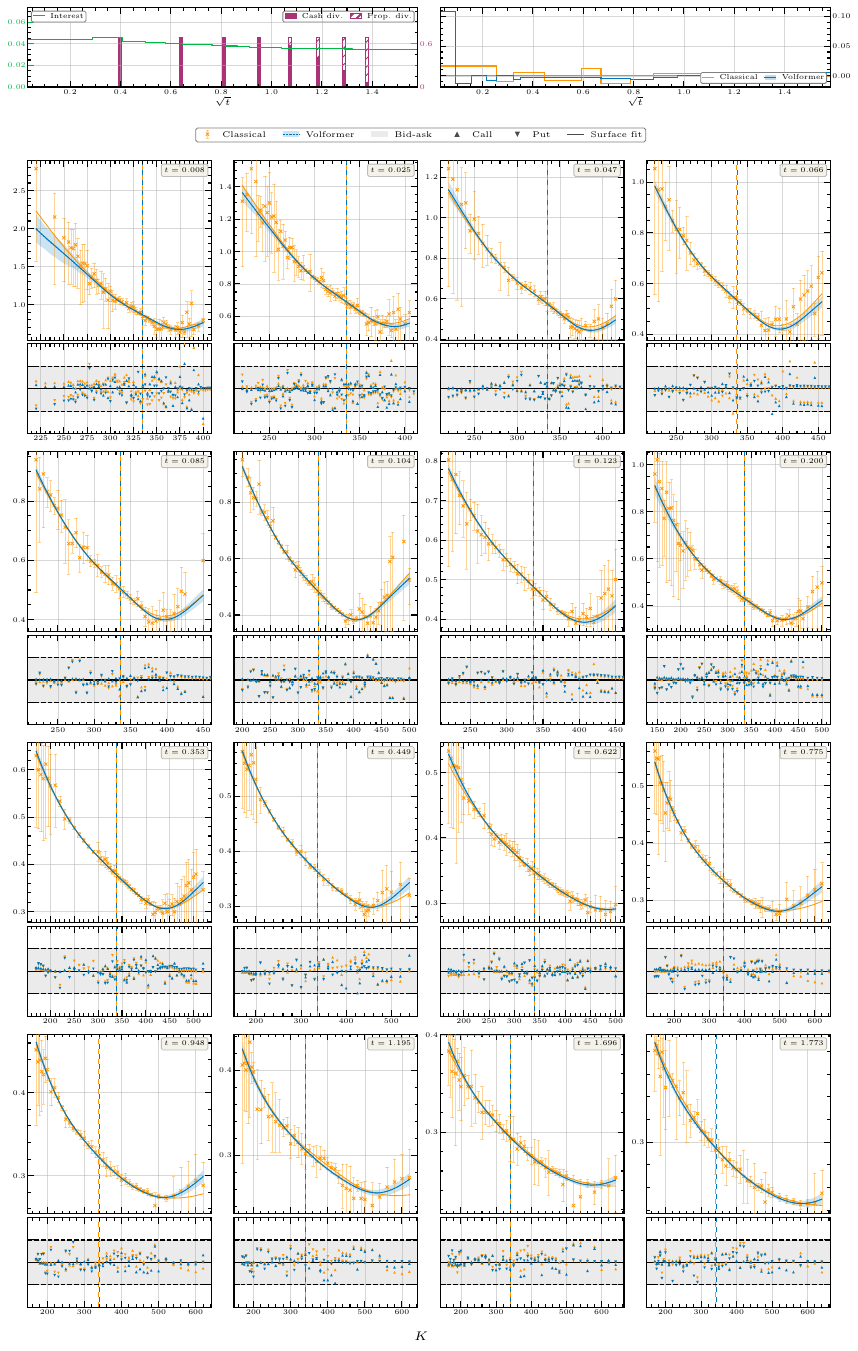}
    \caption{Tariff shock: HD snapshot of 8 April 2025.}
    \label{fig:period-tariff-hd}
\end{figure}

\begin{figure}[p]
    \centering
    \includegraphics[height=0.93\textheight]{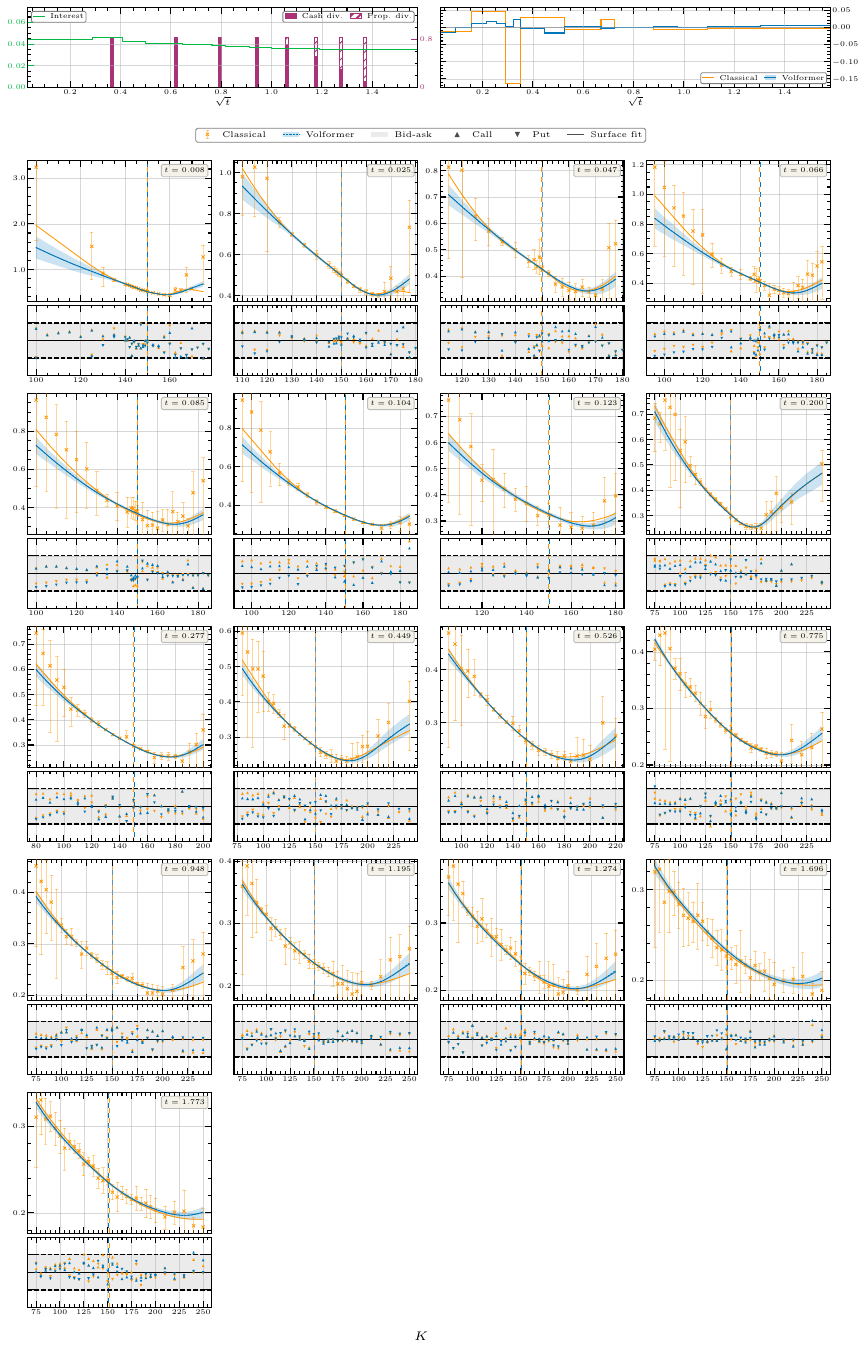}
    \caption{Tariff shock: JNJ snapshot of 8 April 2025.}
    \label{fig:period-tariff-jnj}
\end{figure}

\begin{figure}[p]
    \centering
    \includegraphics[height=0.93\textheight]{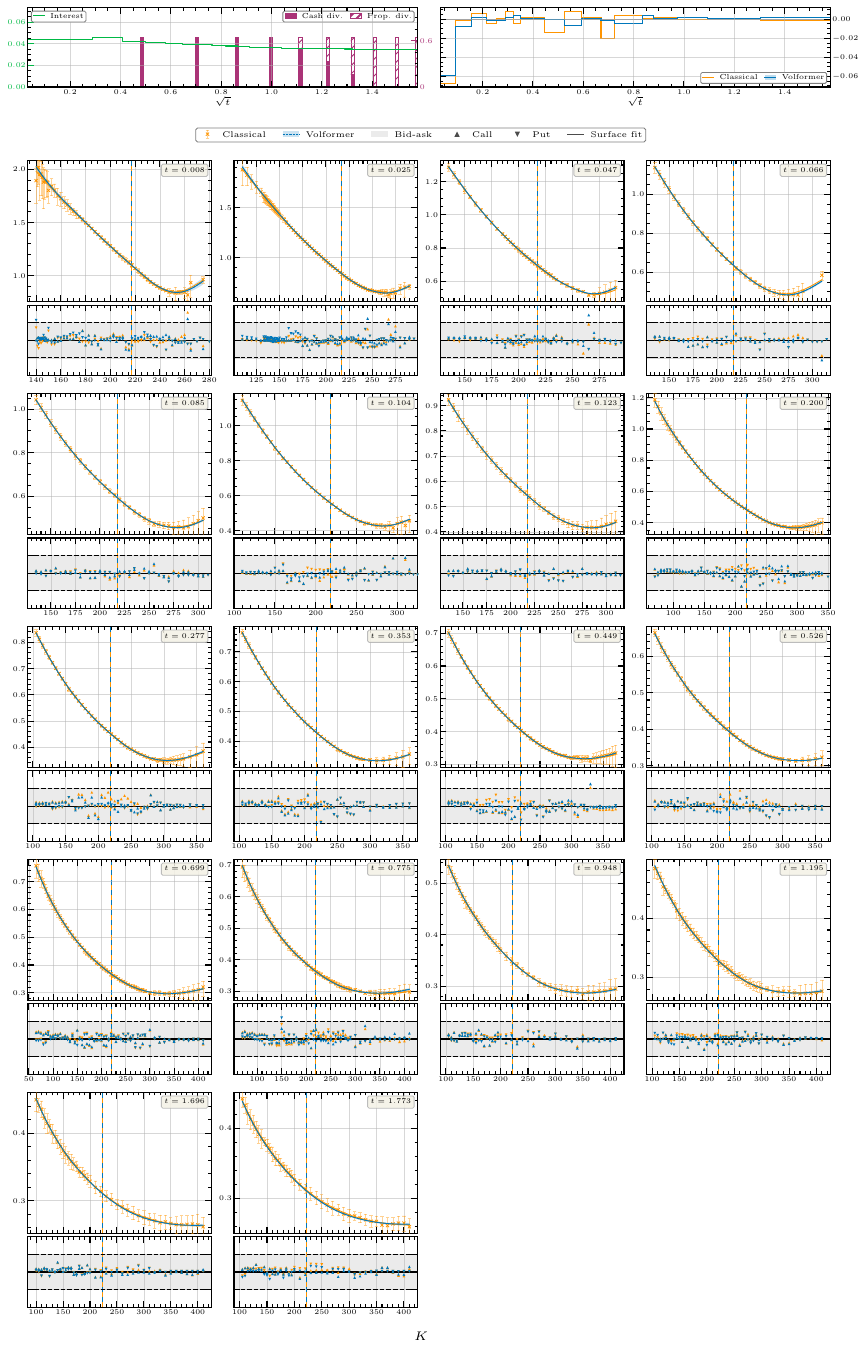}
    \caption{Tariff shock: JPM snapshot of 8 April 2025.}
    \label{fig:period-tariff-jpm}
\end{figure}

\begin{figure}[p]
    \centering
    \includegraphics[height=0.93\textheight]{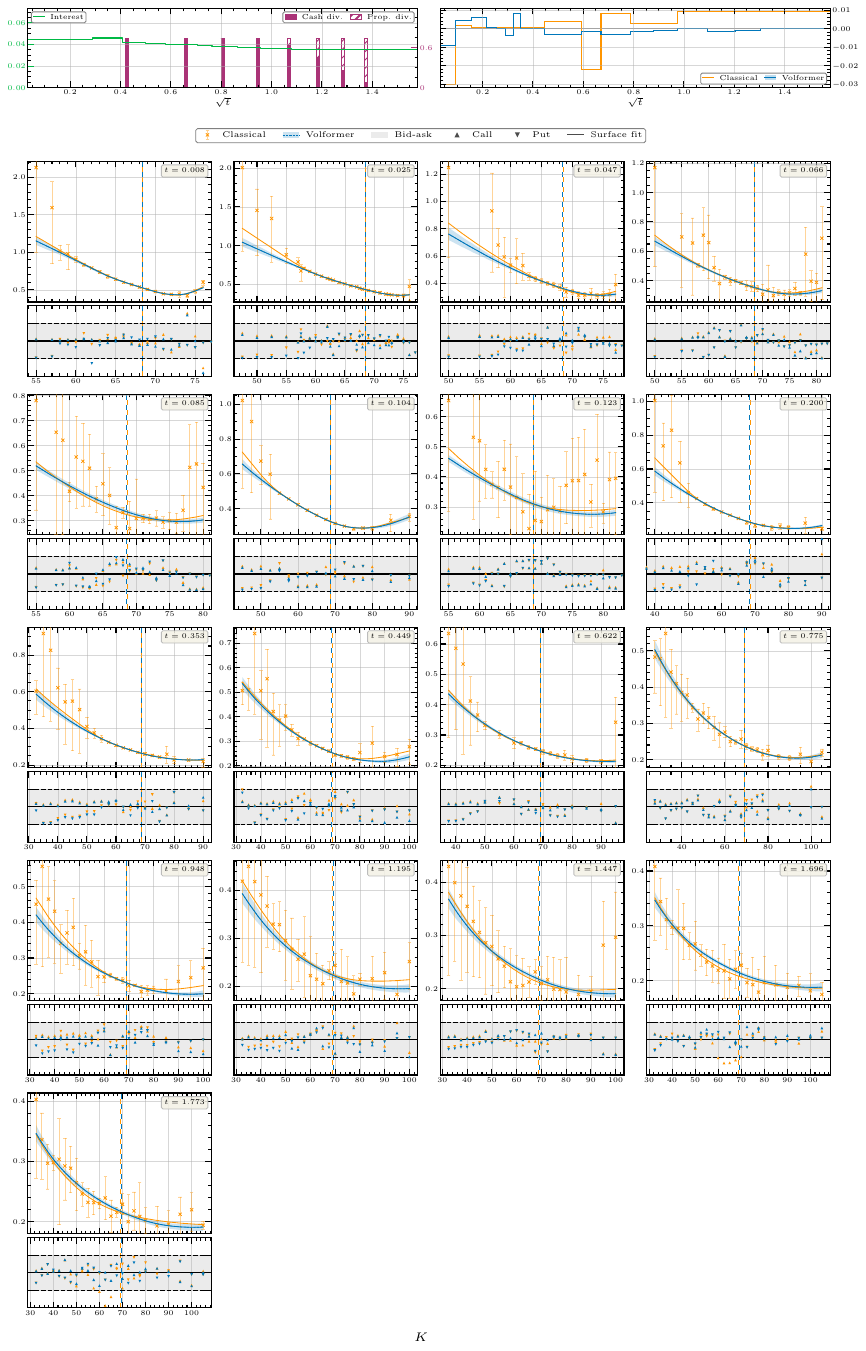}
    \caption{Tariff shock: KO snapshot of 8 April 2025.}
    \label{fig:period-tariff-ko}
\end{figure}

\begin{figure}[p]
    \centering
    \includegraphics[height=0.93\textheight]{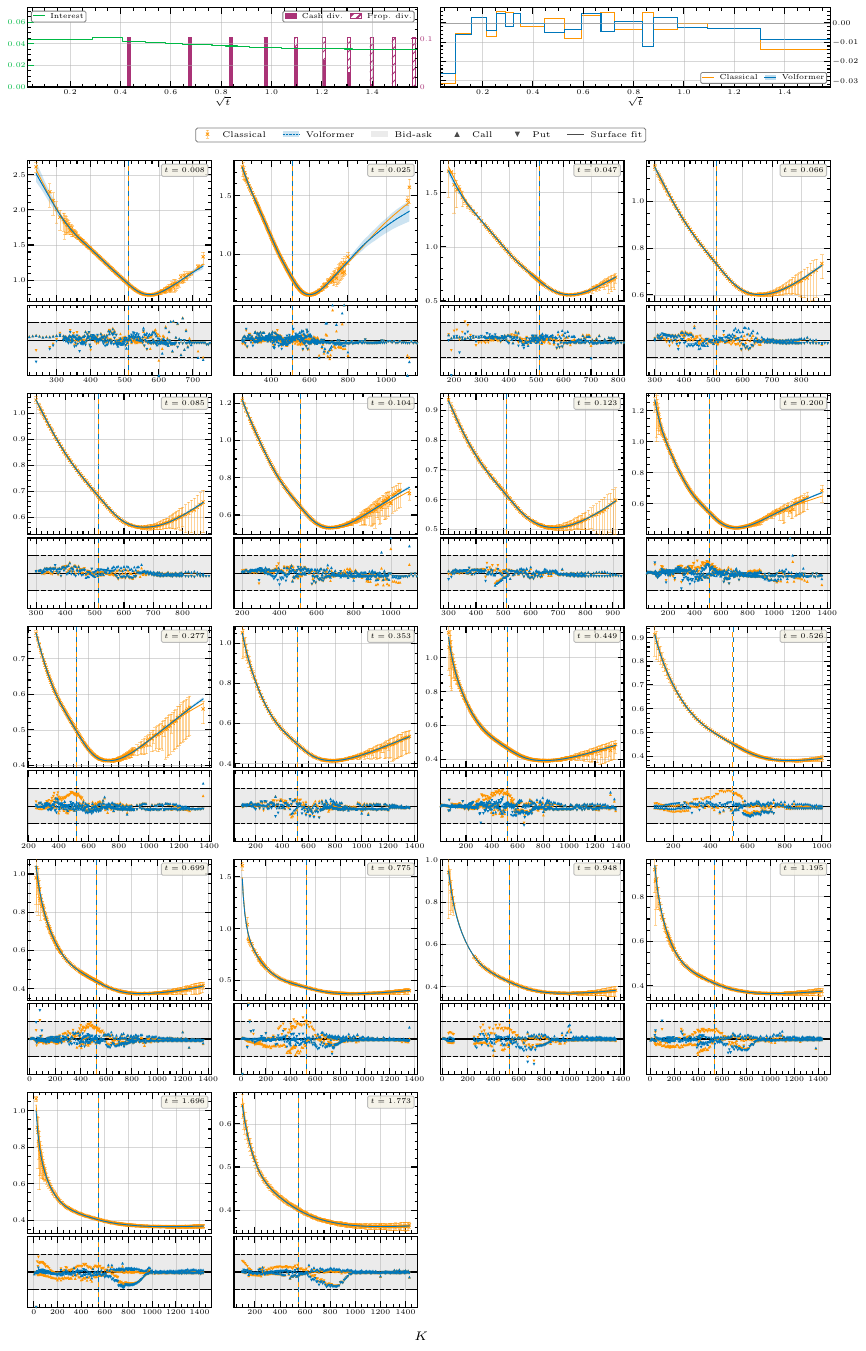}
    \caption{Tariff shock: META snapshot of 8 April 2025.}
    \label{fig:period-tariff-meta}
\end{figure}

\begin{figure}[p]
    \centering
    \includegraphics[height=0.93\textheight]{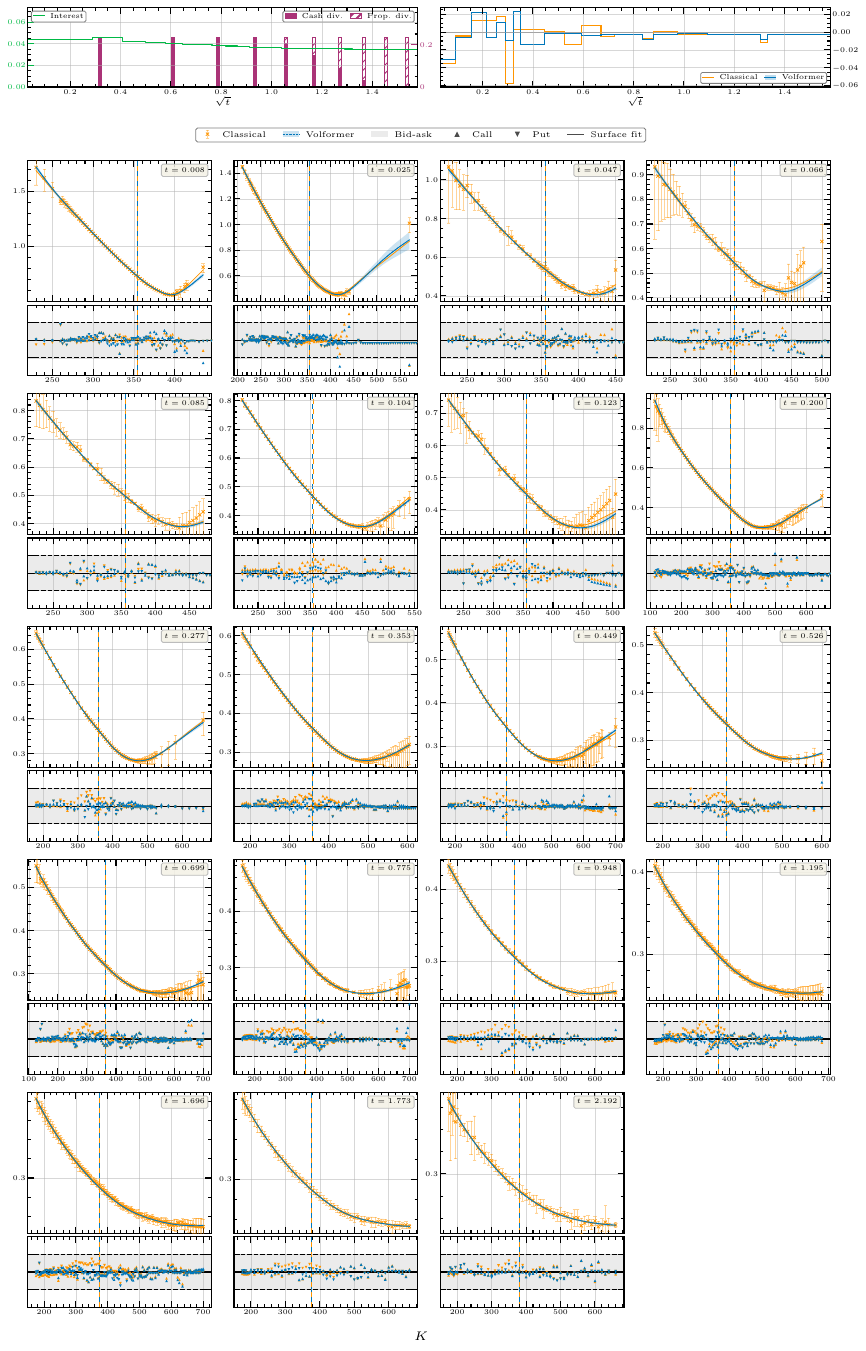}
    \caption{Tariff shock: MSFT snapshot of 8 April 2025.}
    \label{fig:period-tariff-msft}
\end{figure}

\begin{figure}[p]
    \centering
    \includegraphics[height=0.93\textheight]{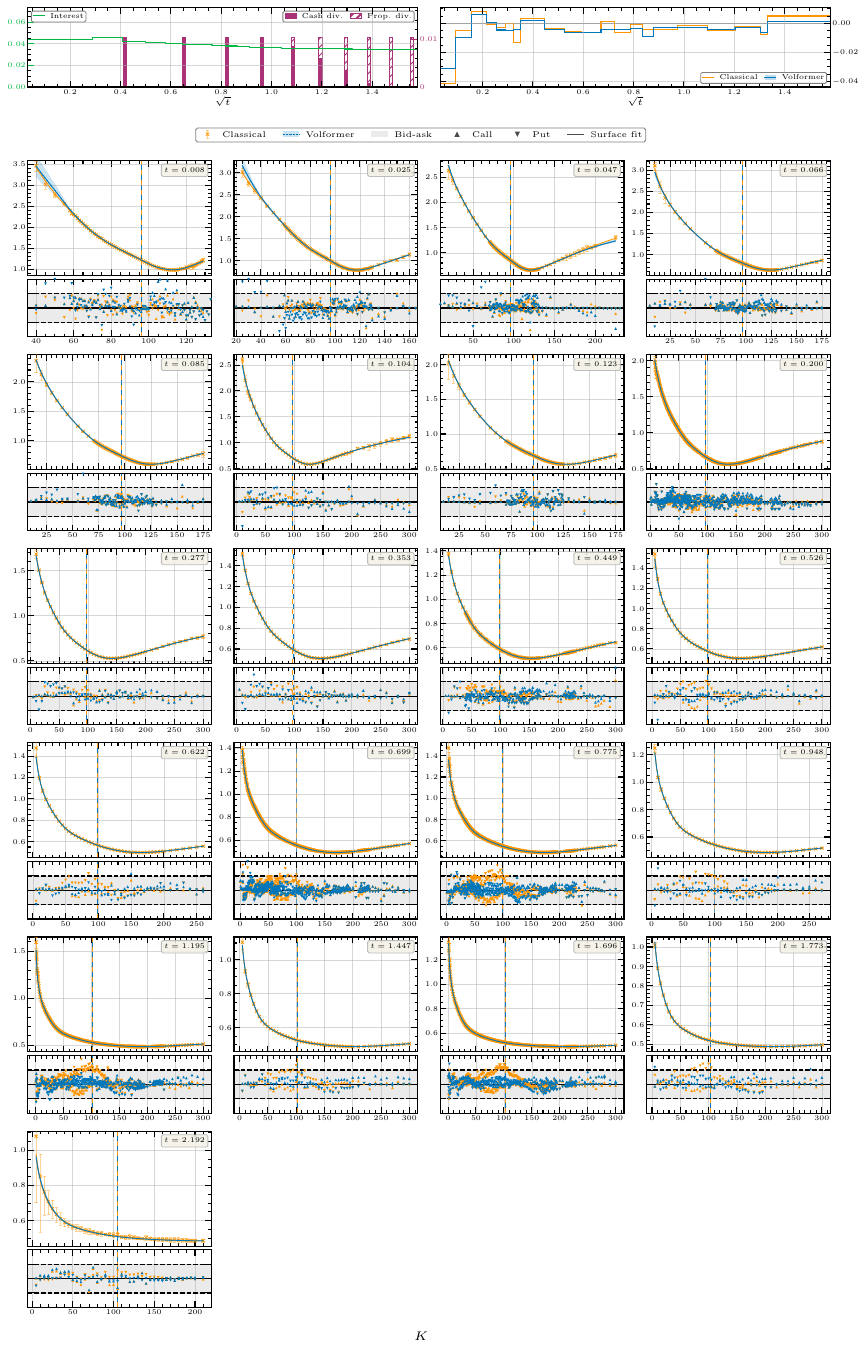}
    \caption{Tariff shock: NVDA snapshot of 8 April 2025.}
    \label{fig:period-tariff-nvda}
\end{figure}

\begin{figure}[p]
    \centering
    \includegraphics[height=0.93\textheight]{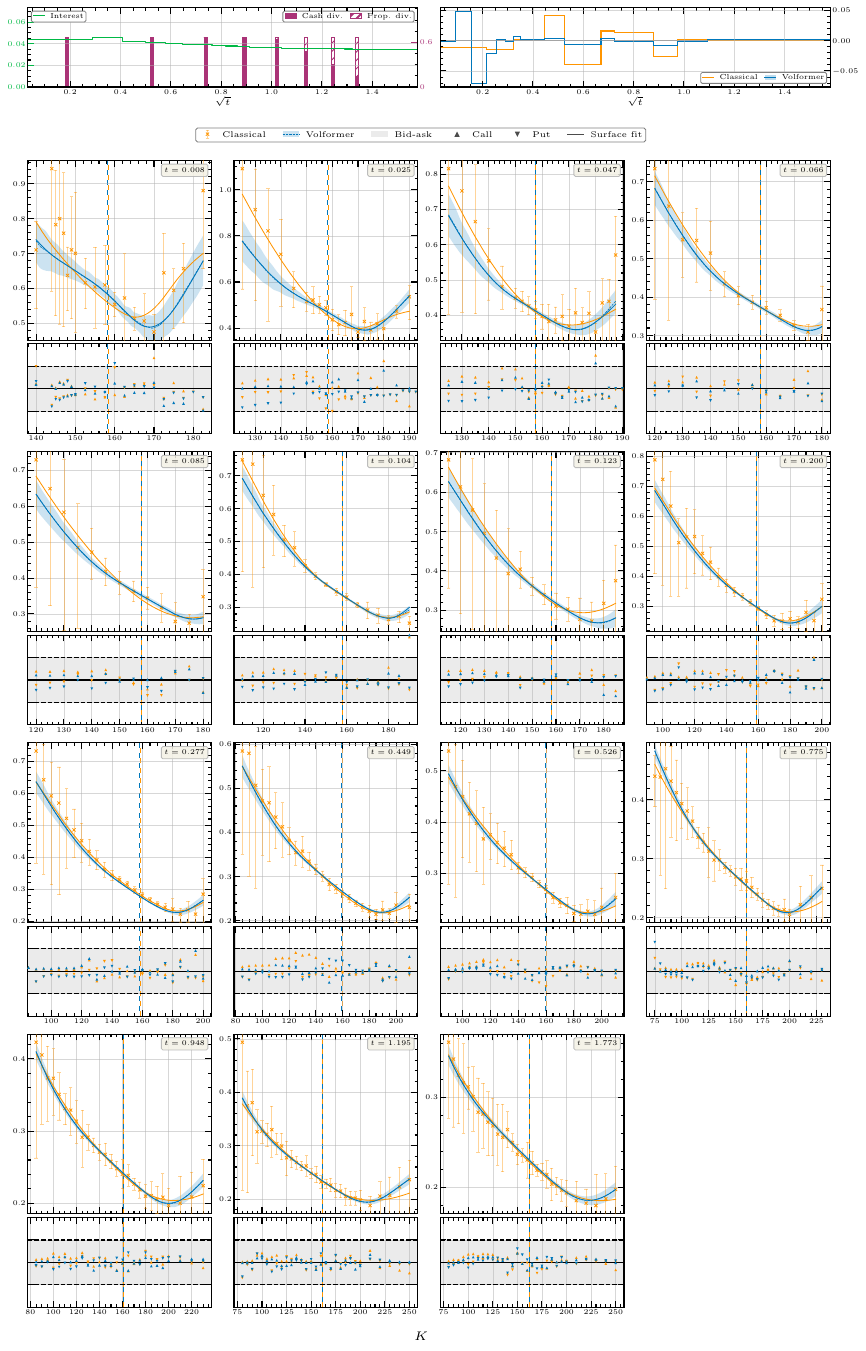}
    \caption{Tariff shock: PG snapshot of 8 April 2025.}
    \label{fig:period-tariff-pg}
\end{figure}

\begin{figure}[p]
    \centering
    \includegraphics[height=0.93\textheight]{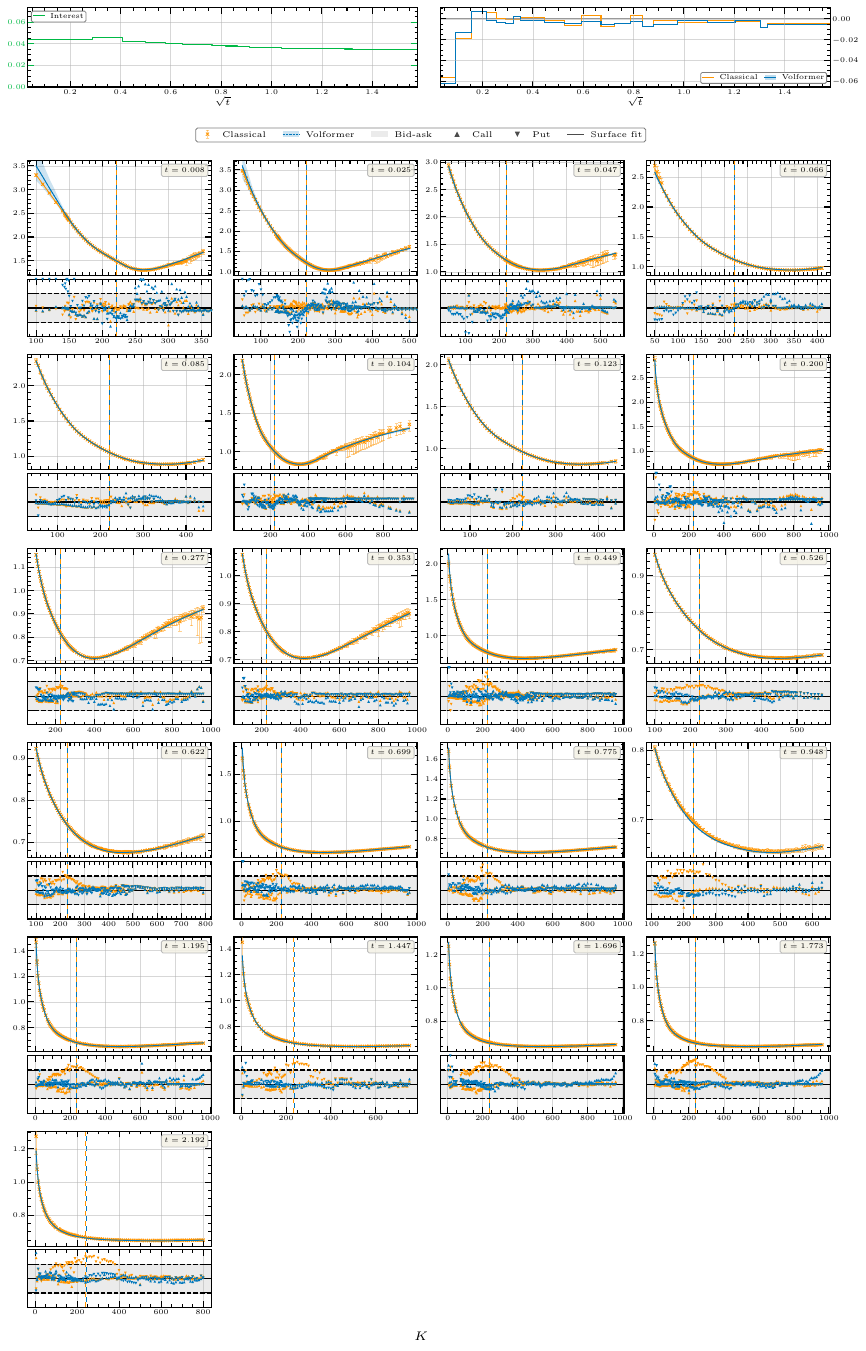}
    \caption{Tariff shock: TSLA snapshot of 8 April 2025.}
    \label{fig:period-tariff-tsla}
\end{figure}

\begin{figure}[p]
    \centering
    \includegraphics[height=0.93\textheight]{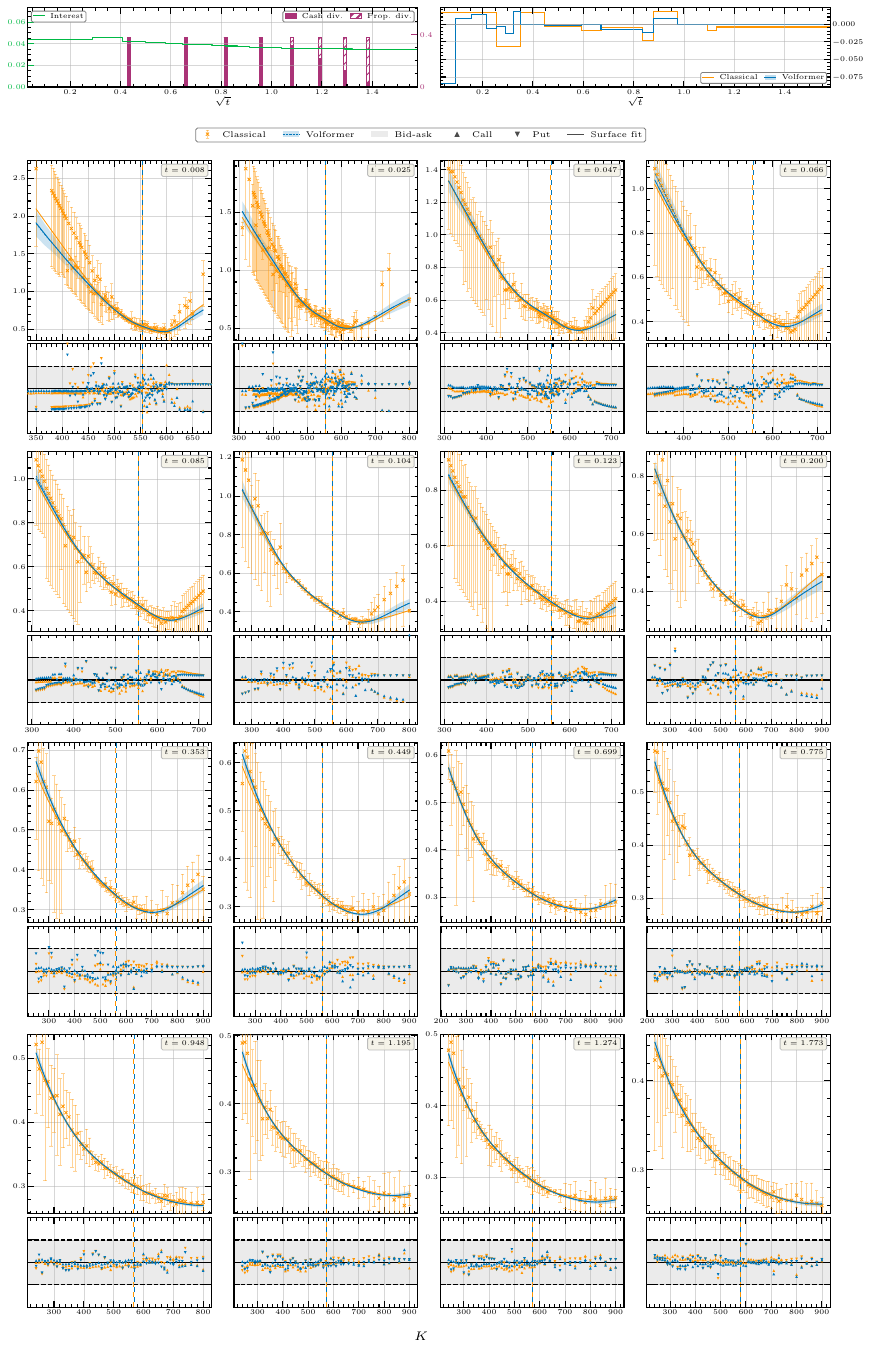}
    \caption{Tariff shock: UNH snapshot of 8 April 2025.}
    \label{fig:period-tariff-unh}
\end{figure}

\begin{figure}[p]
    \centering
    \includegraphics[height=0.93\textheight]{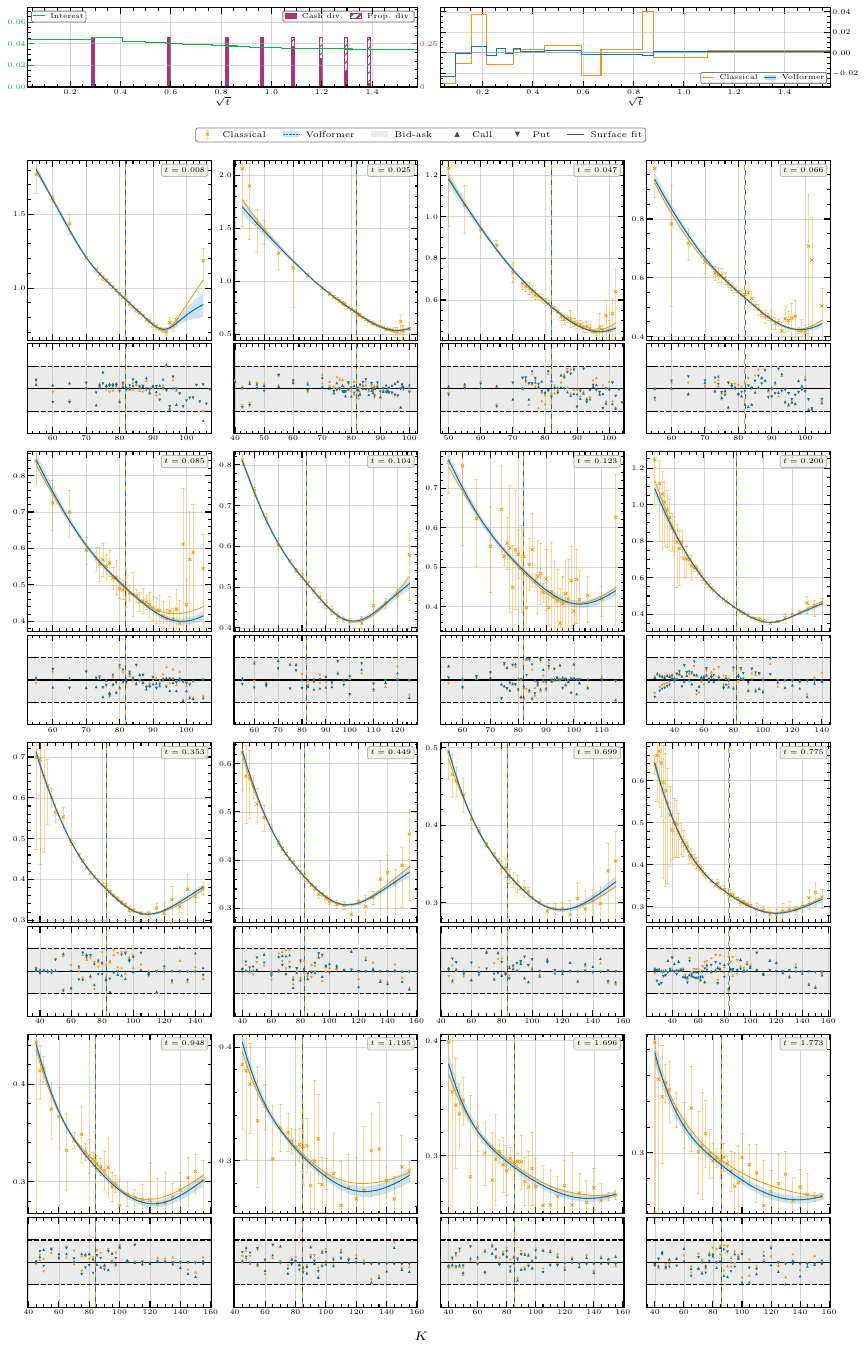}
    \caption{Tariff shock: WMT snapshot of 8 April 2025.}
    \label{fig:period-tariff-wmt}
\end{figure}

\begin{figure}[p]
    \centering
    \includegraphics[height=0.93\textheight]{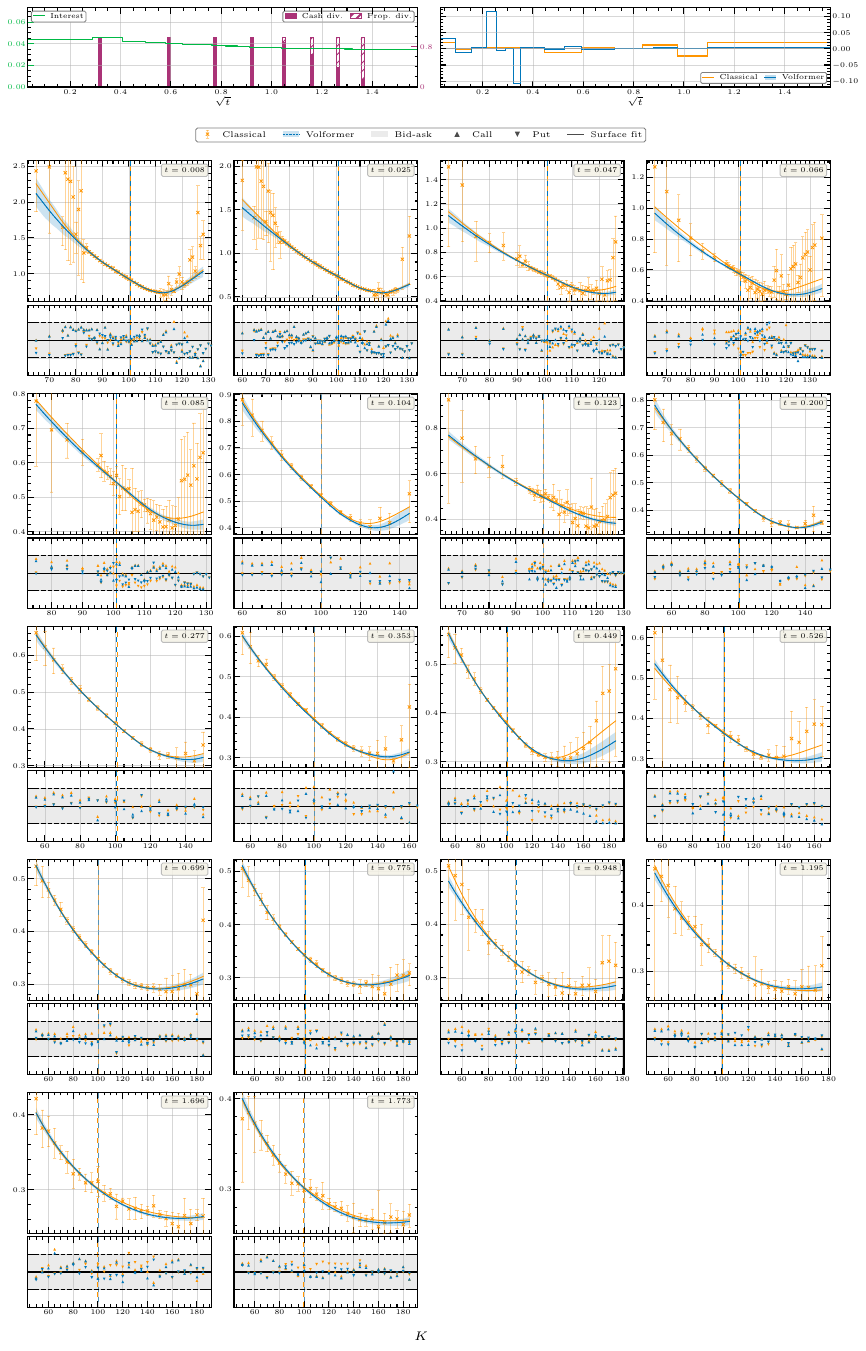}
    \caption{Tariff shock: XOM snapshot of 8 April 2025.}
    \label{fig:period-tariff-xom}
\end{figure}

\begin{figure}[p]
    \centering
    \includegraphics[height=0.93\textheight]{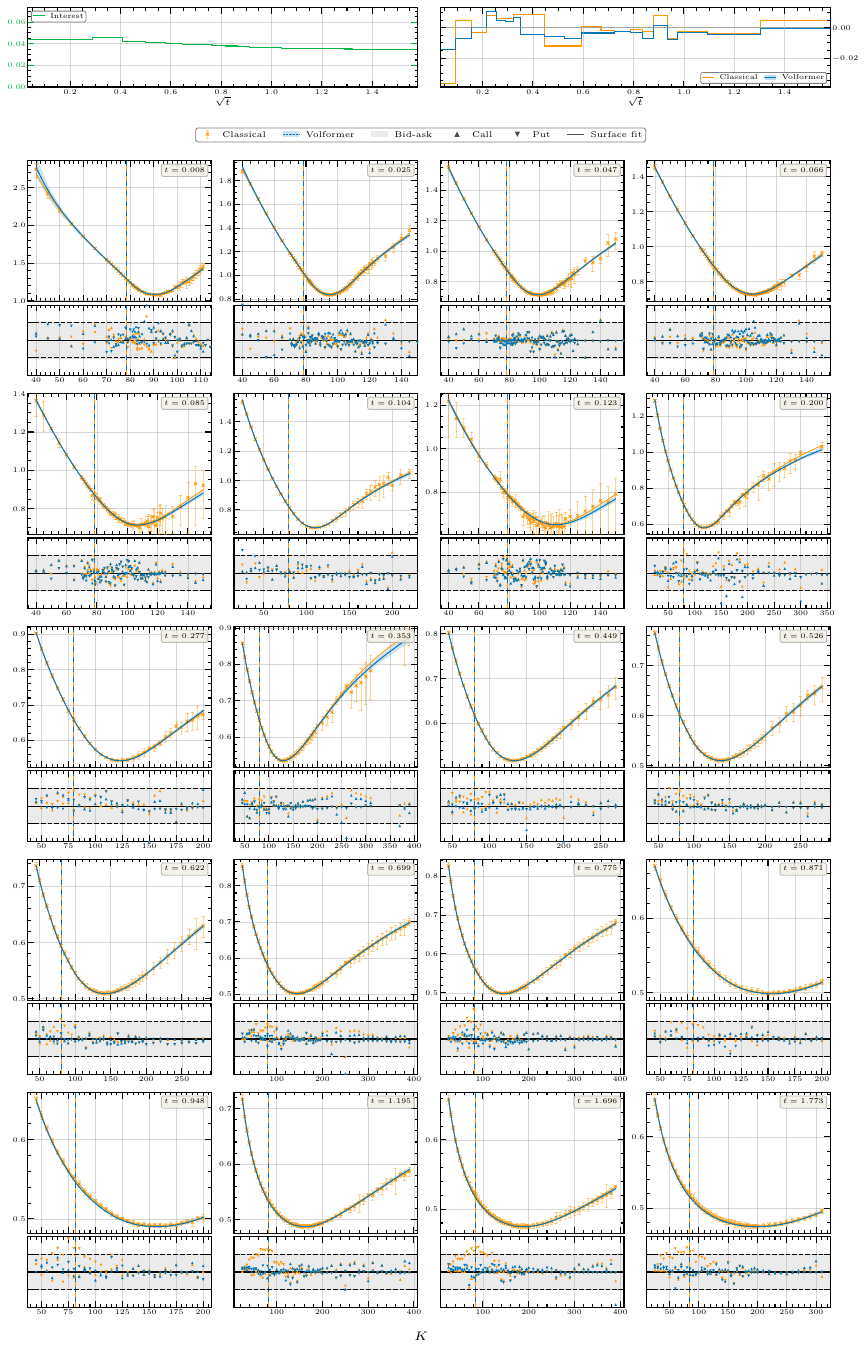}
    \caption{Tariff shock: AMD snapshot of 8 April 2025.}
    \label{fig:period-tariff-amd}
\end{figure}

\begin{figure}[p]
    \centering
    \includegraphics[height=0.93\textheight]{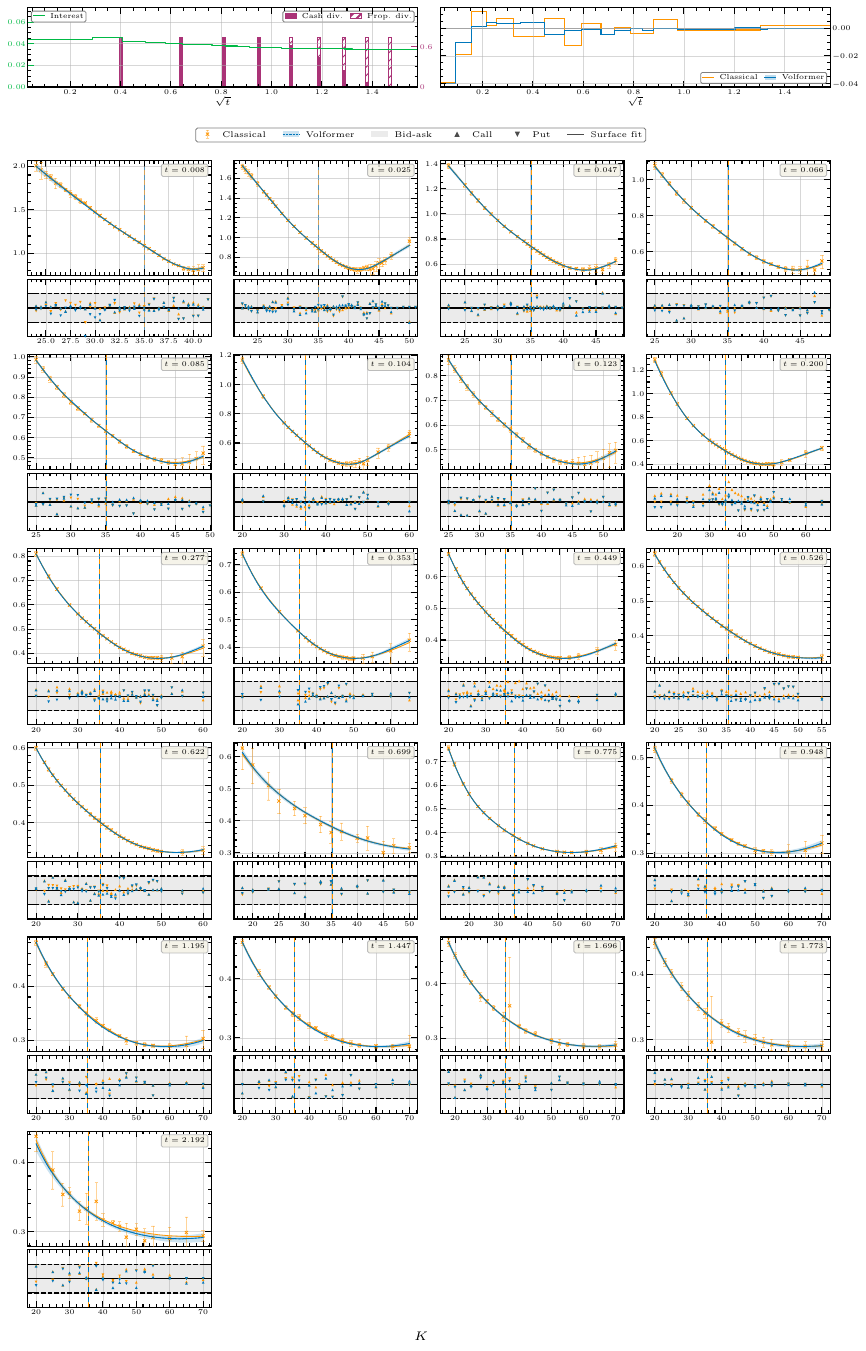}
    \caption{Tariff shock: BAC snapshot of 8 April 2025.}
    \label{fig:period-tariff-bac}
\end{figure}

\begin{figure}[p]
    \centering
    \includegraphics[height=0.93\textheight]{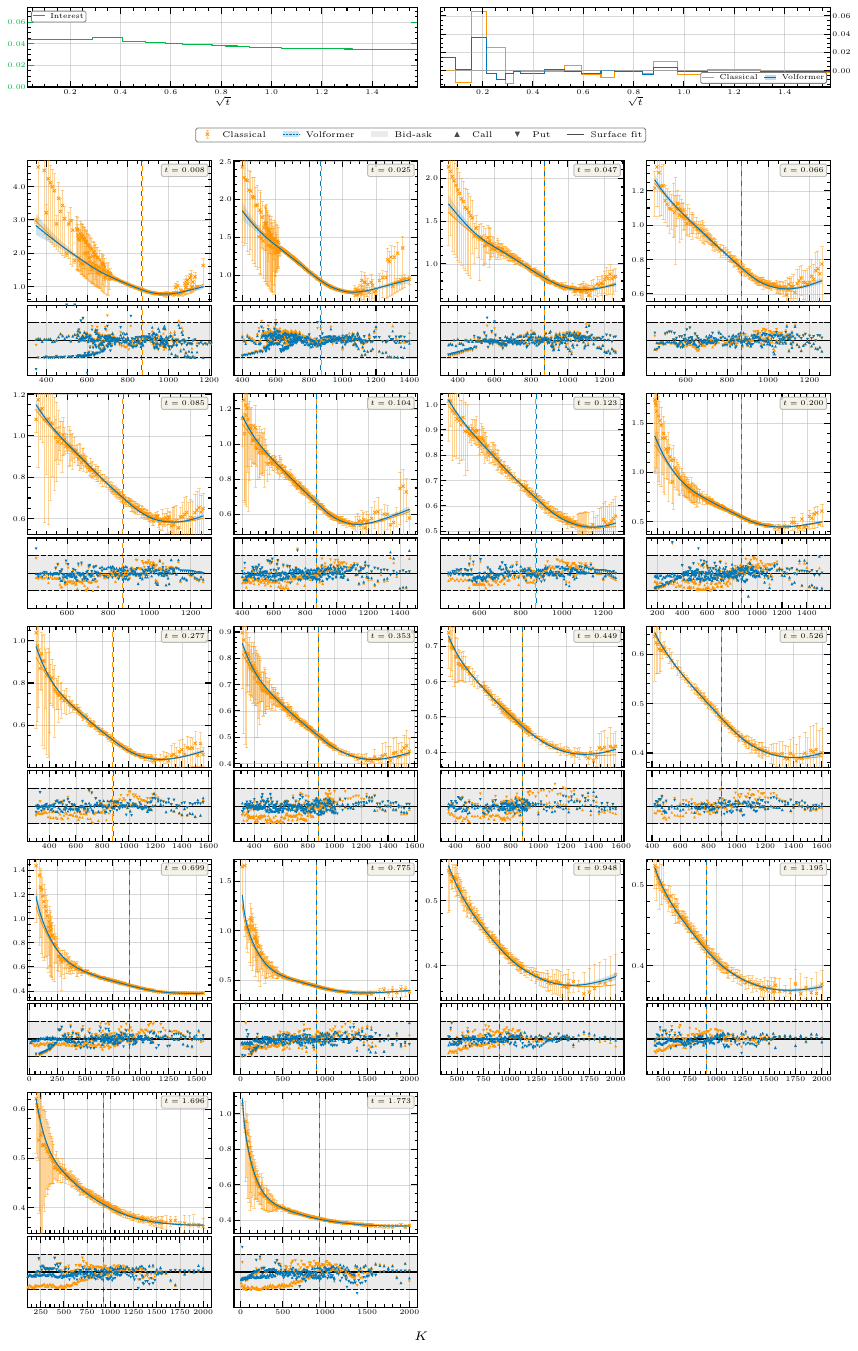}
    \caption{Tariff shock: NFLX snapshot of 8 April 2025.}
    \label{fig:period-tariff-nflx}
\end{figure}

\begin{figure}[p]
    \centering
    \includegraphics[height=0.93\textheight]{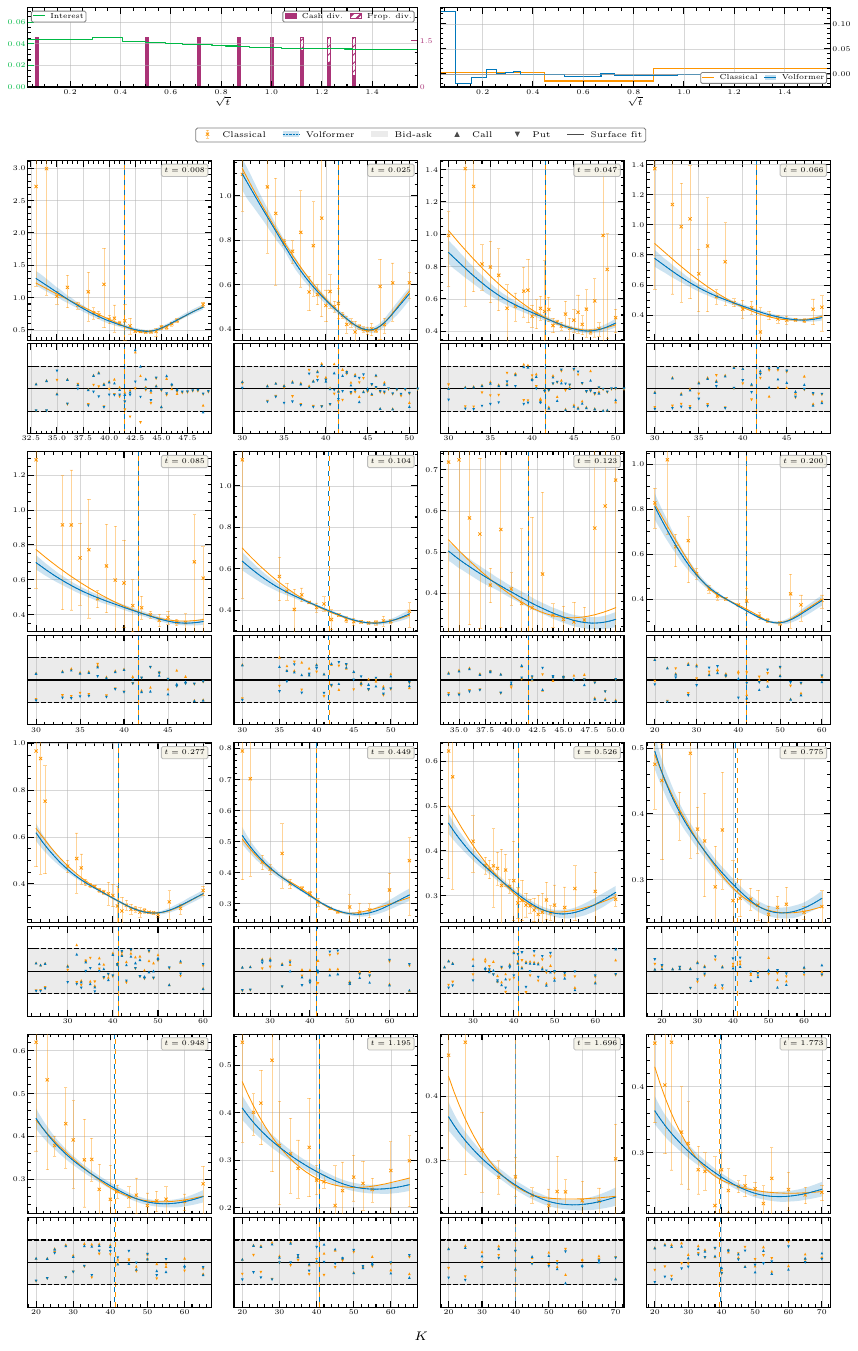}
    \caption{Tariff shock: VZ snapshot of 8 April 2025.}
    \label{fig:period-tariff-vz}
\end{figure}

\clearpage

\subsection{Earnings Season}
\label{sec:market-period-earnings}

The earnings period takes each company on the last snapshot before its release of results in July and August 2025 (\zcref{tab:period-earnings-snapshots}), so that its first expiry spans the release.
A release after the close follows the snapshot of the same day, and a release before the open the snapshot of the previous trading day.

\begin{table}[!h]
    \caption{Snapshots of the earnings period: each company's release of its results for the quarter ending in June 2025 (or its fiscal quarter of that season), its timing, and the last snapshot before it.}
    \label{tab:period-earnings-snapshots}
    \centering
    \small
    \begin{tabular}{@{}llll@{}}
        \toprule
        Ticker & Release & Timing & Snapshot \\
        \midrule
        AAPL & 31 July 2025 & after the close & 31 July 2025 \\
        AMZN & 31 July 2025 & after the close & 31 July 2025 \\
        GOOGL & 23 July 2025 & after the close & 23 July 2025 \\
        HD & 19 August 2025 & before the open & 18 August 2025 \\
        JNJ & 16 July 2025 & before the open & 15 July 2025 \\
        JPM & 15 July 2025 & before the open & 14 July 2025 \\
        KO & 22 July 2025 & before the open & 21 July 2025 \\
        META & 30 July 2025 & after the close & 30 July 2025 \\
        MSFT & 30 July 2025 & after the close & 30 July 2025 \\
        NVDA & 27 August 2025 & after the close & 27 August 2025 \\
        PG & 29 July 2025 & before the open & 28 July 2025 \\
        TSLA & 23 July 2025 & after the close & 23 July 2025 \\
        UNH & 29 July 2025 & before the open & 28 July 2025 \\
        WMT & 21 August 2025 & before the open & 20 August 2025 \\
        XOM & 1 August 2025 & before the open & 31 July 2025 \\
        \midrule
        AMD & 5 August 2025 & after the close & 5 August 2025 \\
        BAC & 16 July 2025 & before the open & 15 July 2025 \\
        NFLX & 17 July 2025 & after the close & 17 July 2025 \\
        VZ & 21 July 2025 & before the open & 18 July 2025 \\
        \bottomrule
    \end{tabular}
\end{table}

\zcref{tab:period-earnings-inside} reports the repricing, and \zcref[range]{fig:period-earnings-aapl,fig:period-earnings-vz} show the snapshots.

\begin{table}[!ht]
    \caption{%
        Inside share as in \zcref{tab:market-inside}, over the snapshots of the earnings period of the prior and non-prior underlyings.
    }
    \label{tab:period-earnings-inside}
    \centering
    \small
    \begin{tabular}{@{}llllrrrr@{}}
\toprule
 &  &  &  & \multicolumn{4}{c}{Inside share (\%) by $|k|/\sqrt{t}$ (Classical / Volformer)} \\
\cmidrule(lr){5-8}
Side & Tickers & Type & Expiry & $[0,0.1)$ & $[0.1,0.25)$ & $[0.25,0.75)$ & $[0.75,\infty)$ \\
\midrule
\multirow[t]{16}{*}{OTM} & \multirow[t]{8}{*}{Prior} & \multirow[t]{4}{*}{Call} & $<$1m &  97.6/ 97.1 &  99.3/ 97.4 &  97.7/ 96.4 &  \textbf{93.8}/ 90.1 \\
 &  &  & 1--3m & 100.0/ 98.9 & 100.0/ 99.3 &  97.7/ 97.1 &  \textbf{99.3}/ 98.2 \\
 &  &  & 3m--1y &  97.9/100.0 &  99.4/ 99.5 &  99.9/ 99.2 &  99.3/ 80.0 \\
 &  &  & $>$1y &  99.3/100.0 & 100.0/ 99.4 & 100.0/ 96.6 & \textbf{100.0}/ 92.2 \\
 &  & \multirow[t]{4}{*}{Put} & $<$1m &  98.0/ 98.8 &  97.8/ 98.2 &  98.6/ 96.3 &  92.1/ 90.5 \\
 &  &  & 1--3m &  97.8/ 98.9 & 100.0/100.0 &  99.6/ 98.0 &  \textbf{98.8}/ 96.5 \\
 &  &  & 3m--1y &  97.3/ 99.9 &  99.7/ 99.4 &  99.6/ 99.6 &  99.0/ 98.5 \\
 &  &  & $>$1y &  95.0/100.0 &  99.8/ 99.7 &  99.8/ 99.6 &  99.9/ 99.9 \\
\addlinespace[\aboverulesep]\cdashline{2-8}[0.4pt/1.2pt]\addlinespace[\belowrulesep]
 & \multirow[t]{8}{*}{Non-prior} & \multirow[t]{4}{*}{Call} & $<$1m & 100.0/ 97.7 & 100.0/100.0 & 100.0/ 94.9 &  97.4/ 90.8 \\
 &  &  & 1--3m &  81.7/100.0 &  97.2/ 97.2 & 100.0/100.0 &  99.5/ 98.2 \\
 &  &  & 3m--1y &  86.6/100.0 & 100.0/100.0 &  98.4/100.0 & 100.0/100.0 \\
 &  &  & $>$1y & 100.0/100.0 & 100.0/100.0 &  99.9/ 99.9 & --- \\
 &  & \multirow[t]{4}{*}{Put} & $<$1m & 100.0/ 97.7 & 100.0/ 99.3 &  98.3/ 97.7 &  97.1/ 89.8 \\
 &  &  & 1--3m & 100.0/100.0 & 100.0/100.0 & 100.0/ 99.2 &  96.3/ 95.9 \\
 &  &  & 3m--1y &  94.1/100.0 &  97.0/100.0 &  99.5/ 99.3 &  99.9/ 98.6 \\
 &  &  & $>$1y &  96.5/ 99.4 & 100.0/ 98.4 & 100.0/ 99.9 &  99.4/ 98.9 \\
\midrule
\multirow[t]{16}{*}{ITM} & \multirow[t]{8}{*}{Prior} & \multirow[t]{4}{*}{Call} & $<$1m &  95.7/100.0 &  95.8/ 99.2 &  98.7/ 99.8 & 100.0/100.0 \\
 &  &  & 1--3m &  95.2/100.0 &  98.5/100.0 &  99.1/100.0 & 100.0/100.0 \\
 &  &  & 3m--1y &  94.6/100.0 &  96.4/100.0 &  99.4/ 99.8 & 100.0/100.0 \\
 &  &  & $>$1y &  93.4/ 99.8 &  95.5/ 99.6 &  99.9/ 99.9 &  99.7/ 99.8 \\
 &  & \multirow[t]{4}{*}{Put} & $<$1m &  98.3/ 99.2 &  98.1/100.0 &  99.4/100.0 &  99.9/100.0 \\
 &  &  & 1--3m &  92.3/ 98.7 &  98.8/100.0 & 100.0/100.0 & 100.0/100.0 \\
 &  &  & 3m--1y &  92.2/ 98.9 &  98.6/ 99.6 & 100.0/100.0 & 100.0/100.0 \\
 &  &  & $>$1y &  85.9/ 95.9 &  97.6/ 98.9 &  99.7/ 99.8 & 100.0/100.0 \\
\addlinespace[\aboverulesep]\cdashline{2-8}[0.4pt/1.2pt]\addlinespace[\belowrulesep]
 & \multirow[t]{8}{*}{Non-prior} & \multirow[t]{4}{*}{Call} & $<$1m &  93.8/100.0 & 100.0/100.0 & 100.0/100.0 & 100.0/100.0 \\
 &  &  & 1--3m &  86.6/ 96.4 &  96.4/100.0 & 100.0/100.0 & 100.0/100.0 \\
 &  &  & 3m--1y &  92.4/ 95.8 &  95.4/100.0 &  97.4/100.0 & 100.0/100.0 \\
 &  &  & $>$1y &  98.1/100.0 &  94.5/100.0 & 100.0/100.0 & 100.0/100.0 \\
 &  & \multirow[t]{4}{*}{Put} & $<$1m & 100.0/ 98.4 & 100.0/ 96.9 & 100.0/ 98.6 & 100.0/100.0 \\
 &  &  & 1--3m & 100.0/100.0 & 100.0/100.0 & 100.0/100.0 & 100.0/100.0 \\
 &  &  & 3m--1y &  95.9/100.0 &  98.8/100.0 & 100.0/100.0 & 100.0/100.0 \\
 &  &  & $>$1y &  97.5/100.0 &  98.9/100.0 & 100.0/100.0 & --- \\
\bottomrule
\end{tabular}

\end{table}

\begin{figure}[p]
    \centering
    \includegraphics[height=0.93\textheight]{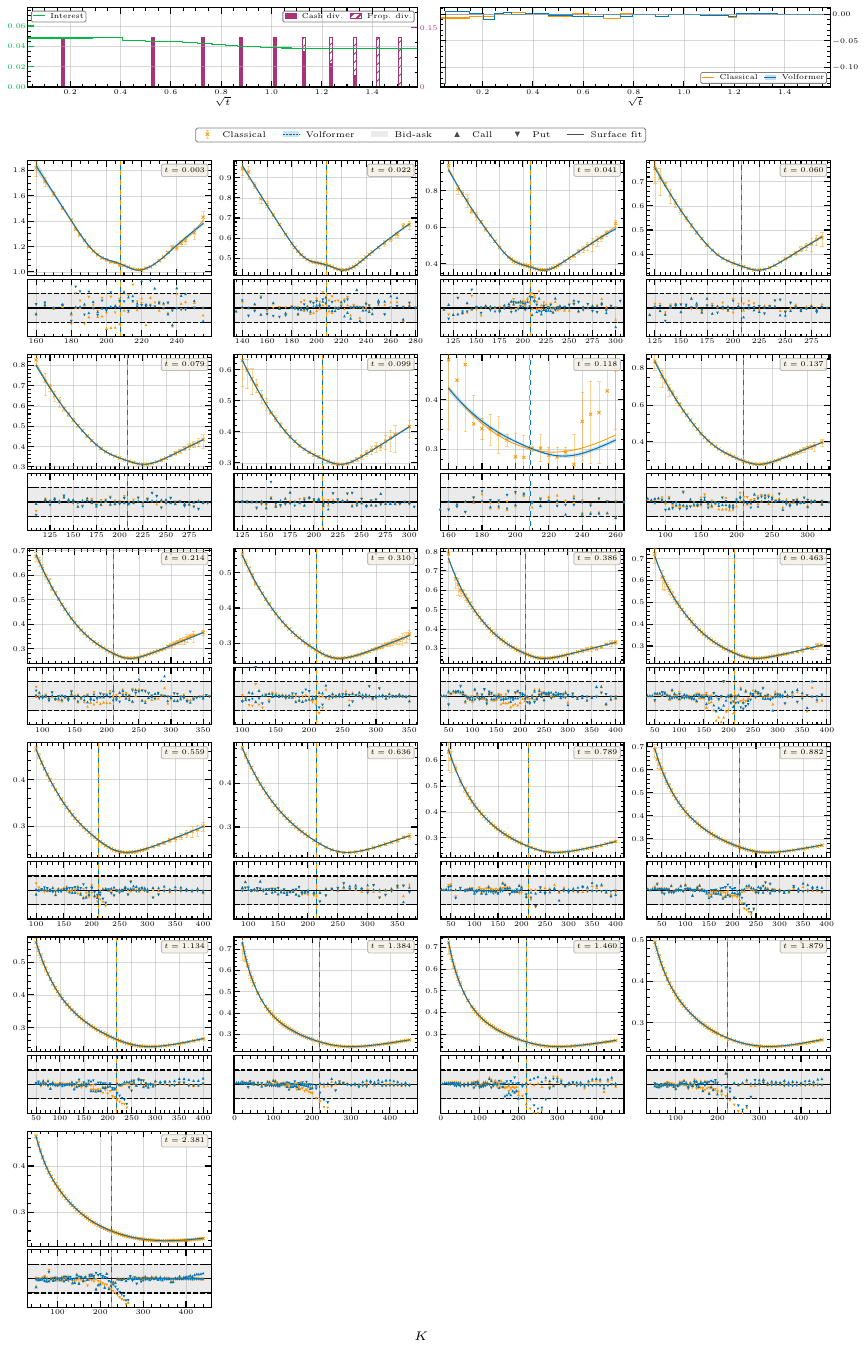}
    \caption{Earnings season: AAPL snapshot of 31 July 2025.}
    \label{fig:period-earnings-aapl}
\end{figure}

\begin{figure}[p]
    \centering
    \includegraphics[height=0.93\textheight]{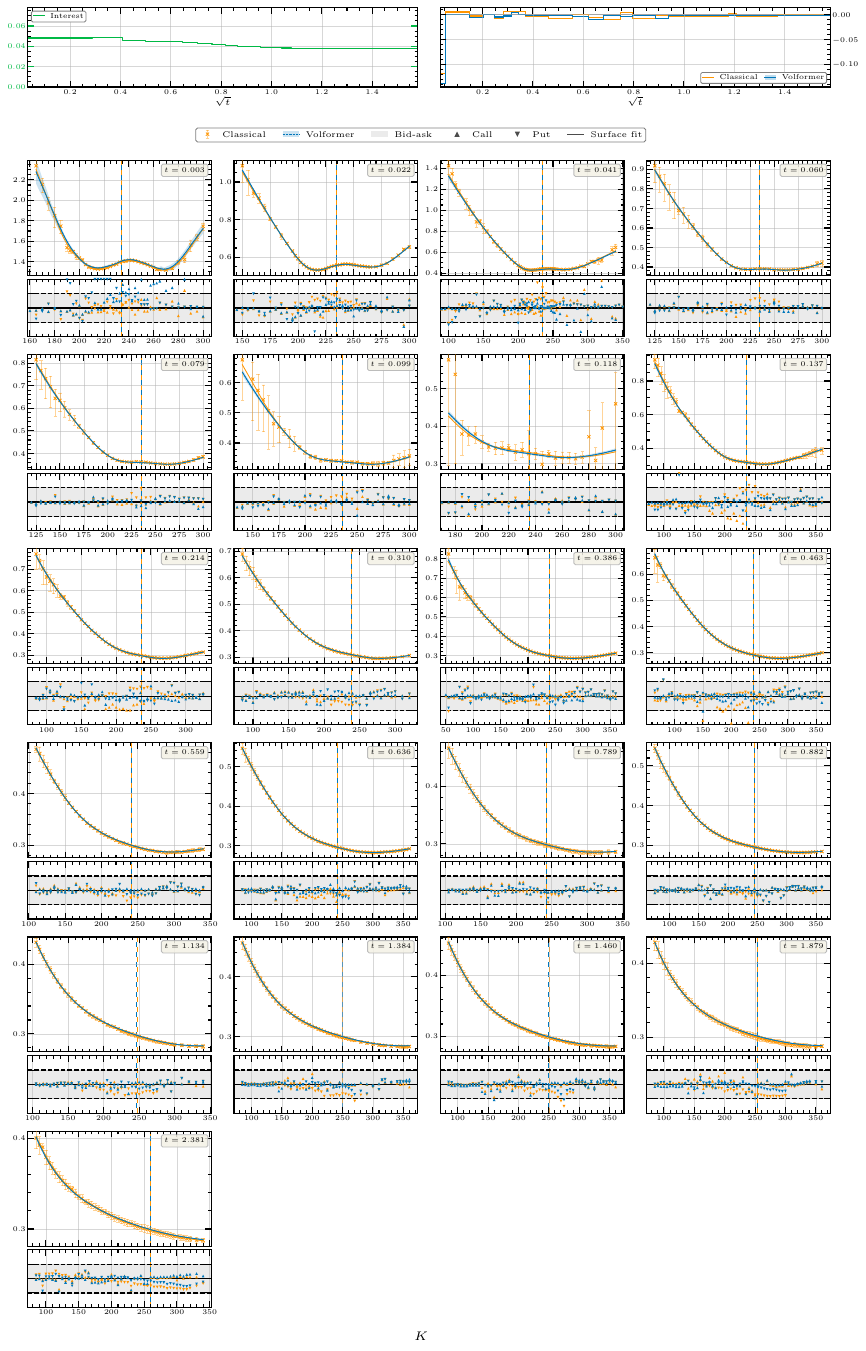}
    \caption{Earnings season: AMZN snapshot of 31 July 2025.}
    \label{fig:period-earnings-amzn}
\end{figure}

\begin{figure}[p]
    \centering
    \includegraphics[height=0.93\textheight]{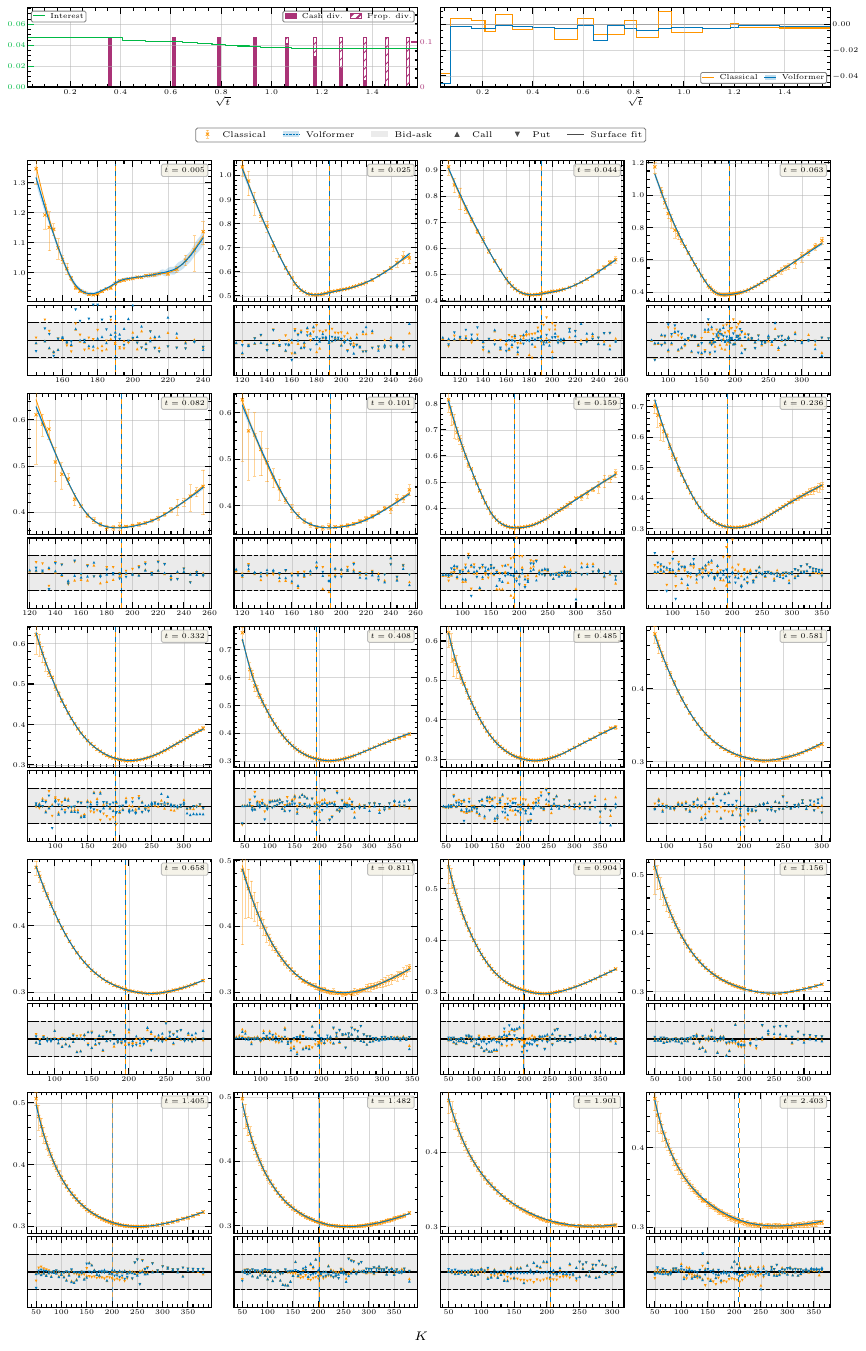}
    \caption{Earnings season: GOOGL snapshot of 23 July 2025.}
    \label{fig:period-earnings-googl}
\end{figure}

\begin{figure}[p]
    \centering
    \includegraphics[height=0.93\textheight]{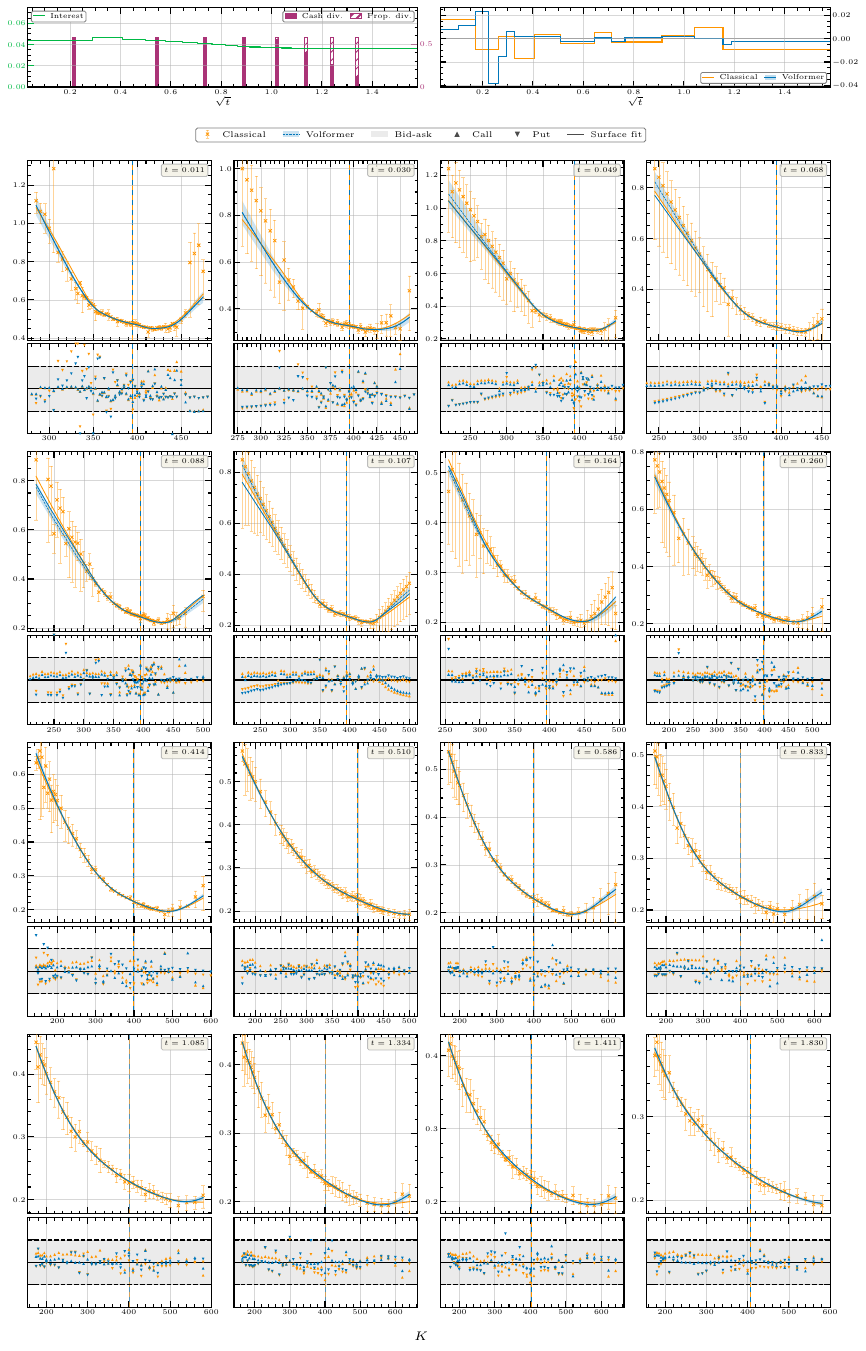}
    \caption{Earnings season: HD snapshot of 18 August 2025.}
    \label{fig:period-earnings-hd}
\end{figure}

\begin{figure}[p]
    \centering
    \includegraphics[height=0.93\textheight]{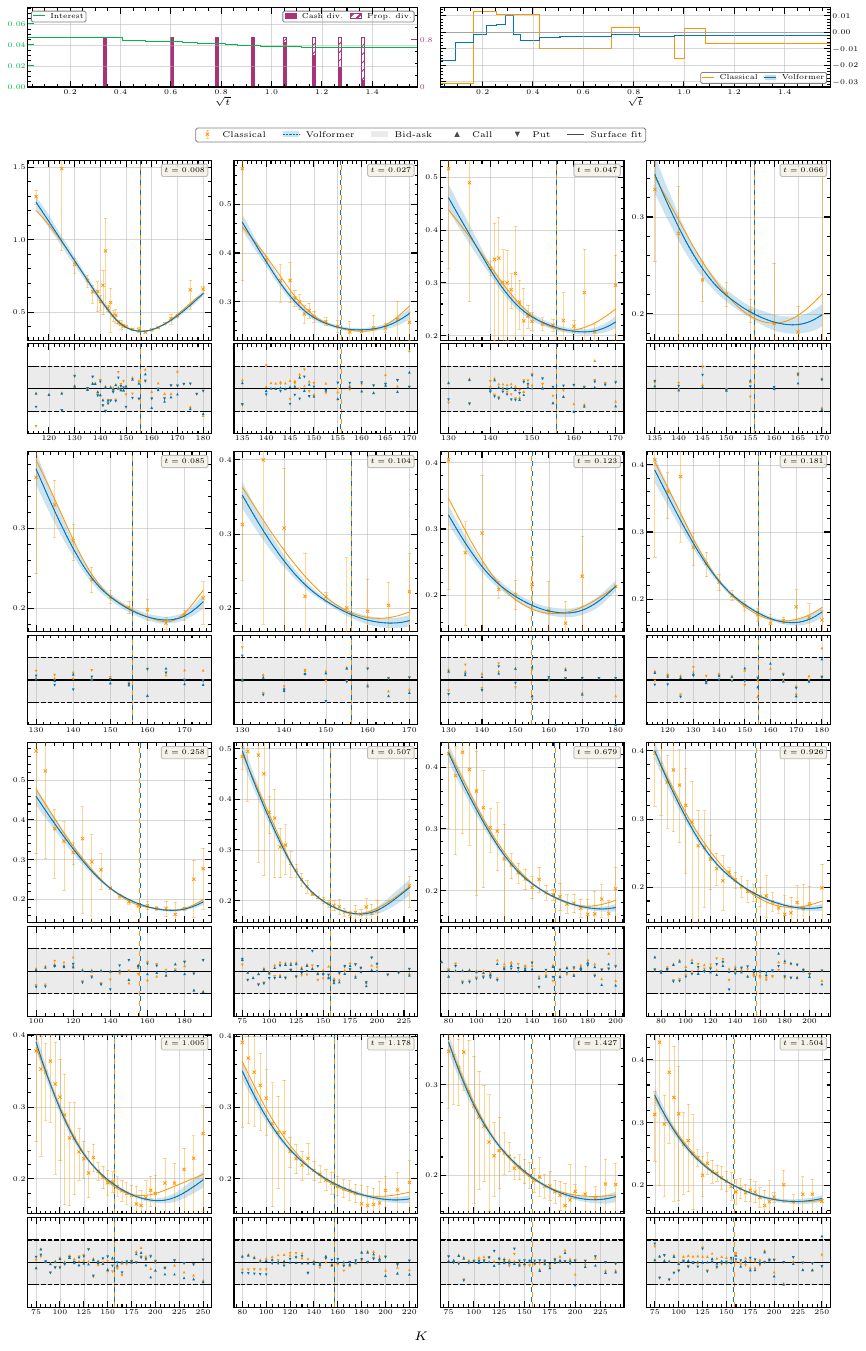}
    \caption{Earnings season: JNJ snapshot of 15 July 2025.}
    \label{fig:period-earnings-jnj}
\end{figure}

\begin{figure}[p]
    \centering
    \includegraphics[height=0.93\textheight]{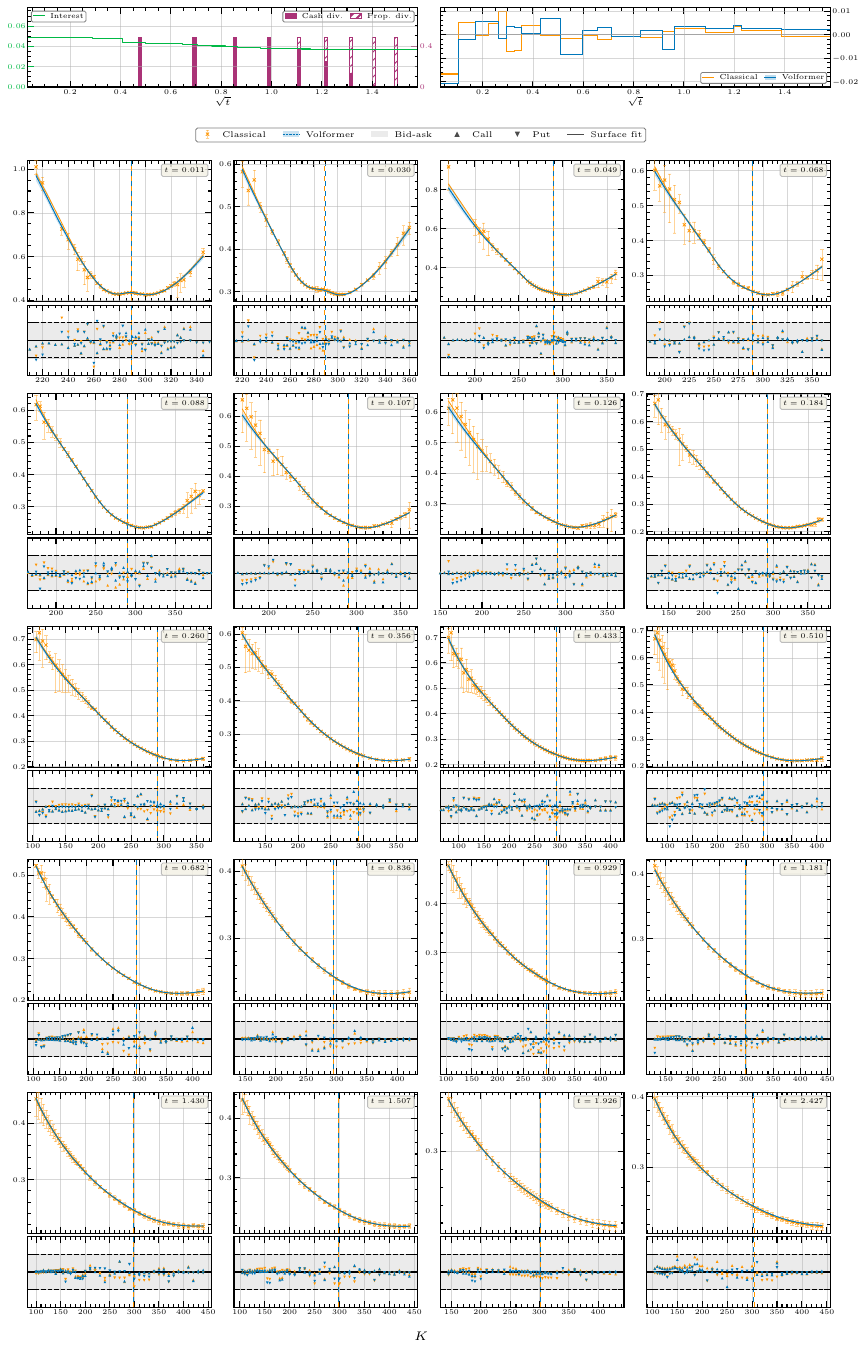}
    \caption{Earnings season: JPM snapshot of 14 July 2025.}
    \label{fig:period-earnings-jpm}
\end{figure}

\begin{figure}[p]
    \centering
    \includegraphics[height=0.93\textheight]{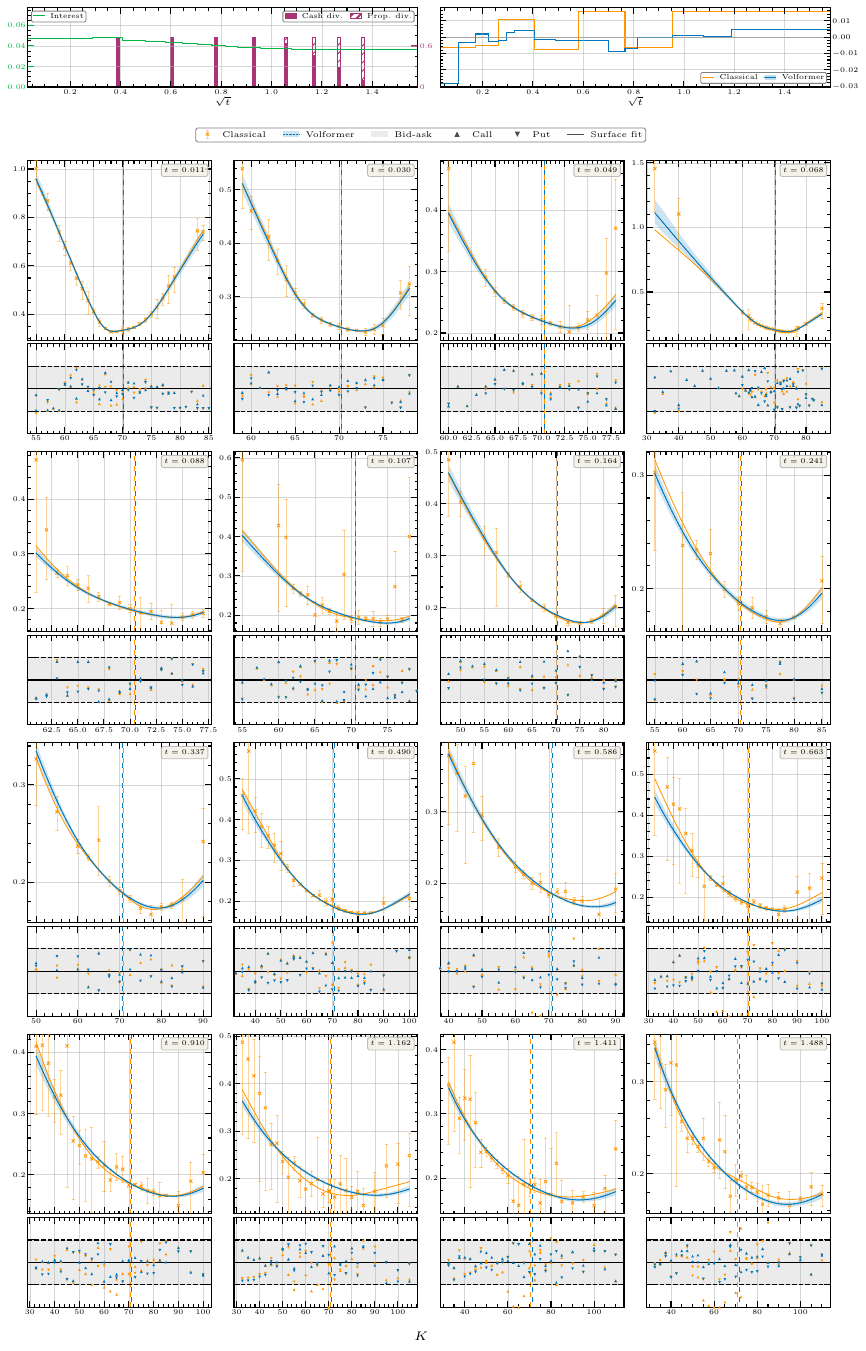}
    \caption{Earnings season: KO snapshot of 21 July 2025.}
    \label{fig:period-earnings-ko}
\end{figure}

\begin{figure}[p]
    \centering
    \includegraphics[height=0.93\textheight]{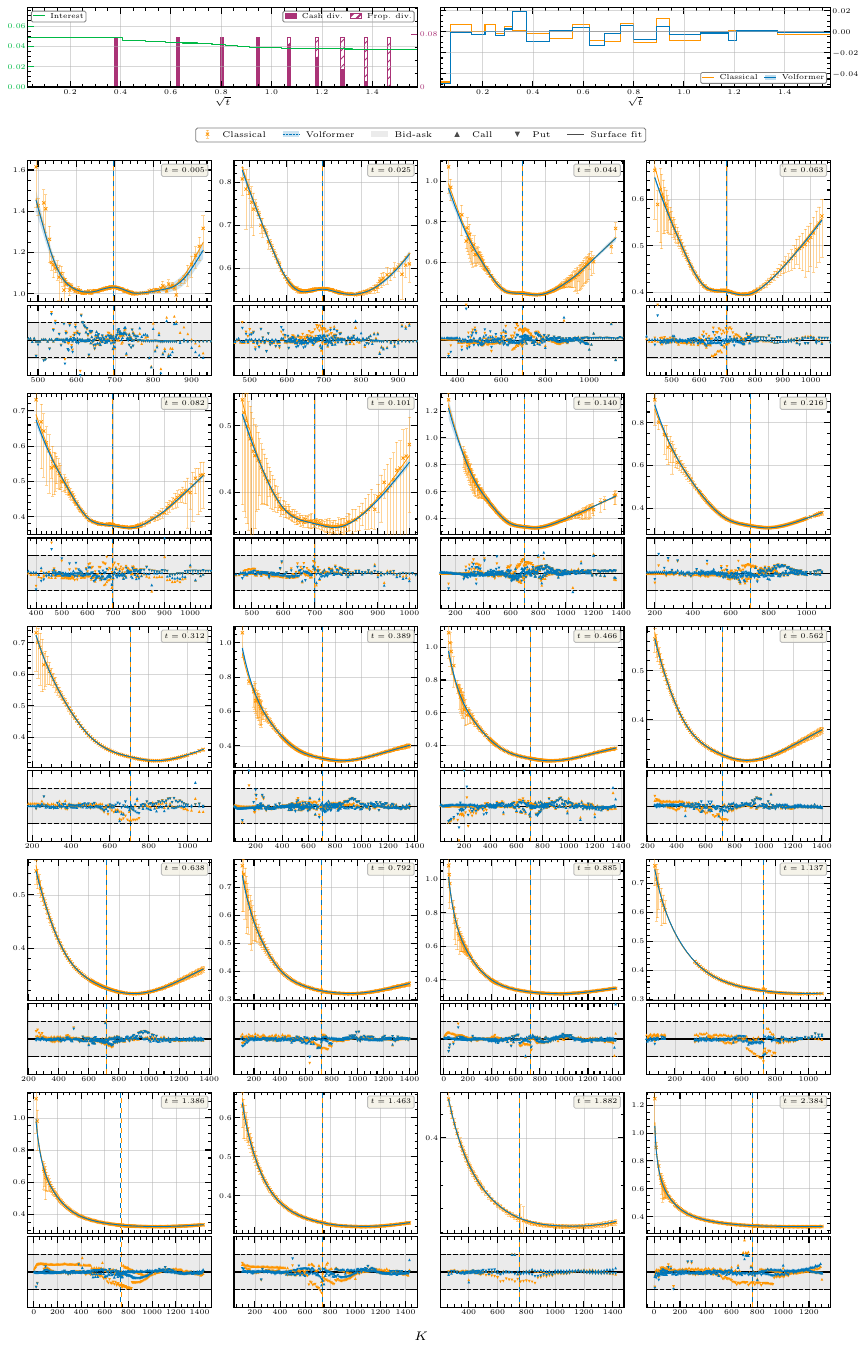}
    \caption{Earnings season: META snapshot of 30 July 2025.}
    \label{fig:period-earnings-meta}
\end{figure}

\begin{figure}[p]
    \centering
    \includegraphics[height=0.93\textheight]{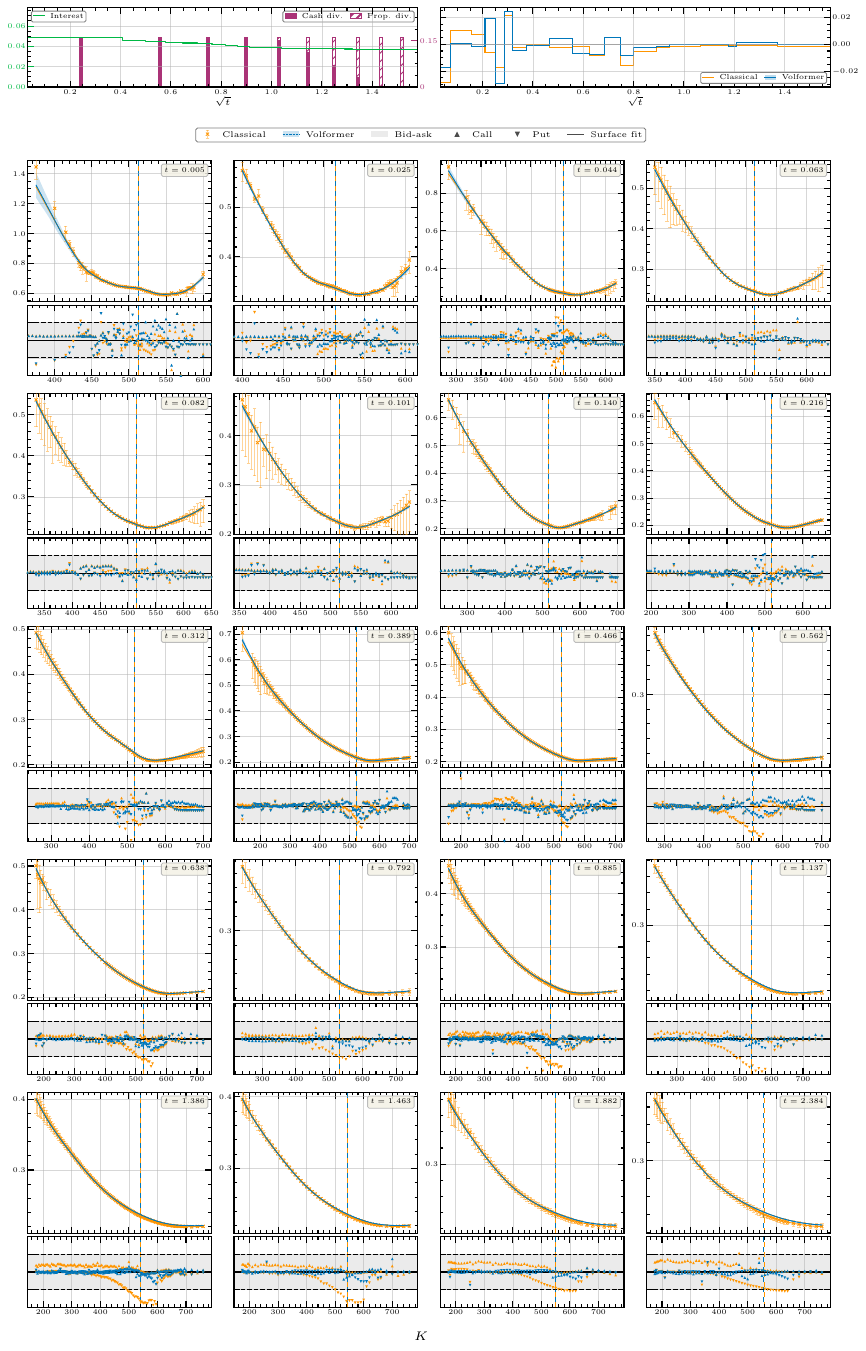}
    \caption{Earnings season: MSFT snapshot of 30 July 2025.}
    \label{fig:period-earnings-msft}
\end{figure}

\begin{figure}[p]
    \centering
    \includegraphics[height=0.93\textheight]{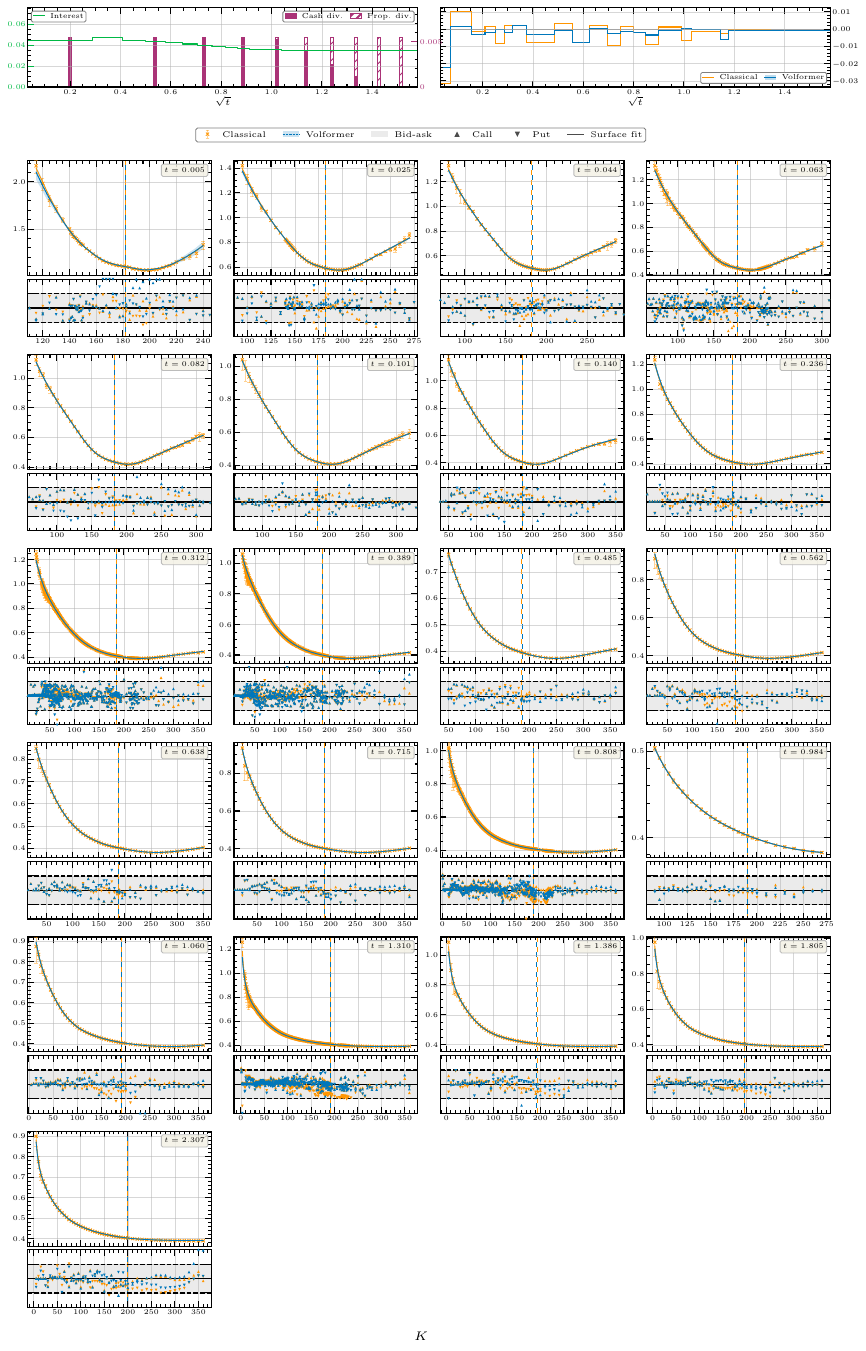}
    \caption{Earnings season: NVDA snapshot of 27 August 2025.}
    \label{fig:period-earnings-nvda}
\end{figure}

\begin{figure}[p]
    \centering
    \includegraphics[height=0.93\textheight]{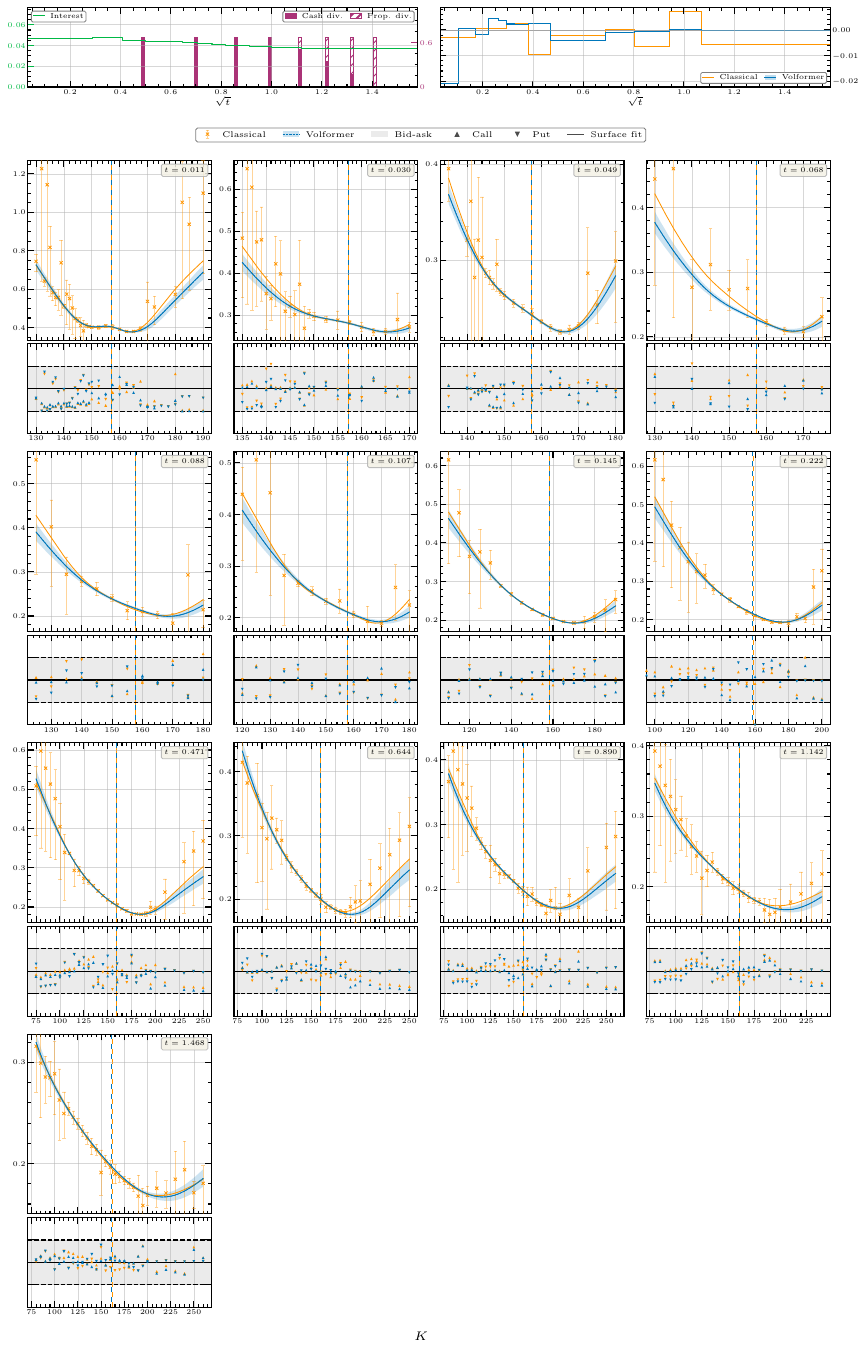}
    \caption{Earnings season: PG snapshot of 28 July 2025.}
    \label{fig:period-earnings-pg}
\end{figure}

\begin{figure}[p]
    \centering
    \includegraphics[height=0.93\textheight]{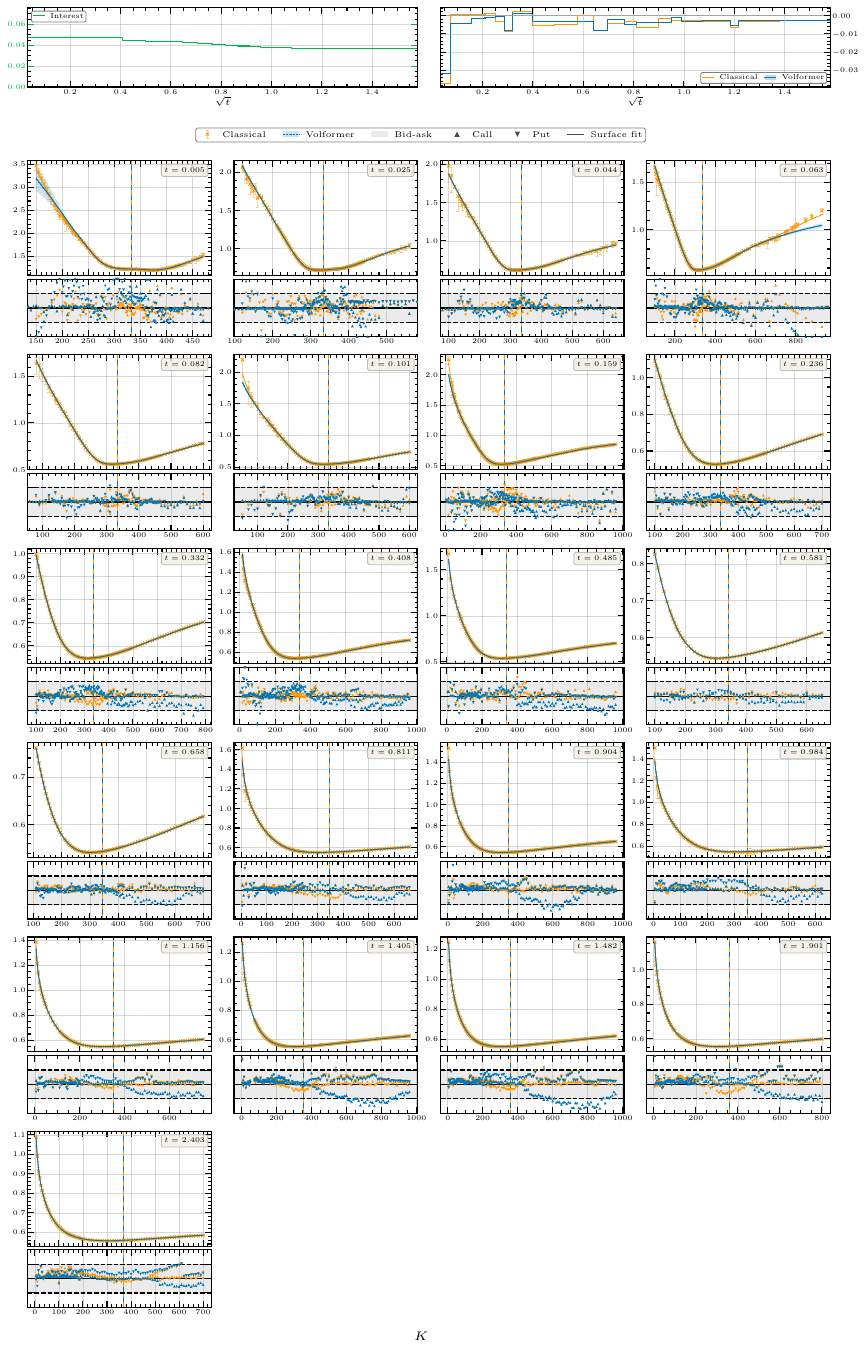}
    \caption{Earnings season: TSLA snapshot of 23 July 2025.}
    \label{fig:period-earnings-tsla}
\end{figure}

\begin{figure}[p]
    \centering
    \includegraphics[height=0.93\textheight]{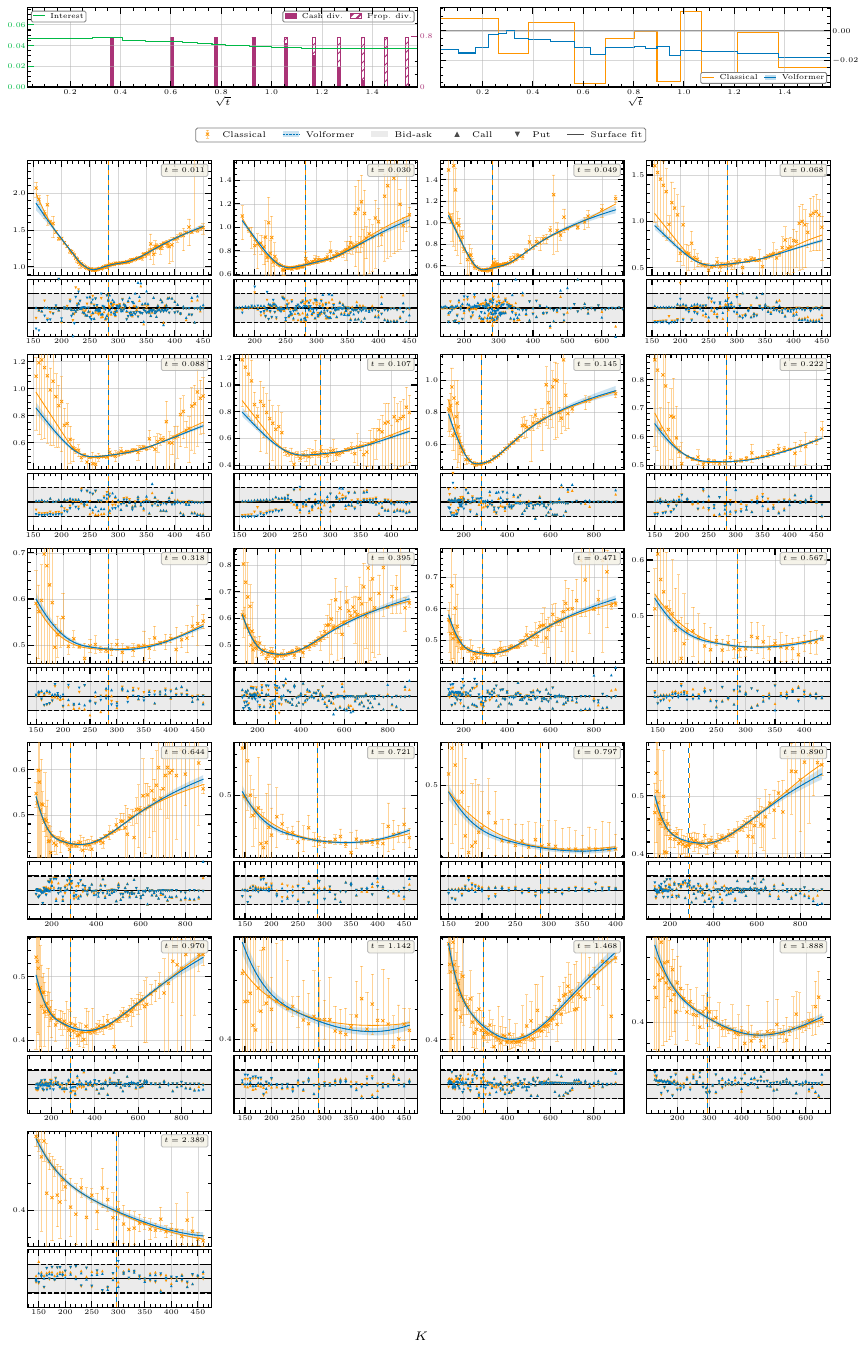}
    \caption{Earnings season: UNH snapshot of 28 July 2025.}
    \label{fig:period-earnings-unh}
\end{figure}

\begin{figure}[p]
    \centering
    \includegraphics[height=0.93\textheight]{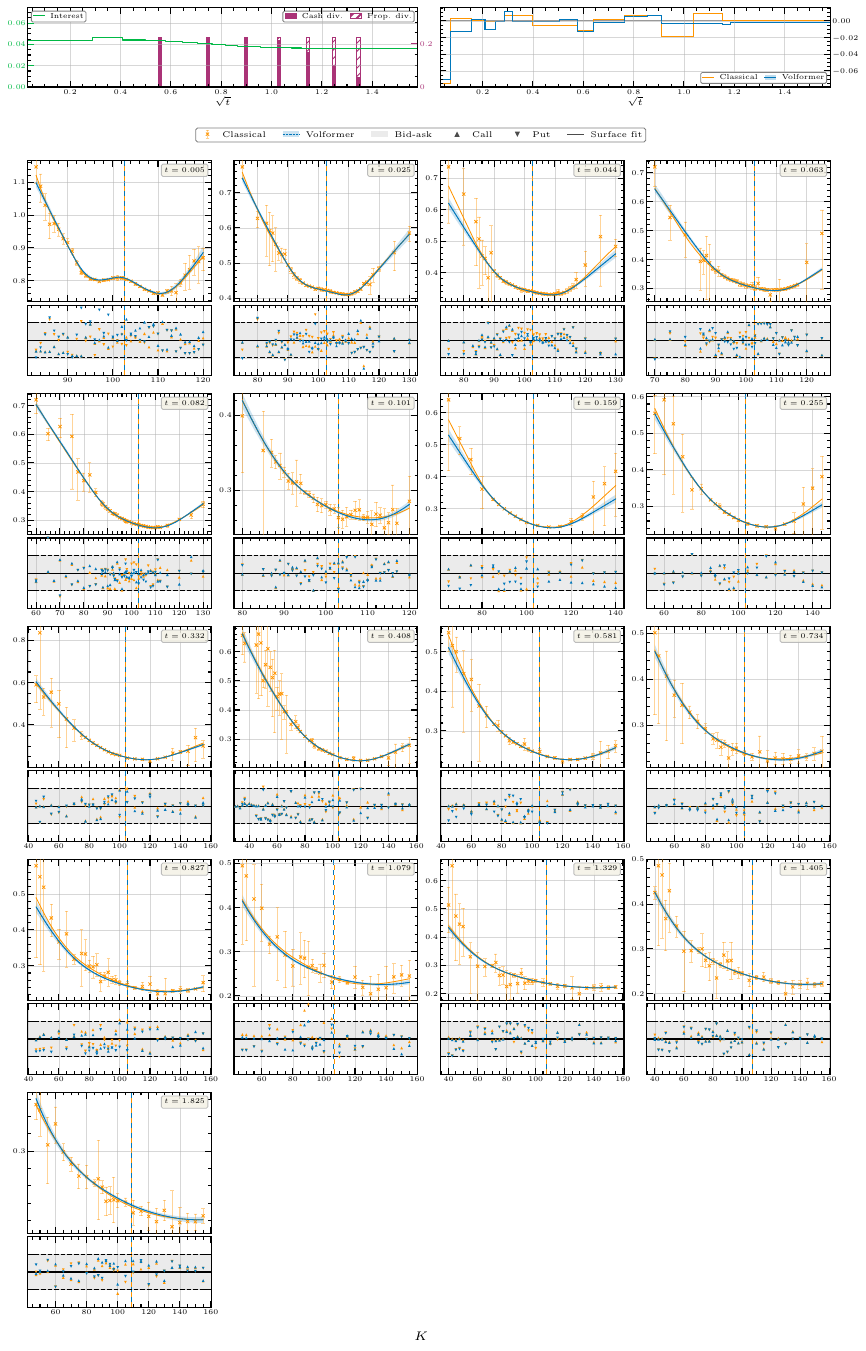}
    \caption{Earnings season: WMT snapshot of 20 August 2025.}
    \label{fig:period-earnings-wmt}
\end{figure}

\begin{figure}[p]
    \centering
    \includegraphics[height=0.93\textheight]{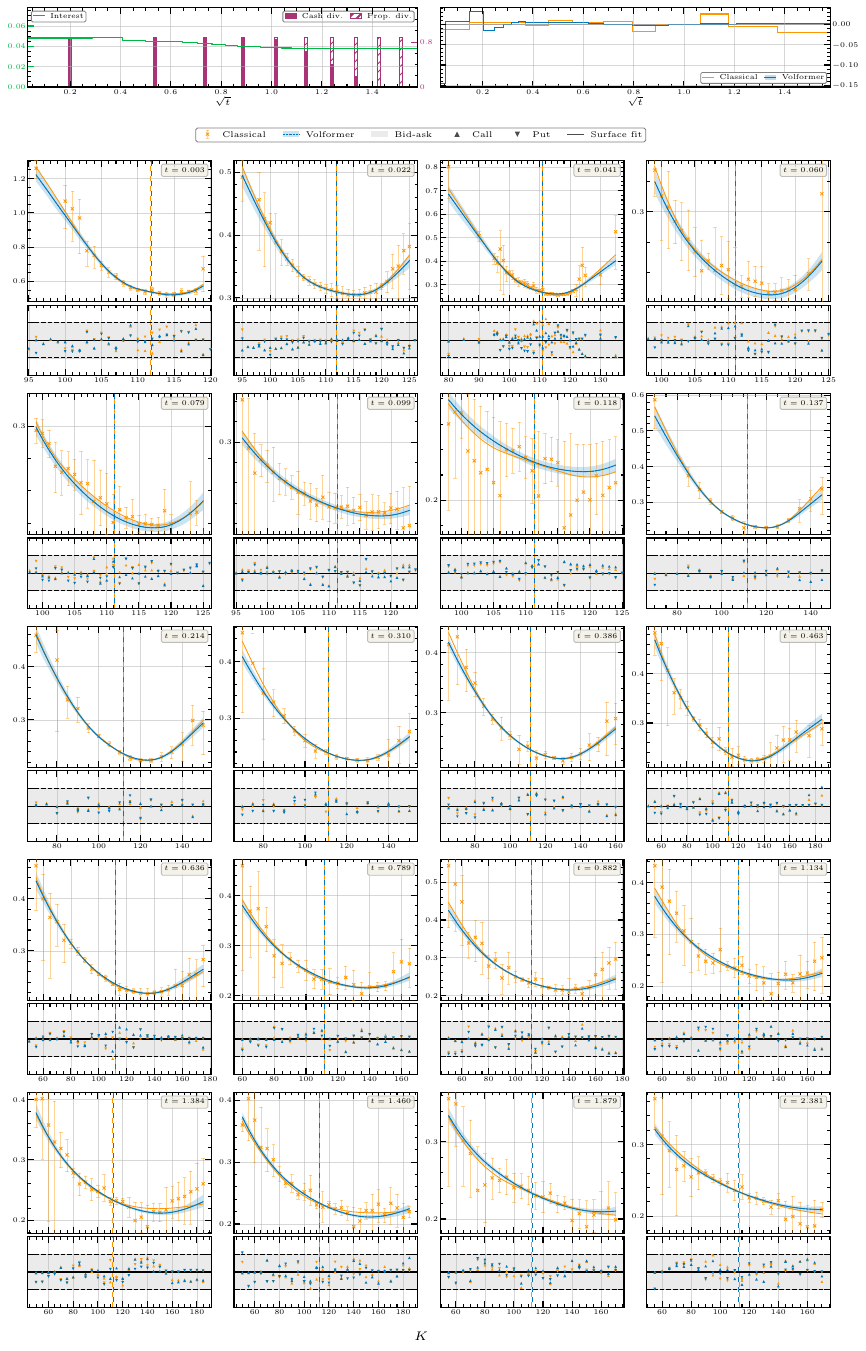}
    \caption{Earnings season: XOM snapshot of 31 July 2025.}
    \label{fig:period-earnings-xom}
\end{figure}

\begin{figure}[p]
    \centering
    \includegraphics[height=0.93\textheight]{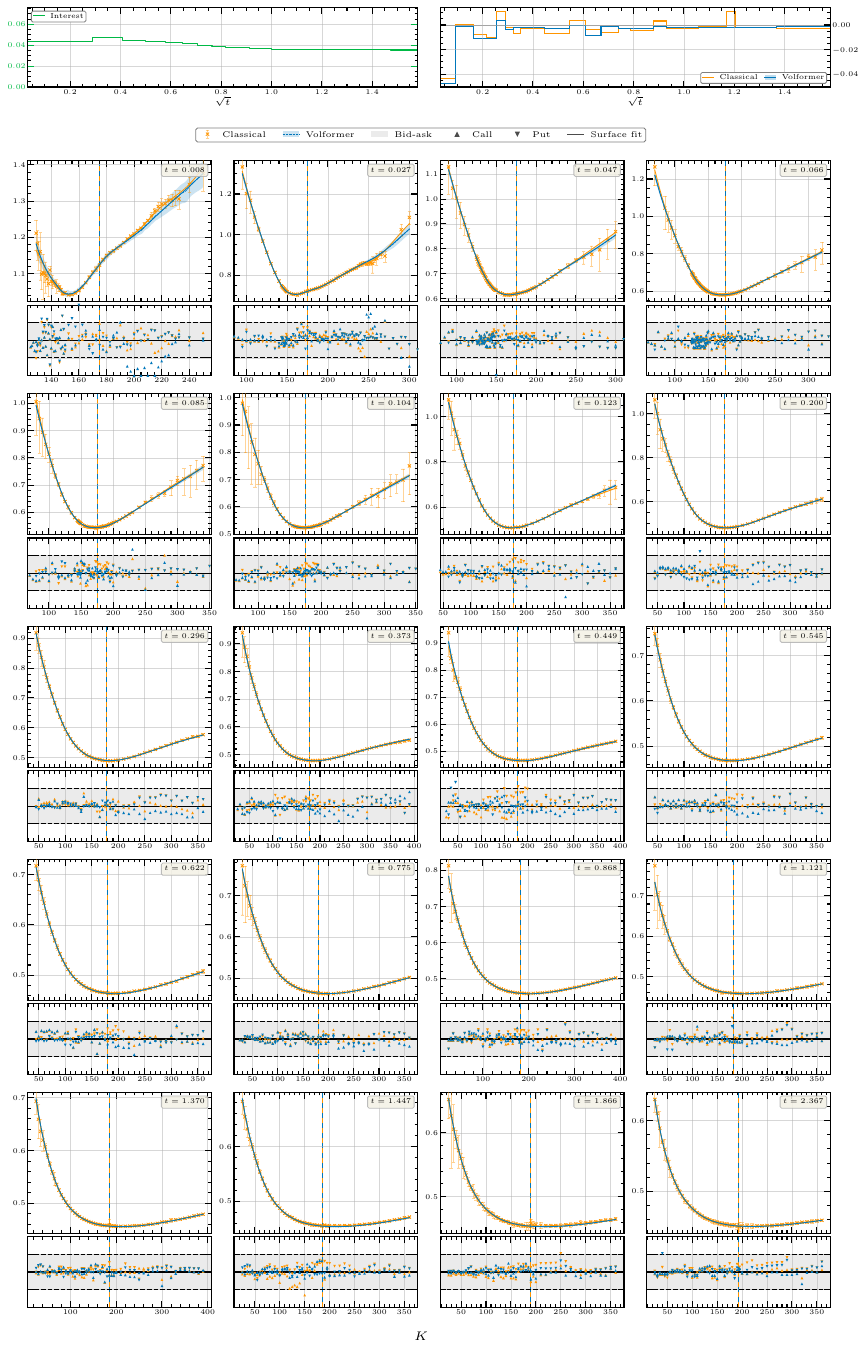}
    \caption{Earnings season: AMD snapshot of 5 August 2025.}
    \label{fig:period-earnings-amd}
\end{figure}

\begin{figure}[p]
    \centering
    \includegraphics[height=0.93\textheight]{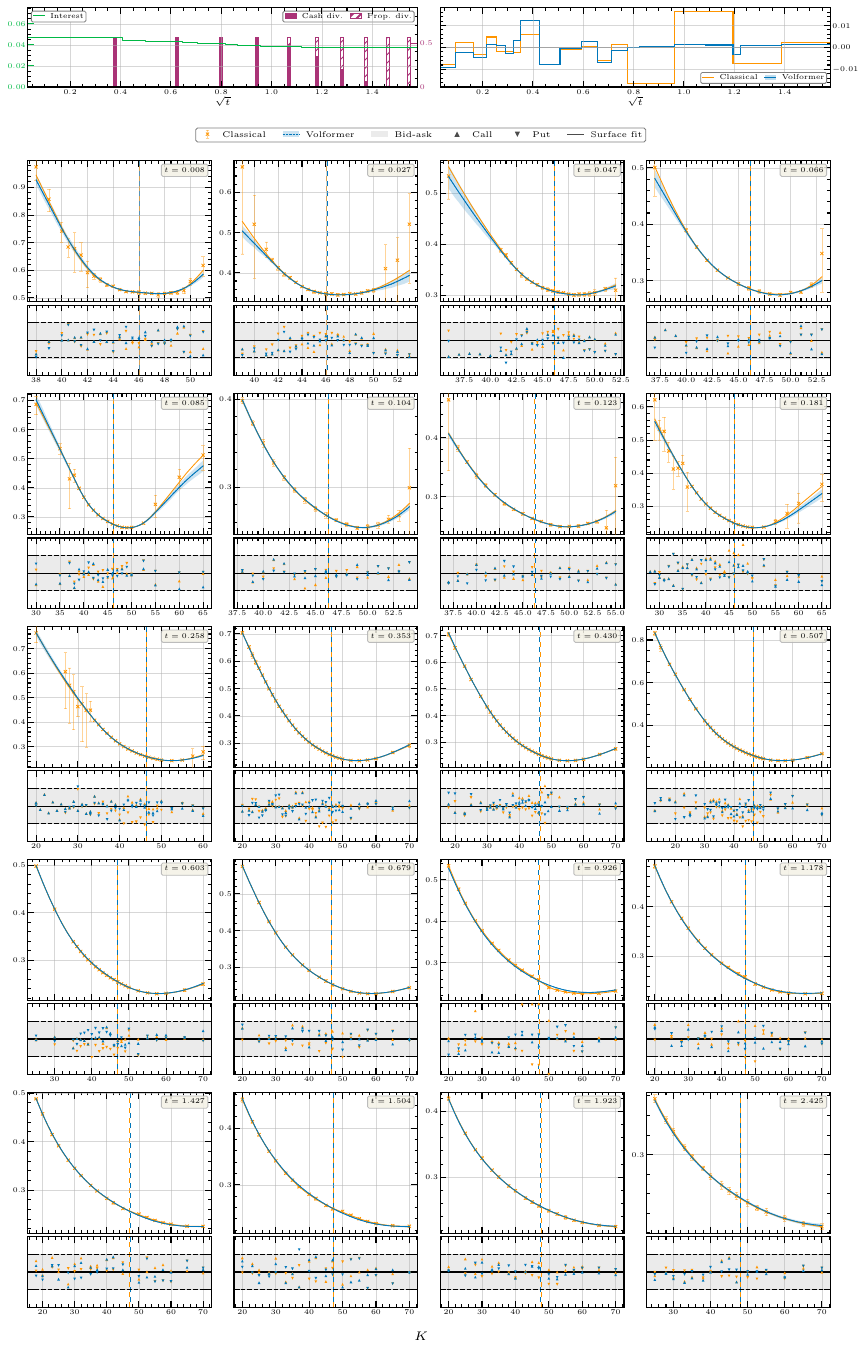}
    \caption{Earnings season: BAC snapshot of 15 July 2025.}
    \label{fig:period-earnings-bac}
\end{figure}

\begin{figure}[p]
    \centering
    \includegraphics[height=0.93\textheight]{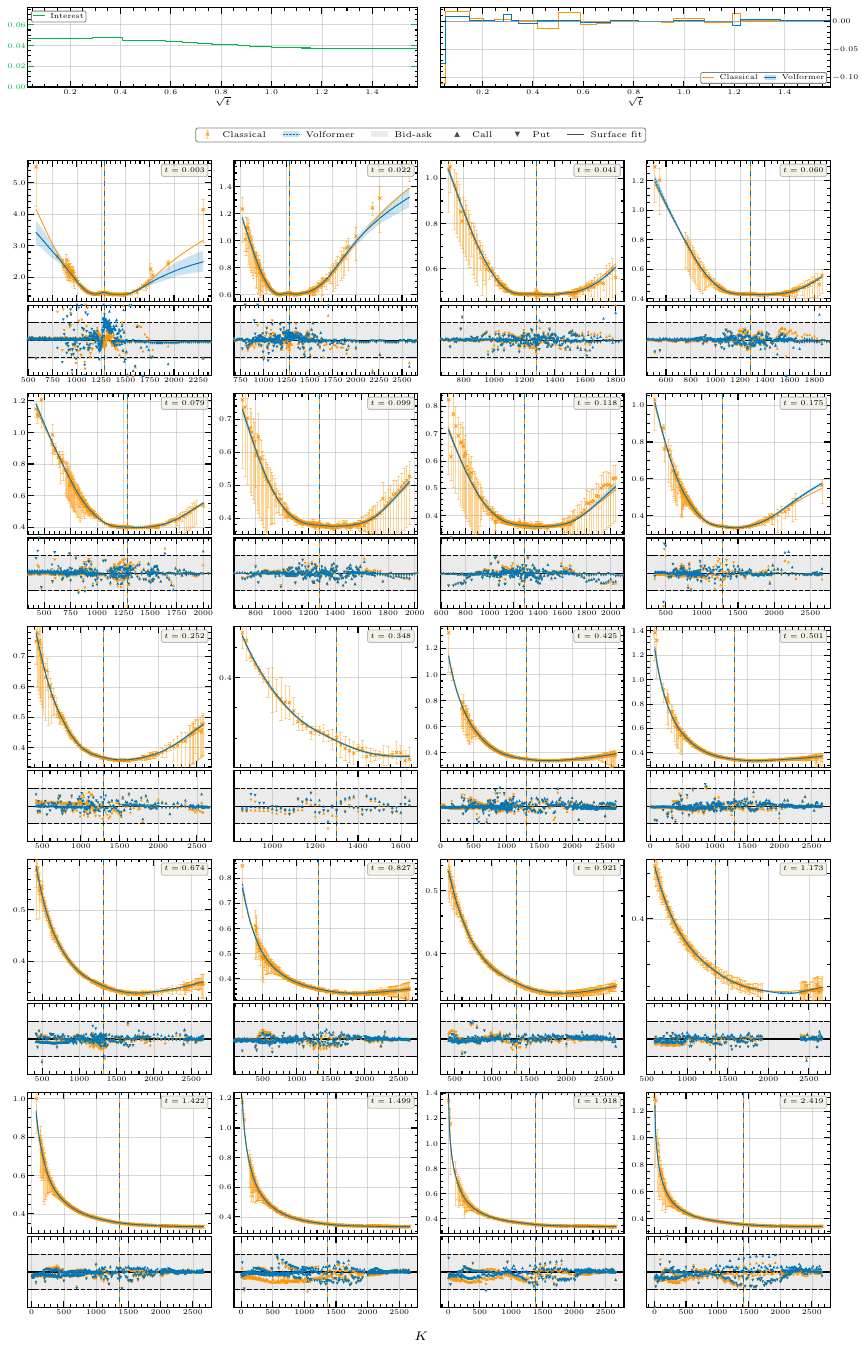}
    \caption{Earnings season: NFLX snapshot of 17 July 2025.}
    \label{fig:period-earnings-nflx}
\end{figure}

\begin{figure}[p]
    \centering
    \includegraphics[height=0.93\textheight]{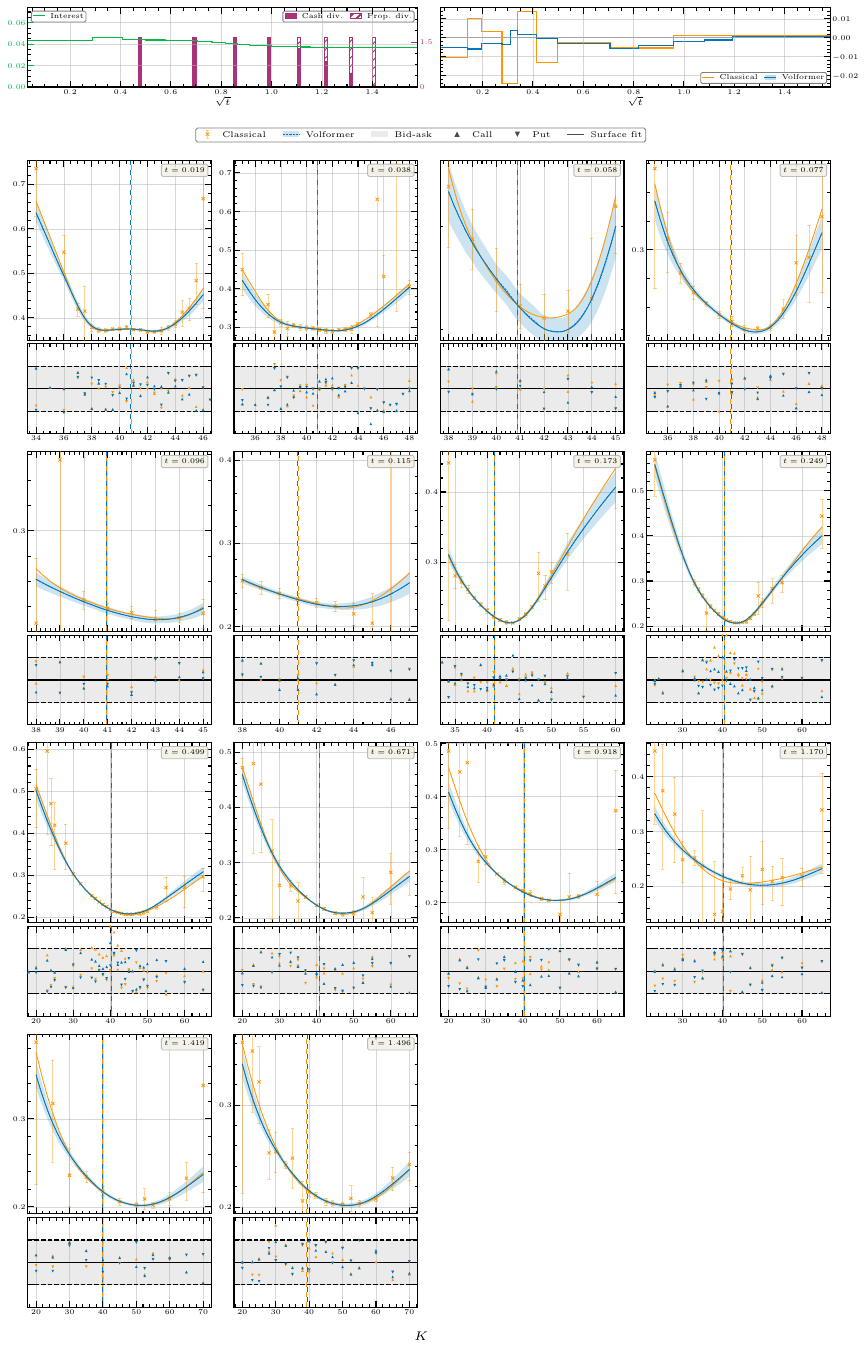}
    \caption{Earnings season: VZ snapshot of 18 July 2025.}
    \label{fig:period-earnings-vz}
\end{figure}

\clearpage

\subsection{Calm Market}
\label{sec:market-period-calm}

The calm period is the snapshot of 9 June 2025 of every underlying, the day of the lowest median 30-day at-the-money implied volatility of the fifteen prior underlyings between the tariff shock and the earnings season, with no company reporting results nearby.
\zcref{tab:period-calm-inside} reports the repricing, and \zcref[range]{fig:period-calm-aapl,fig:period-calm-vz} show the snapshots.

\begin{table}[!ht]
    \caption{%
        Inside share as in \zcref{tab:market-inside}, over the snapshots of the calm period of the prior and non-prior underlyings.
    }
    \label{tab:period-calm-inside}
    \centering
    \small
    \begin{tabular}{@{}llllrrrr@{}}
\toprule
 &  &  &  & \multicolumn{4}{c}{Inside share (\%) by $|k|/\sqrt{t}$ (Classical / Volformer)} \\
\cmidrule(lr){5-8}
Side & Tickers & Type & Expiry & $[0,0.1)$ & $[0.1,0.25)$ & $[0.25,0.75)$ & $[0.75,\infty)$ \\
\midrule
\multirow[t]{16}{*}{OTM} & \multirow[t]{8}{*}{Prior} & \multirow[t]{4}{*}{Call} & $<$1m &  97.7/ 97.7 &  95.9/ 99.6 &  95.8/ 97.6 &  89.6/ 93.6 \\
 &  &  & 1--3m & 100.0/ 99.2 &  99.5/ 99.5 &  98.5/ 99.0 &  99.2/ 98.9 \\
 &  &  & 3m--1y & 100.0/ 99.3 & 100.0/ 99.5 &  99.9/ 99.2 & 100.0/ 98.7 \\
 &  &  & $>$1y & 100.0/100.0 & 100.0/100.0 &  99.8/ 99.0 & 100.0/ 96.7 \\
 &  & \multirow[t]{4}{*}{Put} & $<$1m &  98.9/100.0 &  99.3/ 99.1 &  99.5/ 99.0 &  94.3/ 94.7 \\
 &  &  & 1--3m &  91.2/\textbf{100.0} &  98.9/100.0 &  99.4/ 99.6 &  98.7/ 98.9 \\
 &  &  & 3m--1y &  84.3/ \textbf{98.6} &  95.1/ \textbf{99.8} &  99.9/ 99.8 &  \textbf{99.8}/ 98.7 \\
 &  &  & $>$1y &  73.2/ \textbf{99.3} &  93.1/\textbf{100.0} & 100.0/ 99.7 &  99.7/ 99.5 \\
\addlinespace[\aboverulesep]\cdashline{2-8}[0.4pt/1.2pt]\addlinespace[\belowrulesep]
 & \multirow[t]{8}{*}{Non-prior} & \multirow[t]{4}{*}{Call} & $<$1m & 100.0/100.0 & 100.0/100.0 &  95.3/ 96.4 &  83.9/ 95.0 \\
 &  &  & 1--3m & 100.0/100.0 &  87.5/100.0 &  97.5/100.0 &  97.6/ 97.2 \\
 &  &  & 3m--1y &  95.9/100.0 &  98.6/ 98.6 & 100.0/100.0 & 100.0/ 99.2 \\
 &  &  & $>$1y &  96.9/ 96.9 & 100.0/100.0 & 100.0/ 99.5 & 100.0/ 89.5 \\
 &  & \multirow[t]{4}{*}{Put} & $<$1m & 100.0/100.0 & 100.0/100.0 &  98.6/ 98.6 &  97.4/ 98.4 \\
 &  &  & 1--3m &  90.3/100.0 & 100.0/100.0 &  99.0/100.0 &  99.3/ 99.5 \\
 &  &  & 3m--1y &  91.2/100.0 &  90.5/100.0 &  98.1/ 99.4 &  99.5/ 99.4 \\
 &  &  & $>$1y &  96.4/100.0 & 100.0/100.0 & 100.0/100.0 &  99.8/ 99.7 \\
\midrule
\multirow[t]{16}{*}{ITM} & \multirow[t]{8}{*}{Prior} & \multirow[t]{4}{*}{Call} & $<$1m &  94.6/ 97.8 &  92.6/ 99.0 &  98.1/100.0 &  99.9/100.0 \\
 &  &  & 1--3m &  96.2/100.0 &  97.1/100.0 &  99.1/100.0 & 100.0/100.0 \\
 &  &  & 3m--1y &  97.2/ 98.9 &  99.4/100.0 &  98.2/100.0 &  99.5/100.0 \\
 &  &  & $>$1y &  95.8/100.0 &  98.1/ 99.7 &  99.1/100.0 &  99.4/ 99.5 \\
 &  & \multirow[t]{4}{*}{Put} & $<$1m &  97.3/100.0 &  98.7/100.0 &  98.9/100.0 &  99.9/100.0 \\
 &  &  & 1--3m &  90.8/ \textbf{99.5} &  95.6/ \textbf{98.9} & 100.0/100.0 & 100.0/100.0 \\
 &  &  & 3m--1y &  76.6/ \textbf{96.1} &  92.3/ \textbf{98.3} &  99.9/100.0 & 100.0/100.0 \\
 &  &  & $>$1y &  68.7/ \textbf{92.3} &  87.1/ 92.8 &  99.6/ 99.6 & 100.0/100.0 \\
\addlinespace[\aboverulesep]\cdashline{2-8}[0.4pt/1.2pt]\addlinespace[\belowrulesep]
 & \multirow[t]{8}{*}{Non-prior} & \multirow[t]{4}{*}{Call} & $<$1m & 100.0/100.0 & 100.0/100.0 & 100.0/100.0 & 100.0/100.0 \\
 &  &  & 1--3m &  95.0/100.0 &  91.9/100.0 &  98.5/100.0 & 100.0/100.0 \\
 &  &  & 3m--1y &  96.0/ 97.5 &  96.5/100.0 &  98.8/ 98.8 & 100.0/100.0 \\
 &  &  & $>$1y &  89.3/ 96.4 &  90.6/ 96.9 &  98.5/100.0 & 100.0/100.0 \\
 &  & \multirow[t]{4}{*}{Put} & $<$1m & 100.0/100.0 & 100.0/100.0 & 100.0/100.0 & 100.0/100.0 \\
 &  &  & 1--3m &  86.7/100.0 &  97.5/100.0 & 100.0/100.0 & 100.0/100.0 \\
 &  &  & 3m--1y &  98.4/100.0 & 100.0/100.0 &  98.4/ 98.4 & 100.0/100.0 \\
 &  &  & $>$1y &  91.5/100.0 &  95.8/100.0 & 100.0/100.0 & 100.0/100.0 \\
\bottomrule
\end{tabular}

\end{table}

\begin{figure}[p]
    \centering
    \includegraphics[height=0.93\textheight]{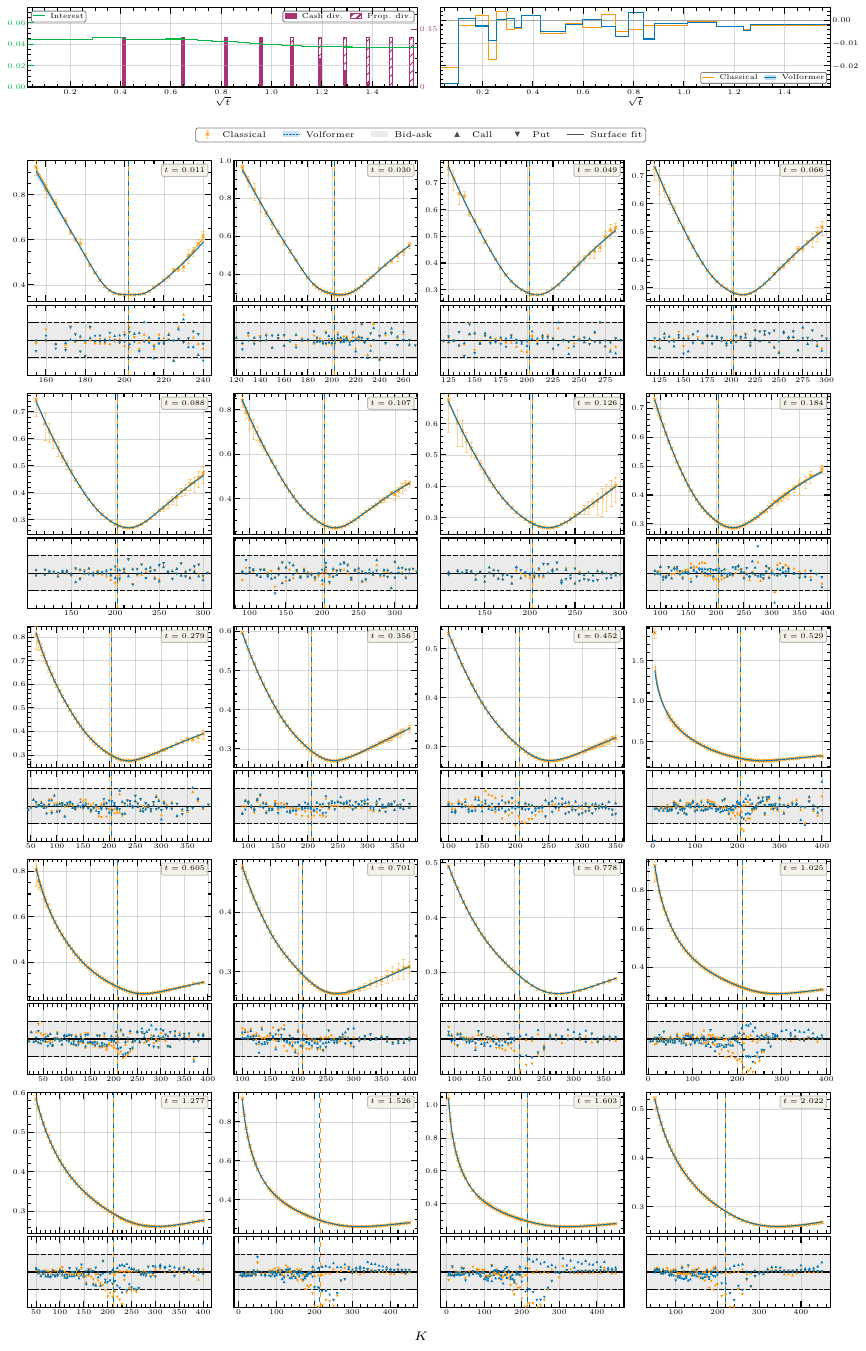}
    \caption{Calm market: AAPL snapshot of 9 June 2025.}
    \label{fig:period-calm-aapl}
\end{figure}

\begin{figure}[p]
    \centering
    \includegraphics[height=0.93\textheight]{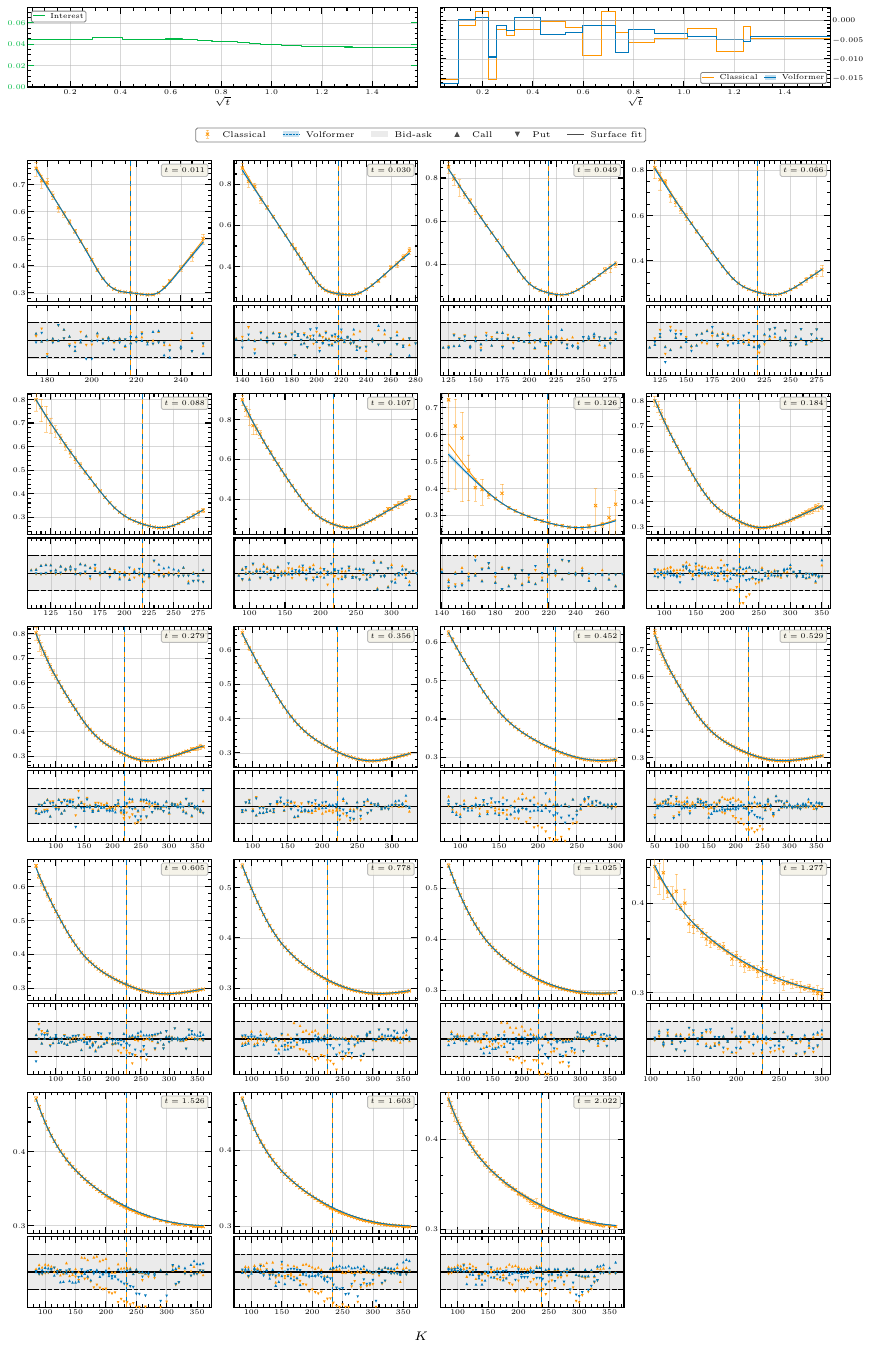}
    \caption{Calm market: AMZN snapshot of 9 June 2025.}
    \label{fig:period-calm-amzn}
\end{figure}

\begin{figure}[p]
    \centering
    \includegraphics[height=0.93\textheight]{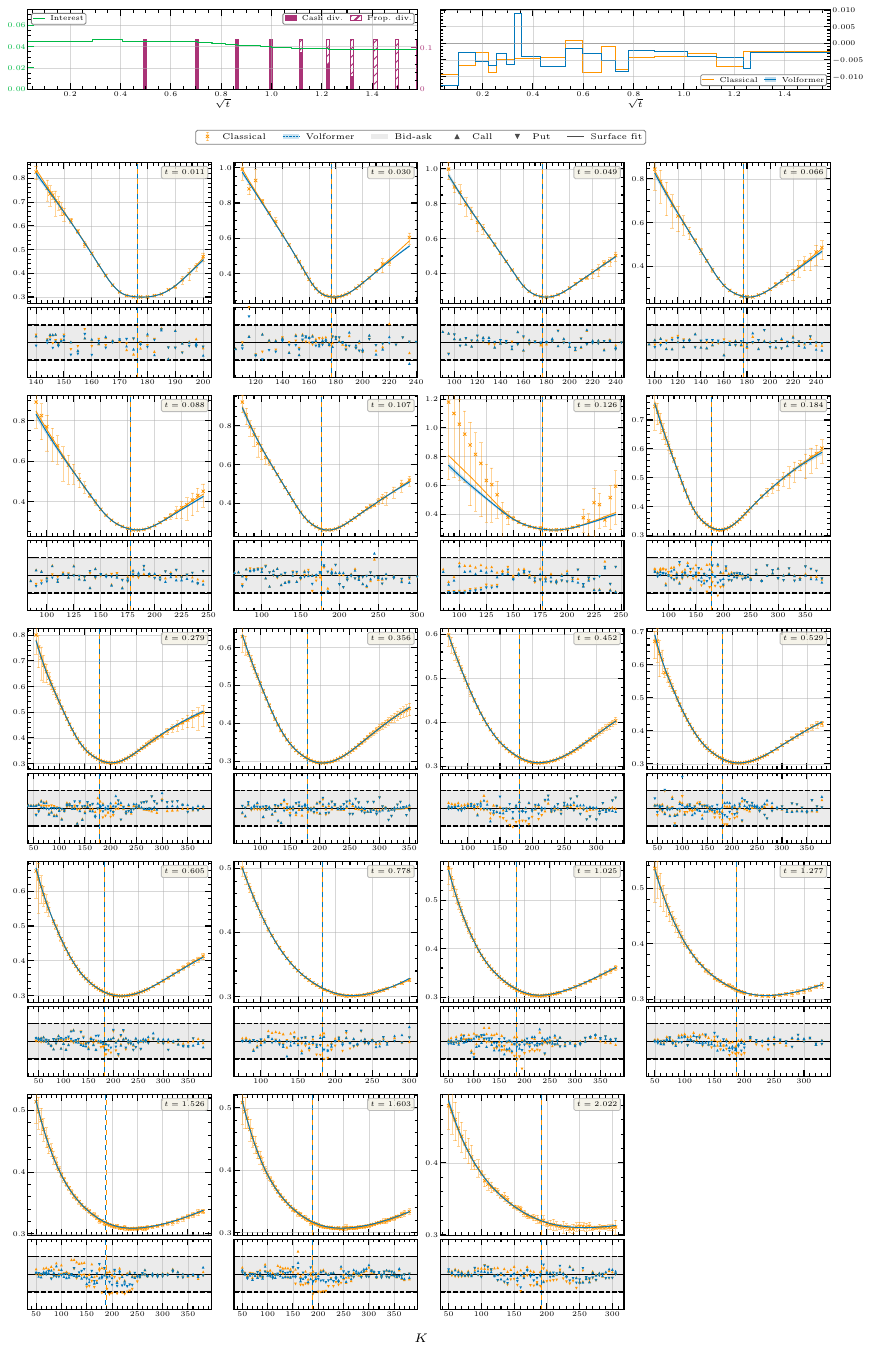}
    \caption{Calm market: GOOGL snapshot of 9 June 2025.}
    \label{fig:period-calm-googl}
\end{figure}

\begin{figure}[p]
    \centering
    \includegraphics[height=0.93\textheight]{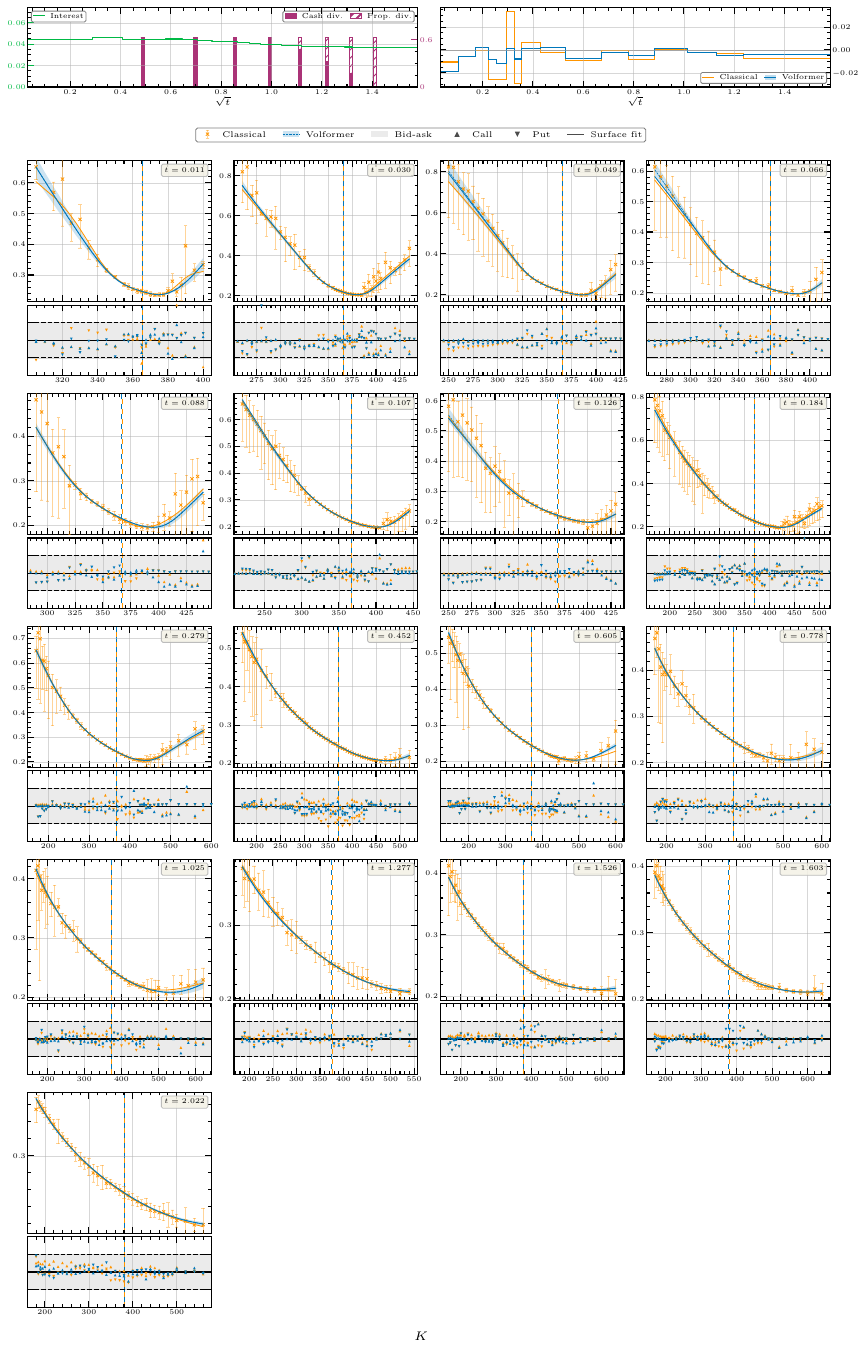}
    \caption{Calm market: HD snapshot of 9 June 2025.}
    \label{fig:period-calm-hd}
\end{figure}

\begin{figure}[p]
    \centering
    \includegraphics[height=0.93\textheight]{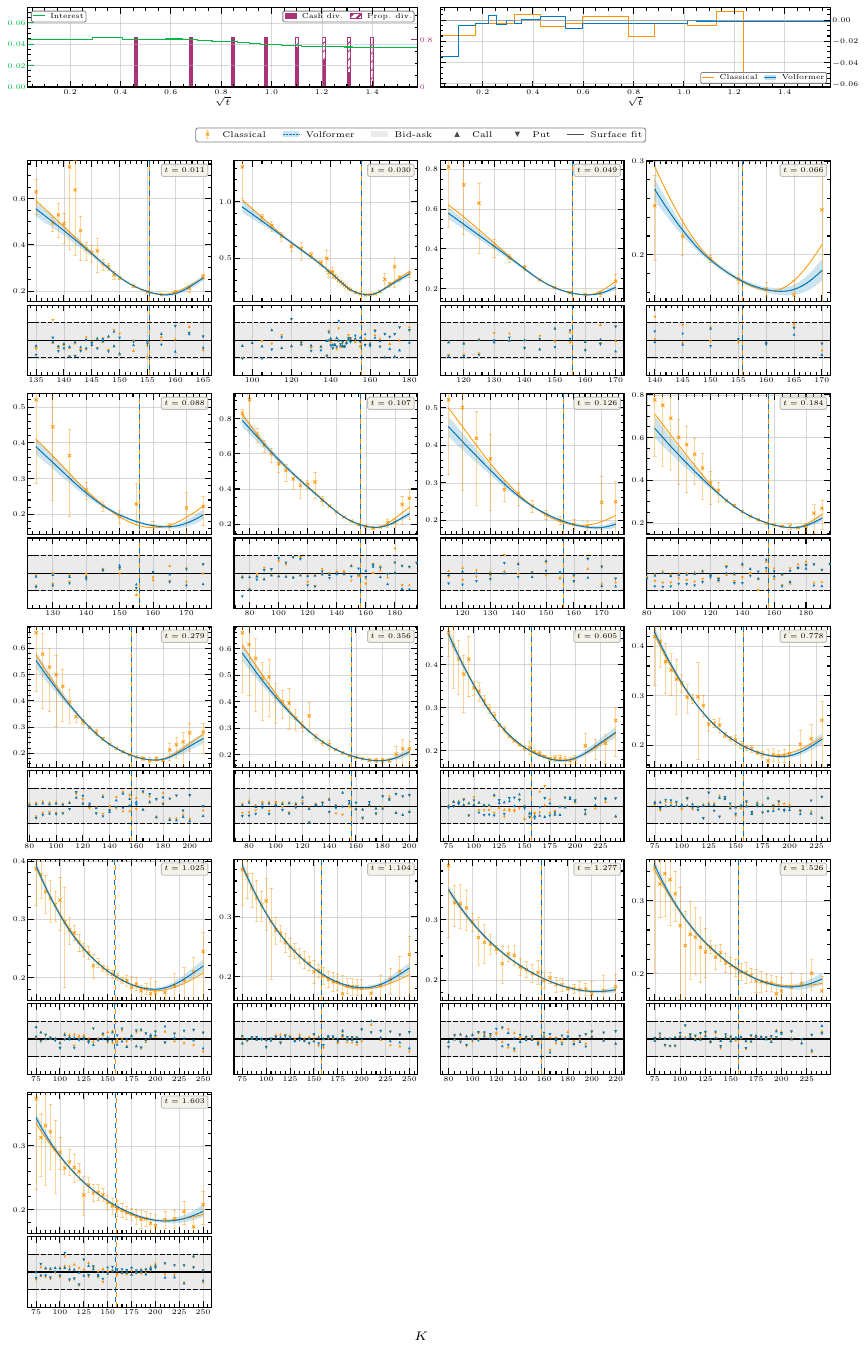}
    \caption{Calm market: JNJ snapshot of 9 June 2025.}
    \label{fig:period-calm-jnj}
\end{figure}

\begin{figure}[p]
    \centering
    \includegraphics[height=0.93\textheight]{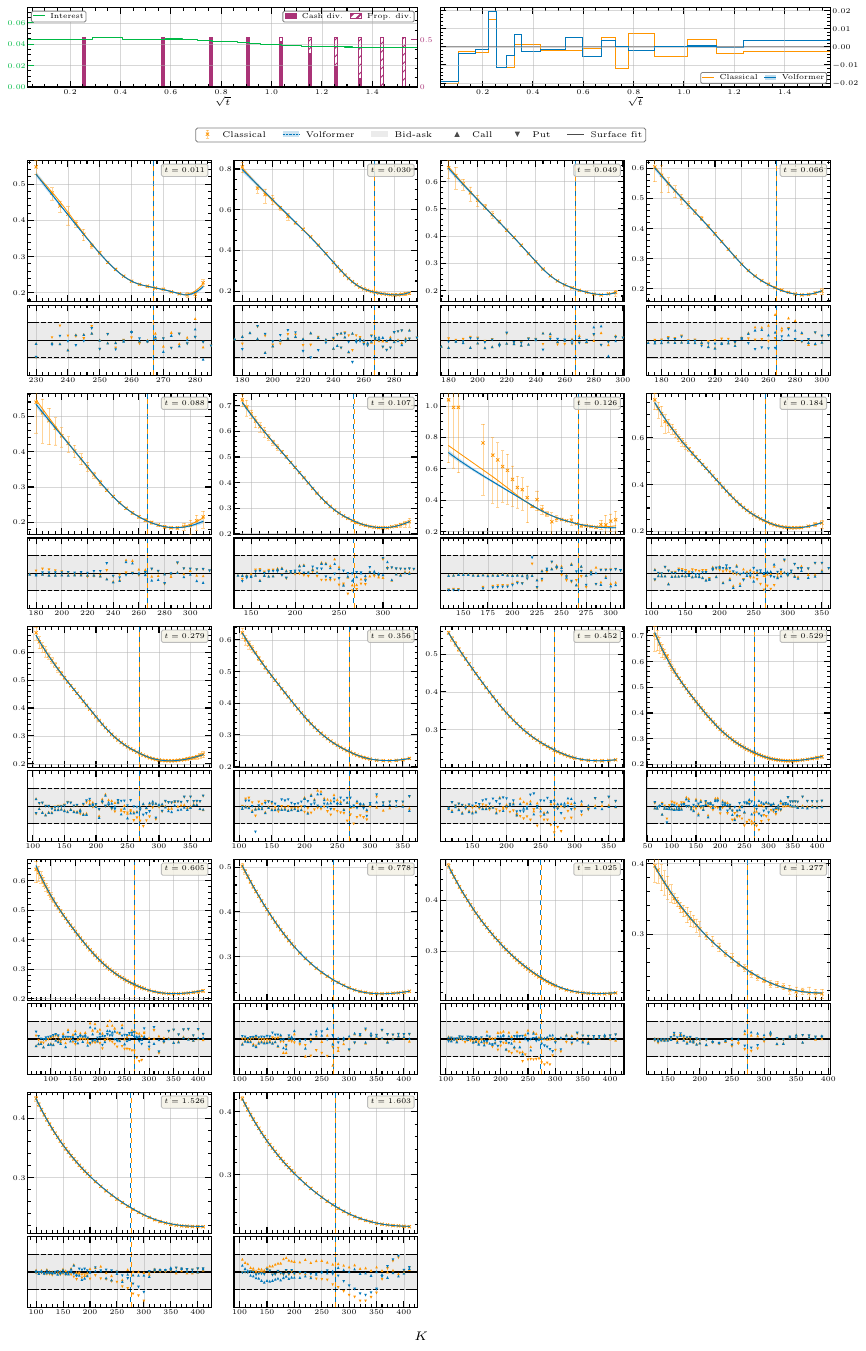}
    \caption{Calm market: JPM snapshot of 9 June 2025.}
    \label{fig:period-calm-jpm}
\end{figure}

\begin{figure}[p]
    \centering
    \includegraphics[height=0.93\textheight]{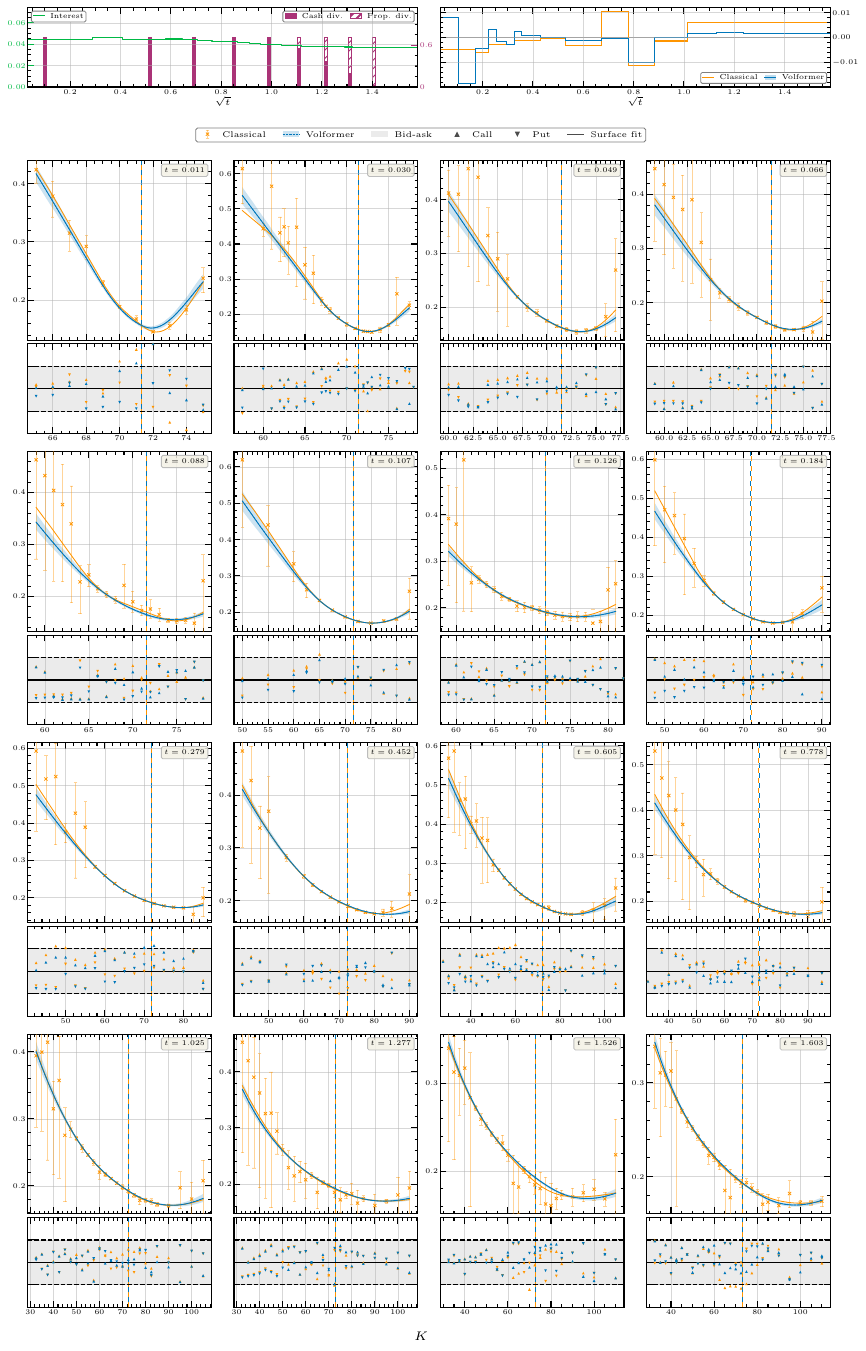}
    \caption{Calm market: KO snapshot of 9 June 2025.}
    \label{fig:period-calm-ko}
\end{figure}

\begin{figure}[p]
    \centering
    \includegraphics[height=0.93\textheight]{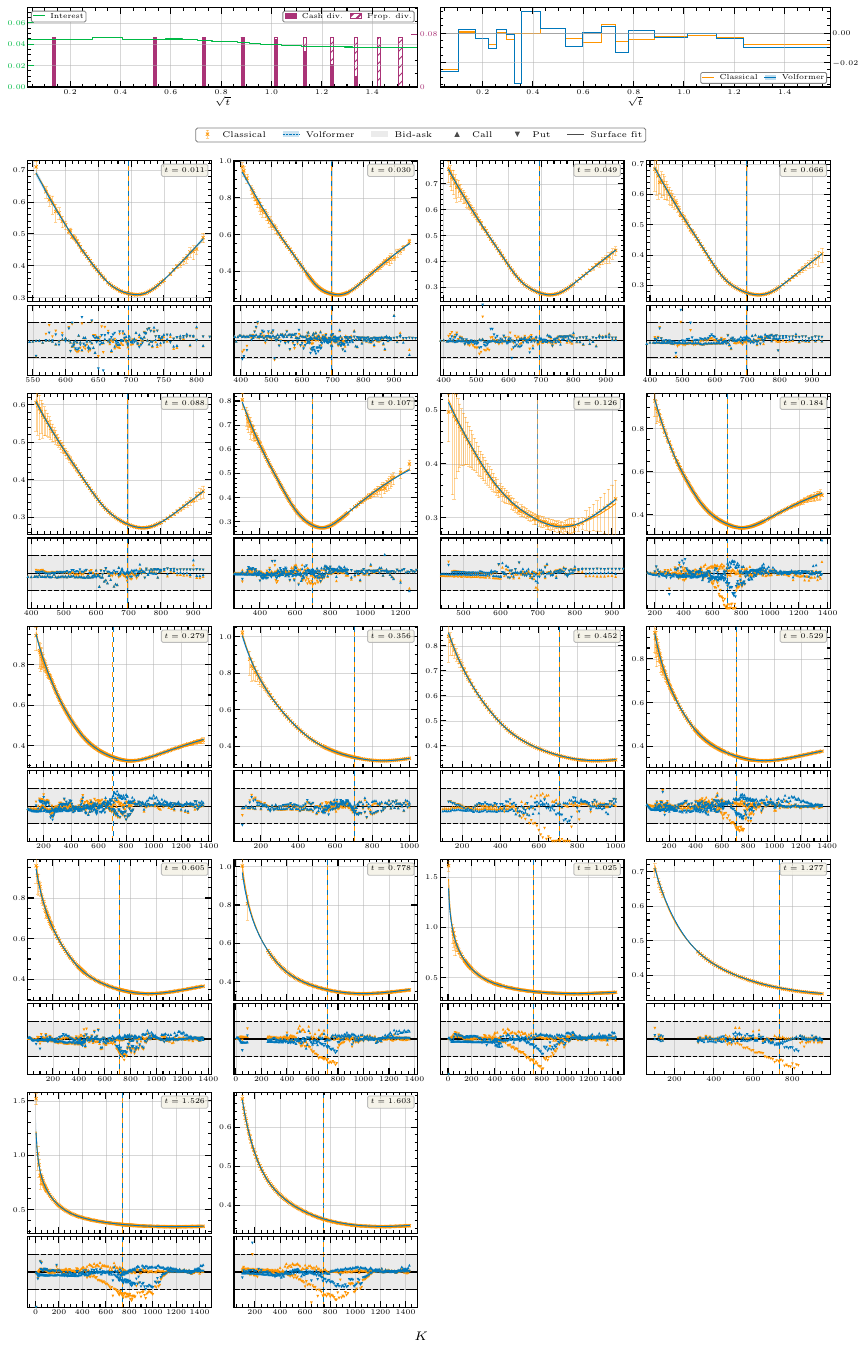}
    \caption{Calm market: META snapshot of 9 June 2025.}
    \label{fig:period-calm-meta}
\end{figure}

\begin{figure}[p]
    \centering
    \includegraphics[height=0.93\textheight]{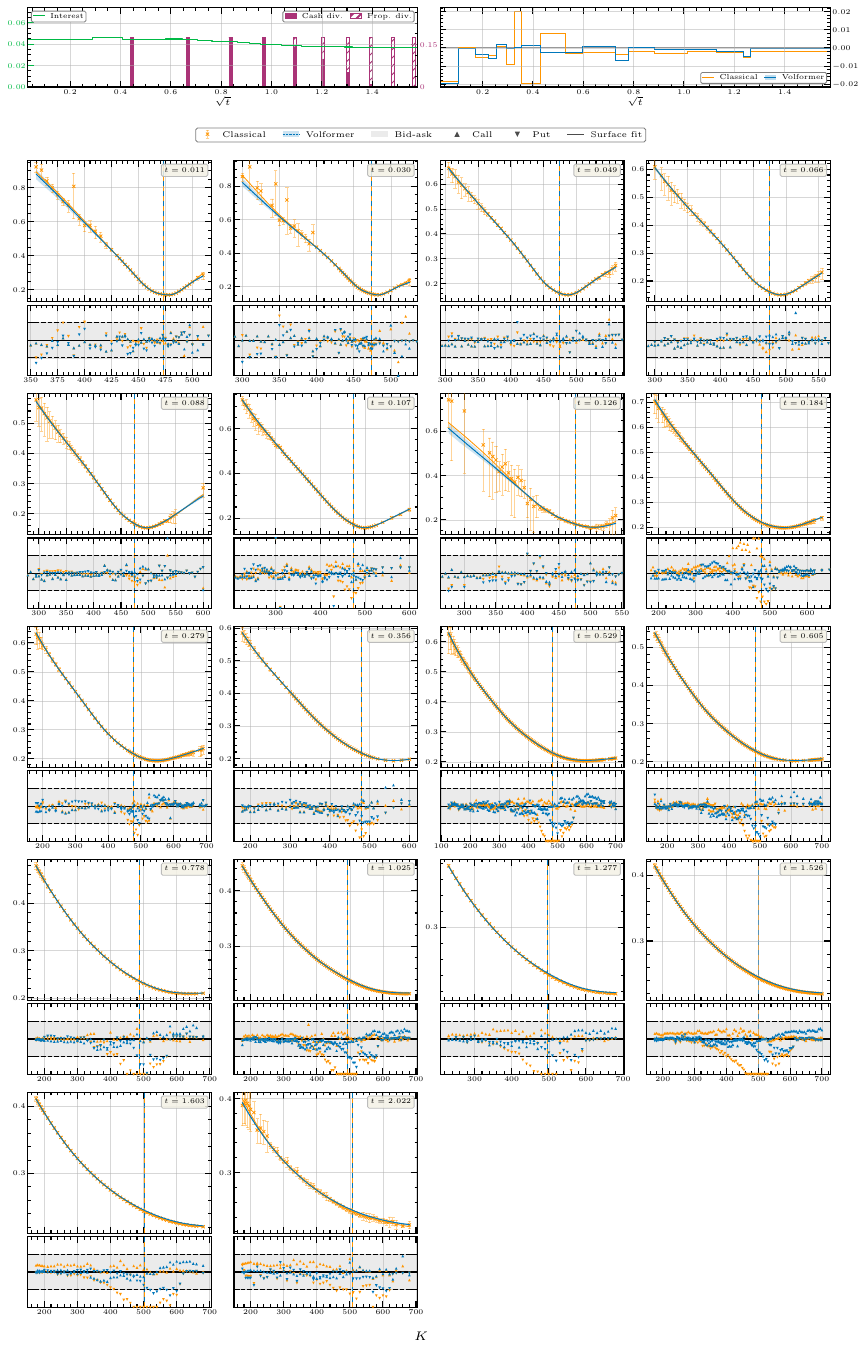}
    \caption{Calm market: MSFT snapshot of 9 June 2025.}
    \label{fig:period-calm-msft}
\end{figure}

\begin{figure}[p]
    \centering
    \includegraphics[height=0.93\textheight]{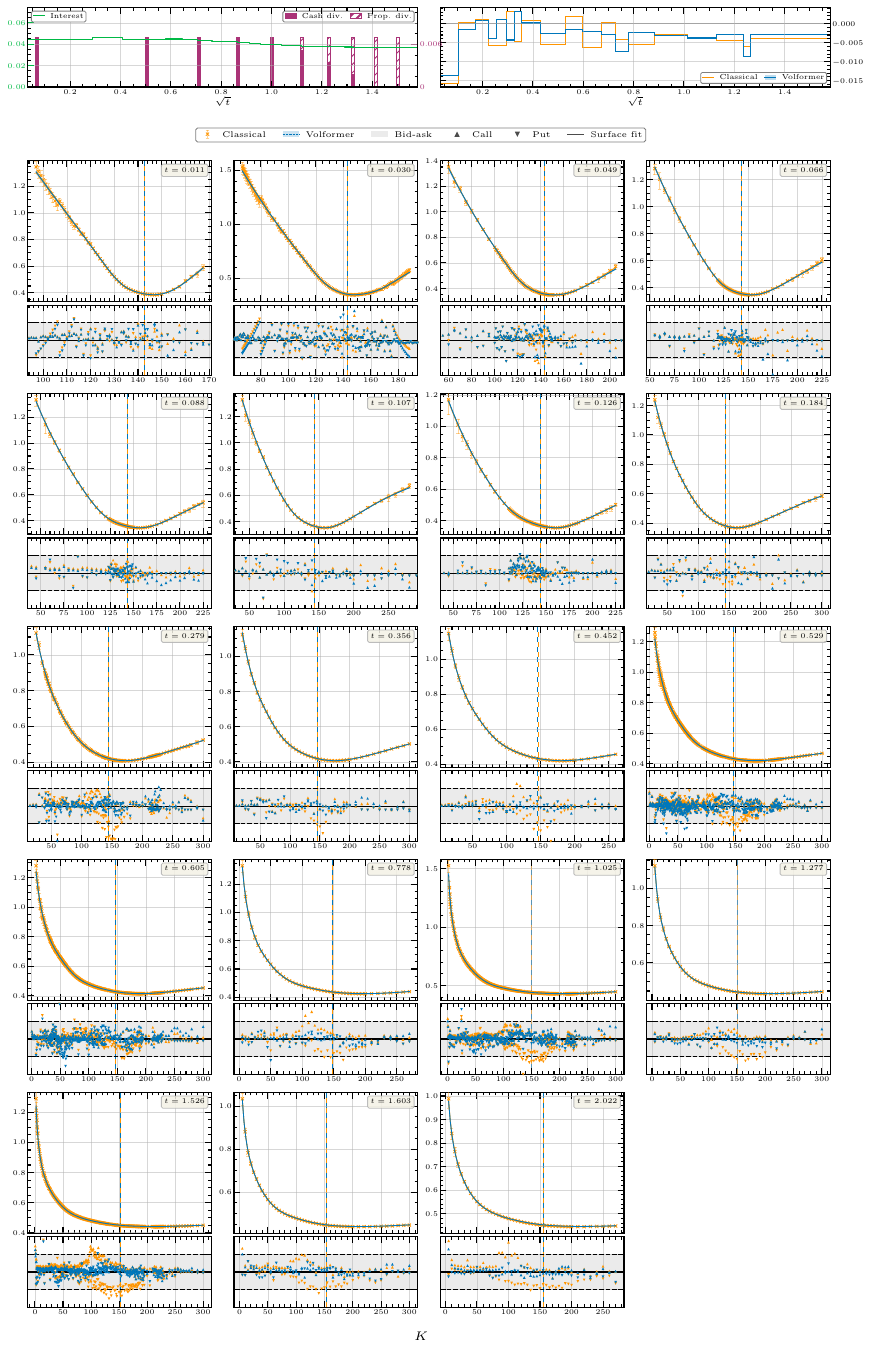}
    \caption{Calm market: NVDA snapshot of 9 June 2025.}
    \label{fig:period-calm-nvda}
\end{figure}

\begin{figure}[p]
    \centering
    \includegraphics[height=0.93\textheight]{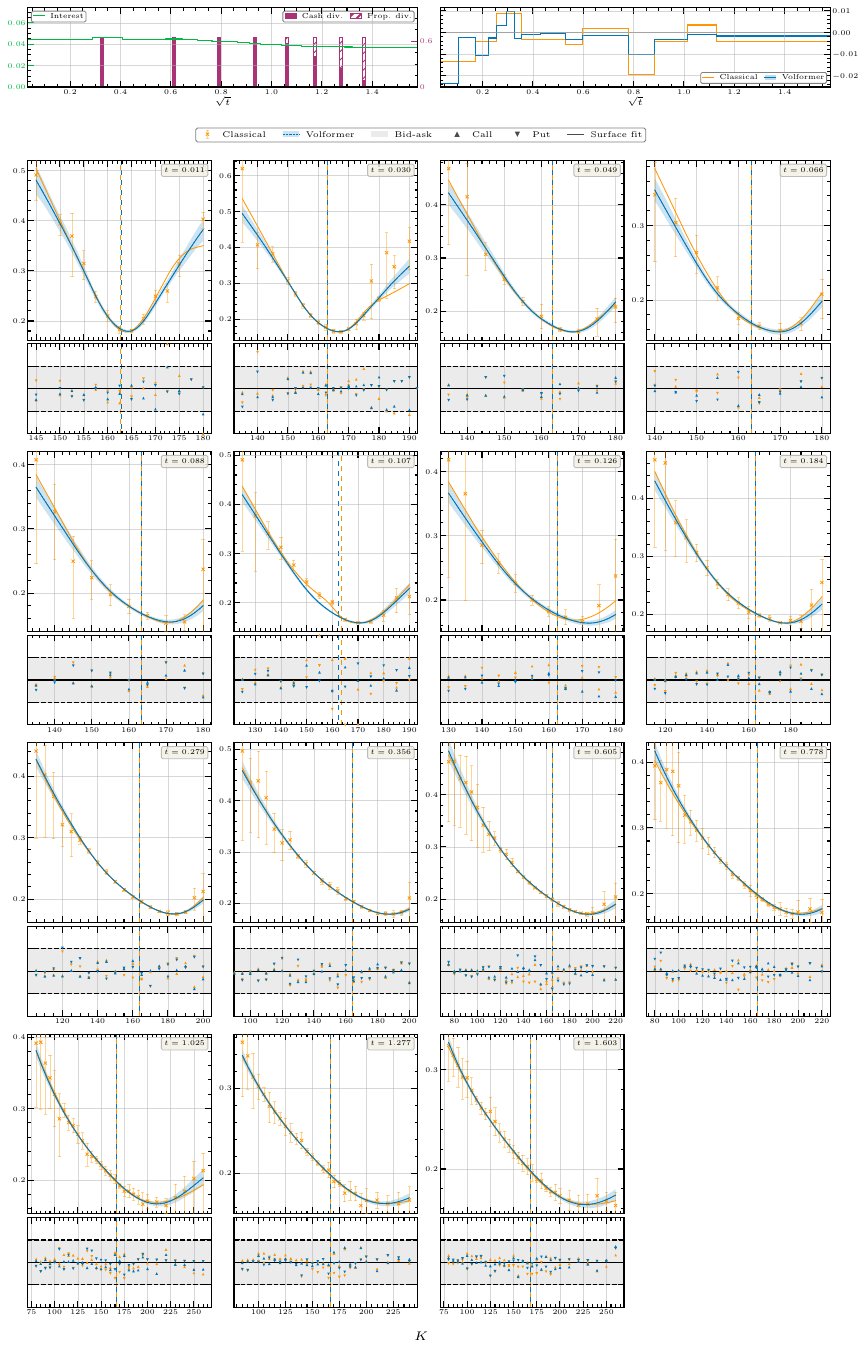}
    \caption{Calm market: PG snapshot of 9 June 2025.}
    \label{fig:period-calm-pg}
\end{figure}

\begin{figure}[p]
    \centering
    \includegraphics[height=0.93\textheight]{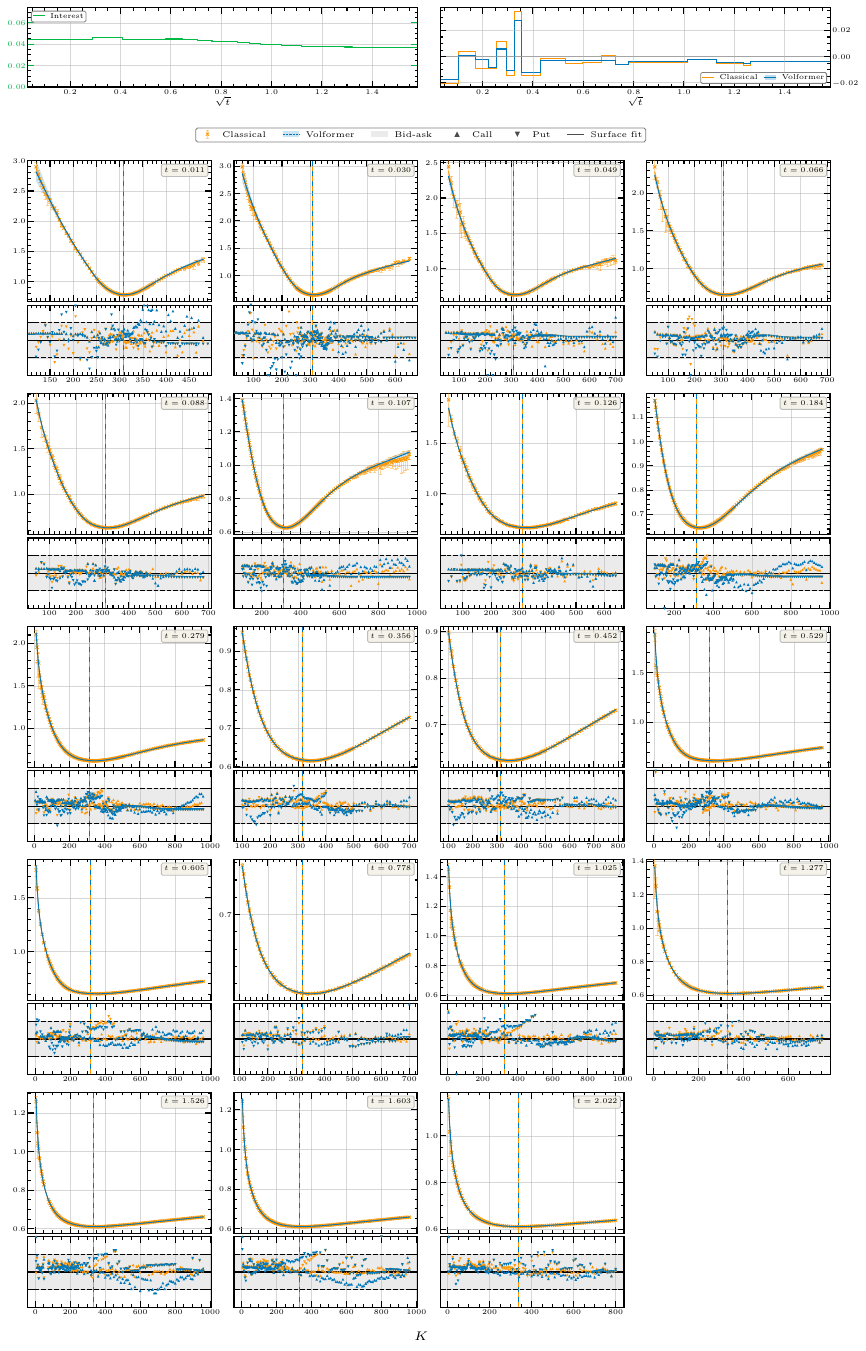}
    \caption{Calm market: TSLA snapshot of 9 June 2025.}
    \label{fig:period-calm-tsla}
\end{figure}

\begin{figure}[p]
    \centering
    \includegraphics[height=0.93\textheight]{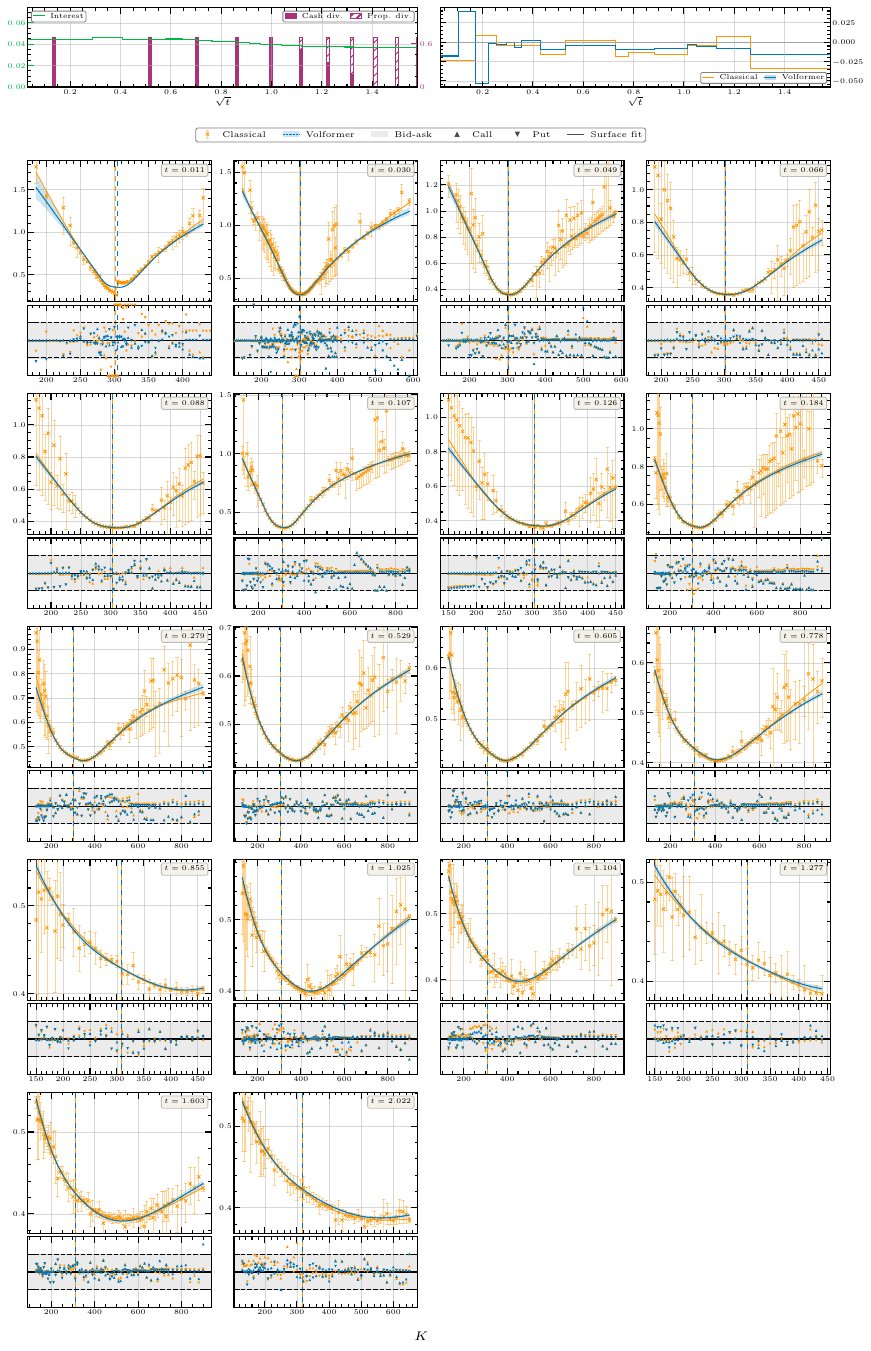}
    \caption{Calm market: UNH snapshot of 9 June 2025.}
    \label{fig:period-calm-unh}
\end{figure}

\begin{figure}[p]
    \centering
    \includegraphics[height=0.93\textheight]{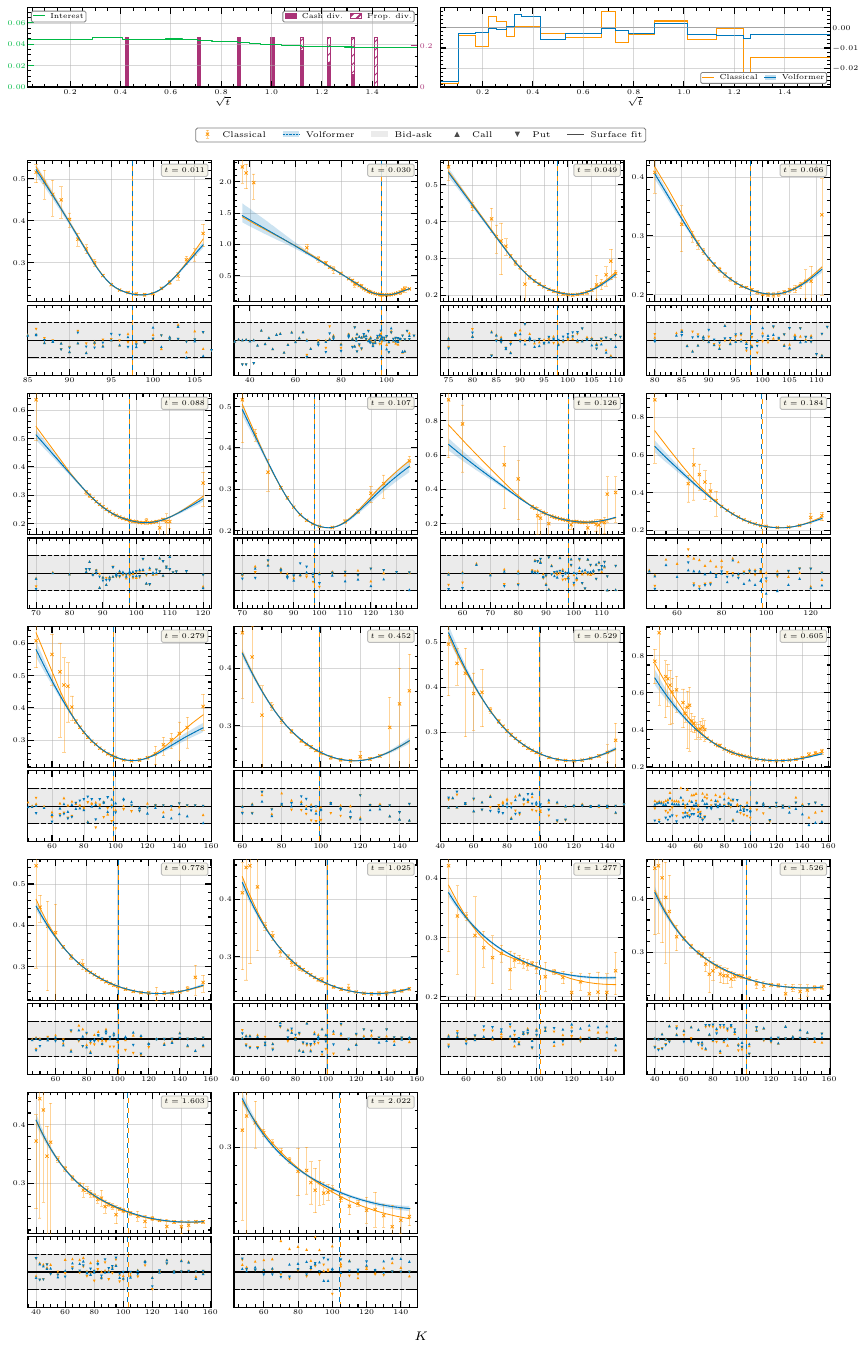}
    \caption{Calm market: WMT snapshot of 9 June 2025.}
    \label{fig:period-calm-wmt}
\end{figure}

\begin{figure}[p]
    \centering
    \includegraphics[height=0.93\textheight]{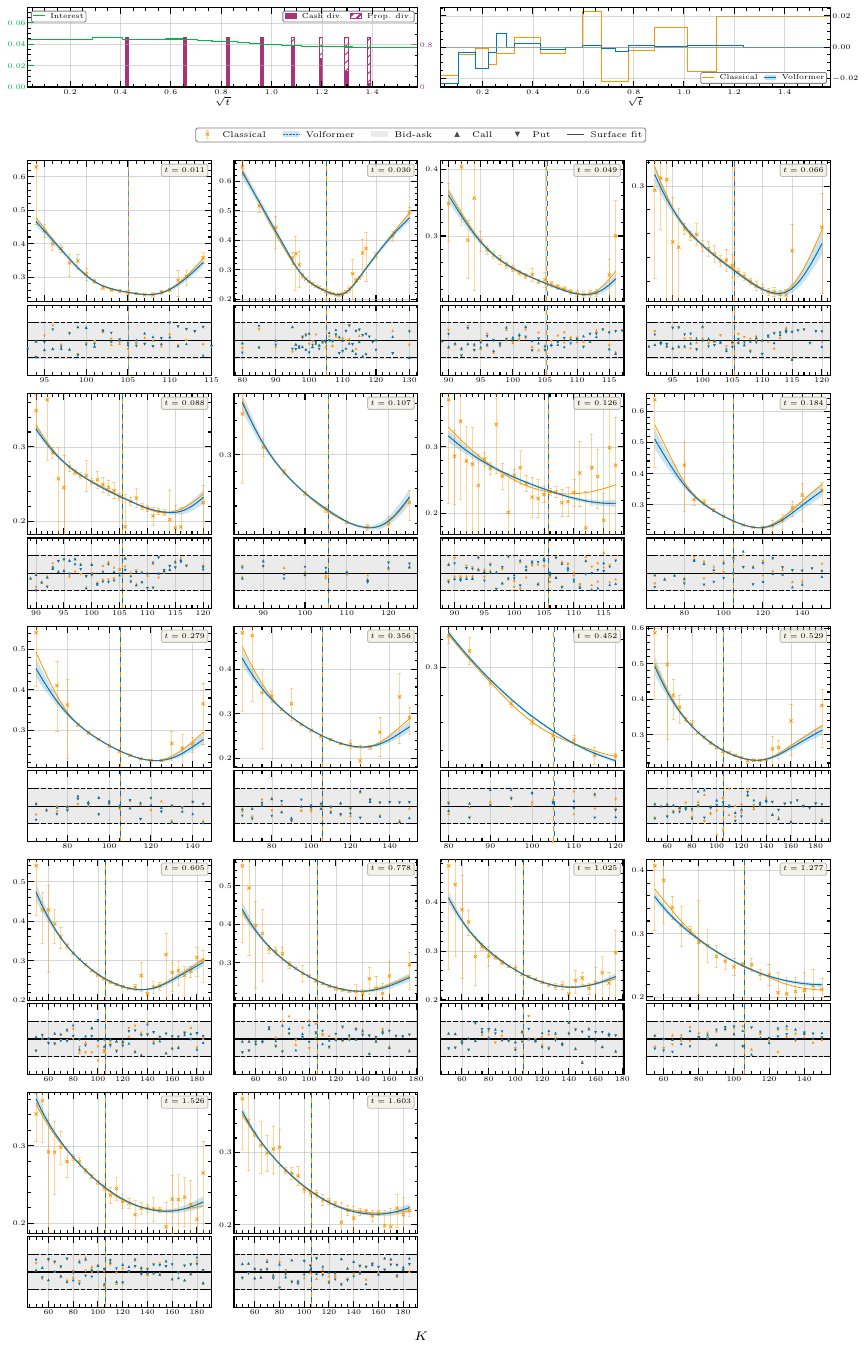}
    \caption{Calm market: XOM snapshot of 9 June 2025.}
    \label{fig:period-calm-xom}
\end{figure}

\begin{figure}[p]
    \centering
    \includegraphics[height=0.93\textheight]{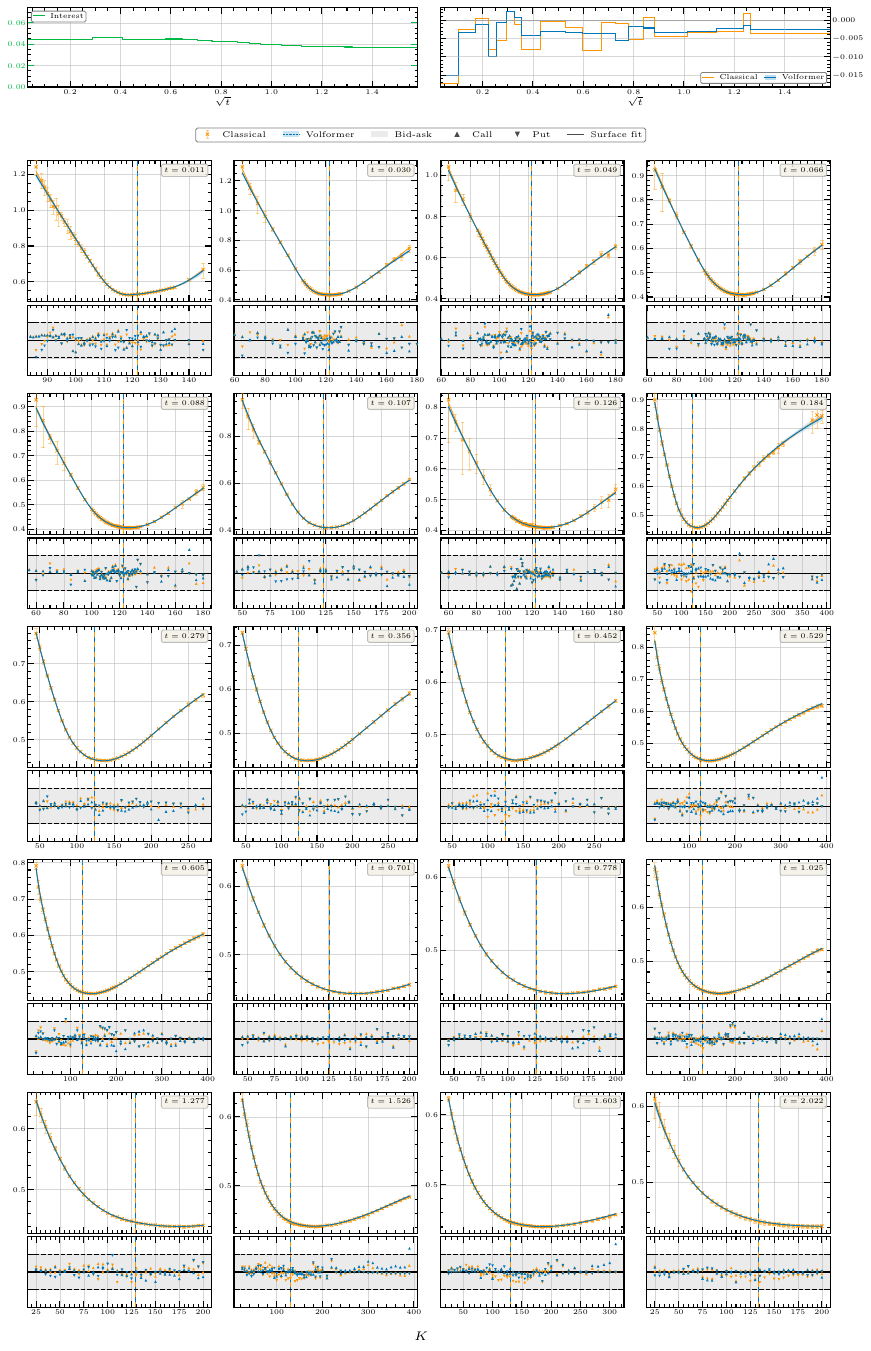}
    \caption{Calm market: AMD snapshot of 9 June 2025.}
    \label{fig:period-calm-amd}
\end{figure}

\begin{figure}[p]
    \centering
    \includegraphics[height=0.93\textheight]{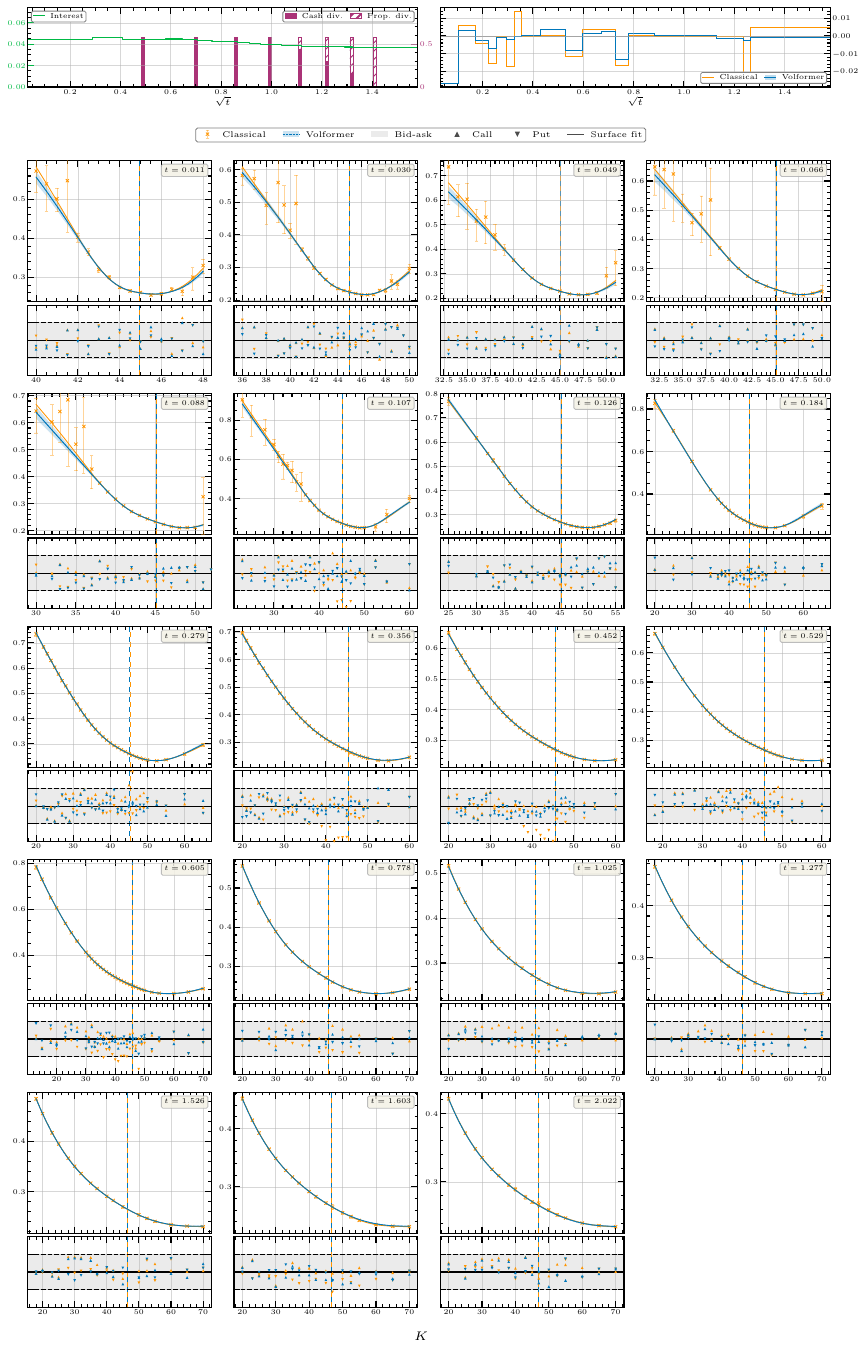}
    \caption{Calm market: BAC snapshot of 9 June 2025.}
    \label{fig:period-calm-bac}
\end{figure}

\begin{figure}[p]
    \centering
    \includegraphics[height=0.93\textheight]{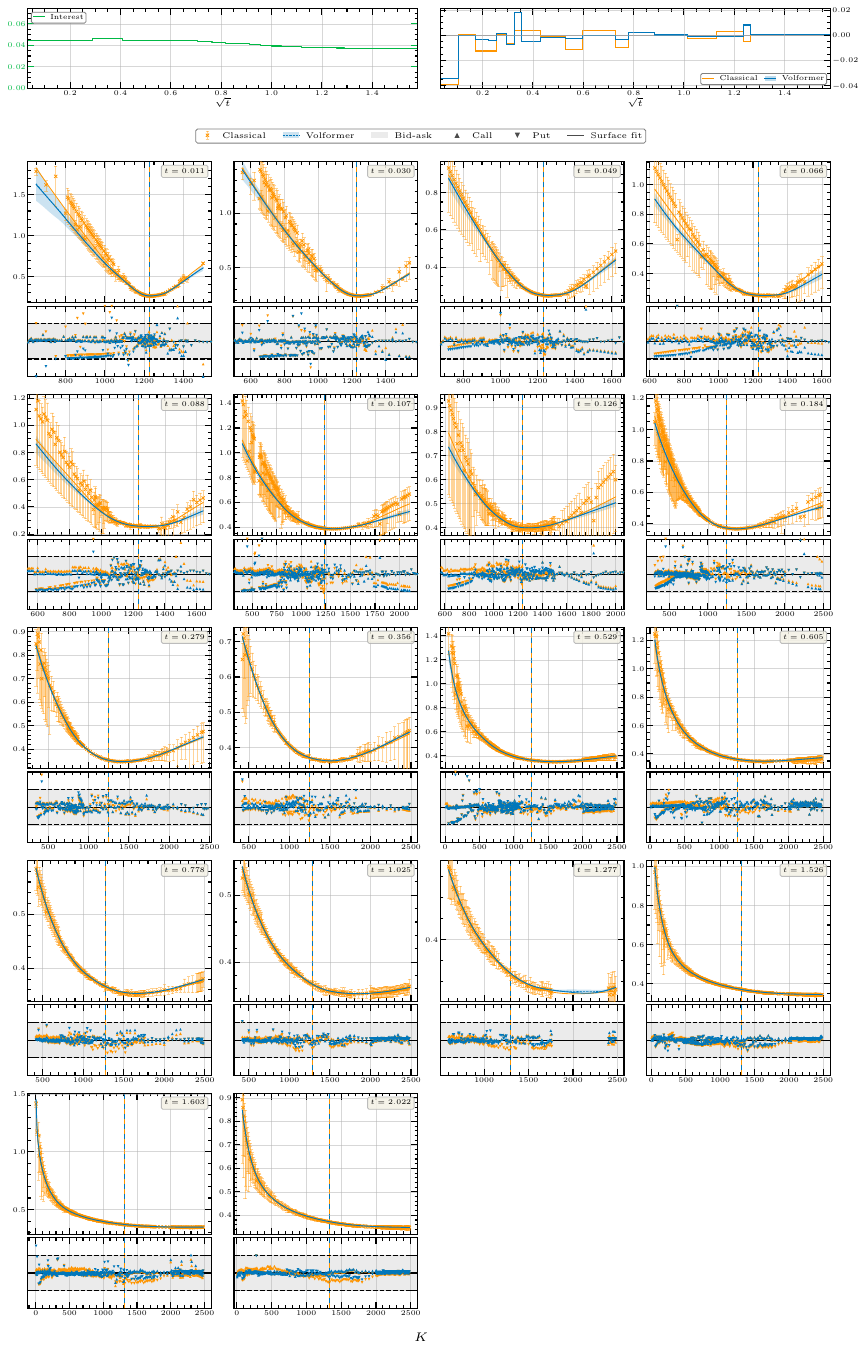}
    \caption{Calm market: NFLX snapshot of 9 June 2025.}
    \label{fig:period-calm-nflx}
\end{figure}

\begin{figure}[p]
    \centering
    \includegraphics[height=0.93\textheight]{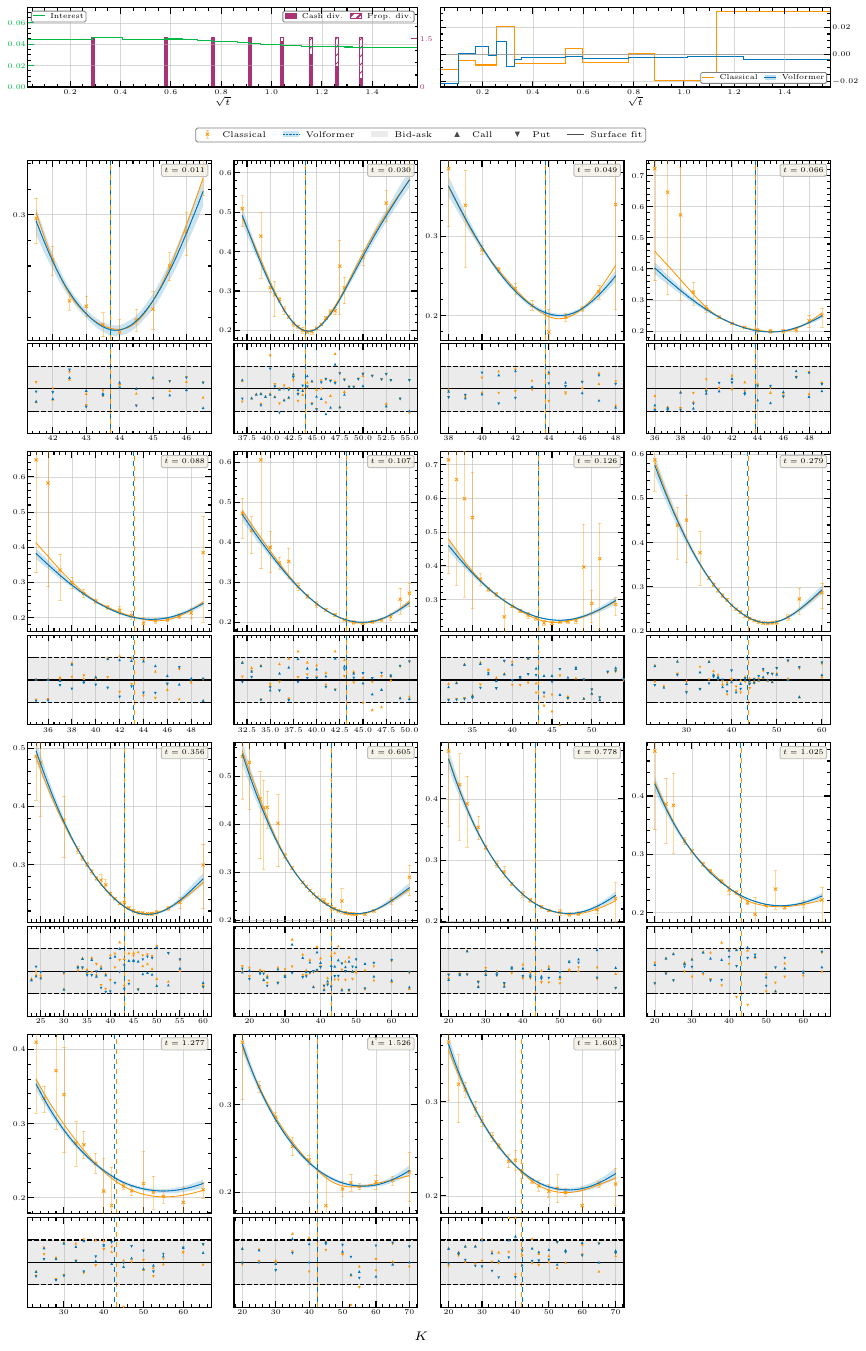}
    \caption{Calm market: VZ snapshot of 9 June 2025.}
    \label{fig:period-calm-vz}
\end{figure}

\end{document}